\documentclass[12pt]{article}
\usepackage{etoolbox}
\usepackage{lmodern}
\usepackage{amsmath,amssymb,amsthm,mathtools,bm}
\usepackage{graphicx}
\usepackage{enumerate}
\usepackage{natbib}
\usepackage{url}
\usepackage{booktabs,multirow,longtable,array}
\usepackage{adjustbox}

\usepackage[dvipsnames]{xcolor}
\usepackage[colorlinks=true,citecolor=blue!60!black,linkcolor=blue!60!black,urlcolor=blue!60!black]{hyperref}

\newtheorem{theorem}{Theorem}
\newtheorem{proposition}{Proposition}
\newtheorem{lemma}{Lemma}
\newtheorem{corollary}{Corollary}
\theoremstyle{definition}
\newtheorem{definition}{Definition}
\newtheorem{assumption}{Assumption}
\theoremstyle{remark}
\newtheorem{remark}{Remark}

\newcommand{\tr}{\operatorname{tr}}
\newcommand{\KL}{\mathrm{KL}}
\newcommand{\R}{\mathbb{R}}
\newcommand{\E}{\mathbb{E}}
\newcommand{\Var}{\operatorname{Var}}
\newcommand{\range}{\operatorname{range}}
\newcommand{\Pp}{P_m^{\perp}}
\newcommand{\Qp}{Q_{\perp}}
\newcommand{\Sp}{S_{\perp}}
\newcommand{\Tp}{T_{\perp}}

\AtBeginEnvironment{table}{\spacingset{1.15}}
\AtBeginEnvironment{figure}{\spacingset{1.15}}
\AtBeginEnvironment{algorithm}{\spacingset{1.15}}
\hypersetup{pdftitle={Extended-Krylov Inverse Compression with a Trace-Matched Remainder for Large Gaussian Posterior Covariances},pdfauthor={Hsin-Hsiung Huang and Kazuyoshi Yata}}
\begin{document}
\addtocontents{toc}{\protect\setcounter{tocdepth}{-1}}

\def\spacingset#1{\renewcommand{\baselinestretch}%
{#1}\small\normalsize} \spacingset{1}

{
  \title{\bf Extended-Krylov Inverse Compression with a Trace-Matched Remainder for Large Gaussian Posterior Covariances}
  \author{Hsin-Hsiung Huang\thanks{
    Corresponding author. Email: \href{mailto:Hsin-Hsiung.Huang@ucf.edu}{\texttt{Hsin-Hsiung.Huang@ucf.edu}}.
    H.-H. Huang acknowledges support from the National Science Foundation under grants DMS-1924792 and DMS-2318925. Both authors acknowledge support from the National Institutes of Health (NIH), National Institute of Allergy and Infectious Diseases (NIAID), under R01 award R01AI206603.}\hspace{.2cm}\\
    Dr.\ Yvette Kanouff School of Data, Mathematical, and Statistical\\
    Sciences, University of Central Florida, Orlando, FL 32816, USA\\
    and \\
    Kazuyoshi Yata \\
    Institute of Mathematics,\\
    University of Tsukuba, Tsukuba, Ibaraki, Japan}
  \date{}
  \renewcommand{\thefootnote}{$\ast$}
  \maketitle
  \renewcommand{\thefootnote}{\arabic{footnote}}
  \setcounter{footnote}{0}
}

\bigskip
\begin{abstract}
A covariance approximation can match the posterior trace yet severely understate uncertainty in a local contrast. We study an extended-Krylov compression of the inverse precision with a trace-matched isotropic remainder. The solves used to estimate the trace also yield observations with covariance equal to the square of the unresolved covariance. We characterize when principal components of these responses recover residual spikes and show how Gaussian probes allow sparse recovery beyond the conventional transition. For Gaussian or Rademacher probes, we bound the Kullback--Leibler (KL) penalty for estimating the enlarged covariance and give a computable interval for the gain in KL loss after adaptive selection. In a Poisson mapping simulation with 4,096 latent variables, sparse augmentation increased the mean fraction of cluster variance retained from 28\% to 80\% and coverage from 62\% to 92\%. The fit used 24\% more matrix--vector products, excluding optional verification. A larger basis was more accurate, and including five known contrasts directly recovered their variances to numerical precision. In US county surveillance data, the choice of coordinates mattered more than augmentation. These comparisons distinguish repeated-data coverage in simulation from agreement with a fitted Laplace Gaussian in applications.
\end{abstract}

\noindent%
\vfill

\newpage
\spacingset{1.9} %

\section{Introduction}\label{sec:intro}
Suppose that a public health analyst wants uncertainty intervals for the average log rate in each of several sparsely observed areas. The fitted latent Gaussian model gives a precision matrix $A$ and a covariance $C=A^{-1}$. For a short list of known contrasts $a$, one can solve $Ax=a$ and report $a^\top x$. The problem changes when analysts need joint draws or will choose contrasts after fitting. A compact covariance must then represent directions that were never specified. A low-rank approximation assigns some of them zero variance. Matching the total variance removes that degeneracy but can still leave the most uncertain areas with the narrowest relative intervals.

We build an orthonormal basis $V$ from Lanczos vectors and one complementary inverse action \citep{golub2010matrices,druskin1998extended,simoncini2007lyapunov}. The retained block is the compression $V^\top A^{-1}V$, which generally differs from the Galerkin matrix $(V^\top AV)^{-1}$. We spread the remaining trace uniformly over the orthogonal complement. The same trace solves can identify directions that deserve their own variance before the approximation is used.

Three questions arise. Can a few probes estimate total residual variance? Which directions can the probes recover? Does adding estimated directions improve the fitted covariance? A concentrated trace need not imply an isotropic remainder or a consistent eigenvector. In particular, the trace concentration ratio differs from the NSSE criterion of \citet{aoshima2018two}.

\subsection{Related work and what is new}\label{sec:related}
Krylov covariance approximations predate this work. \citet{schneider2001krylov,schneider2003krylov} used Lanczos methods for linear estimates, error variances and random-field sampling. Their prior-minus-low-rank construction corresponds to an unresolved prior remainder; \citet{spantini2015optimal} characterise its optimal low-rank version. \citet{liu2022large} use conjugate gradients and stochastic Lanczos quadrature for large spatial likelihoods, with consistency under increasing iteration counts and bounded condition numbers. \citet{lu2026optimal} study Krylov shrinkage filters and oracle risk under proportional asymptotics. These targets differ from a reusable full-rank posterior covariance.

Randomized range finding already uses sketches $Y=D\Xi$ \citep{halko2011finding}, and Hutch++ combines range approximation with independent residual trace estimation \citep{meyer2021hutch}. Our contribution is the statistical analysis of inverse responses from covariance trace estimation, their reuse after data-dependent augmentation, and error bounds for the resulting covariance. The responses have covariance $D^2$, connecting the construction to established noise-reduction and sparse PCA theory \citep{yata2012effective,yata2013pca,yata2025automatic}. The ideal compression preserves bilinear forms within its retained space and gives every contrast positive variance. Supplementary Table~\ref{S-tab:related} compares the objects and guarantees.

\subsection{Contributions}\label{sec:contrib}
\begin{figure}[tbp]\centering\includegraphics[width=.84\textwidth]{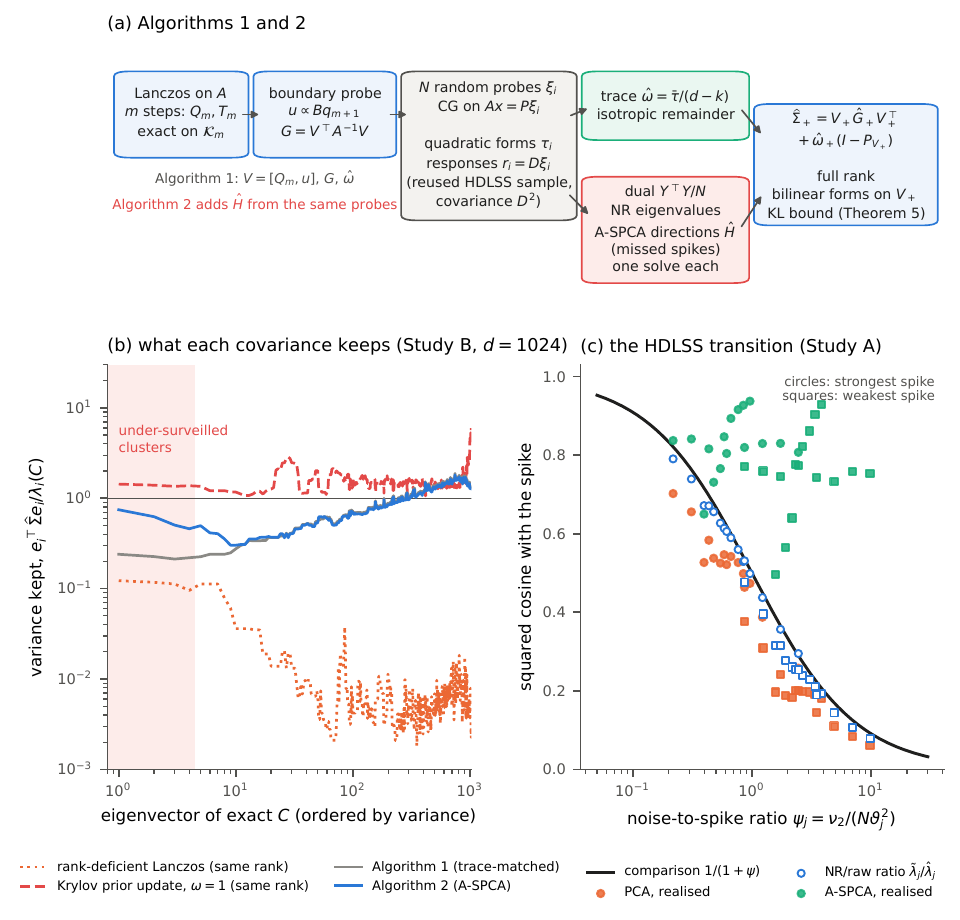}
\caption{The construction and why the remainder matters. (a) Algorithms~1 and~2: the ideal covariance preserves bilinear forms within $\range V$, and the trace probes also return responses $r_i=D\xi_i$, an HDLSS sample obtained from the same solves with covariance $D^2$. (b) Variance kept along each eigenvector of the exact covariance, $e_i^\top\widehat\Sigma e_i/\lambda_i(C)$, for one Study~B dataset ($d=1024$; rolling median). At the rank of Algorithm~2, the rank-deficient Lanczos covariance discards variance outside its Krylov space and the Krylov prior update ($\omega=1$) keeps too much; the trace-matched remainder stays within a factor of about three. The shaded leading directions are the under-surveilled cluster means, which Algorithm~1 understates and Algorithm~2 recovers. (c) Study~A cell means compared with the curve $1/(1+\psi_j)$ and the response-based ratio $\tilde\lambda_j/\hat\lambda_j$. Study~A is a boundary design for sparse recovery; the sharp-limit theorem is checked separately in Supplementary Table~\ref{S-tab:sharp}.}\label{fig:concept}\end{figure}

For the residual covariance $D=(I-VV^\top)C(I-VV^\top)$, the exact responses $D\xi_i$ form a high-dimension, low-sample-size (HDLSS) sample. Theorem~\ref{thm:spikes} relates classical direction recovery to the bulk energy per probe relative to a squared spike. A Gaussian embedding transfers the automatic sparse PCA (A-SPCA) result of \citet{yata2025automatic} to known-mean responses (Proposition~\ref{prop:aspca}). Noise reduction (NR) here corrects sampling distortion of covariance eigenvalues. Figure~\ref{fig:concept} illustrates why the distinction matters for interval widths.

Our covariance analysis separates two comparisons. Against the leading residual eigenspace, a Kullback--Leibler (KL) bound accounts for the coupling of retained and omitted directions (Theorem~\ref{thm:kl}). Against the original fit, we quantify how much estimation error can offset the gain from enlarging the space (Proposition~\ref{prop:adaptive}). The latter comparison allows the same probes to determine both the directions and their number, even when solves are inexact. It requires no sparse recovery assumption.

We compare sparse augmentation with a larger basis and with direct inclusion of the target contrasts. Simulations measure both approximation error and coverage under repeated sampling. Applications assess agreement with a conditional Gaussian reference and time both exact and approximate evaluation of the same county contrasts.

\section{Setting and notation}
\label{sec:setting}

\subsection{Latent Gaussian models and the Laplace approximation}
Let $y=(y_1,\ldots,y_{n_{\rm obs}})^\top$ be observations with conditionally independent likelihood $\prod_{i=1}^{n_{\rm obs}}p(y_i\mid\eta_i,\theta)$, where $\eta=o+Zx$, $o\in\mathbb R^{n_{\rm obs}}$ is a known offset and $Z\in\mathbb R^{n_{\rm obs}\times d}$ is the design matrix. The latent field has prior $x\sim N\{\mu_0,Q(\theta)^{-1}\}$, with positive definite prior precision $Q(\theta)$. At the posterior mode $\hat x$, define
\[
W=\operatorname{diag}\left\{-\left.\frac{\partial^2\log p(y_i\mid\eta_i,\theta)}{\partial\eta_i^2}\right|_{\eta=o+Z\hat x}\right\},\quad H=Z^\top WZ,\quad A=Q+H,\quad C=A^{-1}.
\]
\begin{assumption}[Model and spectral bounds]\label{ass:model}
The prior precision $Q$ is positive definite, the negative log-likelihood is convex in $\eta$ at the mode, so that $W\succeq0$, and certified bounds $0<\lambda_{lo}\le\lambda_{\min}(A)\le\lambda_{\max}(A)\le\lambda_{hi}$ are available.
\end{assumption}
Under Assumption~\ref{ass:model}, $A\succ0$ and $A\succeq Q$; in particular $\lambda_{lo}=\lambda_{\min}(Q)$ is admissible. Poisson and Bernoulli models with canonical links satisfy the convexity condition at every point. The fitted Laplace approximation is $N(\hat x,C)$, conditional on the stated hyperparameters $\theta$ \citep{rue2009approximate}. Up to a constant independent of $\theta$,
\begin{equation}\label{eq:laplace-ml}
\log p(y\mid\theta)\approx \log p(y\mid\hat x,\theta)-\tfrac12(\hat x-\mu_0)^\top Q(\hat x-\mu_0)+\tfrac12\log\det Q-\tfrac12\log\det A.
\end{equation}
The general formula uses the observed likelihood Hessian. A Fisher-information substitute would define a different Gaussian approximation and must be identified explicitly. The empirical analyses below fix hyperparameters; they do not integrate their uncertainty.

The core algorithm accesses the $d\times d$ precision only through $v\mapsto Av$. Write $\lambda_j(A)$ for its ordered eigenvalues, $\lambda_{\max}=\lambda_1(A)\ge\cdots\ge\lambda_d(A)=\lambda_{\min}>0$, and $\kappa=\lambda_{\max}/\lambda_{\min}$. A certified interval satisfies $0<\lambda_{lo}\le\lambda_{\min}\le\lambda_{\max}\le\lambda_{hi}$. In particular, $\lambda_{\min}(Q)$ is a lower bound. Dense references in experiments are outside the core algorithm.

\subsection{Notation and conventions}
Vectors have Euclidean norm $\|\cdot\|_2$; for matrices $\|\cdot\|_2$ is the spectral norm and $\|\cdot\|_F$ the Frobenius norm. An unsubscripted norm has the corresponding meaning. The identity $I$ has the dimension required by its expression. All basis matrices have orthonormal columns. A hat denotes a computed or stochastic quantity; an unadorned quantity is its stated exact target. An oracle comparison uses exact inverse information and is not a feasible zero-cost method. Limits in the spike section concern sequences of operators indexed by $d$; computational-depth limits elsewhere hold the operator fixed.

Table~\ref{S-tab:notation} of the Supplement lists every symbol with its dimension.

\subsection{Lanczos facts}
For a nonzero $b\in\mathbb R^d$, set $q_1=b/\|b\|_2$. Before invariant-subspace breakdown, $m$ steps of the Lanczos algorithm (with full re-orthogonalisation) return $Q_m=[q_1,\dots,q_m]$,
a symmetric tridiagonal $T_m\succ0$, $\beta_m>0$ and a unit vector $q_{m+1}\perp\range Q_m$ with
$AQ_m=Q_mT_m+\beta_mq_{m+1}e_m^\top$. Let $P_m=Q_mQ_m^\top$, $\Pp=I-P_m$, and let $\Qp$ be an orthonormal basis of
$\range\Pp$ whose first column is $q_{m+1}$; it is used only in proofs. Write $\Tp=\Qp^\top A\Qp$,
$t=T_m^{-1}e_m$, $\gamma=\beta_m^2(T_m^{-1})_{mm}$, and $\Sp=\Tp-\gamma e_1e_1^\top$.

\begin{lemma}[Block structure]\label{lem:blocks}
$Q_m^\top A\Qp=\beta_me_me_1^\top$, and in the basis $[Q_m,\Qp]$ the blocks of $A^{-1}$ are
$\Qp^\top A^{-1}\Qp=\Sp^{-1}$, $Q_m^\top A^{-1}Q_m=T_m^{-1}+\beta_m^2 s_{11}tt^\top$ and
$Q_m^\top A^{-1}\Qp=-\beta_m t(\Sp^{-1}e_1)^\top$, where $s_{11}=(\Sp^{-1})_{11}$.
\end{lemma}

We write $B:=\Pp A^{-1}\Pp=\Qp\Sp^{-1}\Qp^\top$ for the covariance on the unexplored space and $p_j=e_1^\top\Sp^{-j}e_1$ for positive integers $j$; thus $s_{11}=p_1$. Each $e_j$ denotes the standard coordinate vector of the dimension required by its matrix product.

\section{\texorpdfstring{The corrected covariance as an extended-Krylov\\ compression}{The corrected covariance as an extended-Krylov compression}}
\label{sec:method}

\subsection{Definition and characterisation}
Let $q_\perp=Bq_{m+1}$, $u=q_\perp/\|q_\perp\|$, $V=[Q_m,u]\in\R^{d\times k}$ with $k=m+1$, and $P_V=VV^\top$.

\begin{definition}\label{def:sigma}
The \emph{corrected covariance} is
\[
\Sigma_m=V\,G\,V^\top+\omega_m\,(I-P_V),\qquad G=V^\top A^{-1}V,\qquad
\omega_m=\frac{\tr A^{-1}-\tr G}{d-k}.
\]
\end{definition}
For any orthonormal $V$ of rank $k<d$, write $G_V=V^\top CV$, $\omega_V=(\tr C-\tr G_V)/(d-k)$ and $\Sigma(V)=VG_VV^\top+\omega_V(I-VV^\top)$. This notation also applies to a numerically constructed basis.
\begin{theorem}[Characterisation]\label{thm:compression}
Suppose $\beta_m>0$, $q_\perp\neq0$, and $k=m+1<d$.
\begin{enumerate}[(a)]
\item With $\sigma_u=p_3/p_2$,
\[
G=\begin{pmatrix}T_m^{-1}+\beta_m^2s_{11}tt^\top & -\beta_m p_2^{1/2}t\\ -\beta_m p_2^{1/2}t^\top & \sigma_u\end{pmatrix},
\] so $\Sigma_m$ is computable from $Q_m,T_m,\beta_m$, the scalars $s_{11},p_2,p_3$, the vector
$u$ and the scalar $\omega_m$.
\item $\range V=\mathrm{span}\{A^{-1}b,\,b,\,Ab,\dots,A^{m-1}b\}$.
\item $\tr\Sigma_m=\tr A^{-1}$, $\omega_m\in[\lambda_{\max}^{-1},\lambda_{\min}^{-1}]$, and $\Sigma_m\succ0$.
\item With $c=(I-P_V)A^{-1}u$,
\[
\Sigma_m-A^{-1}=-(uc^\top+cu^\top)+\{\omega_m(I-P_V)-(I-P_V)A^{-1}(I-P_V)\},
\]
and $\|c\|^2=p_4/p_2-(p_3/p_2)^2$. In particular $Q_m^\top(\Sigma_m-A^{-1})=0$.
\end{enumerate}
\end{theorem}

Part (d) gives exact operator action on $\range Q_m$, and $V^\top\Sigma_mV=V^\top A^{-1}V$ gives exact bilinear forms within $\range V$. In general $(\Sigma_m-A^{-1})u=-c\ne0$: operator action on all of $\range V$ is not exact. The two errors are the isotropic treatment of
the bulk $(I-P_V)A^{-1}(I-P_V)$ and the neglected coupling vector $c$, whose exact norm is determined by boundary moments through $p_4$; Algorithm~1 can evaluate an additional quadrature for $p_4$, but a finite-depth plug-in is not a certified upper bound.
Part (b) places the construction within extended (rational) Krylov methods
\citep{druskin1998extended,simoncini2007lyapunov}. The ideal extended space is reached through a complementary inverse action: $u$ comes from a solve on the complement, deflated by $Q_m$ (Section~\ref{sec:estimation}).

Section~\ref{S-sec:moved-theory} of the Supplement shows that $u$ is one step of inverse iteration on the deflated complement, so it captures the dominant unexplored direction of variance when that direction is well separated (Proposition~\ref{S-prop:inviter}).

\subsection{Geometry}
\label{sec:geometry}
Isotropy of the remainder is a statement about a metric. In this subsection, tildes denote transformed coordinates, and the basis in the transformed remainder is $\widetilde V$. For a symmetric positive definite $M$ with a factor $F$ such
that $FF^\top=M^{-1}$, apply Definition~\ref{def:sigma} to $\tilde A=F^\top AF$ with start $F^\top b$, and set
$\Sigma_m^{(M)}=F\tilde\Sigma_mF^\top$. The remainder then has covariance $\widetilde\omega_mF(I-P_{\widetilde V})F^\top$, shaped like
$M^{-1}$. For a latent Gaussian model, $M=Q$ gives $\tilde A=I+F^\top HF\succeq I$: the floor $\lambda_{\min}(\widetilde A)\ge1$
is certified, and $\widetilde\omega_m=1$ with the retained leading eigenvectors of $F^\top HF$ is the optimal low-rank prior update of
\citet{spantini2015optimal}. Our trace-matched $\widetilde\omega_m\le1$ accounts for data information that the subspace has not
resolved. The public-data experiments use a diagonal Jacobi geometry, whose application costs $O(d)$, and the prior geometry, which is cheap for their Kronecker-sum precisions.
Kullback--Leibler divergences are invariant under the congruence by $F$, so geometries can be compared through the
following identity.

\begin{corollary}[Divergence to the exact Gaussian]\label{cor:kl}
\[
\KL\{N(0,A^{-1})\,\|\,N(0,\Sigma_m)\}=\tfrac12\{\log\det G+(d-k)\log\omega_m+\log\det A\}.
\]
\end{corollary}

The simplified identity is exact only for $G=V^\top A^{-1}V$ and the exact trace-matched $\omega_m$. For an estimated surrogate $\widehat\Sigma$ one must retain
\[
\KL\{N(0,A^{-1})\|N(0,\widehat\Sigma)\}=\tfrac12\{\tr(\widehat\Sigma^{-1}A^{-1})-d+\log\det\widehat\Sigma+\log\det A\}.
\]
Our experiments use this full formula against dense references, with divergences measured in nats. A matrix-free diagnostic requires independent probes for the additional trace term; merely inserting estimated scalars into the simplified formula does not estimate $\KL\{N(0,A^{-1})\|N(0,\widehat\Sigma)\}$. It is only a diagnostic plug-in for an ideal compression, and can be inaccurate or negative (Section~\ref{S-sec:radau}). If the basis is computed, its exact-compression target is $\Sigma(\widehat V)$, not necessarily $\Sigma_m=\Sigma(V)$. Gaussian means are held identical throughout these comparisons. Throughout the empirical sections, ``exact posterior'' means the exact covariance of this fixed-hyperparameter Laplace Gaussian, not the exact posterior of the original non-Gaussian count model. Reference Gaussian interval mass is not repeated-sampling coverage.

\section{Estimation and its guarantees}
\label{sec:estimation}

\subsection{Algorithm}
The unknowns in Theorem~\ref{thm:compression} are $s_{11},p_2,p_3$ and $u$, together with $\tr A^{-1}-\tr G$.
The quadrature version of Algorithm~1 uses at most $m+l_b+Nl$ matrix--vector products. Figure~\ref{fig:concept}(a) shows the steps of Algorithms~1 and~2. A \emph{boundary probe} is $l_b$ steps
of Lanczos on $\Pp A\Pp$ (each new vector re-projected onto $\range\Pp$) started at $q_{m+1}$. It yields a Jacobi
matrix $\Theta_b$ and basis $W_b$. By Lemma~\ref{S-lem:boundary} of the Supplement, $\Theta_{b,\gamma}=\Theta_b-\gamma
e_1e_1^\top$ is the $l_b$-step Lanczos matrix of $\Sp$, so $e_1^\top\Theta_{b,\gamma}^{-j}e_1$ are Gauss quadratures for
$p_j$ and $W_b\Theta_{b,\gamma}^{-1}e_1$ is the conjugate gradient approximation of $q_\perp$. The remainder trace is
$\tr\Sp^{-1}=\tr\Tp^{-1}+c_{\mathrm{SM}}$ with the Sherman--Morrison term $c_{\mathrm{SM}}=\gamma a_2/\delta$, where
$a_j=e_1^\top\Tp^{-j}e_1$ and $\delta=1-\gamma a_1$. The term $\tr\Tp^{-1}$ is estimated by re-projected stochastic
Lanczos quadrature (P-SLQ) with $N$ Rademacher probes of depth $l$.

\paragraph{Algorithm 1. Base estimator.}\label{alg:main}
\begin{enumerate}
\item Supply the operator, start, $m,l_b,N,l$ and certified positive spectral bounds. Run reorthogonalized Lanczos to obtain $Q_m,T_m,\beta_m,q_{m+1}$.
\item If $\beta_m>0$, set $t=T_m^{-1}e_m$, $\gamma=\beta_m^2t_m$. Run the boundary probe, form $\Theta_{b,\gamma}=\Theta_b-\gamma e_1e_1^\top$, and compute $\hat a_j=e_1^\top\Theta_b^{-j}e_1$ and $\hat p_j=e_1^\top\Theta_{b,\gamma}^{-j}e_1$.
\item Set $\hat\delta=1-\gamma\hat a_1$, $\hat c=\gamma\hat a_2/\hat\delta$, $\hat\sigma_u=\hat p_3/\hat p_2$ and $\hat u=W_b\Theta_{b,\gamma}^{-1}e_1/\|W_b\Theta_{b,\gamma}^{-1}e_1\|$. Form $\hat V=[Q_m,\hat u]$ and $\hat G$ from Theorem~\ref{thm:compression}(a) using the corresponding estimated moments. At invariant-subspace breakdown, use $V=Q_m,G=T_m^{-1}$ and no boundary correction.
\item Choose one trace calculation. For the \emph{solve route}, set $P=I-\hat V\hat V^\top$. With $N$ independent standard Gaussian or Rademacher probes, solve $A\hat x_i\simeq P\xi_i$ by conjugate gradients (CG). Save $r_i=P\hat x_i$ if augmenting. Use $\hat\omega_{raw}=\sum_i\xi_i^\top r_i/\{N(d-\dim\hat V)\}$. The product count includes the actual CG iterations.
\item Alternatively, for \emph{P-SLQ}, run depth-$l$ complementary Lanczos from $\Pp\xi_i$ with Rademacher probes, obtaining inverse and log quadratic forms $\tau_i,\ell_i$ for $\Tp$ (zero for a zero start). Use $\hat\omega_{raw}=(N^{-1}\sum_i\tau_i+\hat c-\hat\sigma_u)/(d-\dim\hat V)$, omitting both corrections after breakdown. Only this route uses the correction and returns $\log\det T_m+\log\hat\delta+N^{-1}\sum_i\ell_i$ as a log determinant diagnostic, with $\hat\delta=1$ after breakdown.
\item Check positive Ritz values and denominators. Clip the scalar to $[1/\lambda_{hi},1/\lambda_{lo}]$ and floor eigenvalues of $\hat G$ at $1/\lambda_{hi}$. Return the basis, block and scalar. Use an exact solver if the basis spans the full space.
\end{enumerate}

Storage for P-SLQ is $O\{d(m+l_b+l)\}$; CG needs a constant number of working vectors per sequential solve and retaining responses adds $O(dN)$. Sampling from $\widehat\Sigma$ costs $O(dk)$ per draw plus a $k\times k$ square root, and
sampling from the computational-uncertainty belief of Section~\ref{S-sec:belief} of the Supplement adds $O(dm)$ and no products with $A$.

\paragraph{Error control.} Section~\ref{S-sec:moved-theory} of the Supplement bounds the error of the P-SLQ route in terms of the boundary depth $l_b$, the quadrature depth $l$ and the probe count $N$ (Theorem~\ref{S-thm:e2e}), shows that the Gauss denominator is positive (Lemma~\ref{S-lem:denominator}), and gives certified safeguards for $\hat\omega$ and $\hat G$ (Proposition~\ref{S-prop:safeguard}).

\subsection{Fixed-$N$ consistency and probe-response augmentation}
\label{sec:hd}
For $B=\Pp C\Pp$, put $\eta_d=\tr(B^2)/(\tr B)^2$. If $d-m\to\infty$ and $\eta_d\to0$, the fixed-$N$ stochastic error in the remainder is relatively negligible under the exact trace quadrature and boundary conditions of Theorem~\ref{S-thm:hd} and Corollary~\ref{S-cor:hd-n}. Numerical errors must separately be negligible on this scale. For the solve route the corresponding trace is that of $D$ below.

\paragraph{Probe-response augmentation (Algorithm 2).}
The solve route of Algorithm~1 produces the responses needed to look for unresolved structure. Let $V$ be the computed base basis, $P=I-VV^\top$ and $D=PA^{-1}P$. For each probe, conjugate gradients on $Ax=P\xi_i$ return the Gauss quadratic form $\tau_i=\xi_i^\top P\hat x_i$, used for the remainder trace, and the response $r_i=P\hat x_i\approx D\xi_i$, which is otherwise discarded. With $Y=[r_1,\ldots,r_N]$, let $\hat\lambda_1\ge\cdots\ge\hat\lambda_N$ and $\hat u_j$ be the eigenvalues and unit eigenvectors of the known-zero-mean dual matrix $S_D=Y^\top Y/N$, and define the noise-reduced eigenvalues of \citet{yata2012effective},
\[
\tilde\lambda_j=\hat\lambda_j-\frac{\sum_{i=j+1}^{N}\hat\lambda_i}{N-j},\qquad 1\le j<N.
\]
Since $\hat\lambda_j\ge\hat\lambda_i$ for $i>j$, $\tilde\lambda_j\ge0$ automatically. For exact responses the population eigenvalues targeted by $\tilde\lambda_j$ belong to $D^2$; their square roots estimate residual-covariance eigenvalues. The response mean is known to be zero, so the dual normalization is $N$, not $N-1$, and the divisor is $N-j$, not $N-j-1$.

Directions are estimated in one of two ways. Conventional PCA uses $\hat h_j=Y\hat u_j/(N\hat\lambda_j)^{1/2}$. Automatic sparse PCA (A-SPCA; \citealp{yata2025automatic}) uses the noise-reduced scaling $\tilde h_j=Y\hat u_j/(N\tilde\lambda_j)^{1/2}$, whose norm is at least one, keeps its largest entries in absolute value until their squared sum first reaches one, sets the remaining entries to zero, and normalizes. We stop at the first failed check, when fewer than two trailing values remain, or after eight directions. For $\tilde\lambda_j>0$, require both $\tilde\lambda_j^2/\hat\nu_{4,j}\ge\sqrt{\log N/N}$ and $\sqrt{\tilde\lambda_j}\ge2\hat\omega$, with $\hat\nu_{4,j}=N^2\sum_{i>j}(\hat\lambda_i-\bar\lambda_{>j})^2/(N-j)^2$ and $\bar\lambda_{>j}$ the trailing mean. This rank rule is heuristic. Section~\ref{S-sec:rank} gives additional conditions for consistency of a centred cross-data-matrix alternative \citep{aoshima2018two}. Project the selected vectors off $V$, orthonormalize, and call the resulting $s$ columns $\hat H$. Use one solve per column to estimate the new blocks of $G_{V_+}$ for $V_+=[V,\hat H]$. Before clipping, the exact-subtraction formula is
\begin{equation}\label{eq:reuse}
\hat\omega_+=\frac{N^{-1}\sum_i\tau_i-\tr(\hat H^\top A^{-1}\hat H)}{d-k-s}.
\end{equation}
No fresh probes are drawn. For numerical use the trace subtraction uses computed quadratic forms, and the remainder is clipped to the certified positive spectral interval. Relative to a solve-based base trace estimator, the additional work includes one solve per retained direction and, if needed, a boundary-column solve, as well as $O(dN)$ temporary storage. For a known contrast $a$, appending its residual direction makes $a^\top\Sigma(V_+)a=a^\top Ca$ by compression. For the fitted block, the absolute discrepancy is at most $\|a\|^2\|\hat G_+-G_{V_+}\|_2$ when $a\in\range V_+$.

Proposition~\ref{S-prop:fresh} of the Supplement bounds the residual trace when the responses are computed inexactly.

\begin{proposition}[Probe reuse]\label{prop:reuse}
For independent standard Gaussian or Rademacher probes, let $V$ be constructed without the probes and let $\hat H\in\R^{d\times s}$ be any orthonormal matrix with $\range\hat H\subseteq\range P$, possibly a function of the probes and their responses, with fixed $s$ and $k+s<d$. With exact quadratic forms and exact $\tr(\hat H^\top A^{-1}\hat H)$, the estimator~\eqref{eq:reuse} satisfies
\[
\hat\omega_+-\omega_{V_+}=\frac{\hat t_N-\tr D}{d-k-s},\qquad \hat t_N=N^{-1}\sum_i\xi_i^\top D\xi_i,
\]
so $\E(\hat\omega_+-\omega_{V_+}\mid V)=0$ and $\E\{(\hat\omega_+-\omega_{V_+})^2\mid V\}\le2\tr(D^2)/\{N(d-k-s)^2\}$ whatever the dependence of $\hat H$ on the probes. With inexact solves, the trace-quadrature error of Proposition~\ref{S-prop:fresh} and the error in the subtracted coefficient trace must both be included. For a data-dependent rank the pathwise identity remains valid, but the fixed-rank conditional mean and variance statements need not hold.
\end{proposition}

\paragraph{A computable diagnostic.} In exact arithmetic the Gauss--Radau rule with node $\lambda_{lo}$ brackets the trace-quadrature bias of $\hat\omega$ at no extra products, and for the solve route its gap bounds response error (Proposition~\ref{S-prop:radau} and Theorem~\ref{S-thm:inexact}, Section~\ref{S-sec:moved-theory} of the Supplement).

\subsection{Recovery of residual spikes from probe responses}\label{sec:spike-theory}
Proofs are given in Sections~\ref{S-sec:spikeproofs} and~\ref{S-sec:newproofs} of the Supplement. These results concern exact responses, with Gaussian or Rademacher probes, and the explicitly stated inexact-solve setting.
Let $V$ be an orthonormal basis (for example $[Q_m,\hat u]$), $P=I-VV^\top$, and $D=PA^{-1}P$ the covariance left on the complement. The results below use the following assumptions; each theorem states which it needs.

\begin{assumption}[Probes]\label{ass:probes}
The basis $V$ is constructed independently of the probes $\xi_1,\dots,\xi_N$. The probes are independent, with i.i.d.\ entries of mean zero, unit variance and fourth moment $\mu_4$ bounded in $d$. Gaussian and Rademacher probes are the main cases.
\end{assumption}

\begin{assumption}[Residual spikes]\label{ass:spikes}
For a fixed $s\ge1$,
\[
D=\sum_{j=1}^{s}\vartheta_jv_jv_j^\top+D_0,\qquad D_0\succeq0,\quad D_0v_j=0,\quad V^\top v_j=0,\quad \vartheta_1\ge\dots\ge\vartheta_s>\|D_0\|_2,
\]
with orthonormal $v_1,\ldots,v_s$. Write $V_s=[v_1,\dots,v_s]$, $\nu_2=\tr(D_0^2)$ and $\nu_4=\tr(D_0^4)$.
\end{assumption}

\begin{assumption}[Strong and separated spikes]\label{ass:strength}
(a) $\nu_4^{1/2}/\vartheta_s^2\to0$; that is, the squared residual spectrum $D^2$ is strongly spiked.
(b) $\liminf_d\vartheta_j^2/\vartheta_{j+1}^2>1$ for $j<s$.
\end{assumption}

\begin{assumption}[Sparse spikes]\label{ass:sparse}
For $j\le s$, let $|v_{j(1)}|\ge\cdots\ge|v_{j(d)}|$ be the ordered absolute entries of $v_j$.
(i) $\liminf\vartheta_s^4/\nu_4>0$, $\|D_0\|_2^4/\nu_4\to0$ and Assumption~\ref{ass:strength}(b) holds;
(ii) the diagonal entries of $D_0^2$ are bounded below and those of $D^2$ are bounded above;
(iii) for each $j\le s$ there is $k_j^\ast$ with $\zeta_j=\sum_{l>k_j^\ast}v_{j(l)}^2\to0$, $\liminf\vartheta_j^2v_{j(k_j^\ast)}^2>0$ and $\limsup|v_{j(k_j^\ast+1)}|/|v_{j(k_j^\ast)}|<1$.
\end{assumption}

Assumptions~\ref{ass:probes}--\ref{ass:strength} are those of the HDLSS spiked model of \citet{yata2012effective,yata2013pca}, written for the squared residual covariance $\Sigma=D^2$. Assumption~\ref{ass:strength}(a) is weaker than strong spikedness of $D$ itself, because squaring sharpens spikes (Sections~\ref{S-sec:spectral} and~\ref{S-sec:moved-theory} of the Supplement). Assumption~\ref{ass:sparse} transcribes conditions (C-i)--(C-iii) of \citet{yata2025automatic}, used for sparse recovery. All probabilistic arguments are conditional on the fitted precision and independently constructed initial basis, or apply to deterministic sequences thereof. The Schur complement $\bar C=D-PCVG_V^{-1}V^\top CP$ governs the determinant after augmentation, whereas the responses reveal $D$. These two matrices need not share eigenvectors. We do not assume exact orthogonality of the spikes to $CV$; Theorem~\ref{thm:kl} quantifies the resulting discrepancy. Write $\Lambda_s=\operatorname{diag}(\vartheta_1,\ldots,\vartheta_s)$. The leading residual eigenspace is a variance-capture benchmark, not a claim of global KL optimality.

With $Y=[r_1,\dots,r_N]$, $r_i=D\xi_i$, let $\hat\lambda_1\ge\dots\ge\hat\lambda_N$ be the eigenvalues of the dual
matrix $Y^\top Y/N$, $\hat U_s\in\mathbb R^{d\times s}$ an orthonormal matrix of the $s$ leading left singular vectors of $Y$, and $\Theta$ the diagonal matrix of principal angles between $\range\hat U_s$ and $\range V_s$. Here $\sigma_j(\cdot)$ denotes an ordered singular value. All limits are as
$d\to\infty$; $N\ge s$ may be fixed or tend to infinity.

Write $\psi_j=\nu_2/(N\vartheta_j^2)$ for the noise-to-spike ratio of the $j$th residual spike, and let $\hat h_j=Y\hat u_j/(N\hat\lambda_j)^{1/2}$ be the unit conventional PCA directions.

\begin{theorem}[Response PCA: recovery, sharp limits and a computable overlap]\label{thm:spikes}
Let Assumptions~\ref{ass:probes} and~\ref{ass:spikes} hold.
\begin{enumerate}[(a)]
\item Let $\psi_s\to0$ and let Assumption~\ref{ass:strength}(a) hold. Suppose that $N\to\infty$; or that $N\ge s$ is fixed and the probes are Gaussian; or that $N\ge s$ is fixed and the spikes are delocalised, $\max_{j\le s}\|v_j\|_\infty\to0$. Then $\|\sin\Theta\|_2\to0$ in probability; in particular $\|\hat U_s^\top V_s\|_F^2/s\to1$.
\item Let $N\to\infty$ and let Assumption~\ref{ass:strength} hold. Then for every $j\le s$,
\[
(v_j^\top\hat h_j)^2-\frac{1}{1+\psi_j}\to0\qquad\text{and}\qquad\frac{\tilde\lambda_j}{\hat\lambda_j}-\frac{1}{1+\psi_j}\to0
\]
in probability, and $\|\hat U_s^\top v_s\|^2-(1+\psi_s)^{-1}\to0$. Hence, under these conditions, $\|\sin\Theta\|_2\to0$ if and only if $\psi_s\to0$.
\item For fixed $N\ge2$, $s=1$, Gaussian probes and Assumption~\ref{ass:strength}(a), $(v_1^\top\hat h_1)^2-\chi/(\chi+N\psi_1)\to0$ in probability, where $\chi=\|\Xi^\top v_1\|^2\sim\chi^2_N$ exactly for every $d$.
\item If $\psi_1\to\infty$ and $N\nu_4^{1/2}/\nu_2\to0$, then $\|\hat U_s^\top V_s\|_F^2\to0$ in probability.
\end{enumerate}
\end{theorem}

Theorem~\ref{thm:spikes} concerns conventional PCA directions, not what the responses can reveal. When the residual spikes are sparse, which is the case for weakly identified local contrasts such as the rates of under-surveilled areas, the noise-reduced sparse estimator of \citet{yata2025automatic} removes the requirement $\psi_s\to0$.

\begin{proposition}[A-SPCA recovery of sparse residual spikes]\label{prop:aspca}
Let Assumptions~\ref{ass:probes}, \ref{ass:spikes} and~\ref{ass:sparse} hold with Gaussian probes, and let $N\to\infty$ with $\log d/N\to0$. Let $\tilde h_j^\ast$ be the A-SPCA direction of Algorithm~2 before normalization. Then $\|\tilde h_j^\ast-v_j\|^2=O_p(\zeta_j+N^{-1})$ for $j\le s$, up to sign; hence the orthonormalized A-SPCA directions $\tilde U_s$ satisfy $\|\tilde U_s^\top V_s\|_F^2/s\to1$ in probability. If $\psi_s\to\infty$, the projection of $v_s$ on the entire response span converges to zero in probability.
\end{proposition}

Assumption~\ref{ass:sparse}(i) permits the boundary $\vartheta_s^4\asymp\nu_4$, outside Theorem~\ref{thm:spikes}(b). In Study~A the support size and squared spike both scale as $d^{1/2}$. With $N=\lceil d^{1/3}\rceil$ we have $\psi_s\to\infty$, yet A-SPCA can recover the directions because thresholding can move them outside the response span.

\begin{theorem}[Spike eigenvalues]\label{thm:nr}
Let Assumptions~\ref{ass:probes}, \ref{ass:spikes} and~\ref{ass:strength}(a) hold.
\begin{enumerate}[(a)]
\item If $N\to\infty$, then for $j\le s$, $\hat\lambda_j/\vartheta_j^2-(1+\psi_j)\to0$ and $\tilde\lambda_j/\vartheta_j^2\to1$ in probability. The conventional estimate is consistent only if also $\psi_j\to0$.
\item If $N\ge2$ is fixed, $s=1$ and the probes are Gaussian, then $N\tilde\lambda_1/\vartheta_1^2\to\chi^2_N$ in distribution. If, in addition, $\nu_2/\vartheta_1^2\to0$, then $N\hat\lambda_1/\vartheta_1^2\to\chi^2_N$ in distribution as well.
\end{enumerate}
\end{theorem}

Corollary~\ref{S-cor:clt} of the Supplement gives asymptotic normality of $\tilde\lambda_j$ with a variance that depends on the probe law, and the Supplement discusses the resulting rates for spikes of size $\vartheta_j\asymp d^{\alpha}$.

\paragraph{Inexact responses.} The responses are computed by conjugate gradients. Theorem~\ref{S-thm:inexact} of the Supplement shows that the Gauss--Radau gap of each solve bounds its error, so the conclusions of Theorem~\ref{thm:spikes}(a) hold for the computed responses when that gap is small relative to the weakest spike.

The same quantities control the Frobenius-norm error: Section~\ref{S-sec:frob} of the Supplement shows that exact compressions are Lipschitz in the subspace and decomposes $\|\widehat\Sigma_+-A^{-1}\|_F$ into oracle, subspace, coefficient and remainder terms, with a high-dimensional relative bound (Theorem~\ref{S-thm:decomp}, Corollary~\ref{S-cor:hdfrob}). Let $\mathcal L(S)=\KL\{N(0,C)\|N(0,S)\}$. For any $a\ne0$, projection gives $\varphi(a^\top Ca/a^\top Sa)/2\le\mathcal L(S)$ with $\varphi(x)=x-1-\log x$. A smaller joint divergence need not improve every contrast. Write $V_\star=[V,V_s]$.

\begin{proposition}[What the isotropic remainder misses]\label{prop:miss}
If $V^\top v_j=0$ for $j\le s$, then $\|\Sigma(V)-A^{-1}\|_F^2\ge\sum_{j\le s}(\vartheta_j-\omega_V)^2$, and the variance of the contrast $v_j^\top x$ under $\Sigma(V)$ is $\omega_V$ rather than $\vartheta_j$. Under $\Sigma(V_\star)$ it is exactly $\vartheta_j$.
\end{proposition}

For $\vartheta_j>\omega_V$, the ratio of approximate to exact interval width along $v_j$ is $\sqrt{\omega_V/\vartheta_j}<1$ even with an exact trace. Over $\range P$ the smallest variance ratio is $\omega_V/\vartheta_1$ by the Rayleigh quotient. The ratio $\hat\omega/\sqrt{\tilde\lambda_1}$ estimates it when both components are relatively consistent (Theorem~\ref{thm:nr} and Proposition~\ref{prop:reuse}). At fixed $N$ it is exploratory.

\begin{proposition}[Exact divergence decomposition]\label{prop:klpyth}
For any orthonormal $V\in\R^{d\times k}$ with $k<d$, any $\hat G\succ0$ and $\hat\omega>0$, let $\widehat\Sigma=V\hat GV^\top+\hat\omega(I-P_V)$, $G_V=V^\top CV$ and $\omega_V=\tr\{(I-P_V)C\}/(d-k)$. Then
\begin{align*}
\KL\{N(0,C)\|N(0,\widehat\Sigma)\}={}&\KL\{N(0,C)\|N(0,\Sigma(V))\}+\KL\{N(0,G_V)\|N(0,\hat G)\}\\
&+\tfrac12(d-k)\,\varphi(\omega_V/\hat\omega).
\end{align*}
\end{proposition}

The three terms are the error of the best covariance of this form on $\range V$ (Proposition~\ref{S-prop:nested}), a $k$-dimensional divergence for the coefficients and a scalar term for the remainder level. The scalar penalty accumulates across all omitted dimensions.

\begin{theorem}[Divergence after augmentation]\label{thm:kl}
Let $\hat H\in\R^{d\times s}$ have orthonormal columns orthogonal to $V$, possibly learned from the probes, $V_+=[V,\hat H]$, $V_\star=[V,V_s]$, $k_+=\dim(V)+s$, and $\widehat\Sigma_+=V_+\hat G_+V_+^\top+\hat\omega_+(I-P_{V_+})$ for any $\hat G_+\succ0$ and $\hat\omega_+>0$. Assume $k_+<d$ and Assumption~\ref{ass:spikes}. Let $\theta_1,\ldots,\theta_s\in[0,\pi/2]$ be the principal angles between $\range\hat H$ and $\range V_s$, and define
\[
 L=G_V^{-1/2}V^\top CV_s,\quad J=\Lambda_s^{-1/2}L^\top L\Lambda_s^{-1/2},\quad
 \Gamma_V=-\log\det(I_s-J).
\]
Then $0\preceq J\prec I_s$, $\Gamma_V\ge0$, and
\begin{align*}
\KL\{N(0,C)\|N(0,\widehat\Sigma_+)\}\le{}&\KL\{N(0,C)\|N(0,\Sigma(V_\star))\}
+\frac{\vartheta_1}{2\,\omega_{V_\star}}\sum_{i\le s}\sin^2\theta_i+\frac{\Gamma_V}{2}\\
&+\KL\{N(0,G_{V_+})\|N(0,\hat G_+)\}+\tfrac12(d-k_+)\,\varphi(\omega_{V_+}/\hat\omega_+).
\end{align*}
The coupling penalty vanishes exactly when $V^\top CV_s=0$. Writing $b_V=\|L\|_2$, if $b_V^2<\vartheta_s$ then
\[
\Gamma_V\le -s\log(1-b_V^2/\vartheta_s)\le \frac{s b_V^2}{\vartheta_s-b_V^2}.
\]
If $\hat\omega_+>0$ is given by~\eqref{eq:reuse} with exact quadratic forms, then the last term equals $\frac12(d-k_+)\{\log(1+y)-y/(1+y)\}\le(d-k_+)y^2/\{4(1+\min(y,0))^2\}$, where $y=(\hat t_N-\tr D)/\{(d-k_+)\omega_{V_+}\}$ satisfies $\E(y^2\mid V)\le2\eta_D\bar\varrho^{\,2}/N$ for Gaussian or Rademacher probes, with $\eta_D=\tr(D^2)/(\tr D)^2$ and $\bar\varrho=\tr D/\tr D_0$, whatever the dependence of $\hat H$ on the probes.
\end{theorem}

Section~\ref{S-sec:moved-theory} of the Supplement discusses the size of each term: the coupling penalty for the exact extended basis, which has rank one, and the trace condition under which the remainder term is $O_p[\{1+\mathrm{CV}^2(D)\}/N]$.

\paragraph{An end-to-end guarantee.} Combining Proposition~\ref{prop:aspca}, Proposition~\ref{prop:reuse} and Theorem~\ref{thm:kl} gives a single statement about the covariance that Algorithm~2 delivers in an idealized setting: Gaussian probes, exact responses and quadratic forms, an exact subtracted trace, and a fixed or consistently selected rank. Write $\delta_G=\|G_{V_+}^{-1/2}(\hat G_+-G_{V_+})G_{V_+}^{-1/2}\|_2$ for the relative error of the coefficient matrix, which depends on conditioning and the accuracy of all retained blocks.

\begin{theorem}[End-to-end accuracy of an idealized Algorithm~2]\label{thm:main}
Let Assumptions~\ref{ass:model}--\ref{ass:spikes}, \ref{ass:sparse} hold with Gaussian probes, let $N\to\infty$ with $\log d/N\to0$, and let $\liminf\tr D_0/\tr D>0$. Suppose that Algorithm~2 uses exact probe responses and quadratic forms, uses a fixed rank $s$ (or $\Pr(\hat s=s)\to1$), with $k+s<d$, and computes $\hat G_+$ with $\delta_G<1$. Assume the subtracted trace in~\eqref{eq:reuse} is exact and use certified spectral clipping of the remainder if necessary. Then
\begin{align*}
&\KL\{N(0,C)\|N(0,\widehat\Sigma_+)\}-\KL\{N(0,C)\|N(0,\Sigma(V_\star))\}\\
&\qquad\le \frac{\Gamma_V}{2}+O_p\Big\{\frac{\vartheta_1}{\omega_{V_\star}}\Big(\max_{j\le s}\zeta_j+\frac1N\Big)+\frac{1+\mathrm{CV}^2(D)}{N}\Big\}+\frac{k_+\delta_G^2}{4(1-\delta_G)^2}.
\end{align*}
For conventional PCA the deterministic angle term of Theorem~\ref{thm:kl} applies directly; under the additional hypotheses of Theorem~\ref{thm:spikes}(b), $\sum_i\sin^2\theta_i\ge\psi_s/(1+\psi_s)+o_p(1)$, so the angle term does not vanish unless $\psi_s\to0$.
\end{theorem}

\subsection{Does a selected enlargement improve the fitted covariance?}
A rank chosen from the responses need not satisfy the fixed-rank unbiasedness result. Nevertheless, all enlargements share one trace error. For an orthonormal basis $W$, let $E_W=\mathcal L(\widehat\Sigma(W))-\mathcal L(\Sigma(W))$ and $\delta_W=\|G_W^{-1/2}\hat G_WG_W^{-1/2}-I\|_2$, with $\hat G_W\succ0$.

\begin{proposition}[Simultaneous bound on the fitting penalty]\label{prop:adaptive}
Condition on $A$ and an orthonormal basis $V$ of rank $k$. Assume the probes
$\xi_1,\dots,\xi_N$ are independent of $(A,V)$, with mutually independent entries that are all standard Gaussian or all Rademacher. For any orthonormal extension $W=[V,H]$ with
$H^\top V=0$, possibly chosen using the probes, put
$h=\dim\operatorname{range}H$, $d_\perp=d-k-h>0$, $a_W=\tr(H^\top CH)$ and
$B_W=\KL\{N(0,\Sigma(W))\,\|\,N(0,\Sigma(V))\}$. Then
\[
  \mathcal L\{\widehat\Sigma(V)\}-\mathcal L\{\widehat\Sigma(W)\}
  = B_W+E_V-E_W \;\ge\; B_W-E_W,
  \]
\[
  B_W=\tfrac12\{\log\det\Sigma(V)-\log\det\Sigma(W)\}\ge 0 .
\]
Let $\hat\omega_W$ be $(\tilde t-\tilde a_W)/d_\perp$ clipped to the certified interval
$[\lambda_{hi}^{-1},\lambda_{lo}^{-1}]$, where $\tilde t$ approximates the
common average $\hat t_N$ of Proposition~\ref{prop:reuse} and $\tilde a_W$
approximates $a_W$. For $0<\alpha<1$ define
\[
  \rho_W=\frac{\{2\tr(D^2)/(N\alpha)\}^{1/2}+|\tilde t-\hat t_N|+|\tilde a_W-a_W|}
              {d_\perp\,\omega_W}.
\]
On the event $\{|\hat t_N-\tr D|\le\{2\tr(D^2)/(N\alpha)\}^{1/2}\}$, which has
probability at least $1-\alpha$ and does not involve $W$, every extension
with $\rho_W<1$ and $\delta_W<1$ satisfies
\[
  0\le E_W\le \frac{(k+h)\,\delta_W^2}{4(1-\delta_W)^2}
             +\frac{d_\perp\,\rho_W^2}{4(1-\rho_W)^2}.
\]
\end{proposition}
The same trace event works even when the probes determine both $H$ and its dimension. A gain $B_W$ larger than the penalty bound suffices for improvement. The bound describes how the two sources of error scale, but evaluating it requires unknown quantities such as $\tr(D^2)$, $\omega_W$ and $G_W$. We next give a comparison that avoids these quantities.

\paragraph{A decision based on computed quantities.}
Put $S_0=\widehat\Sigma(V)$, $S_1=\widehat\Sigma(W)$ and $b=\hat\omega_V^{-1}-\hat\omega_W^{-1}$. Form the small matrix $K=W^\top(S_0^{-1}-S_1^{-1}-bP)W$. Given $X\approx CW$ and a common trace bound $|\tilde t-\tr D|\le u$, set
\[
2\widehat\Delta=\log\det S_0-\log\det S_1+\tr(KW^\top X)+b\tilde t.
\]
Since $S_0^{-1}-S_1^{-1}=WKW^\top+bP$, the fitted gain $\Delta=\mathcal L(S_0)-\mathcal L(S_1)$ satisfies
\[
|\widehat\Delta-\Delta|\le\tfrac12\{\|K\|_F\|W-AX\|_F/\lambda_{lo}+|b|u\}.
\]
Supplementary Section~\ref{S-sec:audit} constructs $u$ from the same responses and solve residuals, giving simultaneous coverage of at least $1-\alpha$ over extensions. A positive lower endpoint certifies a decrease in joint KL loss at this confidence level. An interval containing zero is inconclusive.

The optional check solves for $k+h$ columns and verifies the residuals. In Study~B at $d=1024$ it added 651 products on average, or 54.7\% of the cost of Algorithm~2. We report these products separately. With the certified Jacobi floor $\lambda_{lo}=\epsilon\min_i F_{ii}^2$, all 100 sparse fits had positive lower endpoints at $\alpha=0.05$. The mean lower endpoint was 13.34 nats and the mean gain from a dense reference was 18.59 nats. Supplementary Section~\ref{S-sec:gain-mc} tests the interval under repeated probing, including cases with no ideal gain.

\section{Simulation studies}\label{sec:sim}
Section~\ref{S-sec:oldsim} of the Supplement reports simulations at moderate dimension ($d=160$) in which the residual spectrum has no sparse structure. In that regime the extended basis already resolves the dominant directions, the remaining error is anisotropy of the residual bulk, which no isotropic remainder can represent, and augmentation adds cost without improving accuracy. The two studies below address the regime of the theory: high dimension, a small number of probes, and a residual covariance with sparse, weakly identified directions that the Krylov basis does not resolve. Study~A isolates the probe-response step, using exact responses and closed-form metrics for $d$ up to $2^{17}$. Study~B applies the complete procedure to a spatio-temporal Poisson model and compares it with competing approximations at several ranks and product budgets, using exact reference covariances and repeated-data coverage. Code and replicate-level results for both studies are available from the corresponding author upon request.

\subsection{Study A: sparse residual spikes in high dimension}\label{sec:sim-a}
The residual covariance is $D=\sum_{j=1}^3\vartheta_jv_jv_j^\top+D_0$ on $\R^d$, $d=2^{10},\ldots,2^{17}$. Here $D_0=(I-V_sV_s^\top)\operatorname{diag}(b)(I-V_sV_s^\top)$ with $b_i\sim U(0.5,1.5)$, $\vartheta_j^2=c_jd^{1/2}$ with $c=(8,4,2)$, and $v_j$ has equal-magnitude entries of random sign on $k_j=\lceil\vartheta_j^2/4\rceil$ disjoint coordinates per spike. This design satisfies conditions (i)--(iii) of Proposition~\ref{prop:aspca}, with $\vartheta_3^4/\nu_4$ bounded away from zero. However, $\psi_j=\nu_2/(N\vartheta_j^2)\asymp d^{1/2}/N$, which suggests that conventional PCA directions are inconsistent when $N=o(d^{1/2})$. The design is a boundary experiment for A-SPCA (Proposition~\ref{prop:aspca}). It has $\nu_4^{1/2}/\vartheta_3^2\approx0.61$ for every $d$, so it is not in the regime of Theorem~\ref{thm:spikes}(b), which needs this ratio to tend to zero. That theorem is checked in its own regime in Supplementary Table~\ref{S-tab:sharp}. There, with $\vartheta^2=d^{0.7}$ and $\psi\to0$, $\psi\approx1$ or $\psi\to\infty$, the mean squared cosine of the conventional direction is within 0.018 of $1/(1+\psi)$ at $d=2^{12}$ and within 0.003 at $d=2^{20}$. We use fixed $N=20$ and growing $N=\lceil d^{1/3}\rceil$; only the latter satisfies $\log d/N\to0$. Both are evaluated with Gaussian and Rademacher probes and 200 replicates per cell. Responses are exact, $r_i=D\xi_i$. For each estimated subspace $\hat H$ we evaluate the exact compression $\Sigma(\hat H)=\hat H(\hat H^\top D\hat H)\hat H^\top+\omega_{\hat H}(I-\hat H\hat H^\top)$ in closed form.

\begin{figure}[htbp]\centering\includegraphics[width=\textwidth]{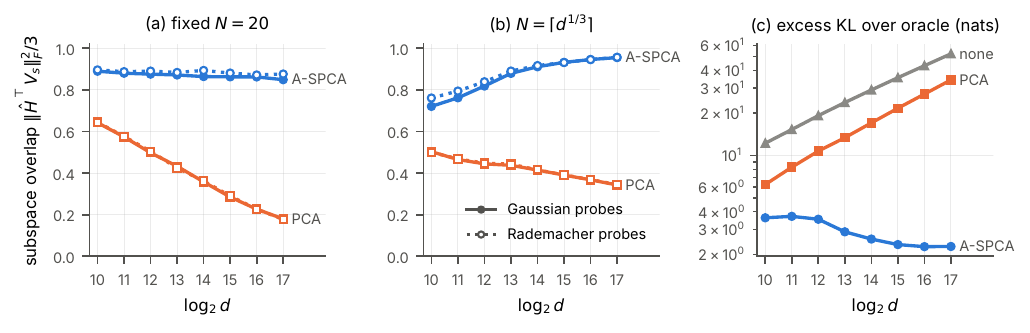}
\caption{Study A. (a, b) Subspace overlap of the three estimated directions with the sparse residual spikes. (c) KL excess of the exact compression on the estimated directions over the oracle compression on $V_s$, with $N=\lceil d^{1/3}\rceil$ and Gaussian probes.}\label{fig:study-a}\end{figure}

Figure~\ref{fig:study-a}, Figure~\ref{fig:concept}(c) and Supplementary Table~\ref{S-tab:study-a} show the separation predicted by the theory. With $N=\lceil d^{1/3}\rceil$, the A-SPCA subspace overlap increases from 0.72 at $d=2^{10}$ to 0.96 at $d=2^{17}$, as Proposition~\ref{prop:aspca} predicts. Conventional PCA decreases from 0.50 to 0.34, as $\nu_2/(N\vartheta_3^2)$ increases from 1.6 to 3.8. With $N=20$ fixed, outside the scope of the proposition, A-SPCA stays between 0.85 and 0.90 while PCA falls to 0.18. The consequences for the covariance are substantial. At $d=2^{17}$ the KL excess over the oracle subspace is 52 nats without augmentation, 34 with PCA and 2.3 with A-SPCA. The excess decreases with $d$ for A-SPCA and increases for the alternatives. For the contrast along the weakest spike, the isotropic remainder reports 4\% of the true variance, PCA 8\% and A-SPCA 89\%. Rademacher and Gaussian probes give similar average direction recovery, consistent with Remark~\ref{S-rem:probelaw} and with the conjectured extension of Proposition~\ref{prop:aspca}.

Section~\ref{S-sec:studya-more} of the Supplement reports further summaries, checks of Theorems~\ref{thm:spikes}(b) and~\ref{thm:kl}, and of the asymptotic normality in Corollary~\ref{S-cor:clt}.

\subsection{Study B: disease mapping with under-surveilled clusters}\label{sec:sim-b}
Areas lie on an $n_x\times n_y$ lattice, observed for $T=8$ periods, with $d=n_xn_yT\in\{1024,2048,4096\}$ ($16\times8$, $16\times16$ and $32\times16$ maps). The latent log relative rates have prior
\[
Q=\tau_sL_w\otimes I_T+\tau_tI\otimes D_t^\top D_t+\epsilon I,\qquad \tau_s=1,\ \tau_t=2,\ \epsilon=0.1,
\]
where $L_w$ is a weighted rook-adjacency Laplacian. An area-specific exposure is drawn from a log-normal distribution with mean 3 and log-scale standard deviation 1 and held constant over the eight periods. Four rectangular clusters of $9$, $8$, $6$ and $4$ areas are under-surveilled: their exposures are multiplied by $0.02$, and their edges to the rest of the map have weight $0.05$, representing remote areas with weak reporting and weak spatial linkage. Each dataset draws the latent truth from the prior and Poisson counts given it. The Laplace approximation is then fitted and its exact covariance $C=A^{-1}$ computed. There are 100 datasets per map. The base estimator uses Jacobi geometry, a Rademacher start, $N=20$ Rademacher probes, $m=8$, $l_b=24$ and CG relative tolerance $10^{-6}$. Methods share the start and probes where applicable. The rank-deficient Lanczos comparator uses the product count of Algorithm~2 capped at $d-1$. The stochastic diagonal estimator \citep{bekas2007estimator} uses a comparable solve budget. One base variant matches the augmented rank with $m=8+\hat s$. Another adds as many Lanczos steps as the observed extra product cost of augmentation. Its actual cost can differ because projection changes the right-hand sides of subsequent CG solves. The estimands are the four cluster-mean log rates, each over its areas and periods, and the map-wide trend (mean of the last four periods minus the first four).

\begin{figure}[htbp]\centering\includegraphics[width=\textwidth]{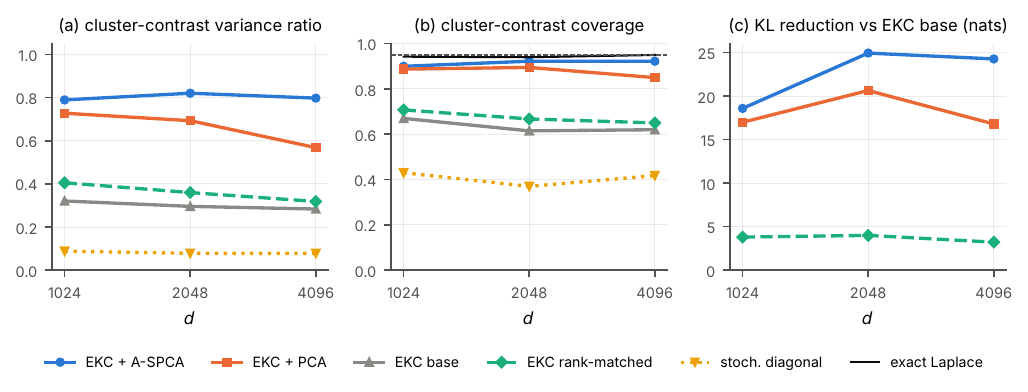}
\caption{Study B across map sizes (100 datasets each). (a) Approximate over exact variance, averaged over the four cluster-mean contrasts. (b) Repeated-data coverage of the cluster-mean truth by nominal 95\% intervals; the dashed line is 0.95. (c) Reduction in $\KL\{N(0,C)\|N(0,\widehat\Sigma)\}$ relative to Algorithm~1 with $m=8$.}\label{fig:study-b}\end{figure}

At $d=4096$, A-SPCA increases the mean cluster-contrast variance ratio from 0.283 to 0.797 and repeated-data coverage from 0.620 to 0.9225, compared with 0.950 for the exact Laplace reference. The paired mean KL reduction is 24.28 nats (Monte Carlo standard error 0.23), and the coverage increase is 0.3025 (0.0208); datasets, rather than individual contrasts, are the replication units. The product count rises by 24\%, from 913 to 1,133. Conventional PCA gives variance ratio 0.568 and coverage 0.850 at a similar product count. These results support compact sparse augmentation, while the Rademacher probes and finite solve tolerances remain outside the exact-Gaussian guarantee.

The larger basis achieves KL 151 with 625 products but stores 229 columns on average, compared with 12.6 for sparse augmentation. The sparse fit captures only 35\% of the dense trend variance. In a separate comparison, adding just the five prespecified contrasts to the base gives variance ratios within $1.2\times10^{-6}$ of one, using 14 columns and about 1,187 products at $d=4096$. With Gaussian probes the sparse fit captures 80.6\% of cluster variance and coverage is 0.925. Supplementary Sections~\ref{S-sec:study-b-details} and~\ref{S-sec:gain} report paired comparisons, sensitivity to probe law and checks against direct solves.
\section{Syphilis surveillance applications}\label{sec:applications}
The application code uses numerical spectral estimates in some transformed geometries, including a largest Ritz value inflated by 5\% and fixed positive clipping floors. These are not certified spectral enclosures. Consequently, the reported approximation errors are empirical comparisons with the stated references; the Gauss--Radau certificates and spectral safeguards require separately verified bounds.
\subsection{Weekly state-level surveillance: matched-product comparison}\label{sec:bench-us}
We use the provisional weekly primary and secondary syphilis counts distributed in the R package \texttt{ZIM}: 19,803 cases in the 50 states and DC during 209 weeks of 2007--2010, with annual state population denominators. The model is $y_{it}\sim\operatorname{Poisson}\{E_{it}\exp(\mu+\delta_{it})\}$, $\delta\sim N[0,\{\tau R_t(\rho_t)\otimes R_s(\rho_s)\}^{-1}]$, and $\mu\sim N(0,100)$, with AR(1) temporal and Leroux spatial precisions. There are $d=10{,}660$ latent variables. Hyperparameters are fixed at their Laplace marginal-likelihood estimates. Supplementary Section~\ref{S-sec:weekly-details} provides model details and the full comparison.

In the Kronecker geometry, Algorithm~1 has KL 430 at 990 products, compared with 449 for inverse Lanczos, 468 for randomized Nystr\"om, and 646 for the geometry alone. At about 4,000 products the corresponding first three values are 283, 408 and 459. The inverse-Lanczos and Nystr\"om comparators use the same trace-matched remainder; inner solve products count toward their budgets. Stochastic diagonal estimation gives accurate marginal intervals but loses covariance: its state-change intervals contain 0.657 of the reference Gaussian mass, versus 0.926 for Algorithm~1 and 0.942 with a projected diagonal remainder (Supplementary Table~\ref{S-tab:bench-us}). Deflated and plain stochastic Lanczos log-determinant estimates have comparable errors, so no log-determinant advantage is claimed.

Sparse factorisation takes only 0.16 seconds at this dimension. Exact-sample Monte Carlo gives marginal and contrast masses of 0.947 and 0.950. Thus the benefit here is a reusable covariance representation without factorisation, rather than infeasibility of the exact method.
\paragraph{Further weekly results.} Section~\ref{S-sec:moved-apps} of the Supplement maps the fitted model and the approximation error by state (Figures~\ref{S-fig:us-fit} and~\ref{S-fig:us-accuracy}), compares calibration across nominal levels (Figure~\ref{S-fig:calibration}), and reports probe-response diagnostics and augmentation on these data (Section~\ref{S-sec:r4}). Fourteen jurisdictions report at most 25 cases in four years, so their mean log rates are weakly identified. In the Kronecker geometry Algorithm~2 lowers mean divergence over seeds from 447 to 434 nats, more than conventional PCA augmentation (440) or a rank-matched basis (443); allocating extra Lanczos steps lowers it to 277 nats, at a rank of about 433 instead of 33.
\subsection{County-level surveillance, 2008--2023}\label{sec:county}
The CDC AtlasPlus data contain 470,026 primary and secondary syphilis cases in 3,140 harmonised US counties during 2008--2023; 54\% of county-years have no reported case. Forty suppressed or unreported county-years are treated as missing. The model of Section~\ref{sec:bench-us} combines an AR(1) temporal precision with a Leroux county precision, giving $d=50{,}241$. Hyperparameters are fixed at their marginal-likelihood estimates. Sparse factorisation supplies reference variances for county mean log rates and changes from 2008--2010 to 2021--2023. Supplementary Section~\ref{S-sec:county-details} gives the data preparation, fitted model and maps.

Table~\ref{tab:county} reports means over three probe seeds. Algorithm~1 used 1,646, 1,363 and 1,378 products (mean 1,462.3), excluding a shared 40-product spectral estimate. Algorithm~1 has reference Gaussian mass 0.951 for nominal 95\% county-mean intervals and 0.949 for changes. The projected diagonal remainder gives similar calibration. The prior update is conservative, whereas rank-deficient Lanczos intervals for changes have mass 0.296. Stochastic diagonal estimation loses temporal covariance and understates uncertainty for county means (mass 0.773). These comparisons evaluate covariance approximation conditional on the fitted Laplace Gaussian, not coverage under the non-Gaussian posterior or repeated surveillance sampling.
\begin{table}[htbp]\centering\small
\caption{County-level syphilis: exact Gaussian mass of nominal 95\% intervals for the 3,140 county mean log rates and the 3,140 changes, and approximate over exact standard deviation of the changes (median and 5\%--95\% range over counties); means over three probe seeds. Products count covariance construction, excluding spectral setup and pilot solves.}\label{tab:county}
\begin{tabular}{lrcccc}\toprule
Method & Products & Means & Changes & s.d.\ ratio & 5\%--95\%\\\midrule
Algorithm 1 & 1,462 & 0.951 & 0.949 & 1.00 & 0.89--1.13 \\
Algorithm 2 (A-SPCA) & 1,462 & 0.951 & 0.949 & 1.00 & 0.89--1.13 \\
Algorithm 1 + projected diagonal & 1,462 & 0.951 & 0.950 & 1.00 & 0.90--1.17 \\
Krylov prior update, $\omega=1$ & 1,462 & 0.998 & 0.993 & 1.49 & 1.15--3.09 \\
Rank-deficient Lanczos & 1,462 & 0.282 & 0.296 & 0.15 & 0.06--0.64 \\
Stochastic diagonal & 1,156 & 0.773 & 0.886 & 0.90 & 0.47--2.13 \\
Diagonal Laplace & 0 & 0.343 & 0.486 & 0.29 & 0.22--0.72 \\
\bottomrule\end{tabular}\end{table}

In Kronecker coordinates Algorithm~2 selects no directions in the three runs. Good average agreement still leaves local errors. For seed zero, 130 of 3,140 county changes have standard deviations more than 20\% from the reference. At seed zero, a single-threaded comparison from the fitted precision through all 6,280 variances took 137.1 seconds for sparse LU and 130.9 seconds for Algorithm~1 (1,686 products including spectral setup). Section~\ref{S-sec:county-cost-details} gives the timing protocol and a Jacobi comparison.

\subsection{Simulated networks and a smaller panel}\label{sec:small-panels-main}
Section~\ref{S-sec:bench-scale} of the Supplement evaluates simulated contact networks calibrated to \citet{zhao2025}. At 300,000 and one million nodes, the tested sparse LU exceeded its 900-second limit under a 5 GiB cap. Over four sizes the projected diagonal remainder gave average reference Gaussian masses of 0.947--0.949 at sampled untested nodes. Section~\ref{S-sec:small-panels} uses a US public panel ($d=462$) to examine how geometry affects contrasts.
\section{Discussion}\label{sec:discussion}
The choice of approximation depends on which contrasts are known when the analyst fits the model. For a short, fixed list, direct solves give the required variances. If joint draws are also needed, the analyst can include the contrasts in the basis. When future contrasts are unknown, Study~B shows how sparse augmentation can improve uncertainty estimates at low rank. The larger basis is preferable when storage permits. On the surveillance panels, changing the remainder geometry had a larger effect than learning extra directions.

The fitted-gain interval addresses a different question from spike recovery. It permits an adaptive rank and inexact solves, but it measures joint KL loss and can leave a small gain unresolved. Verification adds computational cost and requires a valid spectral floor. A favorable result still warrants checking consequential contrasts individually, as the county errors illustrate.

Sparse recovery is proved for Gaussian probes. Its extension to Rademacher probes remains open under our assumptions. The implemented selector is heuristic. A centred cross-data-matrix alternative is consistent under additional conditions (Proposition~\ref{S-prop:rank}). The inexact thresholding result in Proposition~\ref{S-prop:finite-sparse} requires eigengaps and strict threshold margins that we have not verified in every application.

The applications compare covariances for a fixed Laplace Gaussian. Hyperparameter and population uncertainty, non-Gaussian posterior error and surveillance ascertainment require separate analyses.

\section*{Supplementary Materials}
The supplement contains proofs, numerical diagnostics, further applications and a reproducibility guide (Section~\ref{S-sec:repro}).

\section*{Disclosure Statement}
The authors report no competing interests.

\paragraph{Declaration of generative AI use.}
We used Anthropic Claude (Opus 5.5) and OpenAI Codex (\mbox{GPT-6}) to expedite revision and verification. Both tools helped draft and condense the text, check calculations, identify gaps in proofs, propose proof text, and write, run and check numerical code. We incorporated text proposed by Claude into Proposition~\ref{prop:adaptive} and its proof in Supplementary Section~\ref{S-sec:proof-adaptive}. Claude also drafted the Monte Carlo program for the controlled-residual study in Supplementary Section~\ref{S-sec:gain-mc}. We used both tools to rerun analyses and prepare the manuscript files. We take full responsibility for the work.

\section*{Data and Code Availability}
The public data sources include the US \emph{Morbidity and Mortality Weekly Report} via \texttt{ZIM}, the US Census Bureau, CDC AtlasPlus \citep{cdc2026atlasplus}, the Japan Institute for Health Security via \texttt{jpinfect} \citep{hoshi2025jpinfect} and the Statistics Bureau of Japan. The network simulations use parameters from \citet{zhao2025}. The code and reproducibility workflow are available from the corresponding author upon request.

\bibliographystyle{agsm}
\bibliography{references}

\clearpage
\setcounter{tocdepth}{2}\addtocontents{toc}{\protect\setcounter{tocdepth}{2}}
\setcounter{section}{0}\renewcommand{\thesection}{S\arabic{section}}\renewcommand{\theHsection}{S.\arabic{section}}
\setcounter{table}{0}\renewcommand{\thetable}{S\arabic{table}}\renewcommand{\theHtable}{S.\arabic{table}}
\setcounter{figure}{0}\renewcommand{\thefigure}{S\arabic{figure}}\renewcommand{\theHfigure}{S.\arabic{figure}}
\setcounter{equation}{0}\renewcommand{\theequation}{S\arabic{equation}}\renewcommand{\theHequation}{S.\arabic{equation}}
\setcounter{lemma}{0}\renewcommand{\thelemma}{S\arabic{lemma}}\renewcommand{\theHlemma}{S.\arabic{lemma}}
\setcounter{corollary}{0}\renewcommand{\thecorollary}{S\arabic{corollary}}\renewcommand{\theHcorollary}{S.\arabic{corollary}}
\setcounter{theorem}{0}\renewcommand{\thetheorem}{S\arabic{theorem}}\renewcommand{\theHtheorem}{S.\arabic{theorem}}
\setcounter{proposition}{0}\renewcommand{\theproposition}{S\arabic{proposition}}\renewcommand{\theHproposition}{S.\arabic{proposition}}
\setcounter{remark}{0}\renewcommand{\theremark}{S\arabic{remark}}\renewcommand{\theHremark}{S.\arabic{remark}}
\makeatletter
\renewcommand*\l@subsection{\@dottedtocline{2}{1.5em}{3.4em}}
\renewcommand*\l@section{\@dottedtocline{1}{0em}{2.6em}}
\makeatother
\spacingset{1}

\begin{center}
{\LARGE\bf Supplementary Material for ``Extended-Krylov Inverse Compression with a Trace-Matched Remainder for Large
Gaussian Posterior Covariances''}
\end{center}
\medskip

\noindent References to equations, theorems, tables and figures without the prefix S are to the main article. Works cited here are listed in the References of the main article.

\spacingset{1.5}
\tableofcontents
\spacingset{1.42}

\section*{Guide to the proofs}
Every numbered result of the main article is proved in this supplement. The table lists where, and which external results each proof uses. Results marked ``direct'' use only elementary linear algebra and probability.

\begingroup\spacingset{1.1}\small
\begin{longtable}{p{.25\textwidth}p{.14\textwidth}p{.53\textwidth}}
\toprule Result (main article) & Section & External results used\\\midrule\endfirsthead
\toprule Result & Section & External results used\\\midrule\endhead
Lemma~\ref{lem:blocks}, Theorem~\ref{thm:compression}, Corollary~\ref{cor:kl}, Proposition~\ref{S-prop:inviter} & \ref{S-sec:proofs} & direct (block inversion, Schur complements)\\
Lemma~\ref{S-lem:denominator}, Proposition~\ref{S-prop:safeguard} & \ref{S-sec:proofs} & sign of Gauss and Gauss--Radau errors \citep{golub2010matrices}\\
Theorem~\ref{S-thm:e2e} & \ref{S-sec:proofs} & CG error bound \citep{saad2003}; Chebyshev approximation on a Bernstein ellipse\\
Theorem~\ref{S-thm:hd}, Corollary~\ref{S-cor:hd-n} & \ref{S-sec:proofs}, \ref{S-sec:newproofs} & moments of quadratic forms \citep{hutchinson1989,avron2011randomized}\\
Propositions~\ref{S-prop:fresh}, \ref{prop:reuse}, \ref{S-prop:nested}, \ref{S-prop:radau} & \ref{S-sec:proofs}--\ref{S-sec:newproofs} & direct; Gauss--Radau bracket \citep{golub2010matrices}\\
Theorem~\ref{thm:spikes} & \ref{S-sec:spikeproofs}, \ref{S-sec:nongauss} & Wedin's $\sin\Theta$ theorem \citep{wedin1972perturbation}; Davis--Kahan in the form of \citet{yu2015useful}; Ostrowski's theorem \citep{horn2013matrix}; Lemma~\ref{S-lem:relpert}; Lindeberg's theorem (fixed $N$, non-Gaussian probes); for the first two limits in (b), alternatively Theorem~3.1 and Corollary~7.1 of \citet{yata2013pca}\\
Theorem~\ref{thm:nr} & \ref{S-sec:spikeproofs} & Weyl's inequality; Ostrowski's theorem\\
Theorem~\ref{S-thm:inexact} & \ref{S-sec:spikeproofs} & CG energy identity and Gauss--Radau bound \citep{golub2010matrices}; Wedin's theorem; Weyl's inequality for singular values and Davis--Kahan \citep{yu2015useful} (computed eigenvalues and eigenvectors, Proposition~\ref{S-prop:inexact-nr})\\
Proposition~\ref{prop:aspca}, Corollary~\ref{S-cor:clt}(a) & \ref{S-sec:newproofs} & Theorem~1, Corollary~1 and Proposition~1 of \citet{yata2025automatic}, through Lemma~\ref{S-lem:embed}\\
Corollary~\ref{S-cor:clt}(b) & \ref{S-sec:newproofs} & Lemma~\ref{S-lem:relpert}; Lemma~\ref{S-lem:ui} (Rosenthal's inequality, \citealp[Theorem~3.6]{billingsley1999convergence}); Lindeberg--Feller theorem\\
Proposition~\ref{S-prop:lipschitz}, Theorem~\ref{S-thm:decomp}, Corollary~\ref{S-cor:hdfrob}, Proposition~\ref{prop:miss} & \ref{S-sec:spikeproofs}, \ref{S-sec:newproofs} & direct\\
Proposition~\ref{prop:adaptive} & \ref{S-sec:gain} & nested Gaussian KL identity and quadratic-form moments\\
Proposition~\ref{prop:klpyth}, Theorems~\ref{thm:kl} and~\ref{thm:main} & \ref{S-sec:newproofs} & Cauchy interlacing (min--max); Schur complements; matrix determinant lemma\\
Theorem~\ref{S-thm:belief}, Propositions~\ref{S-prop:bayes}, \ref{S-prop:logdet}, \ref{S-prop:diag} & \ref{S-sec:proofs}, \ref{S-sec:spikeproofs} & data-processing inequality; matrix determinant lemma\\
\bottomrule
\end{longtable}\endgroup

\section{Notation and supplementary methodology}\label{S-sec:suppmethods}
This section collects the notation table and results that support the main text but are not needed for its argument: the computational-uncertainty belief for the solver error, the deflated log-determinant, a projected diagonal remainder, Schur-complement probes, the distinctions among spectral conditions, and a Frobenius-norm error decomposition.

\begingroup\spacingset{1.1}\small
\begin{longtable}{p{.23\textwidth}p{.70\textwidth}}
\caption{Notation used throughout the construction and experiments.}\label{S-tab:notation}\\
\toprule Symbol & Definition and dimension\\\midrule\endfirsthead
\toprule Symbol & Definition and dimension (continued)\\\midrule\endhead
$n_{\rm obs},d$ & Number of observations and latent dimension; they need not coincide.\\
$Q,Q_m$ & Prior precision ($d\times d$) and Lanczos basis ($d\times m$), respectively; these are distinct objects.\\
$A,C$ & Posterior precision and exact fitted-Gaussian covariance $C=A^{-1}$ ($d\times d$).\\
$m,k,r$ & Lanczos dimension, augmented basis dimension $k=m+1$, and residual dimension $r=d-k$. An arbitrary learned basis can have a different stated $k$.\\
$T_m,\beta_m,q_{m+1}$ & Lanczos tridiagonal ($m\times m$), boundary recurrence coefficient, and next unit vector ($d$).\\
$P_m,\Pp,\Qp$ & $P_m=Q_mQ_m^\top$, $\Pp=I-P_m$; $\Qp\in\mathbb R^{d\times(d-m)}$ is a proof-only complementary basis.\\
$T_\perp,S_\perp$ & $\Qp^\top A\Qp$ and its rank-one Schur correction ($d-m$ square). All inverse actions on these operators are restricted to the complement.\\
$t,\gamma$ & $T_m^{-1}e_m\in\mathbb R^m$ and $\beta_m^2t_m$, with $t_m$ the last entry of $t$.\\
$B$ & $\Pp C\Pp$ ($d\times d$), zero on $\range Q_m$; its positive spectrum is that of $S_\perp^{-1}$.\\
$p_j,a_j,s_{11}$ & Boundary inverse moments of $S_\perp$ and $T_\perp$; $s_{11}=p_1$. The index $j$ is a moment order, not a basis dimension.\\
$q_\perp,u,V,P_V$ & $q_\perp=Bq_{m+1}$, $u=q_\perp/\|q_\perp\|_2$, $V=[Q_m,u]$, $P_V=VV^\top$.\\
$G,\sigma_u,\omega_m$ & $G=V^\top CV$ ($k\times k$), $\sigma_u=u^\top Cu=p_3/p_2$, and residual mean variance $\operatorname{tr}\{(I-P_V)C\}/r$.\\
$\Sigma_m,\Sigma(V)$ & Ideal trace-matched inverse compression; $\Sigma(V)$ also denotes the same construction for a general stated basis.\\
$c,c_{\rm SM}$ & The vector $(I-P_V)Cu\in\mathbb R^d$ and scalar Sherman--Morrison trace correction $\gamma a_2/(1-\gamma a_1)$; neither is the other.\\
$M,F$ & Chosen geometry and factor $FF^\top=M^{-1}$; transformed precision $\widetilde A=F^\top AF$.\\
$l_b,l,N$ & Boundary Lanczos depth, trace-probe depth, and number of fresh trace probes in the base algorithm.\\
$W_b,\Theta_b$ & Boundary Lanczos basis ($d\times l_b$) and Jacobi matrix ($l_b\times l_b$); $\Theta_{b,\gamma}=\Theta_b-\gamma e_1e_1^\top$. Breakdown can shorten both.\\
$\xi_i,z_i,\tau_i,\ell_i$ & Isotropic random probe, its projection, Gauss inverse quadratic form, and Gauss log quadratic form. Gaussian probes are standard normal; Rademacher coordinates are independent $\pm1$ with equal probabilities.\\
$\eta_d,r_B$ & Trace ratio $\operatorname{tr}(B^2)/\operatorname{tr}(B)^2$ and SSE ratio $\lambda_1(B)^2/\operatorname{tr}(B^2)$.\\
$P,D,D_0$ & In the spike section, $P=I-P_V$, residual $D=PCP$, and its bulk after removing the specified $s$ spikes.\\
$\vartheta_j,v_j,\nu_2,\nu_4$ & Residual-covariance spike eigenvalues/vectors and $\operatorname{tr}(D_0^2),\operatorname{tr}(D_0^4)$. Probe-response spike eigenvalues are $\vartheta_j^2$.\\
$Y,\hat\lambda_j,\tilde\lambda_j$ & Response matrix $Y=[D\xi_1,\ldots,D\xi_N]$ ($d\times N$), dual eigenvalues of $Y^\top Y/N$, and their NR corrections. Algorithm~2 reuses all $N$ probes. The separate pilot variant uses $N_{\rm pilot}$ and $N_{\rm trace}$.\\
$\hat U_s,V_s,\Theta$ & Estimated and target spike bases ($d\times s$) and principal-angle matrix ($s\times s$). Unlike $\Theta_b$, $\Theta$ is not a Lanczos matrix.\\
$W,H,d_\perp$ & In Proposition~\ref{prop:adaptive}, $W=[V,H]$ has $k+h$ orthonormal columns and $d_\perp=d-k-h$ dimensions remain.\\
$B_W,E_W,\Delta$ & Ideal gain, fitting penalty on $W$ and gain in fitted forward KL loss, all in nats.\\
$\widehat\Delta,R_W$ & Computed centre and half-width for the comparison in Section~\ref{S-sec:audit}.\\
\bottomrule
\end{longtable}\endgroup

\subsection{A computational-uncertainty belief with the correct null space}
\label{S-sec:belief}

Consider the solve $x^\star=A^{-1}v$ that a Newton step or a posterior mean requires, computed by the Galerkin
(conjugate gradient) estimate $x_m=Q_mT_m^{-1}Q_m^\top v$ from a fixed basis. If a basis is generated from the observed right-hand side, the following conditional-Gaussian interpretation treats that basis as fixed and does not account for information in the adaptive selection event. Under the prior $x^\star\sim N(0,A^{-1})$
and the exact observations $Q_m^\top Ax^\star=Q_m^\top v$, the conditional distribution is
$N(x_m,\Sigma^\perp)$ with $\Sigma^\perp=A^{-1}-Q_mT_m^{-1}Q_m^\top$
\citep{cockayne2019bayesian,wenger2022posterior}. $\Sigma^\perp$ has rank $d-m$ and null space $\range(AQ_m)$. The
natural plug-in approximation $\Sigma_m-Q_mT_m^{-1}Q_m^\top$ need not have the required rank and need not annihilate
$AQ_m$. Let $L=I-Q_mT_m^{-1}Q_m^\top A$, the complement of the $A$-orthogonal projector onto $\range Q_m$.

\begin{theorem}[Projected belief]\label{S-thm:belief}
For any symmetric positive definite surrogate $\Sigma$ of $A^{-1}$, let $\Sigma^\perp_{\mathrm{proj}}=L\Sigma L^\top$.
\begin{enumerate}[(a)]
\item $\Sigma^\perp_{\mathrm{proj}}\succeq0$, its rank is $d-m$, and $\Sigma^\perp_{\mathrm{proj}}AQ_m=0$.
\item $\Sigma^\perp_{\mathrm{proj}}-\Sigma^\perp=L(\Sigma-A^{-1})L^\top$; in particular $\Sigma^\perp_{\mathrm{proj}}=\Sigma^\perp$ if $\Sigma=A^{-1}$.
\item For every unitarily invariant norm,
$\|A^{1/2}(\Sigma^\perp_{\mathrm{proj}}-\Sigma^\perp)A^{1/2}\|\le\|A^{1/2}(\Sigma-A^{-1})A^{1/2}\|$.
\item On the common support $\range L$,
\[
\KL\{N(0,\Sigma^\perp_{\mathrm{proj}})\,\|\,N(0,\Sigma^\perp)\}\le\KL\{N(0,\Sigma)\,\|\,N(0,A^{-1})\},
\]
and likewise with the arguments exchanged.
\item If $x^\star\sim N(0,\Sigma)$, then
$\Sigma^\perp_{\mathrm{proj}}=\mathrm{Cov}(x^\star-Q_mT_m^{-1}Q_m^\top Ax^\star)$.
\item Products with $L$ and $L^\top$ need no products with $A$, because
\[
Q_m^\top Ax=T_mQ_m^\top x+\beta_me_m(q_{m+1}^\top x).
\]
\end{enumerate}
\end{theorem}

\begin{proposition}\label{S-prop:bayes}
The Gaussian conditional covariance under the surrogate prior $N(0,\Sigma)$,
$\Sigma^\perp_{\mathrm{Bayes}}=\Sigma-\Sigma AQ_m(Q_m^\top A\Sigma AQ_m)^{-1}Q_m^\top A\Sigma$, has the same null
space and satisfies $\Sigma^\perp_{\mathrm{Bayes}}\preceq\Sigma^\perp_{\mathrm{proj}}$.
\end{proposition}

Part (e) explains why we recommend $\Sigma^\perp_{\mathrm{proj}}$: it is the error covariance of the estimate that is
actually reported. The projection repairs the structure of the belief but cannot repair its calibration, which is
governed by the accuracy of $\Sigma$ on the bulk. The experiments report Gaussian reference mass separately from repeated-data coverage.

\subsection{Deflated log-determinant}\label{S-sec:logdet}

\begin{proposition}\label{S-prop:logdet}
$\log\det A=\log\det T_m+\log\delta+\tr\log\Tp$. With exact quadratic-form evaluations and independent probes, the stochastic trace-log term has variance at most $2\|\log\Tp\|_F^2/N$. Finite-depth P-SLQ adds quadrature error, and replacing $\delta$ by $\hat\delta$ adds boundary error; this variance formula alone does not bound the finite-depth estimator.
\end{proposition}

For a fixed basis only the complement contributes Monte Carlo error. With common random numbers across $\theta$, the estimator
supplies $\log\det A$ in~\eqref{eq:laplace-ml} for derivative-free maximisation of the marginal likelihood.

\subsection{A projected diagonal remainder}\label{S-sec:diagrem}
 For a basis constructed independently of these probes, use unprojected probe coordinates and exact responses $r_k=D\xi_k$ to estimate the residual diagonal:
$w_i=N^{-1}\sum_k\xi_{ki}(r_k)_i$. Replacing $\omega(I-P_V)$ by $P_V^\perp\operatorname{diag}(w)P_V^\perp$ gives a
positive definite covariance if $G\succ0$ and every $w_i>0$; its inverse and determinant follow from the block structure in the
basis $[V,V^\perp]$ (Section~\ref{S-sec:spikeproofs}).

\begin{proposition}[Deflated diagonal remainder]\label{S-prop:diag}
With exact responses and Rademacher probes, $\E w_i=D_{ii}$ and $\Var(w_i)=N^{-1}\sum_{j\ne i}D_{ij}^2\le N^{-1}(D^2)_{ii}$.
Since $(D^2)_{ii}=\sum_j\vartheta_j^2(v_j)_i^2+(D_0^2)_{ii}$ for the undeflated complement, exact deflation of an eigenvector of the current residual $D$ removes its contribution $\vartheta_j^2(v_j)_i^2$ from the variance bound.
\end{proposition}

For a non-coordinate projector $P$, $\operatorname{diag}\{P\operatorname{diag}(\operatorname{diag}D)P\}$ generally differs from $\operatorname{diag}D$. Thus an unbiased residual-diagonal estimator does not imply unbiased marginals for the projected full covariance. Finite-sample estimates may be negative; positivity clipping adds bias. Reusing pilot probes after adaptive basis selection also invalidates the conditional unbiasedness argument. This construction is therefore exploratory. Estimating only the diagonal of the full $C$ is a different task and gives no joint contrast covariances.

\subsection{Schur-complement probes}\label{S-sec:schurrem}
\begin{remark}[Schur-complement probes]\label{S-rem:schur}
The same amplification enters probe responses formed by the Sherman--Morrison route,
$r_i=w_i+\gamma\hat\delta^{-1}(q_{m+1}^\top w_i)w_0$ with $w_i$ approximating $\Qp\Tp^{-1}\Qp^\top\xi_i$ and $w_0$ approximating $\Qp\Tp^{-1}e_1$. It is
avoided by running the probes on the Schur complement itself, that is, by re-projected Lanczos on
$v\mapsto\Pp A\Pp v-\gamma(q_{m+1}^\top v)q_{m+1}$, one extra inner product per step. By Lemma~\ref{S-lem:boundary} this operator is
$\Qp\Sp\Qp^\top$, so the quadratures estimate $\tr B=\tr\Sp^{-1}$ and $\tr\log\Sp$ directly,
$\hat\omega_{raw}=(\hat t_S-\hat\sigma_u)/(d-k)$ and $\widehat{\log\det}A=\log\det T_m+N^{-1}\sum_i\ell_i$, with no
$\hat c$ or $\hat\delta$, and the iterates approximate $B\xi_i$ directly. Theorem~\ref{S-thm:e2e} holds with $\Tp$
replaced by $\Sp$ and without the $c_{\mathrm{SM}}$ term. The routes target the same trace with exact inverse actions. Their finite-$N$ estimates can differ: one adds the deterministic Sherman--Morrison trace correction, whereas the other samples that correction through Schur responses. Our implementation offers both routes and tests their agreement at exhaustive depth; finite-depth errors can differ.
\end{remark}

\subsection{Trace concentration, strong spikedness and the squared spectrum}\label{S-sec:spectral}
\paragraph{Three distinct spectral questions.}
Define $r_B=\lambda_1(B)^2/\tr(B^2)$. The NSSE condition of \citet{aoshima2018two} is $r_B\to0$; SSE includes sequences with $\liminf r_B>0$. It is not equivalent to $\eta_d\to0$. For $B_d=\operatorname{diag}(d^{3/4},1,\ldots,1)$, $\eta_d\asymp d^{-1/2}\to0$ but $r_B\to1$. Thus SSE does not by itself prevent fixed-$N$ relative trace consistency. Also, with half the eigenvalues 1 and half 2, $\eta_d=10/(9d)\to0$ but the relative isotropy error $(d\eta_d-1)=1/9$ stays positive. Accurate trace estimation does not imply an accurate isotropic covariance.

\paragraph{Probe-response distribution.}
With exact solves, $r_i=B\xi_i$ has covariance $B^2$, conditionally on the fixed basis. Its NSSE ratio is $\lambda_1(B)^4/\tr(B^4)$, a third quantity. For Gaussian probes, coordinates in a fixed eigenbasis remain independent Gaussian; this property is not generally true for rotated Rademacher probes. Finite-depth CG and Lanczos maps depend on the right-hand side and are generally nonlinear, so computed responses do not automatically have covariance exactly $B^2$.

\paragraph{The squared spectrum sharpens spikes.} Suppose a fixed number of residual eigenvalues are of order $d^\alpha$, and the remaining eigenvalues are bounded above and below by positive constants. The NSSE/SSE transition for the residual covariance is at $\alpha=1/2$, while for its squared spectrum it is at $\alpha=1/4$. Relative trace concentration still holds for $\alpha<1$. These classifications are not recovery theorems: Section~\ref{sec:spike-theory} gives separate sufficient conditions involving probe count and bulk moments. We do not claim necessary-and-sufficient conditions or make a recovery claim at a boundary exponent solely from this classification.

\subsection{A Frobenius-norm error decomposition}\label{S-sec:frob}
\begin{proposition}[Exact compressions are Lipschitz in the subspace]\label{S-prop:lipschitz}
For orthonormal $V_1,V_2\in\R^{d\times k}$ with $3k\le d$, and $\Sigma(V)=P_VA^{-1}P_V+\omega_V(I-P_V)$ with
$\omega_V=\tr\{(I-P_V)A^{-1}\}/(d-k)$,
$\|\Sigma(V_1)-\Sigma(V_2)\|_F\le\{3\|A^{-1}\|_2+\omega_{V_2}\}\,\|P_{V_1}-P_{V_2}\|_F\le4\sqrt2\,\|A^{-1}\|_2\,\|\sin\Theta(V_1,V_2)\|_F$.
\end{proposition}

\begin{theorem}[Error decomposition after augmentation]\label{S-thm:decomp}
Assume $\hat H\in\mathbb R^{d\times s}$ has exactly $s$ orthonormal directions orthogonal to $V$, learned from pilot probes; $V_+=[V,\hat H]$; $\hat G_+$ any
coefficient matrix and $\hat\omega_+$ any remainder estimate; and
$\widehat\Sigma_+=V_+\hat G_+V_+^\top+\hat\omega_+(I-P_{V_+})$. Let $k_+=\dim(V)+s$ and assume $3k_+\le d$. With $V_\star=[V,V_s]$,
\begin{align*}
\|\widehat\Sigma_+-A^{-1}\|_F\le{}&
\underbrace{\|\Sigma(V_\star)-A^{-1}\|_F}_{\text{oracle approximation}}
+\underbrace{4\sqrt2\,\|A^{-1}\|_2\,\|\sin\Theta(\hat H,V_s)\|_F}_{\text{pilot subspace}}\\
&+\underbrace{\|\hat G_+-V_+^\top A^{-1}V_+\|_F}_{\text{coefficients, solves}}
+\underbrace{(d-k_+)^{1/2}|\hat\omega_+-\omega_{V_+}|}_{\text{remainder trace}}.
\end{align*}
\end{theorem}

The first term includes residual anisotropy and any cross-coupling remaining after oracle augmentation. It is the error of the best covariance of this form on the oracle subspace (Proposition~\ref{S-prop:nested}),
the second is controlled by Theorems~\ref{thm:spikes} and~\ref{S-thm:inexact} or by Proposition~\ref{prop:aspca}, the third by the conjugate gradient tolerance,
and the fourth by Proposition~\ref{prop:reuse}, or by Proposition~\ref{S-prop:fresh} with fresh probes. Combining these gives a high-dimensional bound in relative Frobenius norm. Write $\eta_D=\tr(D^2)/(\tr D)^2$ and $\epsilon_G=\|\hat G_+-V_+^\top A^{-1}V_+\|_F/\|A^{-1}\|_F$.

\begin{corollary}[High-dimensional error of the augmented estimator]\label{S-cor:hdfrob}
For independent standard Gaussian or Rademacher probes and an independent initial basis in Theorem~\ref{S-thm:decomp}, let $\hat\omega_+$ be given by~\eqref{eq:reuse} with exact quadratic forms. Then
\[
\frac{\|\widehat\Sigma_+-A^{-1}\|_F}{\|A^{-1}\|_F}\le\frac{\|\Sigma(V_\star)-A^{-1}\|_F}{\|A^{-1}\|_F}+4\sqrt2\,\|\sin\Theta(\hat H,V_s)\|_F+\epsilon_G+\Big(\frac32\Big)^{1/2}\Big|\frac{\hat t_N}{\tr D}-1\Big|,
\]
and $\E(\hat t_N/\tr D-1)^2\le2\eta_D/N$. Consequently, if $\hat H$ is consistent for $V_s$ (Theorem~\ref{thm:spikes}(a) or Proposition~\ref{prop:aspca}), the coefficient errors satisfy $\epsilon_G\to0$, and either $\eta_D\to0$ or $N\to\infty$, then
\[
\frac{\|\widehat\Sigma_+-A^{-1}\|_F}{\|A^{-1}\|_F}=\frac{\|\Sigma(V_\star)-A^{-1}\|_F}{\|A^{-1}\|_F}+o_p(1).
\]
\end{corollary}

The corollary uses $\|A^{-1}\|_2\le\|A^{-1}\|_F$ and $\tr D\le(d-k)^{1/2}\|D\|_F\le(d-k)^{1/2}\|A^{-1}\|_F$, with $3k_+\le d$. It isolates what augmentation can and cannot remove. The oracle term is the bulk anisotropy that no isotropic remainder represents. The spikes are removed at the cost of subspace error. Without augmentation, the residual spikes enter the error at full strength.

\section{Proofs}\label{S-sec:proofs}

Throughout, $A\succ0$ is $d\times d$, the Lanczos quantities are as in Section~\ref{sec:setting}, $\beta_m>0$, and
$\Qp$ is an orthonormal basis of $\range\Pp$ with first column $q_{m+1}$. For symmetric matrices $X\preceq Y$ means
$Y-X\succeq0$. The notation table in the main article applies throughout. In particular $C=A^{-1}$ is the full covariance, $B=\Pp C\Pp$ precedes the boundary augmentation, and $D=(I-P_V)C(I-P_V)$ follows a stated basis $V$. Hutchinson probes $\xi$ are Rademacher or standard Gaussian; for a symmetric test matrix $J$,
$\E\xi^\top J\xi=\tr J$ and $\Var(\xi^\top J\xi)\le2\|J\|_F^2$, with equality in the Gaussian case and
$\Var=2(\|J\|_F^2-\sum_iJ_{ii}^2)$ in the Rademacher case \citep{hutchinson1989,avron2011randomized}.

\subsection{Lemma~\ref{lem:blocks} (block structure)}
Left-multiplying $AQ_m=Q_mT_m+\beta_mq_{m+1}e_m^\top$ by $\Qp^\top$ gives $\Qp^\top AQ_m=\beta_m e_1e_m^\top$, since
$\Qp^\top Q_m=0$ and $\Qp^\top q_{m+1}=e_1$; transposing gives the first claim. In the basis $[Q_m,\Qp]$,
$A=\begin{psmallmatrix}T_m&\beta_me_me_1^\top\\ \beta_me_1e_m^\top&\Tp\end{psmallmatrix}$. The Schur complement of
$T_m$ is $\Tp-\beta_m^2e_1e_m^\top T_m^{-1}e_me_1^\top=\Tp-\gamma e_1e_1^\top=\Sp$, which is positive definite
by the positive-definite Schur-complement theorem. The block-inverse formula gives
$\Qp^\top A^{-1}\Qp=\Sp^{-1}$, the off-diagonal block $-T_m^{-1}(\beta_me_me_1^\top)\Sp^{-1}=-\beta_mt(\Sp^{-1}e_1)^\top$,
and the leading block $T_m^{-1}+T_m^{-1}(\beta_me_me_1^\top)\Sp^{-1}(\beta_me_1e_m^\top)T_m^{-1}=T_m^{-1}+\beta_m^2s_{11}tt^\top$.
\hfill$\square$

\subsection{The boundary probe}
\begin{lemma}\label{S-lem:boundary}
Let $W_b$ and $\Theta_b$ be the basis and Jacobi matrix of $l_b$ steps of Lanczos on $\Pp A\Pp$ started at $q_{m+1}$,
and $\Theta_{b,\gamma}=\Theta_b-\gamma e_1e_1^\top$. Then $W_b$ and $\Theta_{b,\gamma}$ are the basis and Jacobi matrix of
$l_b$ steps of Lanczos on $\Qp\Sp\Qp^\top$ started at $q_{m+1}$. Consequently, $e_1^\top\Theta_{b,\gamma}^{-j}e_1$ is the
$l_b$-point Gauss quadrature for $p_j=e_1^\top\Sp^{-j}e_1$. The vector $W_b\Theta_{b,\gamma}^{-1}e_1$ is the $l_b$-step
conjugate gradient approximation of $q_\perp=\Qp\Sp^{-1}e_1$ from the zero start. The Ritz values of $\Theta_{b,\gamma}$
lie in $[\lambda_{\min}(\Sp),\lambda_{\max}(\Sp)]$.
\end{lemma}

\begin{proof}
In the coordinates of $\Qp$ the start vector is $e_1$ and $\Sp x=\Tp x-\gamma(e_1^\top x)e_1$. At the first step
the two recurrences have diagonal entries $\alpha_1-\gamma$ and $\alpha_1$, and the same residual
$\Tp e_1-\alpha_1e_1$, hence the same $\beta_1$ and second vector. Every later Lanczos vector is orthogonal to $e_1$, so
$\Sp v_j=\Tp v_j$ for $j\ge2$ and the recurrences coincide. The quadrature statement is the classical correspondence
between Lanczos and Gauss quadrature \citep{golub2010matrices}. The conjugate gradient statement holds because
$\widetilde W_b\Theta_{b,\gamma}^{-1}\widetilde W_b^\top e_1$ is the Galerkin approximation in complementary coordinates, where $\widetilde W_b=\Qp^\top W_b$ and $\widetilde W_b^\top e_1=e_1$. The last statement holds because $\Theta_{b,\gamma}=W_b^\top(\Qp\Sp\Qp^\top)W_b$ is a compression of $\Sp$.
\end{proof}

\subsection{Theorem~\ref{thm:compression}}
\emph{(a)} The block $Q_m^\top A^{-1}Q_m$ is given by Lemma~\ref{lem:blocks}. Write
$u=\Qp u_\perp$ with $u_\perp=\Sp^{-1}e_1/p_2^{1/2}$. By Lemma~\ref{lem:blocks},
$Q_m^\top A^{-1}u=-\beta_mt(\Sp^{-1}e_1)^\top u_\perp=-\beta_m t\,p_2/p_2^{1/2}=-\beta_mp_2^{1/2}t$. Also
$u^\top A^{-1}u=u_\perp^\top\Sp^{-1}u_\perp=p_3/p_2$. An expanded form of the same matrix is
$Q_mT_m^{-1}Q_m^\top+s_{11}q_\parallel q_\parallel^\top-q_\parallel q_\perp^\top-q_\perp q_\parallel^\top+\sigma_uuu^\top+\omega(I-Q_mQ_m^\top-uu^\top)$
with $q_\parallel=\beta_mQ_mt$ and $q_\perp=p_2^{1/2}u$. Expanding $VGV^\top$ with $G$ as in (a) gives the same matrix.

\emph{(b)} We have $A^{-1}q_{m+1}=P_mA^{-1}q_{m+1}+q_\perp$, so $\range V=\mathrm{span}(Q_m,A^{-1}q_{m+1})$. Since
$q_{m+1}\in\mathcal K_{m+1}(A,b)=\mathrm{span}\{b,\dots,A^mb\}$, we have
$A^{-1}q_{m+1}\in\mathrm{span}\{A^{-1}b,b,\dots,A^{m-1}b\}=:\mathcal E$, and $\range Q_m=\mathcal K_m(A,b)\subset\mathcal E$.
Hence $\range V\subseteq\mathcal E$. Both have dimension $m+1$, because $q_\perp\ne0$ and $\dim\mathcal E\le m+1$.

\emph{(c)} $\tr\Sigma_m=\tr G+\omega_m(d-k)=\tr A^{-1}$. Let $Z$ be an orthonormal basis of $\range(V)^\perp$.
Then $(d-k)\omega_m=\tr(Z^\top A^{-1}Z)$, and the eigenvalues of $Z^\top A^{-1}Z$ lie in
$[\lambda_{\max}^{-1},\lambda_{\min}^{-1}]$ by the Rayleigh quotient, so their mean does too. $G\succ0$ as a
compression of $A^{-1}$, hence $\Sigma_m=VGV^\top+\omega_mZZ^\top\succ0$.

\emph{(d)} Write $A^{-1}=(P_V+P_V^\perp)A^{-1}(P_V+P_V^\perp)$ with $P_V^\perp=I-P_V$. Then
$P_VA^{-1}P_V=VGV^\top$. Any $x\in\range P_V^\perp$ satisfies $x\in\range\Pp$ and $x\perp u$, so $x=\Qp x_\perp$ with
$x_\perp\perp\Sp^{-1}e_1$. Lemma~\ref{lem:blocks} then gives $Q_m^\top A^{-1}x=-\beta_mt(\Sp^{-1}e_1)^\top x_\perp=0$.
Hence $P_VA^{-1}P_V^\perp=uu^\top A^{-1}P_V^\perp=uc^\top$, and
$A^{-1}=VGV^\top+uc^\top+cu^\top+P_V^\perp A^{-1}P_V^\perp$. Subtracting from $\Sigma_m$ gives the identity. In
$\Qp$-coordinates $c=(I-u_\perp u_\perp^\top)\Sp^{-1}u_\perp$, so
$\|c\|^2=u_\perp^\top\Sp^{-2}u_\perp-(u_\perp^\top\Sp^{-1}u_\perp)^2=p_4/p_2-(p_3/p_2)^2$. Finally,
$Q_m^\top c=0$ and $Q_m^\top P_V^\perp=0$ give $Q_m^\top(\Sigma_m-A^{-1})=0$.\hfill$\square$

\begin{corollary}[Isotropy error]\label{S-cor:frob}
Let $C_\perp=Z^\top A^{-1}Z$ ($Z$ as above, $k'=d-k$). Then
$\|C_\perp-\omega_mI\|_F^2/\|\omega_mI\|_F^2=k'\tr(C_\perp^2)/\tr(C_\perp)^2-1$, the squared coefficient of variation of the eigenvalues
of $C_\perp$. The same identity holds for $B$ on $\range\Pp$ with $\bar\omega=\tr B/(d-m)$:
$\|B-\bar\omega\Pp\|_F^2/\|\bar\omega\Pp\|_F^2=(d-m)\eta_d-1$.
\end{corollary}
\begin{proof}
Write $C_\perp=\sum_i\nu_iw_iw_i^\top$. Then $\|C_\perp-\omega I\|_F^2=\sum_i(\nu_i-\omega)^2=\sum_i\nu_i^2-k'\omega^2$ with
$\omega=k'^{-1}\sum_i\nu_i$; divide by $k'\omega^2$.
\end{proof}

\subsection{Proposition~\ref{S-prop:inviter}}
Since $q_{m+1}\in\range\Pp$ and $\Pp q_{m+1}=q_{m+1}$, we have $q_\perp=\Pp A^{-1}\Pp q_{m+1}=Bq_{m+1}$. Expand
$q_{m+1}=\sum_j\alpha_jv_j$ in eigenvectors of $B$ on $\range\Pp$. Then $Bq_{m+1}=\sum_j\lambda_j(B)\alpha_jv_j$ and
\[
\tan\angle(u,v_1)=\frac{(\sum_{j\ge2}\lambda_j(B)^2\alpha_j^2)^{1/2}}{\lambda_1(B)|\alpha_1|}\le\frac{\lambda_2(B)}{\lambda_1(B)}
\frac{(\sum_{j\ge2}\alpha_j^2)^{1/2}}{|\alpha_1|}=\frac{\lambda_2(B)}{\lambda_1(B)}\tan\angle(q_{m+1},v_1).\qquad\square
\]

\subsection{Corollary~\ref{cor:kl}}
$\Sigma_m^{-1}=VG^{-1}V^\top+\omega_m^{-1}P_V^\perp$. Hence
$\tr(\Sigma_m^{-1}A^{-1})=\tr(G^{-1}V^\top A^{-1}V)+\omega_m^{-1}\tr(P_V^\perp A^{-1})=k+(d-k)=d$ by
Definition~\ref{def:sigma}. Moreover $\log\det\Sigma_m=\log\det G+(d-k)\log\omega_m$. Substituting into
$\KL\{N(0,S_0)\|N(0,S_1)\}=\frac12\{\tr(S_1^{-1}S_0)-d+\log\det S_1-\log\det S_0\}$ with $S_0=A^{-1}$ and
$S_1=\Sigma_m$ gives the claim. Invariance under congruence: if $\tilde A=F^\top AF$ then
$A^{-1}=F\tilde A^{-1}F^\top$, and KL divergence is invariant under the invertible linear map $x\mapsto Fx$.\hfill$\square$

\subsection{Theorem~\ref{S-thm:belief} and Proposition~\ref{S-prop:bayes}}
Let $P_A=Q_mT_m^{-1}Q_m^\top A$, so $L=I-P_A$. Since $Q_m^\top AQ_m=T_m$, $P_A^2=P_A$, and $\operatorname{rank}P_A=m$.

\emph{(a)} $L^\top AQ_m=AQ_m-AQ_mT_m^{-1}Q_m^\top AQ_m=0$, so $L\Sigma L^\top AQ_m=0$. Moreover
$\operatorname{rank}(L\Sigma L^\top)=\operatorname{rank}L=d-m$ because $\Sigma\succ0$.

\emph{(b)} $LA^{-1}=A^{-1}-Q_mT_m^{-1}Q_m^\top$ and
\[
LA^{-1}L^\top=A^{-1}-2Q_mT_m^{-1}Q_m^\top+Q_mT_m^{-1}(Q_m^\top AQ_m)T_m^{-1}Q_m^\top=\Sigma^\perp .
\]
Subtracting this from $L\Sigma L^\top$ gives the claim.

\emph{(c)} $A^{1/2}L=A^{1/2}-A^{1/2}Q_mT_m^{-1}Q_m^\top A=\Pi A^{1/2}$ with $\Pi=I-A^{1/2}Q_mT_m^{-1}Q_m^\top A^{1/2}$,
which is symmetric and idempotent. Hence $A^{1/2}L(\Sigma-A^{-1})L^\top A^{1/2}=\Pi\{A^{1/2}(\Sigma-A^{-1})A^{1/2}\}\Pi$.
For unitarily invariant norms $\|\Pi Y\Pi\|\le\|\Pi\|_2^2\|Y\|\le\|Y\|$.

\emph{(d)} $N(0,L\Sigma L^\top)$ and $N(0,\Sigma^\perp)$ are the images of $N(0,\Sigma)$ and $N(0,A^{-1})$ under the
linear map $L$. Both are supported on $\range L$, and the data-processing inequality for KL divergence gives both
inequalities.

\emph{(e)} By definition, $x^\star-Q_mT_m^{-1}Q_m^\top Ax^\star=Lx^\star$.

\emph{(f)} $Q_m^\top A=(AQ_m)^\top=(Q_mT_m+\beta_mq_{m+1}e_m^\top)^\top$. Similarly
$L^\top w=w-AQ_mT_m^{-1}Q_m^\top w$ uses only $AQ_m=Q_mT_m+\beta_mq_{m+1}e_m^\top$.

\emph{Proposition~\ref{S-prop:bayes}.} Let $x\sim N(0,\Sigma)$ and $y=Q_m^\top Ax$. Among linear estimators $Ky$, the
conditional mean $K_\star y$ with $K_\star=\Sigma AQ_m(Q_m^\top A\Sigma AQ_m)^{-1}$ minimises $\mathrm{Cov}(x-Ky)$ in the
Loewner order, and the minimum is $\Sigma^\perp_{\mathrm{Bayes}}$. The choice $K=Q_mT_m^{-1}$ gives
$\mathrm{Cov}(Lx)=\Sigma^\perp_{\mathrm{proj}}$, so $\Sigma^\perp_{\mathrm{Bayes}}\preceq\Sigma^\perp_{\mathrm{proj}}$.
Direct multiplication gives $\Sigma^\perp_{\mathrm{Bayes}}AQ_m=0$. Its rank is $d-m$, as the conditional covariance of
a non-degenerate Gaussian vector given $m$ linearly independent functionals. The Loewner inequality gives
$\ker\Sigma^\perp_{\mathrm{proj}}\subseteq\ker\Sigma^\perp_{\mathrm{Bayes}}$, so the kernels coincide.\hfill$\square$

\subsection{Lemma~\ref{S-lem:denominator}}
The Sherman--Morrison formula applied to $\Sp=\Tp-\gamma e_1e_1^\top$ gives $s_{11}=a_1/(1-\gamma a_1)$, so
$\delta=a_1/s_{11}$. We have $a_1\ge1/\lambda_{\max}(\Tp)\ge1/\lambda_{\max}$, and
$s_{11}=q_{m+1}^\top A^{-1}q_{m+1}\le1/\lambda_{\min}$, so $\delta\ge\lambda_{\min}/\lambda_{\max}$; and $\delta\le1$
because $\gamma a_1\ge0$. For $f(x)=x^{-j}$ all even derivatives are positive on $(0,\infty)$, so Gauss quadrature
underestimates \citep{golub2010matrices}: $\hat a_j\le a_j$. Hence $\hat\delta=1-\gamma\hat a_1\ge\delta$, and
$\hat c=\gamma\hat a_2/\hat\delta\le\gamma a_2/\delta=c_{\mathrm{SM}}$. Next,
$\Sp^{-1}-\Tp^{-1}=(\gamma/\delta)\Tp^{-1}e_1e_1^\top\Tp^{-1}$ is positive semidefinite of rank one, and
$\Sp^{-1}-\Tp^{-1}\preceq\Sp^{-1}$. So $c_{\mathrm{SM}}=\tr(\Sp^{-1}-\Tp^{-1})=\|\Sp^{-1}-\Tp^{-1}\|_2\le\|\Sp^{-1}\|_2=\|B\|_2$.
Finally,
$\hat c-c_{\mathrm{SM}}=\gamma(\hat a_2-a_2)/\hat\delta+\gamma^2a_2(\hat a_1-a_1)/(\delta\hat\delta)$, and
$\hat\delta\ge\delta\ge\kappa^{-1}$ gives the bound.\hfill$\square$

\subsection{Theorem~\ref{S-thm:e2e}}
Write $\Sigma=\omega I+V(G-\omega I)V^\top$ and $\widehat\Sigma=\hat\omega I+\hat V(\hat G-\hat\omega I)\hat V^\top$,
where $\hat V=[Q_m,\hat u]$, with the signs fixed by the boundary inverse actions. Then
\[
\widehat\Sigma-\Sigma=(\hat\omega-\omega)I+\hat V\{(\hat G-G)-(\hat\omega-\omega)I\}\hat V^\top+\{\hat V(G-\omega I)\hat V^\top-V(G-\omega I)V^\top\}.
\]
The last term equals $(\hat V-V)(G-\omega I)\hat V^\top+V(G-\omega I)(\hat V-V)^\top$, whose norm is at most
$2\|G-\omega I\|_2\|\hat u-u\|$. This proves~\eqref{S-eq:e2e} without any sign-alignment assumption.

By Lemma~\ref{S-lem:boundary}, $\hat q_\perp$ is the $l_b$-step conjugate gradient iterate for $\Sp x=e_1$. The classical
bound $\|x-x_{l_b}\|_{\Sp}\le2\rho_S^{-l_b}\|x\|_{\Sp}$ \citep{saad2003}, together with
$\lambda_{\min}(\Sp)^{1/2}\|z\|_2\le\|z\|_{\Sp}\le\lambda_{\max}(\Sp)^{1/2}\|z\|_2$, gives
$\|\hat q_\perp-q_\perp\|/\|q_\perp\|\le2\kappa_S^{1/2}\rho_S^{-l_b}$. Normalization gives $\|\hat q/\|\hat q\|-q/\|q\|\|\le2\|\hat q-q\|/\|q\|$, yielding the stated factor 4.

The Gauss rule with $l_b$ nodes is exact for polynomials of degree $2l_b-1$. Hence
$|\hat p_j-p_j|\le2\min_{\deg\pi\le2l_b-1}\max_{x\in[\lambda_{\min}(\Sp),\lambda_{\max}(\Sp)]}|x^{-j}-\pi(x)|\le C_j\bar\rho_S^{-2l_b}$
for every fixed interior Bernstein ellipse $1<\bar\rho_S<\rho_S$, by Chebyshev approximation of the analytic function $x^{-j}$ on the spectral interval
\citep{ubaru2017fast,golub2010matrices}. The entries of $\hat G-G$ are
$\beta_m^2(\hat s_{11}-s_{11})tt^\top$, $-\beta_m(\hat p_2^{1/2}-p_2^{1/2})t$ and $\hat\sigma_u-\sigma_u$ with
$|\hat\sigma_u-\sigma_u|\le(|\hat p_3-p_3|+\sigma_u|\hat p_2-p_2|)/\hat p_2$. An inverse-power pole lies on the critical ellipse, so a bound with a depth-independent constant at $\rho_S$ itself is not asserted. After eigenvalue clipping, use Frobenius non-expansiveness and $\|E\|_2\le\|E\|_F$ (with fixed block size). This gives
$\|\hat G-G\|_2\le C_G\bar\rho_S^{-2l_b}$.

For $\omega$: $(d-k)\omega_m=\tr A^{-1}-\tr G=\tr\Sp^{-1}-\sigma_u=t_\perp+c_{\mathrm{SM}}-\sigma_u$. The unprojected
estimate is $(\hat t+\hat c-\hat\sigma_u)/(d-k)$, and the projection does not increase the error
(Proposition~\ref{S-prop:safeguard}). For P-SLQ write $\tau_i=Z_i-e_i$ with $Z_i=u_i^\top\tilde Cu_i$,
$\tilde C=\Qp\Tp^{-1}\Qp^\top$. The quadrature error $e_i$ satisfies $0\le e_i\le\|u_i\|^2C_\perp\bar\rho_\perp^{-2l}\le
dC_\perp\bar\rho_\perp^{-2l}$, since $\|u_i\|^2\le\|\xi_i\|^2=d$ for Rademacher probes; for Gaussian probes the same argument applies with
$d$ replaced by $(\E\|u_i\|^4)^{1/2}$ in the root-mean-square bound. Then $|\hat t-t_\perp|\le|\bar Z-t_\perp|+dC_\perp\bar\rho_\perp^{-2l}$, and
$\E(\bar Z-t_\perp)^2\le2\|\tilde C\|_F^2/N=2\|\Tp^{-1}\|_F^2/N$. Minkowski's inequality gives the stated bound. The
final statement combines these bounds with Lemma~\ref{S-lem:denominator}.\hfill$\square$

\subsection{Proposition~\ref{S-prop:safeguard}}
The first claim was shown in the proof of Theorem~\ref{thm:compression}(c). Projection onto a closed convex set
containing the target is non-expansive. The set $\{X\succeq aI\}$ is closed and convex, it contains $G$ when
$a\le\lambda_{\max}^{-1}\le\lambda_{\min}(G)$, and the Frobenius projection onto it is eigenvalue clipping. For the
Gauss--Radau bracket: for $f(x)=x^{-j}$ the odd derivatives are negative, so the Gauss--Radau rule with a prescribed
node $a\le\lambda_{\min}$ gives an upper bound and the Gauss rule a lower bound \citep{golub2010matrices}.\hfill$\square$

\subsection{Theorem~\ref{S-thm:hd}}
With exact P-SLQ quadrature, $\hat t=N^{-1}\sum_i\xi_i^\top\tilde C\xi_i$, so $\E\hat t=t_\perp$ and
$\Var\hat t\le2\tr(\tilde C^2)/N$. Since $B-\tilde C=\Qp(\Sp^{-1}-\Tp^{-1})\Qp^\top\succeq0$, the eigenvalues of
$\tilde C$ are dominated by those of $B$, so $\tr(\tilde C^2)\le\tr(B^2)$. By Lemma~\ref{S-lem:denominator},
$\hat c,c_{\mathrm{SM}}\in[0,\|B\|]$. By Lemma~\ref{S-lem:boundary}, $\hat\sigma_u$ is a weighted mean of inverse Ritz
values of $\Sp$, so $\hat\sigma_u\in[0,\|B\|]$; likewise $\sigma_u=u_\perp^\top\Sp^{-1}u_\perp\le\|B\|$. Hence
$(d-k)|\hat\omega_{\mathrm{raw}}-\omega_m|\le|\hat t-t_\perp|+2\|B\|$. Also
$(d-k)\omega_m=\tr B-\sigma_u\ge\tr B-\|B\|$, because $\tr B=t_\perp+c_{\mathrm{SM}}$, and
$\|B\|\le\tr(B^2)^{1/2}=\eta_d^{1/2}\tr B$. On the event $|\hat t-t_\perp|\le\varepsilon\tr B$, whose complement has
probability at most $2\tr(B^2)/(N\varepsilon^2\tr(B)^2)=2\eta_d/(N\varepsilon^2)$ by Chebyshev's inequality,
\[
\Big|\frac{\hat\omega_{\mathrm{raw}}}{\omega_m}-1\Big|\le\frac{\varepsilon\tr B+2\eta_d^{1/2}\tr B}{(1-\eta_d^{1/2})\tr B}.
\]
Projection onto an interval containing $\omega_m$ does not increase $|\hat\omega-\omega_m|$.\hfill$\square$

\begin{remark}[Trace dominance is stronger than SSE]
For Gaussian quadratic forms of a fixed residual operator $C$, relative trace-estimator variance is $2\tr(C^2)/(N\tr(C)^2)$. A nonvanishing eigenvalue share of $\tr C$ prevents this variance from vanishing; a nonvanishing share of $\tr(C^2)$ alone does not. The counterexample in the main text establishes the distinction. For Rademacher probes and diagonal $C$, the trace estimate is exact even with one probe, so necessity claims must specify probe distribution and orientation.
\end{remark}

\subsection{Proposition~\ref{S-prop:logdet}}
In the basis $[Q_m,\Qp]$, $\det A=\det T_m\det\Sp$ by the Schur complement, and
$\det\Sp=\det\Tp\,(1-\gamma e_1^\top\Tp^{-1}e_1)=\det\Tp\,\delta$ by the matrix determinant lemma. Moreover
$\log\det\Tp=\tr\log\Tp=\E\{u^\top\Qp\log(\Tp)\Qp^\top u\}$ for $u=\Pp\xi$, and
$\Var\{\xi^\top\Qp\log(\Tp)\Qp^\top\xi\}\le2\|\log\Tp\|_F^2$.\hfill$\square$

\section{Additional proofs}
\subsection{Conditional fresh-probe bound}
Since $A^{-1}z_i-\hat x_i=A^{-1}e_i$, Cauchy--Schwarz gives
$|z_i^\top(A^{-1}z_i-\hat x_i)|\le a^{-1}\|z_i\|\|e_i\|$.
Sum and divide by $Nr$. Conditional independence makes the exact quadratic-form average unbiased; the Gaussian variance is $2\tr(D^2)/(Nr^2)$, while Rademacher variance is at most this value. Scalar projection is non-expansive toward any point in its interval. No independence between the approximate residual and the probe is needed for the deterministic residual bound.

\subsection{Nested exact compressions}
In an orthogonal basis $[V,Z]$, write $C$ in blocks $C_{11},C_{12},C_{22}$. Squared Frobenius error is
$\|H-C_{11}\|_F^2+2\|C_{12}\|_F^2+\|wI-C_{22}\|_F^2$,
minimized at $H=C_{11}$ and $w=\tr(C_{22})/r$. Up to constants, twice the forward Gaussian KL is
$\tr(H^{-1}C_{11})+\log\det H+\tr(C_{22})/w+r\log w$.
Writing $H=C_{11}^{1/2}KC_{11}^{1/2}$ reduces the matrix optimization to minimizing $\sum_j(1/\lambda_j(K)+\log\lambda_j(K))$, whose unique minimum is at $K=I$. Differentiation gives the stated $w$. If $\range V\subseteq\range W$, every covariance in the smaller model belongs to the larger model by giving new directions variance $w$ and zero new cross blocks. Both optimized errors therefore cannot increase. This is a direct optimization fact, not a claim that the top-variance eigenbasis globally minimizes KL over all subspaces.

\section{Executable algorithms and checks}
The study software implements two trace routes. The original numerical experiments, the weekly quadrature benchmark and the network benchmark use complementary quadrature. The Study~B estimator, weekly response experiment, Japan and county comparisons use direct solves after projection onto the complement of the computed basis. In the latter route the trace estimate already excludes the boundary column. Applying the Sherman--Morrison correction again would change the target. The older pilot routine uses independent Gaussian pilot and Rademacher evaluation samples. Algorithm~2 instead reuses the original solve responses. Product counts and stopping criteria are specific to each experiment.

The base tests check the compression and extended-span identities, exact versus estimated KL, projected-belief support, invariant-subspace handling, positivity, conditional count-model Hessians, and absence of held-out-response leakage. Further tests check the Gauss--Radau bracket and CG energy error, Schur/compression agreement of the boundary coefficients at exhaustive depth (not pathwise equality of finite-probe traces), the distinction between compressed inverse and inverse compression, the projected-diagonal counterexample, and the difference between empirical PCA inconsistency and estimation using known probes. Tests check numerical instances and software invariants; they are not proofs of the asymptotic statements.

\section{Count-model and data details}

The public example uses the CDC AtlasPlus table of primary and secondary syphilis among females, 2012--2022, restricted to six age groups from 15--19 to 40--44 and the seven known race/ethnicity categories. Unknown race has no usable population denominator and is excluded. Unavailable earlier case counts are treated as missing, never zero. The complete panel has $7\times6\times11=462$ rows. The model is $y_i\sim\operatorname{Poisson}\{(P_i/10^5)e^{x_i}\}$ with prior mean $\log 3$ and precision
\[
Q=I_7\otimes\{2I_6\otimes D_t^\top D_t+0.5D_a^\top D_a\otimes I_{11}\}+0.1I_{462}.
\]
$D_t,D_a$ are first-difference matrices. No smoothing or ordered adjacency is imposed between race/ethnicity categories. These categories describe surveillance stratification, not biological mechanisms. Jacobi geometry uses $F=\operatorname{diag}(A)^{-1/2}$; exact covariance transforms as $\tilde C=F^{-1}CF^{-\top}$, and approximations map back by $F\widehat\Sigma F^\top$. KL is invariant under this change of coordinates. All main-paper public-data marginal and contrast masses are computed after mapping back to the original log-rate coordinates. Frobenius-norm metrics in Section~\ref{S-sec:oldsim} are computed in the working geometry; all other metrics use the original coordinates. For diagonal $F$, coordinatewise Gaussian mass is unchanged by mapping back, but this does not extend to a general non-diagonal factor.

For public-data contrasts, common age weights are the pooled 2012 population proportions across the seven included groups. The estimand is the weighted average log-rate change from 2012 to 2022, not the log of a conventional age-standardized arithmetic rate. All interval mass calculations use the same Gaussian mean and exact reference covariance. They are not posterior predictive intervals or frequentist coverage. The simulation coverage experiment separately averages truth inclusion within each generated dataset, then across independent datasets. The coverage study uses 100 datasets per setting and includes correctly specified NB2 and misspecified Poisson fits to NB2 data.

\section{Implementation and reproducibility}\label{S-sec:repro}
\emph{Code and data.} The code and reproducibility workflow are available from the corresponding author upon request. The workflow includes saved results and a guide to the numerical exhibits. Run \texttt{bash run\_all.sh} to test the implementations and rebuild simulation summaries and the paired audits from archived results. The \texttt{AUDIT=1} option also repeats the probe-law, adaptive-gain and county timing experiments. The \texttt{MC=1} option regenerates all fixed-precision checks in Section~\ref{S-sec:gain-mc}. The original moderate-dimensional comparisons use archived replicate tables. The guide distinguishes regeneration from those records from a new simulation.

\emph{Tests.} A test suite checks the implementation against dense linear algebra: the exact coefficient matrix $G=V^\top A^{-1}V$ at exhaustive boundary depth, Theorem~\ref{thm:compression}(b)--(c), the reuse identity of Proposition~\ref{prop:reuse}, nonnegativity of the noise-reduced eigenvalues and the closed-form divergence formulas. It also checks the theory numerically: the exact divergence decomposition of Proposition~\ref{prop:klpyth}, the subspace term of Theorem~\ref{thm:kl}, the coefficient bound of Theorem~\ref{thm:main}, the embedding of Lemma~\ref{S-lem:embed}, the route-(i) certificate of Theorem~\ref{S-thm:inexact} and the limit $1/(1+\psi)$ of Theorem~\ref{thm:spikes}(b).

\emph{Implementation in Study~B.} Step~4 of Algorithm~1 solves $Ax=P\xi_i$ with $P=I-VV^\top$ and the computed extended basis $V$. This gives both the trace and the responses for Algorithm~2. Step~5 is the alternative P-SLQ route. The ideal trace targets coincide when the boundary calculation is exact. Finite probe estimates need not agree. Study~B uses Jacobi geometry, CG relative tolerance $10^{-6}$ and a Rademacher start independent of the probes. The reference fits hold the configuration of exposures and clusters fixed across the 100 datasets for each size.

\emph{Computing environment.} We used Python~3.12.16 for the final validation, repeated-probe experiments, matched county timing and exhibit generation. The earlier application reruns used Python~3.13.18. Both environments used NumPy and SciPy \citep{harris2020numpy,virtanen2020scipy}. The archive identifies package versions and thread settings. Wall times refer to the specified experiments and depend on hardware and system load.

\section{Diagnostics, Schur-complement probes and metric definitions}\label{S-sec:ext}
\subsection{Proof of Proposition~\ref{S-prop:radau}}
Condition on the basis and on $z_i$. If $z_i=0$ all three quantities vanish. Otherwise the re-projected Lanczos run
started at $z_i/\|z_i\|$ is the Lanczos process for the compression $\Qp^\top A\Qp=\Tp$ (or $\Sp$ for Schur probes, by
Lemma~\ref{S-lem:boundary}) started at the corresponding coordinate vector, so $\tau_i/\|z_i\|^2$ and
$\tau_i^R/\|z_i\|^2$ are the $l$-point Gauss and $(l+1)$-point Gauss--Radau rules for $\int x^{-1}\,d\mu_i(x)$, where
$\mu_i$ is the spectral measure of that compression with respect to the start vector. Its support lies in
$[\lambda_{\min}(\Tp),\lambda_{\max}]$, or $[\lambda_{\min}(\Sp),\lambda_{\max}]$; both minima are at least
$\lambda_{\min}(A)\ge\lambda_{lo}$, because $\Tp$ is a compression of $A$ and $\Sp^{-1}$ is a compression of $A^{-1}$.
For $f(x)=x^{-1}$ the derivatives of even order are positive and those of odd order negative on $(0,\infty)$, so the
Gauss rule is a lower bound and the Gauss--Radau rule with a prescribed node at or below the support is an upper bound
\citep{golub2010matrices}, as in the proof of Proposition~\ref{S-prop:safeguard}. Averaging over probes and taking expectations gives
$\E\hat t\le\tr C_q\le\E\hat t_R$, since $\E z_i^\top C_qz_i=\tr C_q$ for $C_q$ supported on $\range\Pp$. Subtracting the same fixed boundary terms gives the stated bias relative to $\omega_{\rm bd}$, not relative to $\omega_m$. Boundary estimation and clipping require separate error control.\hfill$\square$

The bracket is certified only in exact arithmetic and only for the trace term; it does not bracket $\hat\sigma_u$, $\hat c$
or the model error $\Sigma_m-A^{-1}$. A loose floor $\lambda_{lo}\ll\lambda_{\min}(A)$ widens it without indicating
bias, so a large gap is a warning, not a measurement of the bias.

\subsection{Schur-complement probes}
For $v\in\range\Pp$, $\Pp A\Pp v-\gamma(q_{m+1}^\top v)q_{m+1}=\Qp(\Tp-\gamma e_1e_1^\top)\Qp^\top v=\Qp\Sp\Qp^\top v$,
because $q_{m+1}=\Qp e_1$. Re-projected Lanczos with this operator is therefore Lanczos for $\Sp$, its Gauss rules
estimate $z_i^\top Bz_i$ and $z_i^\top\Qp\log(\Sp)\Qp^\top z_i$, and its conjugate gradient iterate
$\|z_i\|W^{(i)}(J_i)^{-1}e_1$ approximates $Bz_i=B\xi_i$ with the usual $\Sp$-norm error bound. Since
$\det A=\det T_m\det\Sp$, the log-determinant estimator is $\log\det T_m+N^{-1}\sum_i\ell_i$. The variance bound of
Theorem~\ref{S-thm:e2e} becomes $2\|\Sp^{-1}\|_F^2/N=2\tr(B^2)/N$, which is the quantity in Theorem~\ref{S-thm:hd}, and $\hat c$, $\hat\delta$ and
Lemma~\ref{S-lem:denominator} are no longer needed for the remainder. The boundary probe is unchanged.

\subsection{Metric definitions and replication units}
For a covariance estimate $S\succ0$, relative Frobenius error is $\|S-C\|_F/\|C\|_F$. Forward Gaussian KL is $\frac12\{\operatorname{tr}(S^{-1}C)-d+\log\det S-\log\det C\}$. It concerns the fitted Gaussian, not the exact non-Gaussian posterior. For a nonzero contrast $a$, its approximate 95\% interval is $a^\top\hat x\pm z_{0.975}\sqrt{a^\top Sa}$, and its exact-reference Gaussian mass is
\[
2\Phi\left\{z_{0.975}\sqrt{\frac{a^\top Sa}{a^\top Ca}}\right\}-1,
\]
where $z_{0.975}=1.95996398454$ and $\Phi$ is the standard normal CDF. A mean of these masses is not simultaneous coverage. For simulated truth $x^{(b)}$, pointwise truth coverage first averages the indicators of inclusion over coordinates in dataset $b$. The reported mean and MCSE then use independent datasets, not correlated time points. MCSE is the sample standard deviation of replicate-level statistics divided by the square root of the number of replicates. In fixed-data runs it measures only randomized algorithm variation, not epidemiologic uncertainty.

The spike experiment has residual dimension $d\in\{256,1024,4096\}$ and covariance $D=\operatorname{diag}(d^\alpha,1,\ldots,1)$, with $\alpha\in\{0.25,0.4,0.6,0.8\}$. The probe count is $8$ or $\lceil d^{0.4}\rceil$, and each setting has 200 replicates. A Bartlett factor samples the exact Wishart bulk Gram matrix, avoiding a large response matrix without changing its distribution. The top singular-vector overlap is computed from the spike coordinates and the top dual eigenpair. Gaussian rotational invariance makes this equivalent to any fixed orthogonal orientation of the same spectrum. This is an exact-response experiment, not a test of numerical solves or adaptive direction selection.

In the product-budget experiment, both P-SLQ allocations satisfy $m+l_b+Nl\le1000$, with $l_b=l=24$, $m\in\{8,32\}$ and $N=\lfloor(1000-m-24)/24\rfloor$. The stochastic diagonal comparator averages 40 Rademacher inverse actions, each capped at 25 CG iterations, then clips marginal variances to the true spectral interval. All methods use the same exact-reference precision in a replicate; every single-vector precision product is charged. Dense oracle spectra and fitting are excluded for all methods. Dot products, reorthogonalization, and geometry transformations are not represented by product counts. This is a comparison under a common product cap, not a wall-clock equivalence claim.

\section{\texorpdfstring{Proofs for Section~\ref{sec:spike-theory}}{Proofs for the spike theory}: recovery of residual spikes}\label{S-sec:spikeproofs}
Use the notation of Section~\ref{sec:spike-theory} in the main text: residual $D=\sum_{j\le s}\vartheta_jv_jv_j^\top+D_0$, $D_0v_j=0$, $\nu_2=\operatorname{tr}D_0^2$, $\nu_4=\operatorname{tr}D_0^4$, $\Xi=[\xi_1,\ldots,\xi_N]$, $Y=D\Xi$, and $\Lambda_s=\operatorname{diag}(\vartheta_1,\ldots,\vartheta_s)$. All probabilities are conditional on a fixed or independently constructed starting basis. For random bases, the same conclusions hold when the stated spectral ratios converge in probability.

\subsection{A decomposition and two auxiliary bounds}
Write $Z=V_s^\top\Xi\in\R^{s\times N}$ and $E=D_0\Xi$. Then
\begin{equation}
Y=L+E,\qquad L=V_s\Lambda_s Z,\qquad L^\top E=Z^\top\Lambda_s V_s^\top D_0\Xi=0,\qquad Y^\top Y=Z^\top\Lambda_s^2 Z+E^\top E. \label{S-eq:decompY}
\end{equation}
For Gaussian probes the entries of $Z$ are i.i.d.\ $N(0,1)$; Section~\ref{S-sec:nongauss} treats other probe laws. With $M=D_0^2$, $E^\top E=\Xi^\top M\Xi$ has diagonal entries $\xi_i^\top M\xi_i$
(mean $\nu_2$, variance $2\nu_4$) and off-diagonal entries $\xi_i^\top M\xi_k$ (mean $0$, variance $\nu_4$), so
\begin{equation}
\E\|E^\top E-\nu_2I_N\|_F^2=N(N+1)\nu_4,\qquad\text{hence}\qquad
\|E^\top E-\nu_2I_N\|_2=O_p(N\nu_4^{1/2}). \label{S-eq:auxE}
\end{equation}
Consequently $\|E\|_2^2\le\nu_2+O_p(N\nu_4^{1/2})$ and, when $N\le d$, $\sigma_N(E)^2\ge\nu_2-O_p(N\nu_4^{1/2})$. For
$Z$: if $N$ is fixed, $\sigma_s(Z)^2$ is the smallest eigenvalue of a Wishart$_s(N,I)$ matrix, which is positive almost
surely and does not depend on $d$; if $N\to\infty$, $ZZ^\top/N\to I_s$ almost surely, so $\sigma_s(Z)^2/N\to1$ and
$\sigma_1(Z)^2/N\to1$. Finally $\sigma_s(L)\ge\vartheta_s\sigma_s(Z)$ and $\|L\|_2\le\vartheta_1\|Z\|_2$.

\subsection{Theorem~\ref{thm:spikes}}
\emph{(a)} By Wedin's $\sin\Theta$ theorem \citep{wedin1972perturbation} and Weyl's inequality, the left singular subspaces
of $Y=L+E$ and of the rank-$s$ matrix $L$, whose span is $\range V_s$, satisfy $\|\sin\Theta\|_2\le2\|E\|_2/\sigma_s(L)$
whenever $\|E\|_2\le\sigma_s(L)/2$. By the auxiliary bounds,
\[
\frac{\|E\|_2^2}{\sigma_s(L)^2}\le\frac{\nu_2+O_p(N\nu_4^{1/2})}{\vartheta_s^2\sigma_s(Z)^2}.
\]
If $N\to\infty$ the right-hand side is $O_p\{\psi_s+\nu_4^{1/2}/\vartheta_s^2\}$; if $N$ is fixed it is
$O_p\{(\nu_2+\nu_4^{1/2})/\vartheta_s^2\}$, which is the same condition because $N$ is constant. In both cases it tends to
zero, the event $\|E\|_2\le\sigma_s(L)/2$ has probability tending to one, and $\|\sin\Theta\|_2\to0$. Since
$\|\hat U_s^\top V_s\|_F^2=s-\|\sin\Theta\|_F^2\ge s-s\|\sin\Theta\|_2^2$, the second claim follows. The argument uses $Z$ only through $\sigma_s(Z)^{-2}=O_p(N^{-1})$. Section~\ref{S-sec:nongauss} extends the auxiliary bounds to probes with independent entries and bounded fourth moment, proves $\sigma_s(Z)^{-1}=O_p(1)$ for fixed $N$ under the delocalisation hypothesis of part~(a), and shows by an example that some such hypothesis is needed.

\begin{lemma}[Relative eigen-perturbation]\label{S-lem:relpert}
Let $\Lambda=\operatorname{diag}(\vartheta_1,\ldots,\vartheta_s)$ with $\vartheta_1\ge\cdots\ge\vartheta_s>0$ and $\vartheta_j^2\ge(1+c)\vartheta_{j+1}^2$ for $j<s$ and some $c>0$. Let $W$ be symmetric with $\|W-I_s\|_2\le\epsilon\le c/\{2(1+c)\}$, and let $\mu_j$ and $w_j$ be the ordered eigenvalues and unit eigenvectors of $M=\Lambda W\Lambda$. Then, with a constant $C$ depending only on $c$ and $s$:
(i) $|\mu_j/\vartheta_j^2-1|\le\epsilon$;
(ii) $|e_i^\top w_j|\le C\epsilon\,\vartheta_i\vartheta_j/\max(\vartheta_i^2,\vartheta_j^2)\le C\epsilon$ for $i\ne j$;
(iii) $|\mu_j/\vartheta_j^2-W_{jj}|\le C\epsilon^2$.
\end{lemma}
\begin{proof}
(i) $M$ and $W^{1/2}\Lambda^2W^{1/2}$ have the same eigenvalues, and Ostrowski's theorem gives $\mu_j=\theta_j\vartheta_j^2$ with $\theta_j\in[\lambda_{\min}(W),\lambda_{\max}(W)]\subseteq[1-\epsilon,1+\epsilon]$.
(ii) Write $w=w_j$, $\mu=\mu_j$. The $i$th row of $Mw=\mu w$ reads $(\mu-\vartheta_i^2)w_i=\vartheta_i\{(W-I)\Lambda w\}_i$. Since $M\succeq(1-\epsilon)\Lambda^2$, $\|\Lambda w\|^2\le\mu/(1-\epsilon)\le\vartheta_j^2(1+\epsilon)/(1-\epsilon)$. For $i<j$, $\vartheta_i^2-\mu\ge\vartheta_i^2\{1-(1+\epsilon)/(1+c)\}\ge\vartheta_i^2c/\{2(1+c)\}$; for $i>j$, $\mu-\vartheta_i^2\ge\vartheta_j^2\{1-\epsilon-1/(1+c)\}\ge\vartheta_j^2c/\{2(1+c)\}$. Hence $|w_i|\le\epsilon\vartheta_i\|\Lambda w\|\,2(1+c)/\{c\max(\vartheta_i^2,\vartheta_j^2)\}$, which is (ii).
(iii) Since $\epsilon<1/2$, $\|\Lambda w\|\le3^{1/2}\vartheta_j$, so (ii) holds with $C=2\cdot3^{1/2}(1+c)/c$; the same bound on $\epsilon$ makes $\mu_j$ simple, so $w_j$ is well defined. Let $\epsilon_0=\{2C(s-1)^{1/2}\}^{-1}$. If $\epsilon\ge\epsilon_0$, then (i) gives $|\mu_j/\vartheta_j^2-W_{jj}|\le2\epsilon\le(2/\epsilon_0)\epsilon^2$. If $\epsilon<\epsilon_0$, the $j$th row of $Mw=\mu w$ gives $\mu w_j=\vartheta_j^2W_{jj}w_j+\vartheta_j\sum_{l\ne j}W_{jl}\vartheta_lw_l$; by (ii), $|w_j|^2\ge1-(s-1)C^2\epsilon^2\ge3/4$ and $|(\vartheta_l/\vartheta_j)w_l|\le C\epsilon\,\vartheta_l^2/\max(\vartheta_l^2,\vartheta_j^2)\le C\epsilon$. Dividing by $\vartheta_j^2w_j$ and using $|W_{jl}|\le\epsilon$ for $l\ne j$ gives $|\mu_j/\vartheta_j^2-W_{jj}|\le2(s-1)C\epsilon^2$, which is (iii).
\end{proof}

\emph{(b)} Let $W=ZZ^\top/N$ and $K=Z^\top\Lambda_s^2Z/N$, so that $S_D=K+(\nu_2/N)I_N+\Delta/N$ with $\Delta=E^\top E-\nu_2I_N$. The entries $z_{ji}=v_j^\top\xi_i$ are independent over $i$, with $\E z_{ji}z_{ki}=\delta_{jk}$ and $\E z_{ji}^4\le\max(3,\mu_4)$, so $\|W-I_s\|_2=O_p(N^{-1/2})$. The nonzero eigenvalues of $K=B^\top B$, $B=\Lambda_sZ/N^{1/2}$, are the eigenvalues $\mu_j$ of $BB^\top=\Lambda_sW\Lambda_s$, with unit eigenvectors $k_j=Z^\top\Lambda_sw_j/(N\mu_j)^{1/2}$. By Lemma~\ref{S-lem:relpert}, $\mu_j/\vartheta_j^2\to1$, $w_j\to\pm e_j$, and the gaps of $K$ around $\mu_j$ (including the gap to the zero eigenvalue for $j=s$) are at least $c'\vartheta_j^2$ with probability tending to one, for some $c'>0$. Since $\|\Delta\|_2/N=O_p(\nu_4^{1/2})=o_p(\vartheta_s^2)$ by~\eqref{S-eq:auxE}, the Davis--Kahan theorem gives $\sin\angle(\hat u_j,k_j)\le2\|\Delta\|_2/(Nc'\vartheta_j^2)=o_p(1)$, where $\hat u_j$ are the eigenvectors of $S_D$; the multiple of the identity does not affect eigenvectors. Fix signs so that $\hat u_j^\top k_j\ge0$.

Because $v_j^\top V_s=e_j^\top$ and $v_j^\top D_0=0$, we have $v_j^\top Y=\vartheta_jz_j^\top$, where $z_j^\top$ is the $j$th row of $Z$, and therefore $v_j^\top\hat h_i=\vartheta_jz_j^\top\hat u_i/(N\hat\lambda_i)^{1/2}$. Now
\[
z_j^\top k_i=\frac{N^{1/2}e_j^\top W\Lambda_sw_i}{\mu_i^{1/2}},\qquad e_j^\top W\Lambda_sw_i=\vartheta_j(w_i)_j+\{(W-I)\Lambda_sw_i\}_j .
\]
For $i=j$, Lemma~\ref{S-lem:relpert} gives $z_j^\top k_j=N^{1/2}\{1+o_p(1)\}$. Since $\|z_j\|^2=NW_{jj}=N\{1+o_p(1)\}$, $z_j^\top\hat u_j=z_j^\top k_j+O(\|z_j\|\,\|\hat u_j-k_j\|)=N^{1/2}\{1+o_p(1)\}$. By Weyl's inequality $N\hat\lambda_j=N\mu_j+\nu_2+O_p(N\nu_4^{1/2})=N\vartheta_j^2\{1+\psi_j+o_p(1)\}$. Hence
\[
(v_j^\top\hat h_j)^2=\frac{1+o_p(1)}{1+\psi_j+o_p(1)}=\frac1{1+\psi_j}+o_p(1),
\]
uniformly in $\psi_j\ge0$. For $i<j$, Lemma~\ref{S-lem:relpert}(ii) gives $|z_j^\top k_i|=O_p(\epsilon N^{1/2})(\vartheta_j+\vartheta_i)/\vartheta_i=o_p(N^{1/2})$, so $|z_j^\top\hat u_i|=o_p(N^{1/2})$, and $(v_j^\top\hat h_i)^2\le\vartheta_j^2o_p(N)/\{N\vartheta_i^2(1+o_p(1))\}=o_p(1)$ because $\vartheta_j\le\vartheta_i$. With $j=s$ this gives $\|\hat U_s^\top v_s\|^2=(1+\psi_s)^{-1}+o_p(1)$. Since $v_s\in\range V_s$, $\|\sin\Theta\|_2^2\ge\|(I-\hat U_s\hat U_s^\top)v_s\|^2=\psi_s/(1+\psi_s)+o_p(1)$, which does not tend to zero unless $\psi_s\to0$; conversely, $\psi_s\to0$ implies $\psi_j\to0$ for all $j\le s$, and part~(a) applies. Finally, Theorem~\ref{thm:nr}(a) gives $\tilde\lambda_j/\vartheta_j^2\to1$ and $\hat\lambda_j/\vartheta_j^2-(1+\psi_j)\to0$, so $\tilde\lambda_j/\hat\lambda_j-(1+\psi_j)^{-1}\to0$.

\emph{(c)} With $s=1$ and Gaussian probes, $z=\Xi^\top v_1\sim N(0,I_N)$ exactly, $K=\vartheta_1^2zz^\top/N$ has the single nonzero eigenvalue $\vartheta_1^2\chi/N$, $\chi=\|z\|^2$, with eigenvector $z/\|z\|$, and $\|\Delta\|_2/N=O_p(\nu_4^{1/2})=o_p(\vartheta_1^2)$ for fixed $N$. Since the law of $\chi$ does not depend on $d$ and $\chi>0$ almost surely, the Davis--Kahan theorem gives $\sin\angle(\hat u_1,z)=o_p(1)$, so $z^\top\hat u_1=\chi^{1/2}\{1+o_p(1)\}$, while $N\hat\lambda_1=\vartheta_1^2\chi+\nu_2+o_p(\vartheta_1^2)$. Therefore $(v_1^\top\hat h_1)^2=\vartheta_1^2\chi\{1+o_p(1)\}/\{\vartheta_1^2\chi+\nu_2+o_p(\vartheta_1^2)\}=\chi/(\chi+N\psi_1)+o_p(1)$.

\emph{Relation to \citet{yata2013pca}.} The responses $r_i=D\xi_i$ form a sample of size $N$ with known mean zero from a distribution with covariance $\Sigma=D^2$, whose spikes are $\lambda_j=\vartheta_j^2$ with eigenvectors $v_j$ and whose noise part $\Sigma_{(2)}=D_0^2$ has $\tr\Sigma_{(2)}=\nu_2$ and $\tr\Sigma_{(2)}^2=\nu_4$. In this setting their conditions (B-i) and (C-iii) are equivalent to Assumptions~\ref{ass:strength}(a) and~(b), respectively, and by their Remark~5, (B-i) implies their condition (C-i) under Assumption~\ref{ass:probes}. The first two limits of part~(b), $(v_j^\top\hat h_j)^2-(1+\psi_j)^{-1}\to0$ and $\tilde\lambda_j/\hat\lambda_j-(1+\psi_j)^{-1}\to0$, therefore follow from their Theorem~3.1 and Corollary~7.1. The third limit, $\|\hat U_s^\top v_s\|^2-(1+\psi_s)^{-1}\to0$, also needs $v_s^\top\hat h_j=o_p(1)$ for $j<s$. This is the step $(v_j^\top\hat h_i)^2=o_p(1)$, $i<j$, above, and it is not established in their paper. The argument above is retained because it gives all three limits, is self-contained, covers every probe law with bounded fourth moment, and is uniform in $\psi_j$.

\emph{(d)} Let $W_s$ hold the $s$ leading right singular vectors of $Y$ and $\Sigma_s$ the singular values, so that
$\hat U_s=YW_s\Sigma_s^{-1}$. By \eqref{S-eq:decompY}, $V_s^\top\hat U_s=\Lambda_s ZW_s\Sigma_s^{-1}$, hence
$\|V_s^\top\hat U_s\|_F^2\le\vartheta_1^2\|Z\|_F^2/\sigma_s(Y)^2$. The condition $N\sqrt{\nu_4}/\nu_2\to0$ implies $N=o(\sqrt d)$ by $\nu_2^2\le d\nu_4$, so $N\le d$ eventually. Thus
$\sigma_s(Y)\ge\sigma_N(Y)\ge\sigma_N(E)-\|L\|_2$. By the auxiliary bounds and $N\nu_4^{1/2}/\nu_2\to0$,
$\sigma_N(E)^2=\nu_2\{1+o_p(1)\}$, while $\|L\|_2^2=O_p(\vartheta_1^2N)=o_p(\nu_2)$ because $\psi_1\to\infty$.
Therefore $\sigma_s(Y)^2\ge\nu_2\{1+o_p(1)\}$, and $\|V_s^\top\hat U_s\|_F^2=O_p(sN\vartheta_1^2/\nu_2)\to0$.\hfill$\square$

\subsection{Theorem~\ref{thm:nr}}
The argument uses the probes only through \eqref{S-eq:auxE} and $ZZ^\top/N\to I_s$, both of which hold for i.i.d.\ entries with bounded fourth moment (Section~\ref{S-sec:nongauss}). By \eqref{S-eq:decompY} the dual matrix is $S_D=Y^\top Y/N=K+(\nu_2/N)I_N+\Delta/N$ with $K=Z^\top\Lambda_s^2 Z/N$ of rank $s$ and
$\Delta=E^\top E-\nu_2I_N$, $\|\Delta\|_2=O_p(N\nu_4^{1/2})$. Weyl's inequality gives
$\hat\lambda_i=\lambda_i(K)+\nu_2/N+\varepsilon_i$ with $|\varepsilon_i|\le\|\Delta\|_2/N=O_p(\nu_4^{1/2})$ for every $i$.
The nonzero eigenvalues of $K$ are those of $\Lambda_s(ZZ^\top/N)\Lambda_s$; by Ostrowski's theorem,
$\lambda_j(K)/\vartheta_j^2\in[\lambda_{\min}(ZZ^\top/N),\lambda_{\max}(ZZ^\top/N)]$, which tends to $\{1\}$ as $N\to\infty$.
Hence $\hat\lambda_j/\vartheta_j^2=1+\nu_2/(N\vartheta_j^2)+o_p(1)+O_p(\nu_4^{1/2}/\vartheta_j^2)$, the first claim.

For the noise-reduction estimate, use $\sum_{i>j}\hat\lambda_i=\tr S_D-\sum_{i\le j}\hat\lambda_i$ and
$\tr S_D=\tr K+\nu_2+\tr\Delta/N$:
\[
\frac{\sum_{i>j}\hat\lambda_i}{N-j}=\frac{\nu_2}{N}+\frac{\sum_{i=j+1}^{s}\lambda_i(K)}{N-j}
+\frac{\tr\Delta}{N(N-j)}-\frac{\sum_{i\le j}\varepsilon_i}{N-j}.
\]
The second term is zero when $j=s$ and otherwise $O_p(s\vartheta_{j+1}^2/N)$, the third $O_p(\nu_4^{1/2}N^{-3/2})$ because
$\Var(\tr\Delta)=2N\nu_4$, and the fourth $O_p(j\nu_4^{1/2}/N)$. Subtracting from $\hat\lambda_j$ gives
$\tilde\lambda_j=\lambda_j(K)+O_p(\nu_4^{1/2})+O_p(\vartheta_j^2/N)$, so $\tilde\lambda_j/\vartheta_j^2\to1$ when
$\nu_4^{1/2}/\vartheta_j^2\to0$; the condition for $j=s$ implies it for all $j\le s$. The noise-reduction construction and its
known-mean version are those of \citet{yata2012effective}.

For fixed $N\ge2$, $s=1$ and Gaussian probes, $S_D=\vartheta_1^2zz^\top/N+(\nu_2/N)I_N+\Delta/N$ with $z=\Xi^\top v_1\sim N(0,I_N)$ and $\|\Delta\|_2=O_p(\nu_4^{1/2})$ by \eqref{S-eq:auxE}, since $N$ is fixed. Weyl's inequality gives $\hat\lambda_1=\vartheta_1^2\|z\|^2/N+\nu_2/N+O_p(\nu_4^{1/2})$ and $\hat\lambda_i=\nu_2/N+O_p(\nu_4^{1/2})$ for $i\ge2$. Hence $\sum_{i\ge2}\hat\lambda_i/(N-1)=\nu_2/N+O_p(\nu_4^{1/2})$ and
\[
\frac{N\tilde\lambda_1}{\vartheta_1^2}=\|z\|^2+O_p\Big(\frac{\nu_4^{1/2}}{\vartheta_1^2}\Big)\to\chi^2_N,
\qquad
\frac{N\hat\lambda_1}{\vartheta_1^2}=\|z\|^2+\frac{\nu_2}{\vartheta_1^2}+o_p(1),
\]
so the second limit is $\chi^2_N$ exactly when $\nu_2/\vartheta_1^2\to0$. For other probe laws the same argument gives the limit law of $\|\Xi^\top v_1\|^2$. Neither estimator is relatively consistent for fixed $N$. This does not prove impossibility for procedures using $(\Xi,Y)$. Indeed, if $D=\vartheta vv^\top$ exactly, the response span reveals $v$ up to sign, and $\vartheta=(v^\top r_i)/(v^\top\xi_i)$ whenever the denominator is nonzero.

\emph{Reduction to \citet{yata2013pca}.} The $N\to\infty$ statements also follow directly from that paper. The response matrix $Y=D\Xi$ has the factor form $X=\Gamma W$ of its assumption (A-i), with $\Gamma=D$, $W=\Xi$, $\Sigma=D^2$, spikes $\lambda_j=\vartheta_j^2$, noise part $\Sigma_{(2)}=D_0^2$, $\tr\Sigma_{(2)}=\nu_2$ and $\tr\Sigma_{(2)}^2=\nu_4$. The condition $\nu_4^{1/2}/\vartheta_s^2\to0$ is its (B-i). Its Corollary~3.1 gives the first display of Theorem~\ref{thm:nr}, and its Remark~8 the second. The argument above is retained because it is self-contained, covers every probe law with bounded fourth moment, and covers fixed $N$.\hfill$\square$

\subsection{Selecting the number of spikes}\label{S-sec:rank}
Theorems~\ref{thm:spikes}--\ref{thm:main} are stated for a fixed rank $s$. A selector with a consistency guarantee is the cross-data-matrix (CDM) estimator of \citet[supplement, Propositions~S2.3 and~S2.4]{aoshima2018two}. Split the responses into $Y_1$, the first $n_1=\lceil N/2\rceil$ columns of $Y$, and $Y_2$, the remaining $n_2=N-n_1$, centre each half by its column mean, and let $\acute\lambda_1\ge\acute\lambda_2\ge\cdots$ be the singular values of $S_{D(1)}=\{(n_1-1)(n_2-1)\}^{-1/2}(Y_1-\bar Y_1)^\top(Y_2-\bar Y_2)$. With $\hat\Psi(j)=\tr(S_{D(1)}S_{D(1)}^\top)-\sum_{l<j}\acute\lambda_l^2$ and $\hat\tau(j)=1-\acute\lambda_j^2/\hat\Psi(j)$, let $\hat s$ be the first $j\ge0$ with $\hat\tau(j+1)\{1+(j+1)\kappa_N\}>1$, capped at $n_2-2$. Here $\kappa_N\to0$ and $N^{1/2}\kappa_N\to\infty$; we use $\kappa_N=(N^{-1}\log N)^{1/2}$, and $\kappa_N=N^{-c}$ with $c\in(0,1/2)$ is another choice. Because the responses have known mean zero, the halves can also be left uncentred, with $S_{D(1)}=(n_1n_2)^{-1/2}Y_1^\top Y_2$ and cap $n_2-1$; we call this the known-mean CDM rule.

\begin{proposition}\label{S-prop:rank}
Let Assumptions~\ref{ass:probes}--\ref{ass:strength} hold with Gaussian probes, and let $N\to\infty$ with $\|D_0\|_2^4/\nu_4=O(N^{-c})$ for some $c>1/2$ and $\vartheta_1^4/(\nu_4N)\to0$. Then the centred CDM estimator satisfies $\Pr(\hat s=s)\to1$.
\end{proposition}
\begin{proof}
This is Propositions~S2.3 and~S2.4 of \citet{aoshima2018two} applied to the responses $r_i=D\xi_i$, whose covariance is $\Sigma=D^2$, with $k=s$, $\lambda_j=\vartheta_j^2$ and $\Psi(j)=\sum_{l\ge j}\vartheta_l^4+\nu_4$ for $j\le s+1$. Their conditions hold as follows. For Gaussian probes the sphered scores are Gaussian, so their (A-viii) holds, and with it the weaker (A-i). Their (A-vi) follows from the separation in Assumption~\ref{ass:strength}(b), from boundedness of $\nu_4^{1/2}/\vartheta_s^2$, which Assumption~\ref{ass:strength}(a) implies, and from $\|D_0\|_2^4/\nu_4\to0$. Their (A-ix) is $\vartheta_1^4/(\nu_4N)\to0$. Their rate condition $\lambda_{k+1}^2/\Psi(k+1)=O(N^{-c})$ with $c>1/2$ reads $\|D_0\|_2^4/\nu_4=O(N^{-c})$, because $\lambda_{s+1}=\|D_0\|_2^2$ and $\Psi(s+1)=\nu_4$. Centring the halves does not use the known mean.
\end{proof}
For non-Gaussian probes with independent entries and finite fourth moments, (A-i) still holds, but Assumption~\ref{ass:probes} does not by itself imply (A-viii). The condition $\vartheta_1^4/(\nu_4N)\to0$ is not implied by Assumptions~\ref{ass:model}--\ref{ass:strength}: the strongest spike must not dominate the bulk by more than a factor of order $N^{1/2}$ in the squared spectrum. For the known-mean CDM rule we expect the same conclusion by the same argument, but do not prove it here.

\begin{corollary}\label{S-cor:rank}
Let $\hat s$ be any selector with $\Pr(\hat s=s)\to1$. Then every statement about the output of Algorithm~2 that holds in probability, in distribution or as $O_p$ for the fixed rank $s$, in particular Theorem~\ref{thm:main}, holds when Algorithm~2 uses $\hat s$.
\end{corollary}
\begin{proof}
On the event $\{\hat s=s\}$ the two outputs coincide. Hence, for any events $E_{\hat s}$ and $E_s$ defined by the same property of the two outputs, $|\Pr(E_{\hat s})-\Pr(E_s)|\le\Pr(\hat s\ne s)\to0$.
\end{proof}
The corollary does not cover exact finite-$N$ statements, such as the conditional moments in Proposition~\ref{prop:reuse} or Theorem~\ref{thm:spikes}(c).

Table~\ref{S-tab:rank} compares three selectors in the design of Study A: the centred CDM rule, the known-mean CDM rule and the heuristic of Section~\ref{sec:spike-theory}. That design satisfies $\|D_0\|_2^4/\nu_4\approx3.4/d$ and $\vartheta_1^4/(\nu_4N)\approx42/N$, so the second condition of Proposition~\ref{S-prop:rank} is far from met at $N=20$. The known-mean CDM rule is correct in 86.5\% to 90.5\% of replicates at $N=20$, in 71\% at $N=16$, and in 91.5\% and 99\% at $N=26$ and~41. At $N=11$ it usually overestimates the rank. The centred rule is correct in 82\% to 84\% of replicates at $N=20$ and in more than 90\% for $N\ge26$. At $N=16$ it is correct in only 40\% of replicates and overestimates the rank in 46\%, often up to its cap of 6. At $N=11$ its cap equals $s=3$, so its 98.5\% there partly reflects the cap. The heuristic selects $\hat s=3$ in 81.5\% of replicates at $N=11$ and in 95.5\% to 100\% elsewhere. The reported implementation therefore keeps the heuristic; Proposition~\ref{S-prop:rank} with Corollary~\ref{S-cor:rank} is what the theory rests on. The table is produced by \texttt{code/check\_rank\_selection\_study\_a.py}.

\begin{table}[ht]
\centering
\caption{Selection of the number of residual spikes in the design of Study A ($s=3$, Gaussian probes, exact responses, 200 replicates per row): proportion of replicates with $\hat s=3$ and mean of $\hat s$. CDM: the cross-data-matrix estimator of \citet[Proposition~S2.4]{aoshima2018two} with $\kappa_N=(N^{-1}\log N)^{1/2}$, with centred halves as in their paper, and the same rule with uncentred halves (known mean). Heuristic: the rule of Section~\ref{sec:spike-theory}. Cap: the largest value the centred CDM rule can return, $\lfloor N/2\rfloor-2$; when it equals 3 the rule cannot overshoot.}\label{S-tab:rank}
\small
\begin{tabular}{rrr cc cc cc}
\hline
 & & & \multicolumn{2}{c}{CDM, centred} & \multicolumn{2}{c}{CDM, known mean} & \multicolumn{2}{c}{Heuristic}\\
$d$ & $N$ & cap & $\Pr(\hat s=3)$ & mean $\hat s$ & $\Pr(\hat s=3)$ & mean $\hat s$ & $\Pr(\hat s=3)$ & mean $\hat s$\\
\hline
$2^{10}$ & 11 & 3 & 0.985 & 2.98 & 0.105 & 3.77 & 0.815 & 2.93\\
$2^{10}$ & 20 & 8 & 0.830 & 2.98 & 0.905 & 2.94 & 0.985 & 3.00\\
$2^{12}$ & 16 & 6 & 0.400 & 3.91 & 0.710 & 3.10 & 0.955 & 2.98\\
$2^{12}$ & 20 & 8 & 0.820 & 2.92 & 0.885 & 2.91 & 0.980 & 2.98\\
$2^{14}$ & 20 & 8 & 0.825 & 2.95 & 0.865 & 2.88 & 0.980 & 2.98\\
$2^{14}$ & 26 & 11 & 0.905 & 2.92 & 0.915 & 2.92 & 0.995 & 3.00\\
$2^{16}$ & 20 & 8 & 0.835 & 2.90 & 0.870 & 2.88 & 0.985 & 2.98\\
$2^{16}$ & 41 & 18 & 0.995 & 3.00 & 0.990 & 2.99 & 1.000 & 3.00\\
\hline
\end{tabular}
\end{table}

\subsection{Theorem~\ref{S-thm:inexact}}
\emph{Route (i): CG on $A$ followed by projection.} Let $x_i^\star=A^{-1}z_i$, so that $D\xi_i=PA^{-1}P\xi_i=Px_i^\star$ and $e_i=P(\hat x_i-x_i^\star)$. The $l$-step CG iterate from the zero start satisfies the energy identity $\|x_i^\star-\hat x_i\|_A^2=z_i^\top A^{-1}z_i-z_i^\top\hat x_i$, and $z_i^\top\hat x_i=\|z_i\|^2e_1^\top T_l^{-1}e_1=\tau_i$ is the $l$-point Gauss rule for $z_i^\top A^{-1}z_i=\xi_i^\top D\xi_i$ \citep{golub2010matrices}. The spectral measure of $A$ with respect to $z_i$ is supported in $[\lambda_{\min}(A),\lambda_{\max}(A)]$, so the Gauss--Radau rule with node $\lambda_{lo}\le\lambda_{\min}(A)$ is an upper bound (Proposition~\ref{S-prop:safeguard}), and
\[
\|e_i\|^2\le\|\hat x_i-x_i^\star\|^2\le\lambda_{\min}(A)^{-1}\|\hat x_i-x_i^\star\|_A^2=\lambda_{\min}(A)^{-1}(\xi_i^\top D\xi_i-\tau_i)\le\lambda_{lo}^{-1}(\tau_i^R-\tau_i).
\]
\emph{Route (ii): CG on the Schur complement.} Work in the coordinates of $\range P$, where $Z_\perp^\top D Z_\perp=K^{-1}$. For ambient vectors, write $\mathcal K=Z_\perp KZ_\perp^\top$, restricted to $\range P$. The iterate $\hat r_i$ is the
$\mathcal K$-orthogonal projection of $r_i=Dz_i$ onto the Krylov space, so $\hat r_i^\top\mathcal K\hat r_i=\hat r_i^\top z_i=\tau_i$ and
\[
\|e_i\|_{\mathcal K}^2=(r_i-\hat r_i)^\top\mathcal K(r_i-\hat r_i)=z_i^\top Dz_i-\tau_i\le\tau_i^R-\tau_i,
\]
the last step by Proposition~\ref{S-prop:radau}, because $\lambda_{\min}(K)\ge\lambda_{\min}(A)\ge\lambda_{lo}$ ($K^{-1}$ is a compression of $A^{-1}$). Since $\|e_i\|^2\le\|D\|_2\|e_i\|_{\mathcal K}^2$ and
$\|D\|_2\le\lambda_{\min}(A)^{-1}\le\lambda_{lo}^{-1}$, the same bound follows. For a general basis, $K$ is applied as $v\mapsto P\{Av-AV(V^\top AV)^{-1}V^\top Av\}$ on $\range P$, by the block-inverse formula; $AV$ and $V^\top AV$ are computed once.

\emph{Both routes.} Summing gives $\|\hat E\|_F^2\le\lambda_{lo}^{-1}N\hat g\hat t$,
with $\hat E=[e_1,\dots,e_N]$. The computed response matrix is $L+E+\hat E$, and Wedin's theorem as in Theorem~\ref{thm:spikes}(a)
gives the displayed bound on the stated event with $\|E\|_2+\|\hat E\|_2\le\|E\|_2+\|\hat E\|_F$. The ratio
$\|\hat E\|_F^2/\sigma_s(L)^2\le\lambda_{lo}^{-1}N\hat g\hat t/\{\vartheta_s^2\sigma_s(Z)^2\}$ is of order
$\hat g\hat t/(\lambda_{lo}\vartheta_s^2)$, which proves the consistency statement.\hfill$\square$

\subsection{Inexact responses: eigenvalues, eigenvectors and noise reduction}\label{S-sec:inexact-nr}
Let $R=[r_1,\ldots,r_N]=D\Xi$ be the exact responses and $\hat R=[\hat r_1,\ldots,\hat r_N]$ the computed ones. Write $\hat\lambda_j,\tilde\lambda_j$ for the eigenvalues and noise-reduced eigenvalues of Section~\ref{sec:hd} computed from $R$, and $\hat\lambda_j^{\rm c},\tilde\lambda_j^{\rm c}$ for those computed from $\hat R$.

\begin{proposition}\label{S-prop:inexact-nr}
Let $\delta=\|\hat R-R\|_2$ and $\delta_F=\|\hat R-R\|_F$. For $1\le j<N$,
\begin{align*}
|\hat\lambda_j^{\rm c}-\hat\lambda_j|&\le\frac{2(N\hat\lambda_j)^{1/2}\delta+\delta^2}{N},\\
|\tilde\lambda_j^{\rm c}-\tilde\lambda_j|&\le\frac{2(N\hat\lambda_j)^{1/2}\delta+\delta^2}{N}+\frac{(j+1)(2\|R\|_F\delta_F+\delta_F^2)}{N(N-j)}.
\end{align*}
Let $\hat u_j,\hat u_j^{\rm c}$ be unit eigenvectors of the dual matrices $S_D=R^\top R/N$ and $S_D^{\rm c}=\hat R^\top\hat R/N$, with signs chosen so that $\hat u_j^{{\rm c}\top}\hat u_j\ge0$. If $g_j=\min(\hat\lambda_{j-1}-\hat\lambda_j,\hat\lambda_j-\hat\lambda_{j+1})>0$, with $\hat\lambda_0=\infty$, then
\[
\|\hat u_j^{\rm c}-\hat u_j\|\le\frac{2^{3/2}\{2\sigma_1(R)\delta+\delta^2\}}{Ng_j},\qquad
\|\hat R\hat u_j^{\rm c}-R\hat u_j\|\le\delta+\sigma_1(R)\|\hat u_j^{\rm c}-\hat u_j\|.
\]
If $\|\hat r_i-r_i\|\le\epsilon\|r_i\|$ for every $i$, then $\delta\le\delta_F\le\epsilon\|R\|_F$. For the conjugate gradient responses of Theorem~\ref{S-thm:inexact}, $\delta_F^2\le\lambda_{lo}^{-1}N\hat g\,\hat t$. Since $\|R\|_F\le\|\hat R\|_F+\delta_F$, $\sigma_j(R)\le\sigma_j(\hat R)+\delta$ and, by Weyl's inequality, $g_j\ge g_j^{\rm c}-2\{2\sigma_1(R)\delta+\delta^2\}/N$, the eigenvalue bounds can be evaluated using the computed responses and a certified response-error bound. An eigenvector certificate additionally requires a strictly positive lower bound on $g_j$; if the displayed lower bound is nonpositive, it gives no useful eigenvector guarantee.
\end{proposition}
\begin{proof}
The dual matrix is $R^\top R/N$, so $N\hat\lambda_j=\sigma_j(R)^2$. Weyl's inequality for singular values gives $|\sigma_j(\hat R)-\sigma_j(R)|\le\delta$, hence $|\sigma_j(\hat R)^2-\sigma_j(R)^2|\le\delta\{2\sigma_j(R)+\delta\}$, which is the first bound. For the trace, $|\|\hat R\|_F^2-\|R\|_F^2|=|\langle\hat R-R,\hat R+R\rangle|\le\delta_F(2\|R\|_F+\delta_F)$. Now $\tilde\lambda_j=\hat\lambda_j-(\|R\|_F^2/N-\sum_{i\le j}\hat\lambda_i)/(N-j)$, and likewise for $\hat R$. Subtracting, and bounding each $|\hat\lambda_i^{\rm c}-\hat\lambda_i|$, $i\le j$, by the first bound with $\sigma_i(R)\le\|R\|_F$ and $\delta\le\delta_F$, gives the second. For the eigenvectors, $\hat R^\top\hat R-R^\top R=(\hat R-R)^\top\hat R+R^\top(\hat R-R)$, so $\|S_D^{\rm c}-S_D\|_2\le\delta(2\sigma_1(R)+\delta)/N$. The Davis--Kahan theorem in the form of \citet[Corollary~1]{yu2015useful} gives the first eigenvector bound. The second follows from $\hat R\hat u_j^{\rm c}-R\hat u_j=(\hat R-R)\hat u_j^{\rm c}+R(\hat u_j^{\rm c}-\hat u_j)$. The relative error bound gives $\|\hat R-R\|_F^2=\sum_i\|\hat r_i-r_i\|^2\le\epsilon^2\|R\|_F^2$, and Theorem~\ref{S-thm:inexact} gives $\sum_i\|e_i\|^2\le\lambda_{lo}^{-1}N\hat g\hat t$.
\end{proof}

\begin{corollary}\label{S-cor:inexact-nr}
Let the conditions of Theorem~\ref{thm:nr}(a) hold, and let $\kappa_N=\delta_F^2/(N\vartheta_s^2)$. If $\kappa_N\{1+\psi_s+\vartheta_1^2/(N^2\vartheta_s^2)\}\to0$ in probability, then for $j\le s$, $\tilde\lambda_j^{\rm c}/\vartheta_j^2\to1$ and $\hat\lambda_j^{\rm c}/\vartheta_j^2-(1+\psi_j)\to0$ in probability. If, in addition, Assumption~\ref{ass:strength}(b) holds and $\kappa_N(\vartheta_1/\vartheta_s)^4(1+\psi_s)^2\to0$, then the scaled directions $\tilde h_j=R\hat u_j/(N\tilde\lambda_j)^{1/2}$ and $\tilde h_j^{\rm c}=\hat R\hat u_j^{\rm c}/(N\tilde\lambda_j^{\rm c})^{1/2}$ satisfy, after sign alignment, $\|\tilde h_j^{\rm c}-\tilde h_j\|\to0$ in probability for $j\le s$. For the conjugate gradient responses of Theorem~\ref{S-thm:inexact}, $\kappa_N\le\hat g\hat t/(\lambda_{lo}\vartheta_s^2)$.
\end{corollary}
\begin{proof}
By Theorem~\ref{thm:nr}(a), $N\hat\lambda_j=N\vartheta_j^2\{1+\psi_j+o_p(1)\}$, and by its proof $\|R\|_F^2/N=\tr S_D=\sum_{l\le s}\vartheta_l^2\{1+o_p(1)\}+\nu_2+o_p(\vartheta_s^2)$, so $\|R\|_F^2/(N\vartheta_s^2)\le\{s\vartheta_1^2/\vartheta_s^2+N\psi_s\}\{1+o_p(1)\}$. Divide the bounds of Proposition~\ref{S-prop:inexact-nr} by $\vartheta_j^2\ge\vartheta_s^2$ and use $\psi_j\le\psi_s$. The first term is at most $2\{(1+\psi_s+o_p(1))\kappa_N\}^{1/2}+\kappa_N$. The second is at most
\[
\frac{2(j+1)}{N-j}\Big[\kappa_N\Big\{\frac{s\vartheta_1^2}{\vartheta_s^2}+N\psi_s\Big\}\{1+o_p(1)\}\Big]^{1/2}+\frac{(j+1)\kappa_N}{N-j}.
\]
Both tend to zero under the stated condition, and Theorem~\ref{thm:nr}(a) completes the proof of the first statement.

For the directions, the proof of Theorem~\ref{thm:spikes}(b) shows that, under Assumption~\ref{ass:strength}, the gaps of $K$ around its eigenvalue $\mu_j$, including the gap to zero for $j=s$, are at least $c'\vartheta_j^2$ with probability tending to one. Since $S_D=K+(\nu_2/N)I_N+\Delta/N$ with $\|\Delta\|_2/N=o_p(\vartheta_s^2)$, Weyl's inequality gives $g_j\ge c\vartheta_j^2$ for $j\le s$, with probability tending to one and some $c>0$. Also $\sigma_1(R)^2=N\vartheta_1^2\{1+\psi_1+o_p(1)\}$, $\psi_1\le\psi_s$ and $\tilde\lambda_j^{\rm c}/\vartheta_j^2\to1$. Write $\tilde h_j^{\rm c}-\tilde h_j=(\hat R\hat u_j^{\rm c}-R\hat u_j)/(N\tilde\lambda_j^{\rm c})^{1/2}+R\hat u_j\{(N\tilde\lambda_j^{\rm c})^{-1/2}-(N\tilde\lambda_j)^{-1/2}\}$. By Proposition~\ref{S-prop:inexact-nr}, the norm of the first term is
\[
O_p\Big[\kappa_N^{1/2}\Big\{1+\frac{\vartheta_1^2}{\vartheta_s^2}(1+\psi_s)\Big\}+\kappa_N\frac{\vartheta_1}{\vartheta_s}(1+\psi_s)^{1/2}\Big].
\]
The second has norm $(\hat\lambda_j/\tilde\lambda_j)^{1/2}|(\tilde\lambda_j/\tilde\lambda_j^{\rm c})^{1/2}-1|=O_p\{(1+\psi_s)^{1/2}|\tilde\lambda_j^{\rm c}-\tilde\lambda_j|/\vartheta_j^2\}$. By the first part of the proof this is $O_p\{(1+\psi_s)\kappa_N^{1/2}+(1+\psi_s)^{1/2}\kappa_N\}$, plus $(1+\psi_s)^{1/2}$ times the second displayed term there, which is $O_p[\kappa_N^{1/2}(1+\psi_s)^{1/2}\{\vartheta_1/(N\vartheta_s)+(\psi_s/N)^{1/2}\}+\kappa_N(1+\psi_s)^{1/2}/N]$. Each of these terms tends to zero when $\kappa_N(\vartheta_1/\vartheta_s)^4(1+\psi_s)^2\to0$, because $\vartheta_1\ge\vartheta_s$. This condition also implies that of the first statement.
\end{proof}
Compared with Theorem~\ref{S-thm:inexact}, which keeps the conventional directions consistent when $\hat g\hat t/(\lambda_{lo}\vartheta_s^2)\to0$, the eigenvalues need this quantity to vanish faster by the factor $1+\psi_s$. That is the regime $\psi_s\to\infty$, where noise reduction is needed. The scaled direction $\tilde h_j^{\rm c}$ is the input to A-SPCA's thresholding step, so Corollary~\ref{S-cor:inexact-nr} controls that input. The thresholding step is discontinuous, so input convergence alone is insufficient. Section~\ref{S-sec:finite-sparse} gives a sufficient finite-error certificate under explicit eigengap and threshold margins; these margins have not been verified for all application runs. A dense numerical check (\texttt{code/check\_inexact\_nr.py}) used Gaussian and Rademacher probes and heavy-tailed column errors. Over 44{,}780 eigenvalues the errors were at most 0.99 and 0.62 times the two eigenvalue bounds. Over 11{,}672 eigenvectors they were at most 0.09 times the eigenvector bound and 0.99 times the direction bound.

\subsection{A deterministic stability condition for inexact sparse thresholding}\label{S-sec:finite-sparse}
The response error bound does not by itself imply stability of a discontinuous thresholding rule. The following sufficient condition makes the missing margins explicit. It concerns a fixed selected component and does not prove rank-selection stability.

Let $Y$ be the exact response matrix and $\widehat Y$ its numerical approximation, with a certified bound $\|\widehat Y-Y\|_F\le e$. Set
\[
 a=\frac{2\|\widehat Y\|_2 e+e^2}{N}.
\]
Let $\hat\lambda_i$ and $\hat u_j$ be the eigenvalues and a unit eigenvector of $\widehat Y^\top\widehat Y/N$. Fix $j<N$, define $\hat t_j=\hat\lambda_j-(N-j)^{-1}\sum_{i>j}\hat\lambda_i$, and let $g_j=\min_{i\ne j}|\hat\lambda_j-\hat\lambda_i|$. Suppose $a<g_j/4$ and $t_-=\hat t_j-2a>0$. For $\hat h=\widehat Y\hat u_j/\sqrt{N\hat t_j}$ set
\[
 b=\frac{e+4\|\widehat Y\|_2a/g_j}{\sqrt{Nt_-}}
   +\frac{\|\widehat Y\|_2a}{\sqrt N\,t_-^{3/2}},
 \qquad r=b(2\|\hat h\|_2+b).
\]
Order $|\hat h_{(1)}|\ge\cdots\ge|\hat h_{(d)}|$, and let $q$ be the first index with $S_q=\sum_{l\le q}\hat h_{(l)}^2\ge1$; set $S_0=0$.

\begin{proposition}[Strict-margin certificate]\label{S-prop:finite-sparse}
If
\[
 S_{q-1}+r<1<S_q-r,
 \qquad |\hat h_{(q)}|-|\hat h_{(q+1)}|>2b\quad(q<d),
\]
then the exact-response and computed-response A-SPCA rules select the same $q$ coordinates. After normalization, their directions differ by at most $2b$ in Euclidean norm, up to sign.
\end{proposition}
\begin{proof}
Writing $E=Y-\widehat Y$, the dual matrices differ in operator norm by at most $a$. Weyl's inequality bounds each eigenvalue error by $a$ and the noise-reduced eigenvalue error by $2a$. The residual form of the eigenvector perturbation bound gives, after sign alignment, $\|u_j-\hat u_j\|_2\le\sqrt2a/(g_j-a)\le4a/g_j$: expand the computed eigenvector in the exact eigenbasis, whose other eigenvalues are at distance at least $g_j-a$ from $\hat\lambda_j$. The exact noise-reduced eigenvalue is at least $t_-$. The derivative bound for $x^{-1/2}$ on $[t_-,\infty)$ and a three-term expansion of $Yu_j/\sqrt{Nt_j}-\widehat Y\hat u_j/\sqrt{N\hat t_j}$ therefore give $\|h-\hat h\|_2\le b$.

Every coordinate changes in absolute value by at most $b$, so the ordering gap preserves the set of the largest $q$ entries. For any coordinate set $T$, the change in its squared energy is at most $b(2\|\hat h\|_2+b)=r$. The same bound holds for the largest energy over sets of size $q-1$. Thus every exact set of $q-1$ entries has energy below one, while the preserved set of $q$ entries has energy above one. Both procedures select that set. Their retained vectors differ by at most $b$ and have norms at least one. The elementary normalization inequality then gives a distance at most $2b$.
\end{proof}
For route (i) or (ii) of Theorem~\ref{S-thm:inexact}, use $e^2=\lambda_{lo}^{-1}\sum_i(\tau_i^R-\tau_i)$. If the certificate holds with probability tending to one for each retained component and $\max_jb_j=o_p(1)$, projection against the initial basis and stable orthonormalization transfer exact-response sparse consistency. More precisely, at fixed rank the squared-angle rate gains $O_p(\max_jb_j^2)$, provided the projected retained-vector Gram matrix is bounded away from singularity. The covariance bound must still include errors in both trace terms and in the compressed coefficients. Exact equality $S_q=1$, coordinate ties at the cutoff, very small noise-reduced eigenvalues, or a small dual eigengap can defeat this certificate; failure of the certificate is not proof of instability. This result adds explicit sufficient conditions, not an unconditional theorem for the reported finite-tolerance implementation.

\subsection{Proposition~\ref{S-prop:lipschitz}}
Write $P_i=P_{V_i}$, $\omega_i=\omega_{V_i}$ and $C=A^{-1}$. Then
$\Sigma(V_1)-\Sigma(V_2)=(P_1-P_2)CP_1+P_2C(P_1-P_2)+(\omega_1-\omega_2)(I-P_1)-\omega_2(P_1-P_2)$. The first two terms
have Frobenius norm at most $2\|C\|_2\|P_1-P_2\|_F$ and the last at most $\omega_2\|P_1-P_2\|_F$. Further,
$(d-k)|\omega_1-\omega_2|=|\tr\{(P_2-P_1)C\}|\le\|C\|_2\|P_1-P_2\|_*\le\|C\|_2(2k)^{1/2}\|P_1-P_2\|_F$ because
$\operatorname{rank}(P_1-P_2)\le2k$, so $\|(\omega_1-\omega_2)(I-P_1)\|_F=(d-k)^{1/2}|\omega_1-\omega_2|\le
\|C\|_2\|P_1-P_2\|_F$ when $3k\le d$. Finally $\omega_2\le\|C\|_2$ and $\|P_1-P_2\|_F=\sqrt2\|\sin\Theta(V_1,V_2)\|_F$.\hfill$\square$

\subsection{Theorem~\ref{S-thm:decomp}}
Write $\widehat\Sigma_+-A^{-1}=\{\widehat\Sigma_+-\Sigma(V_+)\}+\{\Sigma(V_+)-\Sigma(V_\star)\}+\{\Sigma(V_\star)-A^{-1}\}$.
The first difference is $V_+(\hat G_+-V_+^\top A^{-1}V_+)V_+^\top+(\hat\omega_+-\omega_{V_+})(I-P_{V_+})$, whose two parts
are orthogonal in the Frobenius inner product, with norms $\|\hat G_+-V_+^\top A^{-1}V_+\|_F$ and
$(d-k_+)^{1/2}|\hat\omega_+-\omega_{V_+}|$. For the second, $V_+$ and $V_\star$ share $V$, and $\hat H$ and $V_s$ are
orthogonal to $V$, so the principal angles between $\range V_+$ and $\range V_\star$ are those between $\hat H$ and $V_s$;
Proposition~\ref{S-prop:lipschitz} applies. The triangle inequality completes the proof.\hfill$\square$

\subsection{Proposition~\ref{S-prop:diag} and the heteroscedastic remainder}
For Rademacher $\xi_k$, $\xi_{ki}(D\xi_k)_i=D_{ii}+\sum_{j\ne i}D_{ij}\xi_{ki}\xi_{kj}$; the products $\xi_{ki}\xi_{kj}$,
$j\ne i$, have mean zero, variance one and are uncorrelated, which gives the mean and variance. For the covariance
$\Sigma_W=VGV^\top+PWP$ with $W=\operatorname{diag}(w)\succ0$: in the basis $[V,Z]$, $Z$ an orthonormal basis of
$\range P$, $\Sigma_W$ is block diagonal with blocks $G$ and $Z^\top WZ$. Hence
$\Sigma_W^{-1}=VG^{-1}V^\top+W^{-1}-W^{-1}V(V^\top W^{-1}V)^{-1}V^\top W^{-1}$ and
$\log\det\Sigma_W=\log\det G+\sum_i\log w_i+\log\det(V^\top W^{-1}V)$, using
$Z(Z^\top WZ)^{-1}Z^\top=W^{-1}-W^{-1}V(V^\top W^{-1}V)^{-1}V^\top W^{-1}$ and
$\det(Z^\top WZ)=\det W\det(V^\top W^{-1}V)$. These identities describe the projected-diagonal covariance but do not make its marginal variances unbiased. For example, with $V=(1,1)^\top/\sqrt2$ and $D=P=I-VV^\top$, $\operatorname{diag}D=(1/2,1/2)$ while $\operatorname{diag}\{P\operatorname{diag}(\operatorname{diag}D)P\}=(1/4,1/4)$. This counterexample is included in the tests.\hfill$\square$

\section{Proofs for the probe-law extension, A-SPCA augmentation and the high-dimensional bound}\label{S-sec:newproofs}

\subsection{Corollary~\ref{S-cor:hd-n} (growing and fixed probe counts)}
Let $B$ have eigenvalues $\mu_1,\ldots,\mu_r$ and weights $w_l=\mu_l/\tr B$, so $\sum_lw_l=1$ and $\sum_lw_l^2=\eta_d$. For Gaussian probes $\hat t_N/\tr B-1=\sum_lw_l(\chi^2_{N,l}/N-1)$ with independent $\chi^2_{N,l}$, so the variance is $2\eta_d/N$. For Rademacher probes, $\Var(\xi^\top B\xi)=2\{\tr(B^2)-\sum_iB_{ii}^2\}\le2\tr(B^2)$, so the variance is at most $2\eta_d/N$. Since $\eta_d\le1$, Chebyshev's inequality gives consistency whenever $N\to\infty$.

For necessity, fix $N$ and Gaussian probes, and pass to a subsequence along which $\eta_d\to\eta^\ast>0$. Since $\eta_d=\sum_lw_l^2\le\max_lw_l$, there is an index $l^\ast$ with $w_{l^\ast}\ge\eta_d$. Write $\hat t_N/\tr B-1=X+Y$, where $X=w_{l^\ast}(\chi^2_{N,l^\ast}/N-1)$ and $Y$ is independent of $X$. If $X+Y\to0$ in probability, then for every real $u$, $|\phi_X(u)|\ge|\phi_X(u)\phi_Y(u)|=|\phi_{X+Y}(u)|\to1$. But $|\phi_X(u)|=\{1+4u^2w_{l^\ast}^2/N^2\}^{-N/4}\le\{1+4u^2\eta_d^2/N^2\}^{-N/4}$, which stays below one for $u\ne0$. This contradiction shows that $\hat t_N/\tr B\not\to1$ in probability. For Rademacher probes the statement fails: if $B$ is diagonal, $\xi^\top B\xi=\tr B$ exactly.\hfill$\square$

\subsection{Theorem~\ref{thm:spikes} and Remark~\ref{S-rem:probelaw} for non-Gaussian probes}\label{S-sec:nongauss}
Let the probe entries be independent with mean zero, unit variance and fourth moment $\mu_4$. For $M=D_0^2$, $\E\xi^\top M\xi=\nu_2$, $\Var(\xi^\top M\xi)=2\nu_4+(\mu_4-3)\sum_iM_{ii}^2\le\max(2,\mu_4-1)\nu_4$, and for independent probes $\E(\xi_i^\top M\xi_k)^2=\nu_4$. Hence \eqref{S-eq:auxE} holds up to the constant $\max(2,\mu_4-1)$, and the auxiliary bounds on $\|E\|_2$ and $\sigma_N(E)$ are unchanged. The rows of $Z=V_s^\top\Xi$ are uncorrelated with unit variance and bounded fourth moments. If $N\to\infty$, the weak law of large numbers gives $ZZ^\top/N\to I_s$, as used in the Gaussian proof. If $N\ge s$ is fixed, part~(a) assumes that the spikes are delocalised, $\max_{j\le s}\|v_j\|_\infty\to0$; this is a hypothesis on $D$, not a consequence of Assumptions~\ref{ass:probes}--\ref{ass:strength}. Fix $a\in\R^s$. Then $a^\top V_s^\top\xi=\sum_lw_l\xi_l$ with $w=V_sa$, so $\sum_lw_l^2=\|a\|^2$ and $\max_l|w_l|\le\|a\|_1\max_j\|v_j\|_\infty\to0$. Since $\E\{\xi_{11}^2\mathbf 1(|\xi_{11}|>K)\}\le\mu_4/K^2$, Lindeberg's condition holds and $a^\top V_s^\top\xi\Rightarrow N(0,\|a\|^2)$. By the Cram\'er--Wold device each column of $Z$ converges in distribution to $N(0,I_s)$, and since the $N$ columns are independent, $Z$ converges in distribution to an $s\times N$ matrix $G$ with i.i.d.\ $N(0,1)$ entries. Because $\sigma_s$ is continuous and $\sigma_s(G)>0$ almost surely for $N\ge s$, the continuous mapping theorem gives $\sigma_s(Z)^{-1}=O_p(1)$; also $\|Z\|_F^2=O_p(N)$. These are the only properties of $Z$ used in Section~\ref{S-sec:spikeproofs}, and the remainder of the proof is unchanged.

\emph{A hypothesis of this kind is needed for fixed $N$.} Let the probes be Rademacher, $N=s=2$, $v_1=e_1$, $v_2=e_2$ and $D_0\ne0$, with $\psi_2\to0$ and Assumption~\ref{ass:strength}(a). Then $Z=V_s^\top\Xi$ consists of four independent signs for every $d$, and on the event $F=\{\det Z=0\}$, which has probability $1/2$, its rows satisfy $z_2=\pm z_1$. On $F$, $L=V_s\Lambda_sZ=\ell a^\top$ with $\ell=(\vartheta_1v_1\pm\vartheta_2v_2)/(\vartheta_1^2+\vartheta_2^2)^{1/2}$ and $\|a\|^2=2(\vartheta_1^2+\vartheta_2^2)$. The columns of $E=D_0\Xi$ lie in $\range D_0$, which is orthogonal to $\range V_s$, so $P_{V_s}x=(\ell^\top x)\ell$ for every $x\in\range Y$. Moreover $\|E\|_2^2\le\|E\|_F^2=O_p(\nu_2)=o_p(\vartheta_2^2)$, so Wedin's theorem gives $\sin\angle(\hat u_1,\ell)\le2\|E\|_2/\|a\|=o_p(1)$ on $F$. The second left singular vector $\hat u_2$ is orthogonal to $\hat u_1$, hence $\|P_{V_s}\hat u_2\|=|\ell^\top\hat u_2|\le\sin\angle(\hat u_1,\ell)=o_p(1)$. Thus, conditionally on $F$, $\range\hat U_s$ contains a unit vector that is asymptotically orthogonal to $\range V_s$, and $\|\sin\Theta\|_2\to1$ in probability. Part~(a) therefore fails with probability $1/2$ for every $d$, although all its other conditions hold.\hfill$\square$

\subsection{An exact embedding of the known-mean procedure}
\begin{lemma}\label{S-lem:embed}
Let $\Xi\in\R^{d\times N}$ have i.i.d.\ $N(0,1)$ entries, let $U\in\R^{(N+1)\times N}$ have orthonormal columns orthogonal to $\mathbf 1_{N+1}$, let $g\sim N(0,I_d)$ be independent of $\Xi$, and set $X=\Xi U^\top+g\mathbf 1^\top/(N+1)^{1/2}$. Then the $N+1$ columns of $X$ are i.i.d.\ $N(0,I_d)$, so those of $DX$ are an i.i.d.\ sample of size $n=N+1$ from $N(0,D^2)$. Moreover, with $Y=D\Xi$, $J=\mathbf 1\mathbf 1^\top/(N+1)$ and the centred dual matrix $S_c=(I-J)X^\top D^2X(I-J)/(n-1)$ of \citet{yata2025automatic}:
(i) $S_c=US_DU^\top$ with $S_D=Y^\top Y/N$, so $S_c$ and $S_D$ have the same nonzero eigenvalues $\hat\lambda_j$, with eigenvectors $U\hat u_j$ and $\hat u_j$;
(ii) the noise-reduced eigenvalues $\hat\lambda_j-\{\tr S_c-\sum_{i\le j}\hat\lambda_i\}/(n-j-1)$ of \citet{yata2025automatic} equal the $\tilde\lambda_j$ of Algorithm~2;
(iii) their scaled directions $\{(n-1)\tilde\lambda_j\}^{-1/2}D X(I-J)U\hat u_j$ equal $\tilde h_j=Y\hat u_j/(N\tilde\lambda_j)^{1/2}$, and hence their A-SPCA directions equal those of Algorithm~2 before normalisation.
\end{lemma}
\begin{proof}
$O=[U,\mathbf 1/(N+1)^{1/2}]$ is orthogonal and $X=[\Xi,g]O^\top$. The rows of $[\Xi,g]$ are i.i.d.\ $N(0,I_{N+1})$ and so are those of $[\Xi,g]O^\top$; hence the columns of $X$ are i.i.d.\ $N(0,I_d)$. Since $U^\top\mathbf 1=0$, $X(I-J)=\Xi U^\top$. Then $S_c=U\Xi^\top D^2\Xi U^\top/N=US_DU^\top$ because $n-1=N$, which gives (i), and $\tr S_c=\tr S_D$. With $n-j-1=N-j$ the noise-reduction formula is that of Algorithm~2, which gives (ii). For (iii), $DX(I-J)U\hat u_j=D\Xi U^\top U\hat u_j=Y\hat u_j$, and $(n-1)\tilde\lambda_j=N\tilde\lambda_j$. The thresholding step acts on these vectors only.
\end{proof}

\subsection{Proposition~\ref{prop:aspca} (A-SPCA recovery)}
We apply Theorem~1 and Corollary~1 of \citet{yata2025automatic} through the Gaussian embedding.

\emph{Conditions.} In their notation $\Sigma=H\Lambda H^\top$ has $m=s$ spikes $\lambda_j=\vartheta_j^2$ with eigenvectors $h_j=v_j$ and noise part $\Sigma_2=D_0^2$; the sphered principal component scores are i.i.d.\ $N(0,1)$. Their assumption (A-i) holds with $M_j=2$. Their (A-ii), exponential moments of $x_{(j),2}^2$ and of $x_{(j),2}z_{j'}$, holds because $x_{(j),2}=(D_0\xi)_j$ is Gaussian with variance $(D_0^2)_{jj}$, bounded by Assumption~\ref{ass:sparse}(ii), and the product of two Gaussian variables with bounded variances has a finite moment generating function near zero. Assumption~\ref{ass:sparse}(i) is their (C-i), since $\lambda_m^2/\tr(\Sigma_2^2)=\vartheta_s^4/\nu_4$ and $\lambda_{m+1}^2/\tr(\Sigma_2^2)=\|D_0\|_2^4/\nu_4$. Assumption~\ref{ass:sparse}(ii) is their (C-ii), Assumption~\ref{ass:sparse}(iii) is their (C-iii), and $\log d/N\to0$ is their $(\star)$, with sample size $N$ or $N+1$.

\emph{Exact reduction for Gaussian probes.} For Gaussian probes the known-mean procedure need not be analysed separately. By Lemma~\ref{S-lem:embed}, the eigenvalues, noise-reduced eigenvalues and A-SPCA directions of Algorithm~2 computed from $N$ Gaussian probes are, exactly and for every $d$, those of the centred procedure of \citet{yata2025automatic} computed from an i.i.d.\ sample of size $n=N+1$ from $N(0,D^2)$, so their Theorem~1 and Corollary~1 apply as stated.

\emph{Conclusion.} Their Theorem~1 and Corollary~1 give $\|\tilde h_j^\ast-v_j\|^2=O_p(\zeta_j+N^{-1})$ and $\tilde h_j^{\ast\top}\tilde h_{j'}^\ast=o_p(1)$ for $j\ne j'$. Hence the Gram matrix of $\tilde H^\ast=[\tilde h_1^\ast,\ldots,\tilde h_s^\ast]$ tends to $I_s$, its orthonormalisation $\tilde U_s$ satisfies $\|\tilde U_s-\tilde H^\ast\|_F=o_p(1)$, and $\|\tilde U_s^\top V_s\|_F^2/s\to1$. For the rate used after Theorem~\ref{thm:kl}, write $\tilde H^\ast=V_s+E$ with $\|E\|_F^2=O_p(\max_j\zeta_j+N^{-1})$. Since $\range\tilde U_s=\range\tilde H^\ast$, $\|\sin\Theta(\tilde U_s,V_s)\|_F=\|(I-P_{V_s})\tilde H^\ast(\tilde H^{\ast\top}\tilde H^\ast)^{-1/2}\|_F\le\|E\|_F\|(\tilde H^{\ast\top}\tilde H^\ast)^{-1/2}\|_2$, so $\sum_i\sin^2\theta_i=O_p(\max_j\zeta_j+N^{-1})$. Orthogonalising against $V$ before augmentation projects onto $\range P$, which contains $\range V_s$; this is a contraction of $E$ and leaves the rate unchanged. The statement for $\psi_s\to\infty$ holds because none of these conditions involves $\nu_2/N$.\hfill$\square$

For the last assertion let $Y=D\Xi$ and $R=\Xi^\top D_0^2\Xi$. Gaussian quadratic-form moments give
$\E\|R-\nu_2 I_N\|_F^2=N(N+1)\nu_4$.
Since $N\sqrt{\nu_4}/\nu_2=(\sqrt{\nu_4}/\vartheta_s^2)/\psi_s\to0$,
$\lambda_{\min}(Y^\top Y)\ge\lambda_{\min}(R)\ge(1-o_p(1))\nu_2$.
Consequently
\[
 \|\operatorname{Proj}_{\range Y}v_s\|^2
 \le \frac{\vartheta_s^2\|\Xi^\top v_s\|^2}{\lambda_{\min}(Y^\top Y)}
 =O_p(1/\psi_s)=o_p(1).
\]
The bound holds on the event of full column rank, whose probability tends to one.

\subsection{Corollary~\ref{S-cor:clt} (asymptotic normality)}
\emph{Case (a).} By Lemma~\ref{S-lem:embed}, under which $\tilde\lambda_j$ is the noise-reduced eigenvalue of \citet{yata2025automatic} for a Gaussian sample of size $n=N+1$, their Proposition~1 under (A-i) and (C-i) gives $(n/M_j)^{1/2}(\tilde\lambda_j/\vartheta_j^2-1)\Rightarrow N(0,1)$ with $M_j=2$. Since $n/N\to1$, the claim follows.

\emph{Case (b).} From the proof of Theorem~\ref{thm:nr},
\[
\tilde\lambda_j=\mu_j+\varepsilon_j-\frac{\sum_{i=j+1}^s\mu_i}{N-j}-\frac{\tr\Delta}{N(N-j)}+\frac{\sum_{i\le j}\varepsilon_i}{N-j},\qquad|\varepsilon_i|\le\|\Delta\|_2/N=O_p(\nu_4^{1/2}),
\]
where $\mu_i$ are the eigenvalues of $\Lambda_sW\Lambda_s$, $W=ZZ^\top/N$. Hence $\tilde\lambda_j/\vartheta_j^2=\mu_j/\vartheta_j^2+O_p(\nu_4^{1/2}/\vartheta_j^2)+O_p(N^{-1})$, and $N^{1/2}\nu_4^{1/2}/\vartheta_s^2\to0$ makes the remainder $o_p(N^{-1/2})$. Lemma~\ref{S-lem:relpert}(iii) with $\|W-I_s\|_2=O_p(N^{-1/2})$ gives $\mu_j/\vartheta_j^2=W_{jj}+O_p(N^{-1})$. Finally $W_{jj}=N^{-1}\sum_iz_{ji}^2$ with $z_{ji}=v_j^\top\xi_i$ i.i.d.\ over $i$, mean one and variance $M_j=\E(v_j^\top\xi)^4-1=2+(\mu_4-3)\|v_j\|_4^4$. By Lemma~\ref{S-lem:ui}(iv), the moment condition of case~(b) makes $\{(v_j^\top\xi)^4\}_{d\ge1}$ uniformly integrable, and Lemma~\ref{S-lem:ui}(iii) gives $(N/M_j)^{1/2}(W_{jj}-1)\Rightarrow N(0,1)$, which is the claim. Only the uniform integrability is used, so the conclusion also holds under that weaker condition, for instance under the conditions of Lemma~\ref{S-lem:ui}(i) or~(ii). For Rademacher entries $\mu_4=1$ and $M_j=2-2\|v_j\|_4^4$.

\begin{lemma}\label{S-lem:ui}
Let $\xi\in\R^d$ have i.i.d.\ entries with mean zero, unit variance and $\mu_4=\E\xi_1^4$, and let $v\in\R^d$ be a unit vector; both may depend on $d$.
(i) If $\{\xi_1^4\}_{d\ge1}$ is uniformly integrable, then $\{(v^\top\xi)^4\}$ is uniformly integrable over $d$ and over unit vectors $v$. This holds in particular when the entry law does not depend on $d$ and has a finite fourth moment, and when $\sup_d\E|\xi_1|^{4+\delta}<\infty$ for some $\delta>0$.
(ii) If $\sup_d\mu_4<\infty$ and $\|v\|_\infty\to0$, then $\{(v^\top\xi)^4\}_{d\ge1}$ is uniformly integrable.
(iii) If $\{(v^\top\xi)^4\}_{d\ge1}$ is uniformly integrable, $M=\Var\{(v^\top\xi)^2\}$ satisfies $\liminf_dM>0$, and $\xi_1,\dots,\xi_N$ are independent copies of $\xi$ with $N\to\infty$, then $(N/M)^{1/2}\{N^{-1}\sum_{i\le N}(v^\top\xi_i)^2-1\}\Rightarrow N(0,1)$.
(iv) If $\sup_d\E|v^\top\xi|^{4+\delta}<\infty$ for some $\delta>0$, then $\{(v^\top\xi)^4\}_{d\ge1}$ is uniformly integrable. If $\sup_d\E|\xi_1|^{4+\delta}<\infty$, then $\sup_{d,v}\E|v^\top\xi|^{4+\delta}<\infty$, the supremum being over unit vectors $v$.
\end{lemma}
\begin{proof}
(i) Fix $K>0$, let $m_K=\E\{\xi_1\mathbf 1(|\xi_1|\le K)\}=-\E\{\xi_1\mathbf 1(|\xi_1|>K)\}$, and split each entry as $\xi_l=a_l+b_l$ with $a_l=\xi_l\mathbf 1(|\xi_l|\le K)-m_K$ and $b_l=\xi_l\mathbf 1(|\xi_l|>K)+m_K$. Both parts have mean zero, $|a_l|\le2K$ and $\E a_l^2\le1$. By H\"older's inequality $m_K^4\le\tau(K):=\E\{\xi_1^4\mathbf 1(|\xi_1|>K)\}$, so $\E b_l^4\le8\{\tau(K)+m_K^4\}\le16\tau(K)$. Rosenthal's inequality, with $\sum_lv_l^2=1$ and $\sum_lv_l^4\le1$, gives $\E(v^\top b)^4\le C_4\{\E b_1^4+(\E b_1^2)^2\}\le32C_4\tau(K)$ and $\E(v^\top a)^8\le C_8\{(2K)^8+1\}=:c_K$. For any event $F$,
\[
\E\{(v^\top\xi)^4\mathbf 1_F\}\le8\E\{(v^\top a)^4\mathbf 1_F\}+8\E(v^\top b)^4\le8c_K^{1/2}\Pr(F)^{1/2}+256C_4\tau(K).
\]
Take $F=\{(v^\top\xi)^4>x\}$, so that $\Pr(F)\le\E(v^\top\xi)^4/x\le(3+\sup_d\mu_4)/x$; uniform integrability of $\{\xi_1^4\}$ gives $\sup_d\mu_4<\infty$ and $\sup_d\tau(K)\to0$ as $K\to\infty$. Choosing $K$ and then $x$ large makes the right-hand side arbitrarily small, uniformly in $d$ and $v$. A fixed law with $\E\xi_1^4<\infty$, and a bounded moment of order $4+\delta$, each make $\{\xi_1^4\}$ uniformly integrable.

(ii) Since $\sum_lv_l^2=1$, $\max_l|v_l|\to0$ and $\E\{\xi_1^2\mathbf 1(|\xi_1|>K)\}\le\sup_d\mu_4/K^2$, Lindeberg's theorem gives $v^\top\xi\Rightarrow G\sim N(0,1)$, hence $(v^\top\xi)^4\Rightarrow G^4$. Moreover $\E(v^\top\xi)^4=3+(\mu_4-3)\|v\|_4^4\to3=\E G^4$, because $\|v\|_4^4\le\|v\|_\infty^2\to0$. For nonnegative random variables, convergence in distribution together with convergence of the means implies uniform integrability \citep[Theorem~3.6]{billingsley1999convergence}.

(iii) Let $Y_i=(v^\top\xi_i)^2-1$, which are i.i.d.\ over $i$ with mean zero and variance $M$. Since $Y_i^2\le2(v^\top\xi_i)^4+2$, uniform integrability and $\liminf M>0$ give, for every $\epsilon>0$, $M^{-1}\E\{Y_1^2\mathbf 1(Y_1^2>\epsilon^2NM)\}\to0$, which is the Lindeberg condition for the triangular array $\{Y_i/(NM)^{1/2}\}_{i\le N}$. The Lindeberg--Feller theorem gives the claim.

(iv) For $x>0$, $\E\{(v^\top\xi)^4\mathbf 1((v^\top\xi)^4>x)\}\le x^{-\delta/4}\E|v^\top\xi|^{4+\delta}$, which tends to zero as $x\to\infty$, uniformly in $d$. For the second claim let $p=4+\delta$. Rosenthal's inequality for the independent, mean-zero summands $v_l\xi_l$ gives $\E|v^\top\xi|^p\le C_p\{\E|\xi_1|^p\sum_l|v_l|^p+(\sum_lv_l^2)^{p/2}\}\le C_p(\E|\xi_1|^p+1)$, because $\sum_l|v_l|^p\le\max_l|v_l|^{p-2}\sum_lv_l^2\le1$.
\end{proof}

\emph{A bound on $M_j$ alone is not sufficient.} Let $v_j=e_1$ and let the entry law depend on $d$ through $N=N(d)\to\infty$: $\xi_{11}=\pm a$ with probability $q/2$ each and $\pm b$ with probability $(1-q)/2$ each, where $q=1/N$, $a^2=N^{1/2}$ and $b^2=(1-N^{-1/2})/(1-N^{-1})$. Then $\E\xi_{11}^2=1$, $\mu_4=1+(1-q)b^4\le2$ and $M_j=\mu_4-1\to1$, so $M_j$ and $\mu_4$ are bounded and Assumption~\ref{ass:probes} holds. With $K\sim\mathrm{Bin}(N,1/N)$ the number of probes for which $|\xi_{1i}|=a$,
\[
N^{1/2}(W_{11}-1)=N^{-1/2}\sum_{i\le N}(\xi_{1i}^2-1)=K(1-b^2N^{-1/2})-\frac{1-N^{-1/2}}{1-N^{-1}}\Rightarrow\mathrm{Poisson}(1)-1,
\]
which is not Gaussian; here $\{\xi_{11}^4\}$ is not uniformly integrable, and $\E|v_1^\top\xi|^{4+\delta}=\E|\xi_{11}|^{4+\delta}\ge qa^{4+\delta}=N^{\delta/4}\to\infty$ for every $\delta>0$. Under the remaining conditions of case~(b), $\tilde\lambda_1/\vartheta_1^2=W_{11}+o_p(N^{-1/2})$, so the conclusion of Corollary~\ref{S-cor:clt} fails.\hfill$\square$

\subsection{Proposition~\ref{prop:klpyth} (exact divergence decomposition)}
Let $Z$ be an orthonormal basis of $\range(V)^\perp$ and $r=d-k$. Since $\widehat\Sigma^{-1}=V\hat G^{-1}V^\top+\hat\omega^{-1}ZZ^\top$, $\tr(\widehat\Sigma^{-1}C)=\tr(\hat G^{-1}G_V)+r\omega_V/\hat\omega$ and $\log\det\widehat\Sigma=\log\det\hat G+r\log\hat\omega$. The same identities with $\hat G=G_V$, $\hat\omega=\omega_V$ give $\tr\{\Sigma(V)^{-1}C\}=d$ and $\log\det\Sigma(V)=\log\det G_V+r\log\omega_V$. Subtracting the two divergences,
\begin{align*}
\KL\{C\|\widehat\Sigma\}-\KL\{C\|\Sigma(V)\}={}&\tfrac12\{\tr(\hat G^{-1}G_V)-k+\log\det\hat G-\log\det G_V\}\\
&+\tfrac r2\Big(\frac{\omega_V}{\hat\omega}-1-\log\frac{\omega_V}{\hat\omega}\Big),
\end{align*}
and the first bracket is $2\KL\{N(0,G_V)\|N(0,\hat G)\}$.\hfill$\square$

\subsection{Theorem~\ref{thm:kl} (divergence after augmentation)}
By Proposition~\ref{prop:klpyth} with $V_+$ in place of $V$, it suffices to show that $\mathcal E:=\KL\{C\|\Sigma(V_+)\}-\KL\{C\|\Sigma(V_\star)\}$ is bounded by the angle and coupling terms, and to bound the remainder term.

\emph{Subspace term.} For $H\in\{\hat H,V_s\}$, orthonormal with $\range H\subseteq\range P$, Corollary~\ref{cor:kl} gives $2\KL\{C\|\Sigma([V,H])\}=\log\det G_{[V,H]}+(d-k-s)\log\omega_{[V,H]}+\log\det A$. By the Schur-complement determinant formula, $\log\det G_{[V,H]}=\log\det G_V+\log\det(H^\top\bar CH)$ with $\bar C=PCP-PCVG_V^{-1}V^\top CP\preceq D$, and $(d-k-s)\omega_{[V,H]}=\tr D-\tr(H^\top DH)$. Hence
\[
2\mathcal E=\log\det(\hat H^\top\bar C\hat H)-\log\det(V_s^\top\bar CV_s)+(d-k-s)\log\frac{\omega_{V_+}}{\omega_{V_\star}}.
\]
\emph{Coupling and angle terms.} Because $C\succ0$, its Schur complement $\bar C$ is positive definite on $\range P$. Thus $V_s^\top\bar CV_s=\Lambda_s-L^\top L\succ0$ and $0\preceq J\prec I_s$. The determinant identity gives $\Gamma_V=\log\det\Lambda_s-\log\det(V_s^\top\bar CV_s)=-\log\det(I_s-J)$. By $\bar C\preceq D$ and the min--max principle, the $i$th largest eigenvalue of $\hat H^\top\bar C\hat H$ is at most $\vartheta_i$, $i=1,\ldots,s$. Consequently
\[
\log\det(\hat H^\top\bar C\hat H)-\log\det(V_s^\top\bar CV_s)\le\Gamma_V.
\]
No nonsingularity of $V_s^\top\hat H$ is required. Write $O=V_s^\top\hat H$ and $R=(I-V_sV_s^\top)\hat H$. The eigendecomposition of $D$ yields $\hat H^\top D\hat H=O^\top\Lambda_sO+R^\top D_0R$. Since $\hat H$ and $V_s$ lie in $\range P$, $(d-k-s)(\omega_{V_+}-\omega_{V_\star})=\tr(V_s^\top DV_s)-\tr(\hat H^\top D\hat H)=\tr\{\Lambda_s(I-OO^\top)\}-\tr(R^\top D_0R)$. Since $D_0\succeq0$ and $\log x\le x-1$,
\[
(d-k-s)\log\frac{\omega_{V_+}}{\omega_{V_\star}}
\le\frac{\tr\{\Lambda_s(I-OO^\top)\}}{\omega_{V_\star}}
\le\frac{\vartheta_1}{\omega_{V_\star}}\sum_i\sin^2\theta_i.
\]
This proves the subspace bound including right angles. The eigenvalues of $J$ lie in $[0,b_V^2/\vartheta_s]$, and $-\log(1-x)\le x/(1-x)$ for $0\le x<1$, proving both coupling bounds. Also $\Gamma_V=0$ iff $J=0$ iff $L=0$. For the exact extended basis, $PCV=ce_k^\top$ by Theorem~\ref{thm:compression}(d); the matrix determinant lemma gives the stated rank-one expression. To obtain the safe bound, the inverse of the Schur complement on $\range P$ is the compression of $A$ to that space, so $\bar C\succeq\lambda_{hi}^{-1}P$, while $D\preceq\lambda_{lo}^{-1}P$. Hence $I_s-J\succeq(\lambda_{lo}/\lambda_{hi}) I_s$. Only $\operatorname{rank}(J)$ eigenvalues can differ from one, giving the rank-sensitive bound. These bounds apply for each realized basis. A standalone dense numerical check (\texttt{code/check\_coupling\_dec7.py}) evaluates the deterministic inequality, spectral bound and rank-one formula on 1,200 positive definite block matrices, varying coupling type, strength and principal angle through $\pi/2$. All inequalities pass to numerical tolerance $10^{-10}$. A second check (\texttt{code/check\_theorem7\_general.py}) uses 1{,}200 general-position cases, with random positive definite $A$, random or exact extended-Krylov bases $V$, and $\hat H$ random, close to $V_s$ or exactly orthogonal to it. It confirms the interlacing step, Theorem~\ref{thm:kl}, both coupling bounds, $\operatorname{rank}(J)\le1$ for the extended basis and the decomposition of Proposition~\ref{prop:klpyth}. The saved CSV and JSON also document checks of the probe-reuse identities and the exact boundary moment formula. These are finite algebraic checks, not evidence of asymptotic consistency or a rerun of the surveillance applications.

\emph{Benchmark versus global optimum.} For example, with $V=e_1$ and $C=\left(\begin{smallmatrix}1&0&.99\\0&2&0\\.99&0&1\end{smallmatrix}\right)$, the leading residual direction is $e_2$ and is uncoupled. Yet augmenting by $e_3$ gives exact compression determinant $2(1-.99^2)<2$, the determinant of the compression augmented by $e_2$. By Corollary~\ref{cor:kl}, the former KL is smaller. Thus the subspace excess is signed even when the leading residual spike is uncoupled. The benchmark is not a globally KL-optimal subspace.

\emph{Remainder term.} By Proposition~\ref{prop:reuse}, $\hat\omega_+-\omega_{V_+}=(\hat t_N-\tr D)/(d-k_+)$, so $\omega_{V_+}/\hat\omega_+=1/(1+y)$ and $\varphi\{1/(1+y)\}=\log(1+y)-y/(1+y)=:f(y)$ for $y>-1$. Since $f(0)=0$ and $f'(y)=y/(1+y)^2$, $f(y)\le y^2/2$ for $y\ge0$ and $f(y)\le y^2/\{2(1+y)^2\}$ for $-1<y<0$. Here $y>-1$ because $\hat\omega_+>0$. Finally $y=\varrho(\hat t_N/\tr D-1)$ with $\varrho=\tr D/\{\tr D-\tr(\hat H^\top D\hat H)\}\le\bar\varrho$, because $\hat H$ has $s$ orthonormal columns in $\range P$, so Ky Fan's maximum principle and Assumption~\ref{ass:spikes} give $\tr(\hat H^\top D\hat H)\le\sum_{j\le s}\vartheta_j=\tr D-\tr D_0$. Here $\tr D_0>0$, because $D$ is positive definite on $\range P$ and $D_0$ is its compression to the $(d-k-s)$-dimensional complement of $\range V_s$ in $\range P$; so $\E(y^2\mid V)\le\bar\varrho^{\,2}\E\{(\hat t_N/\tr D-1)^2\mid V\}\le2\eta_D\bar\varrho^{\,2}/N$ by Corollary~\ref{S-cor:hd-n} for Gaussian or Rademacher probes, whatever the dependence of $\hat H$ on the probes.\hfill$\square$

\subsection{Theorem~\ref{thm:main} (end-to-end accuracy)}
\emph{Structure of the proof.} Proposition~\ref{prop:klpyth} with $V_+$ in place of $V$ writes $\KL\{C\|\widehat\Sigma_+\}-\KL\{C\|\Sigma(V_\star)\}$ as the sum of a signed subspace term and two nonnegative terms: the subspace excess $\mathcal E=\KL\{C\|\Sigma(V_+)\}-\KL\{C\|\Sigma(V_\star)\}$, the coefficient term $\KL\{N(0,G_{V_+})\|N(0,\hat G_+)\}$, and the remainder term $\tfrac{d-k_+}{2}\varphi(\omega_{V_+}/\hat\omega_+)$. Theorem~\ref{thm:kl} bounds the first by the angles between $\range\hat H$ and $\range V_s$ and the third by the relative error of $\hat t_N$; Proposition~\ref{prop:aspca} bounds the angles; Corollary~\ref{S-cor:hd-n} bounds the relative error. The three paragraphs below take the terms in turn, starting with the only term that needs a new argument.

\emph{Coefficient term.} Let $\mu_i$ be the eigenvalues of $G_{V_+}^{-1/2}\hat G_+G_{V_+}^{-1/2}$, so $|\mu_i-1|\le\delta_G<1$. Then $2\KL\{N(0,G_{V_+})\|N(0,\hat G_+)\}=\sum_ig(\mu_i)$ with $g(\mu)=\mu^{-1}-1+\log\mu$. Since $g(1)=0$ and $g'(\mu)=(\mu-1)/\mu^2$, $0\le g(\mu)\le(\mu-1)^2/\{2\min(\mu,1)^2\}\le\delta_G^2/\{2(1-\delta_G)^2\}$, which gives the last term.

\emph{Subspace term.} For fixed rank $s$, or on events of probability tending to one where $\hat s=s$, Proposition~\ref{prop:aspca} gives $\sum_i\sin^2\theta_i=O_p(\epsilon_N)$, where $\epsilon_N=\max_j\zeta_j+N^{-1}$. Projection onto $\range P$ cannot increase the distance to each true $v_j$, and orthonormalization preserves the subspace; the Gram matrix tends to $I_s$ for fixed $s$. Theorem~\ref{thm:kl} gives an upper bound $\Gamma_V/2+O_p\{(\vartheta_1/\omega_{V_\star})\epsilon_N\}$. No lower bound on the signed excess is asserted.

\emph{Remainder term.} By Theorem~\ref{thm:kl}, the remainder term is at most $(d-k_+)y^2/\{4(1+\min(y,0))^2\}$ with $\E(y^2\mid V)\le2\eta_D\bar\varrho^{\,2}/N$, and $\bar\varrho=\tr D/\tr D_0$ is bounded because $\liminf\tr D_0/\tr D>0$. Since $\eta_D\le1$, $y=O_p(N^{-1/2})\to0$, so $1+\min(y,0)\to1$ in probability, and $(d-k_+)y^2=O_p\{(d-k_+)\eta_D/N\}=O_p[\{1+\mathrm{CV}^2(D)\}/N]$ by Corollary~\ref{S-cor:frob}, because $(d-k_+)\eta_D\le(d-k)\tr(D^2)/(\tr D)^2=1+\mathrm{CV}^2(D)$. If $\bar\varrho$ is not bounded but $\bar\varrho^{\,2}\eta_D/N\to0$, the same argument gives $y\to0$ in probability and a remainder term $O_p[\bar\varrho^{\,2}\{1+\mathrm{CV}^2(D)\}/N]$.

\emph{Clipping and conventional directions.} The raw remainder is positive with probability tending to one since $y=o_p(1)$. Clipping to a certified interval containing $\omega_{V_+}$ moves the estimate towards its target and cannot increase $\varphi(\omega_{V_+}/\hat\omega_+)$, by monotonicity on either side of its minimum. The deterministic angle bound holds even for right angles; under the additional hypotheses of Theorem~\ref{thm:spikes}(b), $\sum_i\sin^2\theta_i\ge\psi_s/(1+\psi_s)+o_p(1)$.\hfill$\square$

\subsection{Proposition~\ref{prop:reuse} (probe reuse)}
Since $\range\hat H\subseteq\range P$, $P_{V_+}=P_V+\hat H\hat H^\top$, and $\hat H^\top A^{-1}\hat H=\hat H^\top D\hat H$. Thus $\tr\{(I-P_{V_+})A^{-1}\}=\tr(PA^{-1})-\tr(\hat H^\top D\hat H)=\tr D-\tr(\hat H^\top A^{-1}\hat H)$, and subtracting from~\eqref{eq:reuse} gives the identity. Conditionally on $V$, $\hat t_N$ is an average of $N$ independent quadratic forms in the fixed operator $D$, whatever function of the probes $\hat H$ is. Its mean and variance are as in Corollary~\ref{S-cor:hd-n}.\hfill$\square$

\subsection{Corollary~\ref{S-cor:hdfrob} and Proposition~\ref{prop:miss}}
Divide the four terms of Theorem~\ref{S-thm:decomp} by $\|A^{-1}\|_F$. The second uses $\|A^{-1}\|_2\le\|A^{-1}\|_F$. The fourth is $(d-k_+)^{1/2}|\hat\omega_+-\omega_{V_+}|=|\hat t_N-\tr D|/(d-k_+)^{1/2}$ by Proposition~\ref{prop:reuse}. By Cauchy--Schwarz on the at most $d-k$ nonzero eigenvalues of $D$, $\tr D\le(d-k)^{1/2}\|D\|_F$, and $\|D\|_F=\|PA^{-1}P\|_F\le\|A^{-1}\|_F$. Hence the fourth term is at most $\{(d-k)/(d-k_+)\}^{1/2}|\hat t_N/\tr D-1|\,\|A^{-1}\|_F$, and $3k_+\le d$ gives $(d-k)/(d-k_+)\le d/(d-k_+)\le3/2$. The variance bound is Corollary~\ref{S-cor:hd-n} applied to $D$. For the consequence, the subspace term vanishes by Theorem~\ref{thm:spikes}(a) or Proposition~\ref{prop:aspca} and Proposition~\ref{S-prop:lipschitz}.

For Proposition~\ref{prop:miss}, $v_j\perp V$ gives $v_j^\top\Sigma(V)v_j=\omega_V$ and $v_j^\top A^{-1}v_j=v_j^\top Dv_j=\vartheta_j$. For orthonormal $v_1,\ldots,v_s$ and any symmetric $X$, $\|X\|_F^2\ge\sum_j(v_j^\top Xv_j)^2$. Apply this with $X=\Sigma(V)-A^{-1}$. Under $\Sigma(V_\star)$, $v_j\in\range V_\star$ and Theorem~\ref{thm:compression}(d) gives the exact bilinear form.\hfill$\square$

\section{Simulations at moderate dimension}\label{S-sec:oldsim}
The studies in this section use $d=160$ and residual spectra without sparse structure. They complement Section~\ref{sec:sim} of the main text, which targets the high-dimensional regime of the theory.

We use dense references at moderate dimension to separate model error from numerical estimation error. The core uses precision-vector products. Reported costs charge all such products, including CG calls; reference inverses, reference spectra, fitting, and geometry setup are excluded. A dash denotes an uncharged oracle, not zero computational work. MCSEs use independent replicate-level statistics. Replicate-level results are available from the corresponding author upon request.

\subsubsection{Spectral ablation and trace concentration}\label{S-sec:ablation}
With $d=160$, we draw independent random orthogonal eigenvectors in each of 12 replicates. Covariance spectra are: eight values $0.1$ and a bulk linearly spaced on $[0.8,1.2]$; a geometric spectrum on $[0.1,10]$; one $d^{3/4}$ spike with bulk on $[0.8,1.2]$; and spikes $d,\sqrt d$ with bulk on $[0.5,2]$. The corresponding precision has reciprocal eigenvalues. Base settings are $m=8$, $l_b=l=24$, $N=20$. NR-inspired augmentation uses 24 Gaussian pilot responses, at most three directions, tolerance-controlled CG, and 40 fresh Rademacher trace probes. It is an additional-cost comparison. The oracle extended compression in this table uses the computed extended basis, isolating coefficient and trace estimation from the subspace's approximation error.
\begin{table}[htbp]
\centering\small
\caption{Spectral ablation. KL in nats is mean (MCSE); relative Frobenius error and products are means over 12 realizations.}\label{S-tab:spectral}
\begin{adjustbox}{max width=\textwidth}
\begin{tabular}{lrrrr}\toprule
Spectrum & Method & KL (MCSE) & Frob. & Products\\\midrule
flat bulk & Krylov oracle & 5.331 ($<0.0005$) & 0.218 & --\\
flat bulk & Extended oracle & 5.325 ($<0.0005$) & 0.218 & --\\
flat bulk & P-SLQ & 5.327 (0.001) & 0.218 & 512\\
flat bulk & NR-inspired & 5.321 (0.001) & 0.218 & 1539\\
heterogeneous & Krylov oracle & 56.954 (0.013) & 0.744 & --\\
heterogeneous & Extended oracle & 56.448 (0.020) & 0.736 & --\\
heterogeneous & P-SLQ & 56.500 (0.029) & 0.736 & 512\\
heterogeneous & NR-inspired & 54.544 (0.037) & 0.701 & 8803\\
moderate spike & Krylov oracle & 0.510 ($<0.0005$) & 0.030 & --\\
moderate spike & Extended oracle & 0.504 ($<0.0005$) & 0.030 & --\\
moderate spike & P-SLQ & 0.506 (0.001) & 0.030 & 512\\
moderate spike & NR-inspired & 0.504 (0.001) & 0.030 & 1571\\
trace dominant & Krylov oracle & 10.352 (1.716) & 0.303 & --\\
trace dominant & Extended oracle & 4.990 (0.006) & 0.033 & --\\
trace dominant & P-SLQ & 4.995 (0.008) & 0.033 & 512\\
trace dominant & NR-inspired & 4.942 (0.006) & 0.033 & 2934\\
\bottomrule\end{tabular}\end{adjustbox}
\end{table}
Heterogeneous bulk variance leaves substantial approximation error even with exact inverse compression. The single additional direction is most beneficial in the trace-dominant setting; NR-inspired augmentation does not give a uniform improvement large enough to offset its added cost. These examples do not establish global optimality of any chosen subspace.

For $B_d=\operatorname{diag}(d^\alpha,1,\ldots,1)$, we use $d\in\{64,256,1024,4096\}$, $\alpha\in\{0,1/2,3/4,1\}$, eight Gaussian probes, and 1000 repetitions. Independent chi-square variables generate the exact trace statistic, so there is no solve error. Its relative RMSE is $\{2\eta_d/N\}^{1/2}$. This tests trace concentration separately from the SSE classification. A diagonal operator has zero Rademacher trace variance, so an orientation-independent necessity claim would be inappropriate.
\begin{figure}[htbp]\centering\includegraphics[width=\textwidth]{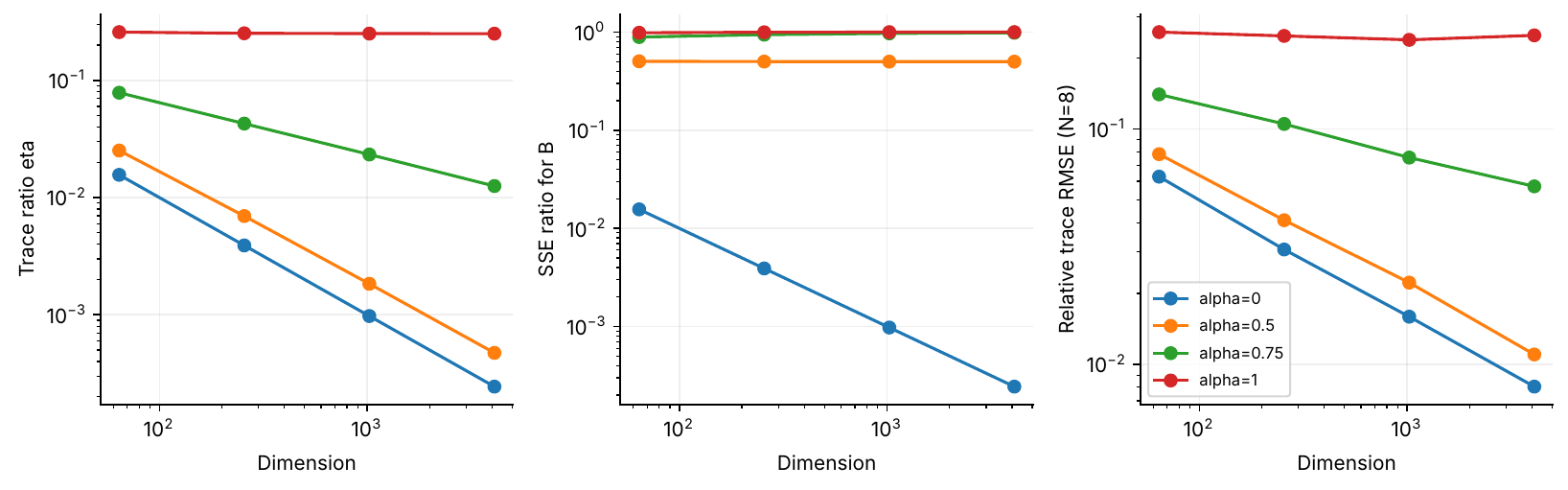}
\caption{Exact Gaussian trace estimation: trace concentration can improve while the SSE ratio remains positive.}\label{S-fig:regimes}\end{figure}
For a geometric covariance spectrum on $[0.1,10]$, the saved convergence study varies $l_b=l\in\{4,8,16,32,64\}$ and $N\in\{8,32,128\}$, with six seeds per setting. It separately reports error relative to the ideal extended compression and error relative to $C$. Increasing quadrature depth or probe count cannot remove the ideal compression's isotropic-model error.

\subsubsection{Exact-response spike recovery and noise reduction}\label{S-sec:spike-sim}
A separate experiment isolates the theory in Section~\ref{sec:spike-theory} of the main text. The residual covariance has one spike $\vartheta_1=d^\alpha$ and unit bulk, with $d=256,1024,4096$, $\alpha=0.25,0.4,0.6,0.8$, and either $N=8$ or $N=\lceil d^{0.4}\rceil$. There are 200 independent replicates per setting (4800 in total). Exact Wishart sampling generates the dual Gram matrix without solve error. We report squared spike-direction overlap, eigenvalue bias, and relative RMSE, rather than interpreting the SSE ratio as a recovery metric.
\begin{table}[htbp]
\centering\small
\caption{Exact-response study at $d=4096$. Overlap is mean (MCSE); eigenvalue biases and NR RMSE are relative to $\vartheta_1^2$.}\label{S-tab:spikes}
\begin{adjustbox}{max width=\textwidth}
\begin{tabular}{lrrrrr}\toprule
$\alpha$ & $N$ & Overlap & PCA bias & NR bias & NR RMSE\\\midrule
0.25 & 8 & 0.095 (0.004) & 8.192 & 0.214 & 0.538\\
0.25 & 28 & 0.284 (0.004) & 2.310 & 0.028 & 0.234\\
0.4 & 8 & 0.571 (0.009) & 0.699 & 0.039 & 0.539\\
0.4 & 28 & 0.833 (0.002) & 0.178 & -0.011 & 0.243\\
0.6 & 8 & 0.970 (0.001) & 0.062 & 0.038 & 0.537\\
0.6 & 28 & 0.993 ($<0.0005$) & -0.004 & -0.011 & 0.244\\
0.8 & 8 & 0.999 ($<0.0005$) & 0.039 & 0.038 & 0.537\\
0.8 & 28 & 1.000 ($<0.0005$) & -0.011 & -0.011 & 0.244\\
\bottomrule\end{tabular}\end{adjustbox}
\end{table}
\begin{figure}[htbp]\centering\includegraphics[width=\textwidth]{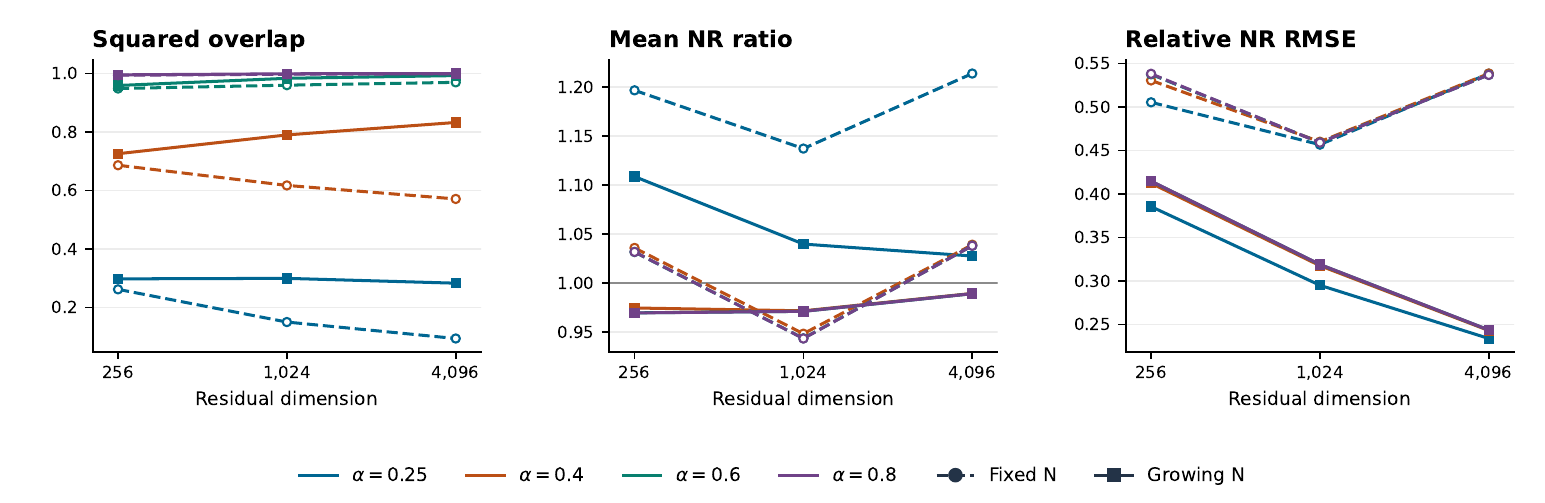}
\caption{Exact-response spike study. Dashed curves use eight probes; solid curves use growing probe counts. A mean NR ratio near one does not imply vanishing estimation variance or accurate spike directions.}\label{S-fig:new-spikes}\end{figure}
The boundary exponent $\alpha=0.25$ is included as a stress case, not as a consistency regime covered by the theorem. For stronger spikes, fixed-$N$ directions can be accurate while empirical eigenvalue variability persists. Increasing $N$ improves the eigenvalue estimates. This experiment does not validate adaptive selection, approximate response distributions, or recovery with rotated Rademacher probes.

\subsubsection{Allocation under a common product cap}\label{S-sec:budget}
For the heterogeneous and trace-dominant spectra above, 24 independent replicates compare two P-SLQ allocations under a cap of 1000 precision-vector products. Both use $l_b=l=24$; one has $m=8,N=40$ and the other $m=32,N=39$, each using 992 products. A stochastic diagonal comparator \citep{bekas2007estimator} uses 40 Rademacher probes with at most 25 CG iterations each and clips variances to the exact spectral range. This comparator estimates marginal variances and discards covariances; its diagonal covariance is nevertheless evaluated by the same full KL formula. Products, rather than elapsed time, define the common cap; orthogonalization costs differ.
\begin{table}[htbp]
\centering\small
\caption{Common product-cap comparison. KL is mean (MCSE), with 24 paired realizations per spectral family.}\label{S-tab:budget}
\begin{adjustbox}{max width=\textwidth}
\begin{tabular}{lrrrr}\toprule
Spectrum & Method & KL (MCSE) & Frob. & Products\\\midrule
heterogeneous & P-SLQ m=32 & 40.605 (0.023) & 0.680 & 992\\
heterogeneous & P-SLQ m=8 & 56.454 (0.016) & 0.735 & 992\\
heterogeneous & Stochastic diagonal & 62.892 (0.066) & 0.764 & 1000\\
trace dominant & P-SLQ m=32 & 3.348 (0.003) & 0.028 & 992\\
trace dominant & P-SLQ m=8 & 5.009 (0.019) & 0.034 & 992\\
trace dominant & Stochastic diagonal & 73.031 (1.275) & 0.986 & 1000\\
\bottomrule\end{tabular}\end{adjustbox}
\end{table}
The larger basis improves joint covariance accuracy in both tested families at the same number of products. Allocating all additional work to trace probes is therefore not automatically the best use of a budget. These results compare the listed implementations only; they do not establish superiority over optimized Nystr\"om or rational-Krylov methods.

\subsubsection{Repeated-data coverage and misspecification}\label{S-sec:coverage}
For each of four settings, 100 datasets have $d=120$ latent log intensities from $N(\log3\,\mathbf1,Q^{-1})$, where $Q=\tau D_t^\top D_t+0.1I$ and $D_t$ is the first-difference matrix. The settings are smooth Poisson ($\tau=8$), rough Poisson ($\tau=0.5$), NB2 generated and fitted with size 2 ($\tau=2$), and the same NB2 data fitted with a Poisson likelihood. Hyperparameters are known or deliberately fixed; there is no test-set tuning. Base settings are $m=8,l_b=l=24,N=20$ in Jacobi geometry. NR-inspired augmentation uses the same pilot/fresh-probe settings as the spectral study and is charged its added products.

Pointwise truth coverage first averages over coordinates within each dataset, then over datasets. The temporal contrast is the average log intensity in the last 60 periods minus that in the first 60. Its coverage is a dataset-level indicator; its MCSE is consequently larger. Exact Laplace intervals are a reference for compression, not an assumption that the non-Gaussian posterior or repeated-data coverage is exact.
\begin{table}[htbp]
\centering\small
\caption{Coverage of generated latent truth over 100 datasets per setting. Entries are mean (MCSE); width is mean pointwise log-intensity interval width.}\label{S-tab:coverage}
\begin{adjustbox}{max width=\textwidth}
\begin{tabular}{lrrrrr}\toprule
Setting & Method & Pointwise & Contrast & Width & Products\\\midrule
NB2 fitted NB2 & Exact Laplace & 0.942 (0.003) & 0.930 (0.026) & 2.180 & --\\
NB2 fitted NB2 & Jacobi NR-inspired & 0.942 (0.003) & 0.850 (0.036) & 2.177 & 3568\\
NB2 fitted NB2 & Jacobi P-SLQ & 0.943 (0.003) & 0.830 (0.038) & 2.175 & 512\\
NB2 fitted Poisson & Exact Laplace & 0.802 (0.005) & 0.800 (0.040) & 1.651 & --\\
NB2 fitted Poisson & Jacobi NR-inspired & 0.807 (0.005) & 0.720 (0.045) & 1.641 & 2988\\
NB2 fitted Poisson & Jacobi P-SLQ & 0.808 (0.005) & 0.710 (0.046) & 1.639 & 512\\
rough Poisson & Exact Laplace & 0.938 (0.002) & 0.970 (0.017) & 1.995 & --\\
rough Poisson & Jacobi NR-inspired & 0.938 (0.002) & 0.920 (0.027) & 1.984 & 2061\\
rough Poisson & Jacobi P-SLQ & 0.938 (0.002) & 0.910 (0.029) & 1.985 & 512\\
smooth Poisson & Exact Laplace & 0.946 (0.002) & 0.920 (0.027) & 1.215 & --\\
smooth Poisson & Jacobi NR-inspired & 0.947 (0.002) & 0.890 (0.031) & 1.214 & 4380\\
smooth Poisson & Jacobi P-SLQ & 0.948 (0.002) & 0.860 (0.035) & 1.213 & 512\\
\bottomrule\end{tabular}\end{adjustbox}
\end{table}
The contrast results expose errors hidden by near-nominal pointwise coverage. The misspecified Poisson analysis has substantial undercoverage even for the exact Laplace covariance; covariance compression cannot correct that likelihood error. NR-inspired augmentation must be judged against both its cost and contrast-level behavior, not merely marginal mass. These 100-dataset experiments improve precision over the earlier 12-dataset illustration but remain finite simulation evidence.

\section{Additional results for the weekly US data}\label{S-sec:us-supp}
\begin{figure}[htbp]\centering\includegraphics[width=\textwidth]{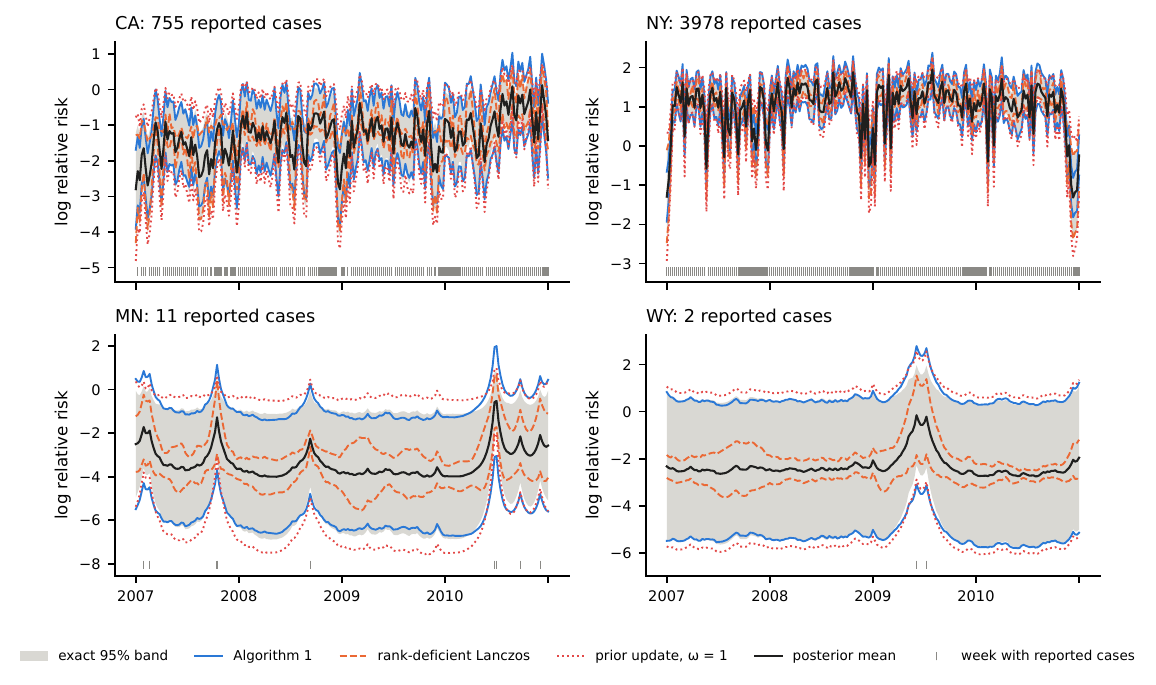}
\caption{Weekly US syphilis (Section~\ref{sec:bench-us}): posterior mean weekly log relative risk (black) with exact 95\% intervals (grey band) and the 95\% interval limits of three approximations at the budget of Figure~\ref{S-fig:us-accuracy}, for two high-count states (top) and two low-count states (bottom). Tick marks along the bottom of each panel show weeks with at least one reported case.}\label{S-fig:us-series}\end{figure}
\begin{table}[htbp]\centering\small
\caption{Weekly US syphilis ($d=10{,}660$): calibration of interval estimates against the exact Laplace covariance at a common budget of about 2{,}200 products, means over 5 seeds. Mass: exact Gaussian probability inside the nominal 90\% or 95\% interval. s.d.\ ratio: approximate over exact standard deviation (median, and 5th--95th percentiles for cells). Kronecker geometry except the prior update (prior geometry) and the stochastic diagonal (Jacobi geometry).}\label{S-tab:r5}
\begin{adjustbox}{max width=\textwidth}\begin{tabular}{lrrrrrrrrr}\toprule
 & & & \multicolumn{3}{c}{102 state contrasts} & \multicolumn{4}{c}{10{,}659 state-week log rates}\\
\cmidrule(lr){4-6}\cmidrule(lr){7-10}
Method & Products & Rank & 90\% & 95\% & s.d.\ ratio & 90\% & 95\% & s.d.\ ratio & 5\%--95\%\\\midrule
Algorithm 1 & 2{,}200 & 51 & 0.864 & 0.922 & 0.957 & 0.896 & 0.942 & 1.009 & 0.71--1.56\\
Algorithm 2 (A-SPCA) & 2{,}475 & 52 & 0.867 & 0.924 & 0.957 & 0.896 & 0.942 & 1.009 & 0.71--1.56\\
Algorithm 1, projected diagonal remainder & 2{,}200 & 51 & 0.893 & 0.943 & 1.009 & 0.902 & 0.947 & 1.015 & 0.74--1.59\\
Inverse Lanczos + trace-matched remainder & 2{,}237 & 19 & 0.873 & 0.929 & 0.953 & 0.894 & 0.941 & 0.996 & 0.72--1.56\\
Randomized Nystr\"om + trace-matched remainder & 2{,}137 & 16 & 0.857 & 0.914 & 0.962 & 0.896 & 0.942 & 1.013 & 0.71--1.59\\
Krylov prior update, $\omega=1$ (Schneider--Willsky) & 2{,}200 & 2200 & 0.953 & 0.981 & 1.239 & 0.957 & 0.984 & 1.237 & 1.12--1.36\\
Rank-deficient Lanczos covariance & 2{,}200 & 2200 & 0.732 & 0.801 & 0.783 & 0.544 & 0.609 & 0.440 & 0.15--0.97\\
Stochastic diagonal & 2{,}131 & 0 & 0.705 & 0.767 & 0.623 & 0.858 & 0.907 & 1.018 & 0.52--1.64\\
Diagonal Laplace & 0 & 0 & 0.426 & 0.488 & 0.301 & 0.726 & 0.798 & 0.722 & 0.40--0.98\\
\bottomrule\end{tabular}\end{adjustbox}\end{table}
\begin{table}[htbp]\centering\small
\caption{Weekly US syphilis: augmentation by the trace-probe responses, means over 10 probe seeds (MCSE for KL). Variance ratio and masses refer to the mean log rate of each jurisdiction (low-count: at most 25 reported cases in four years) and, in the last mass column, to all 51 changes from 2007 to 2010. Rank-matched: $m+\hat s$ Lanczos steps; extra steps: the extra products of Algorithm~2 spent on Lanczos steps. The stochastic diagonal estimator has no covariances, so its contrast variances use the diagonal alone.}\label{S-tab:r4-aug}
\begin{adjustbox}{max width=\textwidth}\begin{tabular}{llrrrrrrrr}\toprule
 & & & & \multicolumn{3}{c}{state mean} & change & & \\
\cmidrule(lr){5-7}\cmidrule(lr){8-8}
Geometry & Method & KL & $\hat s$ & ratio, low & mass, low & mass, other & mass & Products & Rank\\\midrule
Jacobi ($M=\operatorname{diag}A$) & Algorithm~1 & 3{,}756 (11.7) & 0.0 & 0.083 & 0.419 & 0.790 & 0.684 & 2{,}598 & 31\\
 & + PCA augmentation & 3{,}735 (2.27) & 0.6 & 0.086 & 0.426 & 0.790 & 0.686 & 2{,}732 & 32\\
 & + A-SPCA (Algorithm~2) & 3{,}737 (2.99) & 0.6 & 0.087 & 0.427 & 0.796 & 0.685 & 2{,}733 & 32\\
 & Algorithm~1, rank-matched & 3{,}754 (11.0) & 0.0 & 0.083 & 0.420 & 0.790 & 0.684 & 2{,}598 & 32\\
 & Algorithm~1, extra steps & 3{,}611 (53.5) & 0.0 & 0.162 & 0.505 & 0.797 & 0.711 & 2{,}453 & 166\\
 & + A-SPCA + 51 state contrasts & 3{,}614 (2.65) & 0.6 & 1.000 & 0.950 & 0.950 & 0.684 & 9{,}100 & 83\\
 & Stochastic diagonal (equal products) & 4{,}955 (69.7) & 0.0 & 0.223 & 0.640 & 0.947 & 0.669 & 2{,}665 & 0\\
\midrule
Kronecker & Algorithm~1 & 447 (4.04) & 0.0 & 0.986 & 0.948 & 0.910 & 0.917 & 2{,}350 & 31\\
 & + PCA augmentation & 440 (0.47) & 2.2 & 0.985 & 0.948 & 0.911 & 0.918 & 2{,}750 & 33\\
 & + A-SPCA (Algorithm~2) & 434 (0.85) & 2.2 & 0.984 & 0.948 & 0.914 & 0.922 & 2{,}752 & 33\\
 & Algorithm~1, rank-matched & 443 (1.05) & 0.0 & 0.986 & 0.948 & 0.910 & 0.917 & 2{,}353 & 33\\
 & Algorithm~1, extra steps & 277 (10.7) & 0.0 & 0.961 & 0.945 & 0.932 & 0.936 & 1{,}260 & 433\\
 & + A-SPCA + 51 state contrasts & 433 (0.78) & 2.2 & 1.000 & 0.950 & 0.950 & 0.922 & 8{,}231 & 84\\
\bottomrule\end{tabular}\end{adjustbox}\end{table}

\section{A smaller public panel and the remainder geometry}\label{S-sec:small-panels}
The panel below is small enough for dense references. It isolates the effect of the remainder geometry on contrasts of scientific interest; the matrix-free method is not needed at this size.

\subsection{US female surveillance panel}\label{S-sec:syphilis}
The CDC AtlasPlus export distributed in \texttt{mintturonn/syphilis-incidence-prg} supplies 462 complete primary/secondary syphilis cells for females aged 15--44, six age groups, seven known race/ethnicity categories, and 2012--2022. These cells total 49,318 reported cases. Earlier unavailable counts are not zeros. Unknown race is excluded because its population denominator is unavailable. The repository's pregnancy-specific diagnosis data are restricted; our example uses the general-population female export, not pregnancy diagnoses \citep{ronnrepo}.

With ordering race/ethnicity, age, year, the likelihood is $y_i\sim\operatorname{Poisson}\{(P_i/10^5)e^{x_i}\}$, the prior mean is $\log3$, and
\[
Q=I_7\otimes\{2I_6\otimes D_t^\top D_t+0.5D_a^\top D_a\otimes I_{11}\}+0.1I_{462},
\]
where $D_t\in\mathbb R^{10\times11}$ and $D_a\in\mathbb R^{5\times6}$ are first differences. No ordered adjacency is assigned to race/ethnicity categories. The contrast within each group is the common-age-weighted mean log-rate change from 2012 to 2022. Age weights are pooled 2012 population proportions across the included groups, fixed for all contrasts. This is not the log of a conventional age-standardized arithmetic rate, and the recorded categories do not identify biological or causal mechanisms.
\begin{figure}[htbp]\centering\includegraphics[width=\textwidth]{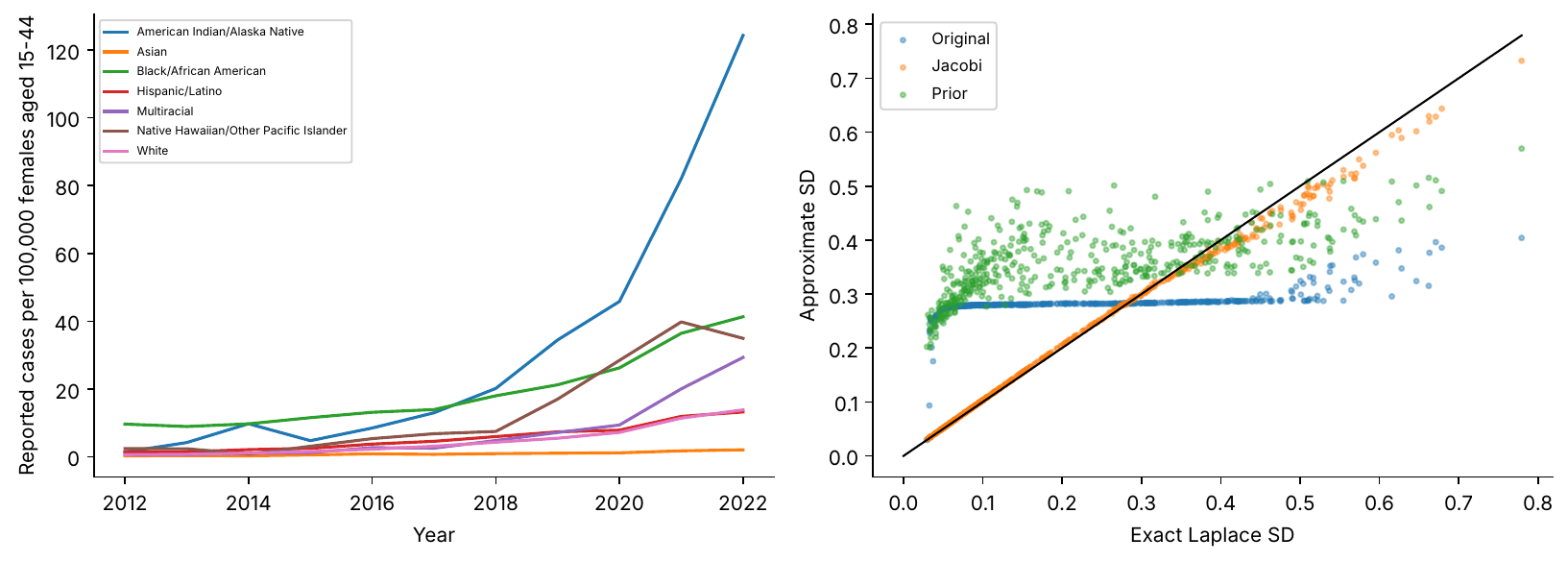}
\caption{Included US female surveillance cells: crude rates by recorded group and fitted log-rate uncertainty. Crude rates are not age-standardized rates.}\label{S-fig:public}\end{figure}
\subsection{Geometry, randomized variability and contrasts}
For this panel, we fix $m=16,l_b=l=40,N=40$ and repeat each geometry with eight independent probe seeds, holding the fitted model and start vector fixed. The geometries are original coordinates ($M=I$), Jacobi ($F=\operatorname{diag}(A)^{-1/2}$), and prior ($F=U_Q\Lambda_Q^{-1/2}$). All reported marginal and contrast masses in Table~\ref{S-tab:real-seeds} are evaluated after mapping back to the original log-rate coordinates. This matters for the non-diagonal prior factor; transformed-coordinate marginal accuracy is not the scientific marginal accuracy. KL is invariant to the invertible transformation. All methods share the same fitted mean. Every base run uses 1656 products; exact dense inverse references are tractable here.

\begin{table}[htbp]
\centering\small
\caption{Fixed-data variation across eight probe seeds: mean (MCSE). Gaussian mass is the reference probability inside approximate 95\% intervals, not repeated-data coverage.}\label{S-tab:real-seeds}
\begin{adjustbox}{max width=\textwidth}
\begin{tabular}{lrrrr}\toprule
Dataset & Geometry & Full KL & Marginal mass & Contrast mass\\\midrule
US female & Jacobi & 7.973 (0.001) & 0.950 ($<0.0005$) & 0.941 ($<0.0005$)\\
US female & Original & 212.564 (0.005) & 0.937 ($<0.0005$) & 0.912 ($<0.0005$)\\
US female & Prior & 206.807 ($<0.0005$) & 0.974 ($<0.0005$) & 0.987 ($<0.0005$)\\
\bottomrule\end{tabular}\end{adjustbox}
\end{table}

Jacobi geometry reduces full KL from 212.6 to 8.0 nats, but its contrast mass is 0.941 despite an accurate average marginal mass of 0.950. The small between-seed MCSEs show that these differences mainly concern covariance structure rather than stochastic trace fluctuation. Prior geometry gives over-wide contrast intervals here, with mass 0.987. This single example favors neither a universal geometry nor geometry selection from a trace gap alone.

The analysis remains conditional on surveillance completeness, the reported population denominators and the stated prior. Before epidemiologic publication, the denominator vintage and case definitions need verification against the original agency releases. The results describe notification contrasts and covariance approximation, not causes of disparities or intervention effects.
\section{Adaptive augmentation and paired validation}\label{S-sec:gain}
\subsection{Proof of Proposition~\ref{prop:adaptive}}\label{S-sec:proof-adaptive}
\textit{The identity.} For any orthonormal $U$ with $k_U<d$ columns,
$\Sigma(U)^{-1}=UG_U^{-1}U^\top+\omega_U^{-1}(I-P_U)$, so
$\tr\{\Sigma(U)^{-1}C\}=k_U+\omega_U^{-1}\tr\{(I-P_U)C\}=d$. Hence
$\mathcal L\{\Sigma(U)\}=\tfrac12\{\log\det\Sigma(U)-\log\det C\}$ and
\[
  \mathcal L\{\Sigma(V)\}-\mathcal L\{\Sigma(W)\}
  =\tfrac12\{\log\det\Sigma(V)-\log\det\Sigma(W)\}.
\]
The same computation with $C$ replaced by $\Sigma(W)$ uses
$V^\top\Sigma(W)V=G_V$ and $\tr\{(I-P_V)\Sigma(W)\}=a_W+d_\perp\omega_W=\tr D$,
so $\tr\{\Sigma(V)^{-1}\Sigma(W)\}=d$ and the right-hand side equals $B_W$.
With $\bar C=D-PCVG_V^{-1}V^\top CP$, the block determinant formula in the proof of Theorem~\ref{thm:kl} gives
\[
2B_W=(d-k)\log\omega_V-\log\det(H^\top\bar CH)-d_\perp\log\omega_W.
\] Writing
$\mathcal L\{\widehat\Sigma(U)\}=\mathcal L\{\Sigma(U)\}+E_U$ for $U=V,W$ proves
the identity, and Proposition~\ref{prop:klpyth} gives $E_V,E_W\ge0$.
These are deterministic identities for each realized basis.

The exact common trace average has expectation $\tr D$ and variance at most $2\tr(D^2)/N$ conditional on $A,V$. Indeed, the variance of a single quadratic form is $2\tr(D^2)+(\mu_4-3)\sum_i D_{ii}^2$ by independence and pairing. Thus the event
\[
|\hat t_N-\tr D|\le q,\qquad q=\sqrt{2\tr(D^2)/(N\alpha)}
\]
has probability at least $1-\alpha$ by Chebyshev's inequality. On this event, $d_\perp\omega_W=\tr D-a_W$ and contraction of scalar clipping give $|\hat\omega_W/\omega_W-1|\le\rho_W$ for every extension, even if its dimension depends on $\hat t_N$. No conditioning on the final basis is involved.

Write $1+x_j$ for the eigenvalues of $G_W^{-1/2}\hat G_WG_W^{-1/2}$ and $y=\hat\omega_W/\omega_W-1$. With $f(x)=\log(1+x)-x/(1+x)$,
\[
 2 E_W=\sum_{j=1}^{k+h}f(x_j)+d_\perp f(y).
\]
Integrating $f'(x)=x/(1+x)^2$ from zero shows $0\le f(x)\le x^2/\{2(1-\beta)^2\}$ for $|x|\le\beta<1$. Use $\beta=\delta_W$ for the block and $\beta=\rho_W$ for the scalar. The probability statement is simultaneous because the only random event used in the proof concerns the original trace.

\paragraph{Numerical errors.}
For $z_i=P\xi_i$, let $\tilde t=N^{-1}\sum_i z_i^\top\hat x_i$ and $\tilde a_W=\sum_j h_j^\top\hat y_j$, where $h_j$ are the columns of $H$. Then
\[
|\tilde t-\hat t_N|\le\frac{\sum_i\|z_i\|\|z_i-A\hat x_i\|}{N\lambda_{lo}},
\qquad
|\tilde a_W-a_W|\le\frac{\sum_j\|h_j-A\hat y_j\|}{\lambda_{lo}} .
\]
Both follow from $\|C\|_2\le1/\lambda_{lo}$. Also $q\le\sqrt{2(d-k)/(N\alpha)}/\lambda_{lo}$ and $\omega_W\ge1/\lambda_{hi}$. For any matrix $X$ approximating $CW$,
\[
\delta_W\le\lambda_{hi}\left(\|\hat G_W-W^\top X\|_2+\|W-AX\|_2/\lambda_{lo}\right).
\]
This follows by inserting $W^\top X$ and using $\lambda_{\min}(G_W)\ge1/\lambda_{hi}$. It accounts for block symmetrization, clipping and boundary error. Evaluating it may require additional solves. Loose spectral bounds can make the sufficient condition vacuous.

\subsection{Dense validation and solve sensitivity}
We used 100 Study~B datasets at $d=1024$ with $N=20$ Rademacher probes, a separate dense Cholesky inverse in Jacobi coordinates and the computed base space. Table~\ref{S-tab:gain12} compares three enlargements of that same space. We evaluated the exact $B_W$ both as a difference of losses and by its block representation. All 300 identities for the fitted gain agreed within $10^{-8}$ nats. The common trace event held in all 100 datasets. We used exact reference quantities to evaluate $\rho_W$ and $\delta_W$. This benchmark illustrates the size of the penalty when a reference is available. Section~\ref{S-sec:audit} gives a separate check based entirely on computed quantities.

\begin{table}[htbp]\centering\small
\caption{Mean gains and costs in nats at $d=1024$. The last column counts datasets in which the ideal gain exceeded the upper bound on $E_W$ at $\alpha=0.05$. The mean base excess was 0.030 nats.}\label{S-tab:gain12}
\begin{tabular}{lrrrrr}\toprule
Extension & $B_W$ & Fitted gain & $E_W$ & Bound & Count\\\midrule
A-SPCA & 18.594 & 18.591 & 0.033 & 1.433 & 100 \\
PCA & 16.999 & 16.996 & 0.032 & 1.422 & 100 \\
Five targets & 20.315 & 20.312 & 0.033 & 1.447 & 100 \\

\bottomrule\end{tabular}\end{table}

We also paired the original Rademacher probes with independent Gaussian probes, keeping each dataset, model, starting vector, CG tolerance and selection rule fixed. For each law we recomputed the responses using sparse LU with the same computed $V$, then repeated rank selection and thresholding. All 400 ranks agreed. In one Gaussian run the selected supports differed before projection. Agreement measures sensitivity to solver error at the chosen tolerance. The rank itself need not equal a population spike count. Across the two sizes, the 2,000 Rademacher variance ratios for the base and sparse fits reproduced the archived ratios within $5\times10^{-14}$.

\begin{table}[htbp]\centering\small
\caption{Paired Study~B results for 100 datasets per size. Base and sparse columns give cluster variance ratios. Gains are sparse minus base, with Monte Carlo standard errors in parentheses. Each dataset contributes one mean across four clusters. Match counts identical selected supports with CG and LU.}\label{S-tab:paired12}
\begin{adjustbox}{max width=\linewidth}
\begin{tabular}{rlrrrrr}\toprule
$d$ & Probes & Base & Sparse & Ratio gain & Coverage gain & Match\\\midrule
1024 & Rademacher & 0.321 & 0.789 & 0.4686 (0.0062) & 0.2300 (0.0215) & 100 \\
1024 & Gaussian & 0.321 & 0.764 & 0.4439 (0.0069) & 0.2200 (0.0196) & 99 \\
4096 & Rademacher & 0.283 & 0.797 & 0.5141 (0.0054) & 0.3025 (0.0208) & 100 \\
4096 & Gaussian & 0.283 & 0.806 & 0.5224 (0.0058) & 0.3050 (0.0209) & 100 \\

\bottomrule\end{tabular}\end{adjustbox}\end{table}

The paired Gaussian minus Rademacher difference in the augmented variance ratio was $-0.0247$ (0.0083) at $d=1024$ and $0.0083$ (0.0070) at $4096$. Thus the two laws gave gains of similar practical scale but the evidence does not imply equivalence. A separate fit appended only the five transformed contrast vectors to the base. Across both sizes and laws the maximum absolute deviation of a target variance ratio from one was below $1.2\times10^{-6}$. The resulting coverage agreed with the Laplace reference in these runs. For a short fixed list, direct solves for those contrasts alone remain simpler if no joint covariance is required.
\subsection{A computable interval for the fitted gain}\label{S-sec:audit}
Proposition~\ref{prop:adaptive} explains improvement through an ideal gain. For a decision between fitted covariances, the following alternative requires no exact compression. It exploits cancellation of the two log determinants of $C$ and uses the original probe responses. All residual bounds below assume exact residual evaluation and a certified $\lambda_{lo}$.

Write $S_0=\widehat\Sigma(V)$, $S_1=\widehat\Sigma(W)$, with fitted positive remainder levels $w_0,w_1$ and blocks $\hat G_V,\hat G_W$. Set
\[
 b=w_0^{-1}-w_1^{-1},\qquad
 K=\operatorname{diag}(\hat G_V^{-1},w_0^{-1}I_h)
       -\hat G_W^{-1}-b\operatorname{diag}(0_k,I_h).
\]
Here $0_k$ is a square zero block. Then $S_0^{-1}-S_1^{-1}=WKW^\top+bP$, since $P=HH^\top+I-WW^\top$. Thus for $\Delta=\mathcal L(S_0)-\mathcal L(S_1)$,
\[
2\Delta=\log\det S_0-\log\det S_1+\tr(KW^\top CW)+b\tr D.
\]
Both log determinants use only small blocks and scalar levels. Replace $CW$ by $X$ and $\tr D$ by $\tilde t$ to define $2\widehat\Delta$. If $|\tilde t-\tr D|\le u$, then simultaneously for all such fits
\[
|\widehat\Delta-\Delta|
\le R_W=\tfrac12\{\|K\|_F\|W-AX\|_F/\lambda_{lo}+|b|u\}.
\]
Indeed $CW-X=C(W-AX)$, and the Frobenius inner product bound applies without any independence requirement on $K$ or $X$. The proof requires a common trace bound for the original $P$. Replacing $P$ with a projector chosen from these same probes would require a separate argument.

\paragraph{Trace width from saved responses.}
Choose $\alpha_1,\alpha_2>0$ with $\alpha_1+\alpha_2=\alpha$ and
$c=1-\sqrt{2(\alpha_1^{-1/N}-1)}>0$. Put $e_i=P\xi_i-A\hat x_i$ and
\[
 U=\frac{\max_i(\|P\hat x_i\|+\|e_i\|/\lambda_{lo})^2}{c},
\qquad
 u=\sqrt{2U/(N\alpha_2)}
 +\frac{\sum_i\|P\xi_i\|\|e_i\|}{N\lambda_{lo}}.
\]
For the two probe laws, $Z_i=\|D\xi_i\|^2$ has mean $T=\tr(D^2)>0$ and variance at most $2\tr(D^4)\le2T^2$. The one-sided Chebyshev inequality gives
$\Pr(Z_i<cT)\le 2/\{2+(1-c)^2\}=\alpha_1^{1/N}$. Independence of the exact $Z_i$ gives $\Pr(\max_i Z_i<cT)\le\alpha_1$. Each computed norm plus its residual allowance dominates the exact norm. Hence $T\le U$ except with probability at most $\alpha_1$. Intersect this event with the earlier trace event at error probability $\alpha_2$ to obtain the stated width with probability at least $1-\alpha$. If $c\le0$, use $U=(d-k)/\lambda_{lo}^2$ instead. This deterministic bound permits $\alpha_2=\alpha$ in the width formula. For Gaussian probes, a weighted chi-square inequality \citep[Lemma~1]{laurent2000adaptive} also gives an exponential tail bound. We use the same second-moment inequalities for both laws. The shared trace event permits adaptive choice among the candidate spaces without splitting the sample.

\paragraph{Evaluation.}
In the 100 Rademacher datasets of Table~\ref{S-tab:gain12} we set $\alpha_1=\alpha_2=0.025$ and used the certified Jacobi floor $\epsilon\min_i F_{ii}^2$ for diagonal $F=\operatorname{diag}(A)^{-1/2}$ in the original coordinates. The interval calculation used only the fitted blocks, trace solves, the floor and CG solves for every column of $W$ at relative tolerance $10^{-6}$. For the sparse extension we solved an average of 13.09 additional systems, using 617.70 precision products. Explicit verification of the $N$ saved trace solutions and the $k+h$ block solutions used a further 33.09 products. Thus the check added 650.79 products to the mean fitting cost of 1,188.94. The percentage reported in the article is the ratio of these means. This accounting excludes the dense validation calculations. The residual norms can also be logged during fitting without retaining all the unprojected solutions. The mean lower endpoints were 13.34, 12.15 and 14.62 nats for sparse, conventional and target-only augmentation, respectively. The intervals included the dense gains and had positive lower endpoints in all 300 comparisons. These three comparisons share each dataset's probes. The coverage statement is conditional for a single dataset and simultaneous over its enlargements, with no familywise assertion across the 100 datasets.
\subsection{Monte Carlo check under adaptive selection}\label{S-sec:gain-mc}

Table~\ref{S-tab:gain12} varies the data and uses one probe set per dataset. We next hold the precision and initial basis fixed and repeatedly draw probes. A failure of simultaneous coverage occurs when at least one of eight intervals from the same probe set misses its fitted gain. The two grid experiments use independent random streams. All intervals use $\alpha=0.05$ and $\alpha_1=\alpha_2=0.025$. The unit of replication is the probe set.

\paragraph{Controlled residuals.}
On a $30\times20$ grid ($d=600$) let $A=L_w+0.1I+\operatorname{diag}(m_i\exp(0.3g_i))$, with independent $g_i\sim N(0,1)$ and lognormal exposures $m_i$ of mean three and log standard deviation one before rescaling. Four clusters of sizes 9, 8, 6 and 4 have exposure multiplier 0.02 and boundary edge weight 0.05. The remaining grid edges have weight one. We fixed this draw and used a QR basis for $\{b,Ab,\ldots,A^7b,Cb\}$ from a fixed Rademacher start ($k=9$). The certified floor is 0.1 and the maximum absolute row sum supplies the upper bound. Each combination of probe law and tolerance used 1,000 independent sets of $N=20$ probes. To control the numerical error exactly, each solve with right-hand side $z$ returned $C(z-e)$ with a residual $e$ of independent uniform direction and norm $\mathrm{tol}\,\|z\|$. We used the dense inverse for this experiment.

The candidates were the four leading response PCA spaces of ranks one through four, an adaptive PCA space, its thresholded version and two controls. The adaptive rank was the number among the first five NR eigenvalues exceeding four times the median absolute NR eigenvalue, truncated to $[1,5]$. The sparse variant zeroed entries smaller in magnitude than $3/\sqrt d$ before projecting off $V$ and orthonormalizing the surviving columns. This stress test uses a different rank rule and threshold from Algorithm~2. The controls used the first projected probe and the first two columns of $Z-Y/\operatorname{median}(\operatorname{diag} D)$, where $Z=P\Xi$ and $Y$ contains the computed responses. The latter uses reference information and achieved a mean gain of 9.60 nats. Neither control imposes zero gain.

\begin{table}[htbp]
\centering\small
\caption{Repeated-probe checks. Each set generates eight extensions. Counts of nonpositive gains, positive lower endpoints and false positives are over extensions. A false positive has $\Delta\le0$ and $L=\widehat\Delta-R_W>0$. The last column is the maximum of $|\widehat\Delta-\Delta|/R_W$. Every interval covered its fitted gain.}\label{S-tab:gain-mc}
\begin{adjustbox}{max width=\linewidth}
\begin{tabular}{lllrrrrr}\toprule
Experiment & Law & Tol. & Sets & $\Delta\le0$ & $L>0$ & False positives & Max. ratio\\\midrule
Controlled & Gaussian & $10^{-6}$ & 1000 & 37 & 7123 & 0 & 0.2905 \\
Controlled & Gaussian & $10^{-3}$ & 1000 & 31 & 7000 & 0 & 0.2189 \\
Controlled & Rademacher & $10^{-6}$ & 1000 & 16 & 7136 & 0 & 0.1669 \\
Controlled & Rademacher & $10^{-3}$ & 1000 & 19 & 7000 & 0 & 0.1393 \\
CG grid & Gaussian & $10^{-6}$ & 250 & 3 & 1577 & 0 & 0.2388 \\
CG grid & Gaussian & $10^{-3}$ & 250 & 5 & 1523 & 0 & 0.2023 \\
CG grid & Rademacher & $10^{-6}$ & 250 & 6 & 1569 & 0 & 0.1354 \\
CG grid & Rademacher & $10^{-3}$ & 250 & 1 & 1517 & 0 & 0.1461 \\

\bottomrule\end{tabular}\end{adjustbox}
\end{table}

\begin{figure}[htbp]\centering
\includegraphics[width=\linewidth]{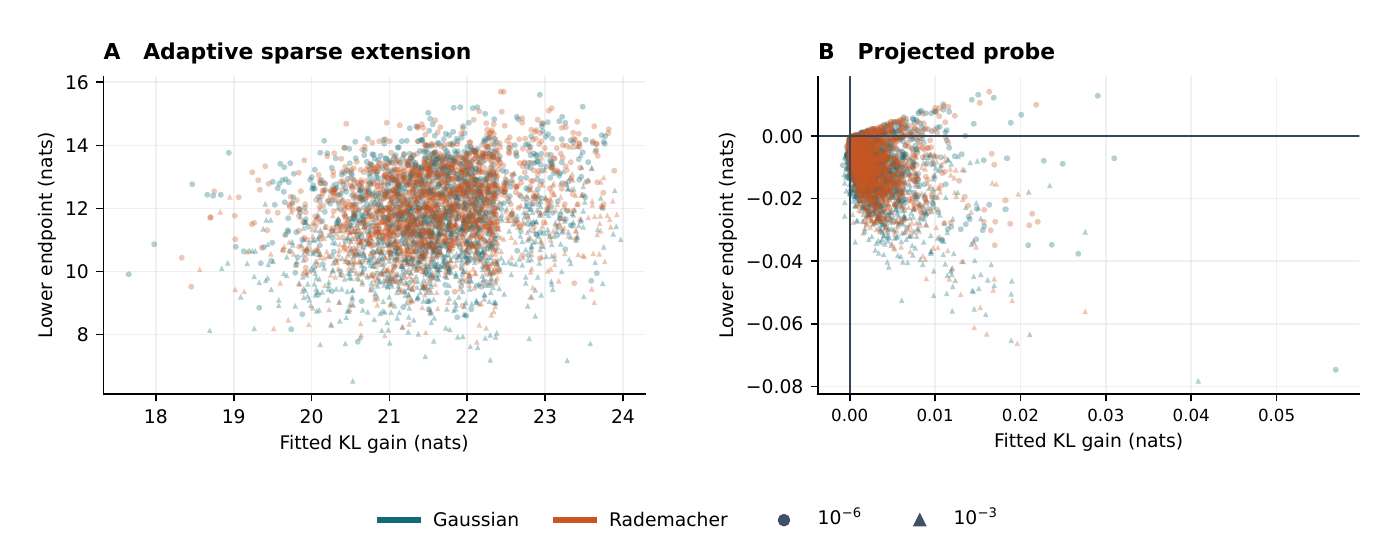}
\caption{Fitted gain and lower endpoint for two candidates from the same 4,000 probe sets with controlled residuals. Axis scales differ across panels. In panel B a point above the horizontal zero line and on or left of the vertical zero line would be a false positive. Colors identify probe laws and symbols identify relative residual norms.}\label{S-fig:gain-mc}
\end{figure}

Across 4,000 sets, the maximum ratio of $|\hat t_N-\tr D|$ to the Chebyshev radius in Proposition~\ref{prop:adaptive} was 0.7499. The conditions $\rho_W,\delta_W<1$ held in all 32,000 comparisons. The fitting penalty always satisfied the bound, and the maximum absolute interval error was 0.2905 of its half-width. All 103 nonpositive gains occurred for the single projected probe. Its lower endpoint was positive in only 259 of 4,000 runs, despite positive gains in 3,897 runs. The thresholded extension had a mean gain of 21.55 nats and mean lower endpoint of 11.75 nats (Figure~\ref{S-fig:gain-mc}). These outcomes illustrate how a conservative interval can miss small improvements.

\paragraph{Independent grid with CG solves.}
A second $30\times20$ grid used the same cluster sizes with different locations, the same edge weights and ridge, and a fixed diagonal contribution of 0.06 within clusters and 3 elsewhere. The basis used eight Lanczos steps and a boundary depth of 24. We drew 250 new sets per cell and ran CG with the indicated relative residual tolerance. The four fixed PCA ranks were unchanged. The two adaptive candidates used the rank rule of Algorithm~2 capped at four and either ordinary PCA or A-SPCA. The other candidates used the first projected probe and the last two left singular vectors of the thin response SVD. We symmetrized the block from column solves and floored its eigenvalues. A separate dense calculation verified the fitted loss difference. All 8,000 intervals contained their gains, including 15 nonpositive gains. The maximum normalized error was 0.2388. Table~\ref{S-tab:gain-mc} reports the two experiments separately because both the operators and the candidate spaces differ.

\paragraph{An exact null for the ideal gain.}
Take $A=C=I_{600}$, let $V$ consist of nine coordinate vectors, and use exact blocks with a certified spectral interval $[1/2,2]$. For each of 1,000 independent Gaussian probe sets, let $h$ be one plus the number of positive entries in the first three columns of the first residual coordinate. Any $h$ orthonormal residual directions give $B_W=0$. Writing $p=d-k$ and $t=\hat t_N$, the fitted remainders before clipping are $t/p$ and $(t-h)/(p-h)$. Neither value required clipping in these runs. Thus the fitted gain equals
\[
 \Delta=\tfrac12\{p\,\varphi(p/t)-(p-h)\,\varphi((p-h)/(t-h))\}.
\]
All fitted gains were nonpositive. No lower endpoint was positive. This checks a setting with zero ideal gain and estimation noise in the fitted levels.

The lack of observed failures does not imply certain coverage. With zero failures in 1,000 independent sets for one fixed configuration, the one-sided 95\% binomial upper limit on its failure probability is $1-0.05^{1/1000}\simeq0.0030$. This limit applies separately to that configuration. The simulations cover selected operators and candidates, while the simultaneous statement follows from the common trace event in the proof.

\section{Weekly syphilis notifications in Japan}\label{S-sec:japan}
This section repeats the analysis of Section~\ref{sec:county} for a second country, at a different resolution: weekly notifications in the 47 prefectures of Japan, 2012--2024. The counts are the confirmed weekly notifications of the Japan Institute for Health Security, as distributed in the R package \texttt{jpinfect} \citep{hoshi2025jpinfect}; expected counts multiply the prefecture populations from the 2020 Census (Statistics Bureau of Japan) by each week’s national rate. The model of Section~\ref{sec:county} is used with an AR(1) process over the 677 weeks and a Leroux field over the prefecture graph. The graph joins prefectures whose boundaries are within 0.02 degrees, plus six links across straits: the Seikan tunnel, the Kanmon strait, the three Honshu--Shikoku bridge routes and Kagoshima--Okinawa. The marginal-likelihood estimates are $\hat\tau=404$, $\hat\rho_t=0.997$ and $\hat\rho_s=0.17$, and $d=31{,}820$. A sparse factorisation of the precision matrix has 3.2 million nonzeros, so the exact posterior variances of all 31,819 prefecture-week log rates are available as a reference.

\begin{figure}[htbp]\centering\includegraphics[width=\textwidth]{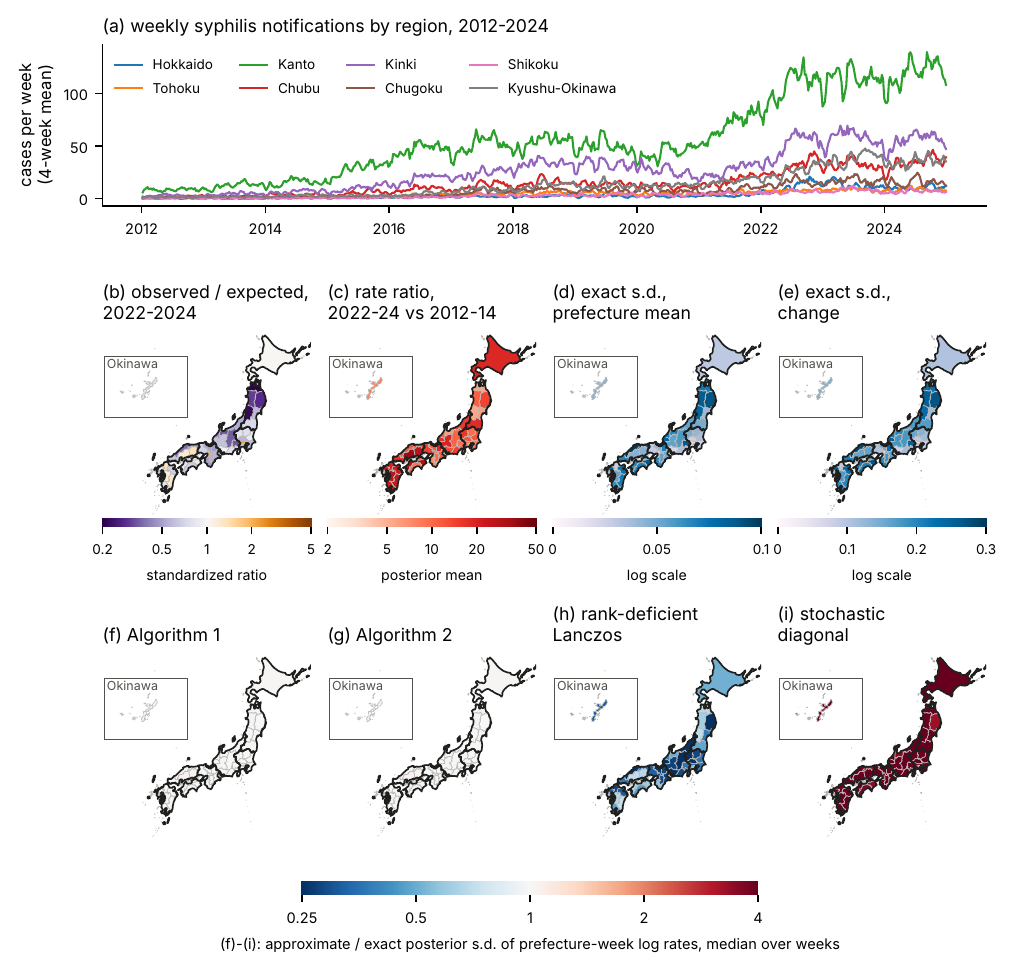}
\caption{Weekly syphilis notifications in Japan, 2012--2024 ($d=31{,}820$). (a) Weekly notifications by region (four-week moving average). (b) Observed over expected notifications, 2022--2024. (c) Posterior mean rate ratio, 2022--2024 against 2012--2014. (d)--(e) Exact posterior standard deviations of the prefecture mean log rate and of the change. (f)--(i) Approximate over exact posterior standard deviation of the prefecture-week log rates, median over weeks, for one probe seed; values are truncated to $[0.25,4]$. Thick lines: the eight regions. The inset enlarges Okinawa Island. Boundaries adapted from Global Map Japan (Geospatial Information Authority of Japan) via Data of Japan.}\label{S-fig:japan}\end{figure}

Notifications rose from 875 in 2012 to 14,829 in 2024, with a peak in 2023 (Figure~\ref{S-fig:japan}a). Every prefecture shared in the increase: the posterior mean rate ratio between 2012--2014 and 2022--2024 ranges from 5.5 (Yamagata) to 35.9 (Hiroshima), against 12.1 nationally (panel c). The exact posterior standard deviations of the changes range from 0.03 to 0.29 on the log scale, largest in less populous prefectures such as Tottori, Shimane, Iwate and Tokushima and smallest in Tokyo and Osaka (panel e).

Table~\ref{S-tab:japan} reports the exact mass of nominal 95\% intervals, averaged over three probe seeds. At a budget of about 255 products, which is less than one Jacobi-preconditioned solve here, Algorithms~1 and~2 are calibrated for every estimand (0.949 for cells, prefecture means, changes and regional means). The Kronecker geometry nearly whitens this posterior, because the temporal process is close to a random walk ($\hat\rho_t\approx1$), so the isotropic remainder is accurate and the probe responses show no residual spike to add. The Krylov prior update is conservative (mass 0.992 for cells). The rank-deficient Lanczos covariance has median standard-deviation ratio 0.35 for cells, between 0.16 and 0.72 across prefectures (Figure~\ref{S-fig:japan}h), and mass 0.527. A single Jacobi-preconditioned solve took 1701 products, so stochastic diagonal estimation could use only one probe even at 6.7 times the budget of Algorithm~1. Its cell standard deviations are inflated by a median factor of 6.0 (panel i), because the off-diagonal terms of a strongly correlated posterior dominate a one-probe estimate. The diagonal Laplace approximation ignores the temporal correlation and gives mass 0.129 for prefecture means and 0.037 for changes.

\begin{table}[htbp]\centering\small
\caption{Weekly syphilis in Japan: exact Gaussian mass of nominal 95\% intervals, mean over three probe seeds. Cells: 31,819 prefecture-week log rates; means and changes: 47 prefectures; regions: 8 population-weighted regional means.}\label{S-tab:japan}
\begin{tabular}{lrcccc}\toprule
Method & Products & Cells & Means & Changes & Regions\\\midrule
Algorithm 1 & 255 & 0.949 & 0.949 & 0.950 & 0.949 \\
Algorithm 2 (A-SPCA) & 255 & 0.949 & 0.949 & 0.950 & 0.949 \\
Algorithm 1 + projected diagonal & 255 & 0.946 & 0.941 & 0.943 & 0.941 \\
Krylov prior update, $\omega=1$ & 255 & 0.992 & 0.986 & 0.995 & 0.986 \\
Rank-deficient Lanczos & 255 & 0.527 & 0.740 & 0.663 & 0.812 \\
Stochastic diagonal & 1701 & 0.993 & 1.000 & 0.627 & 1.000 \\
Diagonal Laplace & 0 & 0.308 & 0.129 & 0.037 & 0.288 \\
\bottomrule\end{tabular}\end{table}

\section{Additional results for Studies A and B}\label{S-sec:newsim}
\begin{table}[htbp]
\centering\small
\caption{Study A: recovery of three sparse residual spikes from exact probe responses, 200 replicates per cell. G and R denote Gaussian and Rademacher probes. Subspace overlap $\|\hat H^\top V_s\|_F^2/3$ is mean (MCSE). Excess KL is $\KL\{N(0,D)\|N(0,\Sigma(\hat H))\}-\KL\{N(0,D)\|N(0,\Sigma(V_s))\}$ in nats for the exact compression on the estimated directions; ``iso'' uses no augmentation. The last three columns give $v_3^\top\Sigma(\hat H)v_3/\vartheta_3$, the variance ratio for the contrast along the weakest spike. The column $\nu_2/(N\vartheta_3^2)$ is the noise-to-spike ratio that governs conventional PCA.}\label{S-tab:study-a}
\begin{adjustbox}{max width=\textwidth}
\begin{tabular}{llrlrcccccccc}\toprule
& & & & & \multicolumn{2}{c}{Subspace overlap} & \multicolumn{3}{c}{Excess KL} & \multicolumn{3}{c}{Contrast variance ratio}\\
\cmidrule(lr){6-7}\cmidrule(lr){8-10}\cmidrule(lr){11-13}
Regime & $d$ & $N$ & & $\frac{\nu_2}{N\vartheta_3^2}$ & PCA & A-SPCA & iso & PCA & A-SPCA & iso & PCA & A-SPCA\\\midrule
$N=20$ & $2^{10}$ & 20 & G & 0.871 & 0.643 (0.003) & 0.890 (0.004) & 12.2 & 4.41 & 1.42 & 0.129 & 0.346 & 0.771\\
 &  &  & R & 0.871 & 0.645 (0.003) & 0.896 (0.003) & 12.2 & 4.41 & 1.36 & 0.129 & 0.355 & 0.787\\
 & $2^{12}$ & 20 & G & 1.74 & 0.498 (0.003) & 0.876 (0.004) & 19.1 & 9.67 & 2.45 & 0.090 & 0.203 & 0.740\\
 &  &  & R & 1.74 & 0.505 (0.003) & 0.890 (0.004) & 19.1 & 9.52 & 2.18 & 0.090 & 0.207 & 0.773\\
 & $2^{14}$ & 20 & G & 3.46 & 0.358 (0.003) & 0.864 (0.004) & 29.1 & 18.8 & 3.98 & 0.063 & 0.114 & 0.722\\
 &  &  & R & 3.46 & 0.362 (0.003) & 0.894 (0.004) & 29.1 & 18.7 & 3.13 & 0.063 & 0.115 & 0.770\\
 & $2^{16}$ & 20 & G & 6.94 & 0.227 (0.002) & 0.862 (0.005) & 43.1 & 33.7 & 5.92 & 0.044 & 0.063 & 0.716\\
 &  &  & R & 6.94 & 0.227 (0.002) & 0.872 (0.005) & 43.1 & 33.8 & 5.50 & 0.044 & 0.064 & 0.737\\
 & $2^{17}$ & 20 & G & 9.81 & 0.180 (0.002) & 0.849 (0.006) & 52.4 & 43.4 & 7.84 & 0.037 & 0.049 & 0.695\\
 &  &  & R & 9.81 & 0.177 (0.002) & 0.876 (0.005) & 52.4 & 43.5 & 6.28 & 0.037 & 0.048 & 0.728\\
\midrule
$N=\lceil d^{1/3}\rceil$ & $2^{10}$ & 11 & G & 1.58 & 0.503 (0.005) & 0.721 (0.009) & 12.2 & 6.23 & 3.63 & 0.129 & 0.259 & 0.560\\
 &  &  & R & 1.58 & 0.501 (0.004) & 0.761 (0.008) & 12.2 & 6.17 & 3.03 & 0.129 & 0.248 & 0.597\\
 & $2^{12}$ & 16 & G & 2.17 & 0.445 (0.003) & 0.819 (0.006) & 19.1 & 10.7 & 3.54 & 0.090 & 0.181 & 0.652\\
 &  &  & R & 2.17 & 0.448 (0.003) & 0.839 (0.006) & 19.1 & 10.7 & 3.13 & 0.090 & 0.179 & 0.680\\
 & $2^{14}$ & 26 & G & 2.66 & 0.415 (0.003) & 0.911 (0.003) & 29.1 & 17.0 & 2.57 & 0.063 & 0.134 & 0.797\\
 &  &  & R & 2.66 & 0.415 (0.003) & 0.917 (0.003) & 29.1 & 17.0 & 2.41 & 0.063 & 0.136 & 0.808\\
 & $2^{16}$ & 41 & G & 3.39 & 0.368 (0.002) & 0.946 (0.002) & 43.1 & 27.2 & 2.27 & 0.044 & 0.095 & 0.869\\
 &  &  & R & 3.39 & 0.369 (0.002) & 0.946 (0.002) & 43.1 & 27.1 & 2.26 & 0.044 & 0.095 & 0.860\\
 & $2^{17}$ & 51 & G & 3.85 & 0.343 (0.002) & 0.955 (0.001) & 52.4 & 34.3 & 2.27 & 0.037 & 0.079 & 0.892\\
 &  &  & R & 3.85 & 0.345 (0.002) & 0.957 (0.001) & 52.4 & 34.1 & 2.17 & 0.037 & 0.080 & 0.894\\
\bottomrule\end{tabular}\end{adjustbox}
\end{table}
\begin{table}[htbp]
\centering\small
\caption{Study A, further summaries (means over 200 replicates). Trace RMSE is the root mean squared relative error of $\hat t_N$ for $\tr D$ (Theorem~\ref{S-thm:hd}, Corollary~\ref{S-cor:hd-n}, Proposition~\ref{prop:reuse}). Eigenvalue ratios and overlaps refer to the weakest spike $j=3$; $\hat k_3/k_3$ is the A-SPCA support size relative to the true support; the last column is the frequency with which the selection rule of Algorithm~2 returns $\hat s=3$.}\label{S-tab:study-a-supp}
\begin{adjustbox}{max width=\textwidth}
\begin{tabular}{llrrrrrrrr}\toprule
$N$ & law & $d$ & trace RMSE & $\hat\lambda_3/\vartheta_3^2$ & $\tilde\lambda_3/\vartheta_3^2$ & PCA $(\hat h_3^\top v_3)^2$ & A-SPCA & $\hat k_3/k_3$ & $\Pr(\hat s=3)$\\\midrule
20 & G & $2^{10}$ & 0.012 & 1.70 & 0.830 & 0.376 & 0.772 & 1.82 & 0.990\\
20 & G & $2^{11}$ & 0.008 & 2.08 & 0.839 & 0.309 & 0.759 & 1.79 & 0.995\\
20 & G & $2^{12}$ & 0.006 & 2.56 & 0.820 & 0.242 & 0.746 & 1.73 & 1.00\\
20 & G & $2^{13}$ & 0.004 & 3.30 & 0.851 & 0.201 & 0.773 & 1.65 & 0.985\\
20 & G & $2^{14}$ & 0.003 & 4.28 & 0.825 & 0.146 & 0.742 & 1.65 & 0.990\\
20 & G & $2^{15}$ & 0.002 & 5.73 & 0.834 & 0.110 & 0.733 & 1.64 & 0.985\\
20 & G & $2^{16}$ & 0.001 & 7.77 & 0.831 & 0.083 & 0.759 & 1.55 & 0.985\\
20 & G & $2^{17}$ & 0.001 & 10.6 & 0.835 & 0.061 & 0.752 & 1.56 & 0.995\\
20 & R & $2^{10}$ & 0.006 & 1.71 & 0.840 & 0.367 & 0.755 & 1.97 & 0.995\\
20 & R & $2^{11}$ & 0.004 & 2.09 & 0.855 & 0.317 & 0.774 & 1.85 & 0.995\\
20 & R & $2^{12}$ & 0.002 & 2.58 & 0.848 & 0.261 & 0.796 & 1.74 & 0.995\\
20 & R & $2^{13}$ & 0.001 & 3.29 & 0.837 & 0.194 & 0.757 & 1.73 & 0.975\\
20 & R & $2^{14}$ & 0.001 & 4.34 & 0.882 & 0.161 & 0.795 & 1.68 & 0.995\\
20 & R & $2^{15}$ & 0.000 & 5.76 & 0.866 & 0.117 & 0.770 & 1.69 & 0.980\\
20 & R & $2^{16}$ & 0.000 & 7.81 & 0.867 & 0.082 & 0.729 & 1.76 & 0.995\\
20 & R & $2^{17}$ & 0.000 & 10.6 & 0.835 & 0.061 & 0.761 & 1.67 & 0.995\\
$\lceil d^{1/3}\rceil$ & G & $2^{10}$ & 0.016 & 2.34 & 0.767 & 0.197 & 0.497 & 1.70 & 0.825\\
$\lceil d^{1/3}\rceil$ & G & $2^{11}$ & 0.010 & 2.66 & 0.762 & 0.188 & 0.564 & 1.62 & 0.860\\
$\lceil d^{1/3}\rceil$ & G & $2^{12}$ & 0.006 & 2.95 & 0.786 & 0.183 & 0.640 & 1.74 & 0.955\\
$\lceil d^{1/3}\rceil$ & G & $2^{13}$ & 0.004 & 3.15 & 0.813 & 0.201 & 0.776 & 1.65 & 0.995\\
$\lceil d^{1/3}\rceil$ & G & $2^{14}$ & 0.002 & 3.51 & 0.850 & 0.198 & 0.822 & 1.62 & 0.995\\
$\lceil d^{1/3}\rceil$ & G & $2^{15}$ & 0.001 & 3.98 & 0.916 & 0.197 & 0.861 & 1.68 & 1.00\\
$\lceil d^{1/3}\rceil$ & G & $2^{16}$ & 0.001 & 4.30 & 0.912 & 0.190 & 0.904 & 1.57 & 1.00\\
$\lceil d^{1/3}\rceil$ & G & $2^{17}$ & 0.001 & 4.78 & 0.933 & 0.180 & 0.929 & 1.53 & 1.00\\
$\lceil d^{1/3}\rceil$ & R & $2^{10}$ & 0.008 & 2.28 & 0.704 & 0.192 & 0.540 & 1.76 & 0.785\\
$\lceil d^{1/3}\rceil$ & R & $2^{11}$ & 0.004 & 2.65 & 0.748 & 0.179 & 0.574 & 1.76 & 0.915\\
$\lceil d^{1/3}\rceil$ & R & $2^{12}$ & 0.002 & 2.97 & 0.801 & 0.195 & 0.691 & 1.73 & 0.940\\
$\lceil d^{1/3}\rceil$ & R & $2^{13}$ & 0.001 & 3.21 & 0.880 & 0.211 & 0.771 & 1.78 & 0.990\\
$\lceil d^{1/3}\rceil$ & R & $2^{14}$ & 0.001 & 3.53 & 0.865 & 0.201 & 0.826 & 1.74 & 1.00\\
$\lceil d^{1/3}\rceil$ & R & $2^{15}$ & 0.000 & 3.97 & 0.909 & 0.196 & 0.868 & 1.71 & 1.00\\
$\lceil d^{1/3}\rceil$ & R & $2^{16}$ & 0.000 & 4.28 & 0.898 & 0.187 & 0.899 & 1.66 & 1.00\\
$\lceil d^{1/3}\rceil$ & R & $2^{17}$ & 0.000 & 4.79 & 0.938 & 0.179 & 0.918 & 1.61 & 1.00\\
\bottomrule\end{tabular}\end{adjustbox}
\end{table}
\begin{table}[htbp]
\centering\small
\caption{Study A, checks of the theory (Gaussian probes, 200 replicates). Theorem~\ref{thm:spikes}(b): for the strongest ($j=1$) and weakest ($j=3$) spike, the limit $1/(1+\psi_j)$ of the squared cosine of the PCA direction, its realised mean $(\hat h_j^\top v_j)^2$, and the mean of the response-based estimate $\tilde\lambda_j/\hat\lambda_j$. In this design $\nu_4^{1/2}/\vartheta_j^2$ does not vanish (about 0.15 for $j=1$ and 0.6 for $j=3$), so the limiting curve is a reference outside the theorem's assumptions. Theorem~\ref{thm:kl}: mean realised excess KL over the oracle subspace and mean of the bound. There is no initial basis, so $\Gamma_V=0$, the coefficient block is exact and the remainder is trace-matched exactly; the bound is the angle term $\frac{\vartheta_1}{2\omega_{V_\star}}\sum_{i\le3}\sin^2\theta_i$ with $\sum_i\sin^2\theta_i=3-\|\hat H^\top V_s\|_F^2$. The bound holds in 12{,}800 of the 12{,}800 replicate--method pairs, including Rademacher probes.}\label{S-tab:study-a-theory}
\begin{adjustbox}{max width=\textwidth}
\begin{tabular}{llrccccccrrrr}\toprule
& & & \multicolumn{3}{c}{squared cosine, $j=1$} & \multicolumn{3}{c}{squared cosine, $j=3$} & \multicolumn{2}{c}{excess KL, PCA} & \multicolumn{2}{c}{excess KL, A-SPCA}\\
\cmidrule(lr){4-6}\cmidrule(lr){7-9}\cmidrule(lr){10-11}\cmidrule(lr){12-13}
Regime & $d$ & $N$ & limit & realised & $\tilde\lambda_1/\hat\lambda_1$ & limit & realised & $\tilde\lambda_3/\hat\lambda_3$ & realised & bound & realised & bound\\\midrule
20 & $2^{10}$ & 20 & 0.821 & 0.702 & 0.790 & 0.535 & 0.376 & 0.477 & 4.41 & 8.55 & 1.42 & 2.63\\
 & $2^{12}$ & 20 & 0.697 & 0.583 & 0.671 & 0.365 & 0.242 & 0.315 & 9.67 & 17.0 & 2.45 & 4.21\\
 & $2^{14}$ & 20 & 0.536 & 0.464 & 0.531 & 0.224 & 0.146 & 0.190 & 18.8 & 30.8 & 3.98 & 6.52\\
 & $2^{16}$ & 20 & 0.365 & 0.315 & 0.357 & 0.126 & 0.083 & 0.106 & 33.7 & 52.4 & 5.92 & 9.32\\
 & $2^{17}$ & 20 & 0.290 & 0.258 & 0.295 & 0.092 & 0.061 & 0.078 & 43.4 & 66.2 & 7.84 & 12.2\\
\addlinespace
$\lceil d^{1/3}\rceil$ & $2^{10}$ & 11 & 0.716 & 0.527 & 0.671 & 0.387 & 0.197 & 0.316 & 6.23 & 11.9 & 3.63 & 6.68\\
 & $2^{12}$ & 16 & 0.648 & 0.525 & 0.627 & 0.315 & 0.183 & 0.261 & 10.7 & 18.8 & 3.54 & 6.15\\
 & $2^{14}$ & 26 & 0.600 & 0.542 & 0.590 & 0.273 & 0.198 & 0.239 & 17.0 & 28.1 & 2.57 & 4.25\\
 & $2^{16}$ & 41 & 0.541 & 0.498 & 0.529 & 0.228 & 0.190 & 0.211 & 27.2 & 42.9 & 2.27 & 3.65\\
 & $2^{17}$ & 51 & 0.510 & 0.473 & 0.498 & 0.206 & 0.180 & 0.194 & 34.3 & 53.0 & 2.27 & 3.60\\
\bottomrule\end{tabular}\end{adjustbox}
\end{table}

\paragraph{A sharp-limit check of Theorem~\ref{thm:spikes}(b).} Study A sits at the boundary of Assumption~\ref{ass:strength}(a), so Table~\ref{S-tab:sharp} checks Theorem~\ref{thm:spikes}(b) where its conditions hold. The design has one spike with $\vartheta^2=d^{0.7}$ and unit bulk, so $\nu_4^{1/2}/\vartheta^2\approx d^{-0.2}\to0$. The probe counts are $N=\lceil d^{0.45}\rceil$, $\lceil d^{0.3}\rceil$ and $\lceil d^{0.15}\rceil$, giving $\psi\to0$, $\psi\approx1$ and $\psi\to\infty$, with $d=2^{12},\ldots,2^{20}$. Gaussian probes and the Bartlett factorisation of the bulk Gram matrix make the dual matrix exact in distribution. The mean squared cosine of the leading conventional direction and the noise-reduced ratio $\tilde\lambda_1/\hat\lambda_1$ both track $1/(1+\psi)$ in all three regimes. The gaps are at most 0.021 for $d\le2^{14}$ and at most 0.003 at $d=2^{20}$.
\begin{table}[ht]
\centering
\caption{Sharp-limit check of Theorem~\ref{thm:spikes}(b) in its own regime: one spike with $\vartheta^2=d^{0.7}$ and unit bulk, so $\nu_4^{1/2}/\vartheta^2\approx d^{-0.2}\to0$ (Assumption~\ref{ass:strength}(a)); Gaussian probes, exact responses, 200 replicates per row. Squared cosine $(v^\top\hat h_1)^2$ of the leading conventional PCA direction (mean, MCSE in parentheses) and noise-reduced ratio $\tilde\lambda_1/\hat\lambda_1$, both against the limit $1/(1+\psi)$. Produced by \texttt{code/check\_sharp\_limit.py}.}\label{S-tab:sharp}
\small
\begin{tabular}{llrrccc}
\hline
Probe count & $d$ & $N$ & $\psi$ & $1/(1+\psi)$ & $(v^\top\hat h_1)^2$ & $\tilde\lambda_1/\hat\lambda_1$\\
\hline
$N=\lceil d^{0.45}\rceil$, $\psi\to0$ & $2^{12}$ & 43 & 0.282 & 0.780 & 0.774 (0.003) & 0.775\\
 & $2^{14}$ & 79 & 0.233 & 0.811 & 0.807 (0.002) & 0.808\\
 & $2^{16}$ & 148 & 0.188 & 0.842 & 0.839 (0.001) & 0.839\\
 & $2^{18}$ & 275 & 0.154 & 0.867 & 0.867 (0.001) & 0.867\\
 & $2^{20}$ & 513 & 0.125 & 0.889 & 0.889 (0.000) & 0.889\\
\hline
$N=\lceil d^{0.30}\rceil$, $\psi\approx1$ & $2^{12}$ & 13 & 0.933 & 0.517 & 0.504 (0.007) & 0.508\\
 & $2^{14}$ & 19 & 0.967 & 0.508 & 0.488 (0.006) & 0.490\\
 & $2^{16}$ & 28 & 0.995 & 0.501 & 0.489 (0.004) & 0.489\\
 & $2^{18}$ & 43 & 0.982 & 0.505 & 0.501 (0.004) & 0.501\\
 & $2^{20}$ & 64 & 1.000 & 0.500 & 0.498 (0.003) & 0.498\\
\hline
$N=\lceil d^{0.15}\rceil$, $\psi\to\infty$ & $2^{12}$ & 4 & 3.031 & 0.248 & 0.231 (0.009) & 0.238\\
 & $2^{14}$ & 5 & 3.676 & 0.214 & 0.202 (0.008) & 0.205\\
 & $2^{16}$ & 6 & 4.643 & 0.177 & 0.167 (0.005) & 0.167\\
 & $2^{18}$ & 7 & 6.032 & 0.142 & 0.138 (0.005) & 0.138\\
 & $2^{20}$ & 8 & 8.000 & 0.111 & 0.110 (0.003) & 0.110\\
\hline
\end{tabular}
\end{table}
\begin{table}[htbp]
\centering\small
\caption{Asymptotic normality of the noise-reduced spike eigenvalue (Corollary~\ref{S-cor:clt}), $d=2^{13}$, one spike $\vartheta^2=d^{3/4}$ supported on $k$ coordinates, 1000 replicates per row. $z=(N/M)^{1/2}(\tilde\lambda/\vartheta^2-1)$ with the true $M$. Coverage is that of the nominal 95\% interval $\tilde\lambda\exp\{\mp1.96(M/N)^{1/2}\}$ for $\vartheta^2$ with $M=2$ (Gaussian formula), the true $M$, or the A-SPCA plug-in $\hat M=2-2\|\tilde h^\ast\|_4^4$ (Rademacher; $\hat M=2$ for Gaussian probes).}\label{S-tab:study-a2}
\begin{adjustbox}{max width=\textwidth}
\begin{tabular}{llrrrrrrrrrr}\toprule
$k$ & probes & $N$ & $M$ & $\hat M$ & $\hat\lambda/\vartheta^2$ & $\tilde\lambda/\vartheta^2$ & mean $z$ & sd $z$ & cover, $M{=}2$ & true $M$ & $\hat M$\\\midrule
2 & Gaussian & 25 & 2.00 & 2.00 & 1.42 & 1.01 & 0.025 & 0.968 & 0.942 & 0.942 & 0.942\\
 &  & 50 & 2.00 & 2.00 & 1.21 & 1.00 & 0.020 & 0.998 & 0.949 & 0.949 & 0.949\\
 &  & 100 & 2.00 & 2.00 & 1.11 & 1.01 & 0.059 & 0.998 & 0.954 & 0.954 & 0.954\\
 &  & 200 & 2.00 & 2.00 & 1.05 & 0.999 & -0.014 & 1.01 & 0.939 & 0.939 & 0.939\\
\addlinespace
2 & Rademacher & 25 & 1.00 & 1.01 & 1.42 & 1.00 & 0.015 & 1.00 & 0.975 & 0.937 & 0.937\\
 &  & 50 & 1.00 & 1.00 & 1.21 & 1.00 & 0.007 & 1.04 & 0.989 & 0.939 & 0.939\\
 &  & 100 & 1.00 & 1.00 & 1.10 & 0.997 & -0.034 & 1.01 & 0.990 & 0.936 & 0.936\\
 &  & 200 & 1.00 & 1.00 & 1.05 & 1.00 & 0.032 & 1.00 & 0.992 & 0.947 & 0.947\\
\addlinespace
16 & Gaussian & 25 & 2.00 & 2.00 & 1.41 & 0.997 & -0.011 & 1.01 & 0.933 & 0.933 & 0.933\\
 &  & 50 & 2.00 & 2.00 & 1.21 & 0.998 & -0.008 & 0.997 & 0.948 & 0.948 & 0.948\\
 &  & 100 & 2.00 & 2.00 & 1.10 & 0.996 & -0.029 & 0.959 & 0.956 & 0.956 & 0.956\\
 &  & 200 & 2.00 & 2.00 & 1.05 & 1.00 & 0.020 & 0.962 & 0.958 & 0.958 & 0.958\\
\addlinespace
16 & Rademacher & 25 & 1.88 & 1.88 & 1.42 & 1.01 & 0.026 & 0.984 & 0.954 & 0.949 & 0.949\\
 &  & 50 & 1.88 & 1.88 & 1.21 & 1.01 & 0.034 & 0.991 & 0.955 & 0.950 & 0.950\\
 &  & 100 & 1.88 & 1.88 & 1.10 & 0.998 & -0.018 & 1.02 & 0.951 & 0.938 & 0.938\\
 &  & 200 & 1.88 & 1.88 & 1.05 & 0.998 & -0.025 & 0.970 & 0.964 & 0.957 & 0.957\\
\addlinespace
$d$ & Gaussian & 25 & 2.00 & 2.00 & 1.43 & 1.01 & 0.045 & 1.03 & 0.948 & 0.948 & 0.948\\
 &  & 50 & 2.00 & 2.00 & 1.20 & 0.995 & -0.023 & 1.01 & 0.944 & 0.944 & 0.944\\
 &  & 100 & 2.00 & 2.00 & 1.11 & 1.01 & 0.044 & 0.973 & 0.954 & 0.954 & 0.954\\
 &  & 200 & 2.00 & 2.00 & 1.05 & 0.996 & -0.042 & 0.959 & 0.953 & 0.953 & 0.953\\
\addlinespace
$d$ & Rademacher & 25 & 2.00 & 2.00 & 1.40 & 0.987 & -0.046 & 0.998 & 0.945 & 0.945 & 0.945\\
 &  & 50 & 2.00 & 2.00 & 1.20 & 0.994 & -0.031 & 1.07 & 0.929 & 0.929 & 0.929\\
 &  & 100 & 2.00 & 2.00 & 1.11 & 1.01 & 0.043 & 0.972 & 0.958 & 0.958 & 0.958\\
 &  & 200 & 2.00 & 2.00 & 1.05 & 0.997 & -0.028 & 1.02 & 0.946 & 0.946 & 0.946\\
\bottomrule\end{tabular}\end{adjustbox}
\end{table}
\begin{table}[htbp]
\centering\small
\caption{Study B, $d=4096$ (100 datasets): spatio-temporal Poisson disease mapping with four under-surveilled clusters. Entries are means, with MCSE in parentheses where shown. KL is $\KL\{N(0,C)\|N(0,\widehat\Sigma)\}$ in nats; Frobenius is relative; trace is $\tr\widehat\Sigma/\tr C$; marginal is the mean absolute log ratio of marginal variances. Variance ratios are approximate over exact contrast variances, averaged over the four cluster-mean contrasts, and for the map-wide trend contrast. Coverage is of the generated latent truth by nominal 95\% intervals (repeated-data coverage), for the cluster contrasts, the trend and pointwise. Products are precision-vector products; rank is the number of basis columns stored.}\label{S-tab:study-b-4096}
\begin{adjustbox}{max width=\textwidth}
\begin{tabular}{lccccccccccc}\toprule
& & & & & \multicolumn{2}{c}{Variance ratio} & \multicolumn{3}{c}{Coverage} & & \\
\cmidrule(lr){6-7}\cmidrule(lr){8-10}
Method & KL & Frob. & Trace & Marginal & Clusters & Trend & Clusters & Trend & Pointwise & Products & Rank\\\midrule
Exact Laplace (reference) & -- & -- & -- & -- & -- & -- & 0.950 (0.010) & 0.920 & 0.947 & -- & --\\
Lanczos, rank-deficient & $\infty$ & 0.485 & 0.388 & 1.16 & 0.999 ($<$0.001) & 0.953 & 0.950 (0.010) & 0.920 & 0.721 & 1133 & 1133.2\\
Stochastic diagonal & 241 (0.592) & 0.749 & 1.00 & 0.088 & 0.078 ($<$0.001) & 0.320 & 0.417 (0.025) & 0.700 & 0.944 & 1135 & 0.0\\
\midrule
Krylov + isotropic, $m=8$ & 232 (0.476) & 0.717 & 0.967 & 0.080 & 0.118 (0.003) & 0.327 & 0.448 (0.024) & 0.700 & 0.946 & 891 & 8.0\\
EKC, $m=8$ (Algorithm 1) & 227 (0.466) & 0.673 & 0.971 & 0.075 & 0.283 (0.001) & 0.334 & 0.620 (0.021) & 0.700 & 0.947 & 913 & 9.0\\
EKC + projected diagonal & 238 (0.579) & 0.678 & 0.997 & 0.096 & 0.303 (0.001) & 0.341 & 0.657 (0.021) & 0.720 & 0.944 & 913 & 9.0\\
EKC + PCA augmentation & 210 (0.465) & 0.559 & 0.975 & 0.067 & 0.568 (0.004) & 0.346 & 0.850 (0.017) & 0.720 & 0.947 & 1138 & 12.6\\
EKC + A-SPCA (Algorithm 2) & 202 (0.455) & 0.489 & 0.978 & 0.061 & 0.797 (0.005) & 0.353 & 0.922 (0.012) & 0.730 & 0.947 & 1133 & 12.6\\
EKC, $m=8+\hat s$ (rank-matched) & 224 (0.488) & 0.657 & 0.972 & 0.073 & 0.318 (0.003) & 0.355 & 0.650 (0.021) & 0.730 & 0.947 & 915 & 12.6\\
\midrule
EKC + A-SPCA + target contrasts & 196 (0.453) & 0.422 & 0.982 & 0.057 & 1.000 ($<$0.001) & 1.000 & 0.950 (0.010) & 0.920 & 0.947 & 1369 & 17.6\\
EKC, large basis (extra steps) & 151 (0.607) & 0.284 & 0.988 & 0.040 & 0.999 ($<$0.001) & 0.676 & 0.950 (0.010) & 0.860 & 0.947 & 625 & 229.0\\
EKC, $m=40$ & 195 (0.536) & 0.447 & 0.980 & 0.058 & 0.823 (0.007) & 0.424 & 0.882 (0.015) & 0.790 & 0.947 & 863 & 41.0\\
EKC, $m=40$ + A-SPCA & 189 (0.464) & 0.390 & 0.982 & 0.055 & 0.944 (0.003) & 0.439 & 0.943 (0.011) & 0.800 & 0.947 & 987 & 42.6\\
\bottomrule\end{tabular}\end{adjustbox}
\end{table}
\begin{table}[htbp]
\centering\small
\caption{Study B, $d=1024$ (100 datasets): spatio-temporal Poisson disease mapping with four under-surveilled clusters. Entries are means, with MCSE in parentheses where shown. KL is $\KL\{N(0,C)\|N(0,\widehat\Sigma)\}$ in nats; Frobenius is relative; trace is $\tr\widehat\Sigma/\tr C$; marginal is the mean absolute log ratio of marginal variances. Variance ratios are approximate over exact contrast variances, averaged over the four cluster-mean contrasts, and for the map-wide trend contrast. Coverage is of the generated latent truth by nominal 95\% intervals (repeated-data coverage), for the cluster contrasts, the trend and pointwise. Products are precision-vector products; rank is the number of basis columns stored.}\label{S-tab:study-b-1024}
\begin{adjustbox}{max width=\textwidth}
\begin{tabular}{lccccccccccc}\toprule
& & & & & \multicolumn{2}{c}{Variance ratio} & \multicolumn{3}{c}{Coverage} & & \\
\cmidrule(lr){6-7}\cmidrule(lr){8-10}
Method & KL & Frob. & Trace & Marginal & Clusters & Trend & Clusters & Trend & Pointwise & Products & Rank\\\midrule
Exact Laplace (reference) & -- & -- & -- & -- & -- & -- & 0.943 (0.011) & 0.940 & 0.947 & -- & --\\
Lanczos, rank-deficient & $\infty$ & 0.010 & 0.999 & 0.001 & 1.000 ($<$0.001) & 1.000 & 0.943 (0.011) & 0.940 & 0.947 & 1023 & 1023.0\\
Stochastic diagonal & 101 (0.398) & 0.828 & 1.00 & 0.126 & 0.088 (0.001) & 0.275 & 0.430 (0.025) & 0.700 & 0.942 & 1203 & 0.0\\
\midrule
Krylov + isotropic, $m=8$ & 92.8 (0.299) & 0.778 & 0.952 & 0.155 & 0.156 (0.004) & 0.301 & 0.517 (0.025) & 0.730 & 0.946 & 929 & 8.0\\
EKC, $m=8$ (Algorithm 1) & 87.6 (0.308) & 0.705 & 0.962 & 0.137 & 0.321 (0.003) & 0.320 & 0.670 (0.023) & 0.730 & 0.947 & 950 & 9.0\\
EKC + projected diagonal & 94.2 (0.451) & 0.712 & 0.992 & 0.130 & 0.337 (0.002) & 0.327 & 0.682 (0.023) & 0.730 & 0.942 & 950 & 9.0\\
EKC + PCA augmentation & 70.6 (0.297) & 0.500 & 0.973 & 0.095 & 0.728 (0.005) & 0.381 & 0.887 (0.016) & 0.760 & 0.948 & 1193 & 13.1\\
EKC + A-SPCA (Algorithm 2) & 69.0 (0.307) & 0.483 & 0.976 & 0.085 & 0.789 (0.006) & 0.384 & 0.900 (0.015) & 0.760 & 0.948 & 1189 & 13.1\\
EKC, $m=8+\hat s$ (rank-matched) & 83.8 (0.332) & 0.667 & 0.964 & 0.127 & 0.405 (0.006) & 0.351 & 0.708 (0.022) & 0.730 & 0.948 & 953 & 13.1\\
\midrule
EKC + A-SPCA + target contrasts & 64.1 (0.260) & 0.403 & 0.983 & 0.074 & 1.000 ($<$0.001) & 1.000 & 0.943 (0.011) & 0.940 & 0.949 & 1425 & 18.1\\
EKC, large basis (extra steps) & 24.3 (0.399) & 0.151 & 0.994 & 0.023 & 1.000 ($<$0.001) & 0.976 & 0.943 (0.011) & 0.940 & 0.948 & 565 & 248.2\\
EKC, $m=40$ & 59.8 (0.293) & 0.369 & 0.979 & 0.071 & 0.945 (0.007) & 0.534 & 0.927 (0.013) & 0.800 & 0.949 & 853 & 41.0\\
EKC, $m=40$ + A-SPCA & 56.7 (0.269) & 0.336 & 0.982 & 0.064 & 0.972 (0.003) & 0.599 & 0.938 (0.011) & 0.840 & 0.949 & 988 & 42.9\\
\bottomrule\end{tabular}\end{adjustbox}
\end{table}
\begin{table}[htbp]
\centering\small
\caption{Study B, $d=2048$ (100 datasets): spatio-temporal Poisson disease mapping with four under-surveilled clusters. Entries are means, with MCSE in parentheses where shown. KL is $\KL\{N(0,C)\|N(0,\widehat\Sigma)\}$ in nats; Frobenius is relative; trace is $\tr\widehat\Sigma/\tr C$; marginal is the mean absolute log ratio of marginal variances. Variance ratios are approximate over exact contrast variances, averaged over the four cluster-mean contrasts, and for the map-wide trend contrast. Coverage is of the generated latent truth by nominal 95\% intervals (repeated-data coverage), for the cluster contrasts, the trend and pointwise. Products are precision-vector products; rank is the number of basis columns stored.}\label{S-tab:study-b-2048}
\begin{adjustbox}{max width=\textwidth}
\begin{tabular}{lccccccccccc}\toprule
& & & & & \multicolumn{2}{c}{Variance ratio} & \multicolumn{3}{c}{Coverage} & & \\
\cmidrule(lr){6-7}\cmidrule(lr){8-10}
Method & KL & Frob. & Trace & Marginal & Clusters & Trend & Clusters & Trend & Pointwise & Products & Rank\\\midrule
Exact Laplace (reference) & -- & -- & -- & -- & -- & -- & 0.940 (0.012) & 0.940 & 0.947 & -- & --\\
Lanczos, rank-deficient & $\infty$ & 0.270 & 0.691 & 0.477 & 1.000 ($<$0.001) & 0.981 & 0.940 (0.012) & 0.940 & 0.873 & 1194 & 1193.7\\
Stochastic diagonal & 148 (0.528) & 0.811 & 0.999 & 0.100 & 0.078 ($<$0.001) & 0.303 & 0.370 (0.026) & 0.690 & 0.944 & 1206 & 0.0\\
\midrule
Krylov + isotropic, $m=8$ & 140 (0.400) & 0.769 & 0.953 & 0.113 & 0.138 (0.004) & 0.316 & 0.460 (0.026) & 0.720 & 0.947 & 926 & 8.0\\
EKC, $m=8$ (Algorithm 1) & 135 (0.393) & 0.714 & 0.960 & 0.103 & 0.296 (0.002) & 0.329 & 0.615 (0.025) & 0.730 & 0.948 & 945 & 9.0\\
EKC + projected diagonal & 143 (0.520) & 0.719 & 0.995 & 0.107 & 0.314 (0.002) & 0.339 & 0.640 (0.025) & 0.740 & 0.944 & 945 & 9.0\\
EKC + PCA augmentation & 114 (0.381) & 0.522 & 0.969 & 0.079 & 0.693 (0.004) & 0.365 & 0.895 (0.015) & 0.760 & 0.948 & 1199 & 13.2\\
EKC + A-SPCA (Algorithm 2) & 110 (0.413) & 0.477 & 0.974 & 0.070 & 0.820 (0.004) & 0.379 & 0.922 (0.014) & 0.760 & 0.948 & 1194 & 13.2\\
EKC, $m=8+\hat s$ (rank-matched) & 131 (0.459) & 0.685 & 0.962 & 0.098 & 0.360 (0.006) & 0.354 & 0.667 (0.023) & 0.760 & 0.948 & 946 & 13.2\\
\midrule
EKC + A-SPCA + target contrasts & 105 (0.381) & 0.398 & 0.980 & 0.064 & 1.000 ($<$0.001) & 1.000 & 0.940 (0.012) & 0.940 & 0.948 & 1434 & 18.1\\
EKC, large basis (extra steps) & 60.0 (0.521) & 0.198 & 0.991 & 0.032 & 1.000 ($<$0.001) & 0.906 & 0.940 (0.012) & 0.940 & 0.948 & 614 & 257.5\\
EKC, $m=40$ & 102 (0.481) & 0.408 & 0.976 & 0.064 & 0.894 (0.009) & 0.475 & 0.907 (0.014) & 0.810 & 0.948 & 887 & 41.0\\
EKC, $m=40$ + A-SPCA & 97.0 (0.382) & 0.346 & 0.980 & 0.058 & 0.962 (0.003) & 0.525 & 0.938 (0.012) & 0.850 & 0.948 & 1023 & 42.8\\
\bottomrule\end{tabular}\end{adjustbox}
\end{table}
\begin{table}[htbp]
\centering\small
\caption{Study B, sensitivity to the number of probes $N$ at $d=2048$. $\hat s$ is the mean number of augmenting directions selected.}\label{S-tab:study-b-probes}
\begin{adjustbox}{max width=\textwidth}
\begin{tabular}{llrcccrr}\toprule
$N$ & Method & datasets & KL & Cluster variance ratio & Cluster coverage & $\hat s$ & Products\\\midrule
10 & EKC, $m=8$ (Algorithm 1) & 100 & 135 (0.391) & 0.296 & 0.615 & 0.000 & 489\\
 & EKC + PCA augmentation & 100 & 120 (0.403) & 0.542 & 0.830 & 3.52 & 713\\
 & EKC + A-SPCA (Algorithm 2) & 100 & 116 (0.424) & 0.664 & 0.880 & 3.52 & 708\\
 & EKC, $m=8+\hat s$ (rank-matched) & 100 & 132 (0.421) & 0.346 & 0.665 & 0.000 & 491\\
\addlinespace
20 & EKC, $m=8$ (Algorithm 1) & 100 & 135 (0.393) & 0.296 & 0.615 & 0.000 & 945\\
 & EKC + PCA augmentation & 100 & 114 (0.381) & 0.693 & 0.895 & 4.15 & 1199\\
 & EKC + A-SPCA (Algorithm 2) & 100 & 110 (0.413) & 0.820 & 0.922 & 4.15 & 1194\\
 & EKC, $m=8+\hat s$ (rank-matched) & 100 & 131 (0.459) & 0.360 & 0.667 & 0.000 & 946\\
\addlinespace
40 & EKC, $m=8$ (Algorithm 1) & 100 & 135 (0.393) & 0.296 & 0.615 & 0.000 & 1860\\
 & EKC + PCA augmentation & 100 & 110 (0.370) & 0.813 & 0.922 & 4.97 & 2151\\
 & EKC + A-SPCA (Algorithm 2) & 100 & 106 (0.405) & 0.909 & 0.935 & 4.97 & 2145\\
 & EKC, $m=8+\hat s$ (rank-matched) & 100 & 130 (0.439) & 0.383 & 0.688 & 0.000 & 1854\\
\bottomrule\end{tabular}\end{adjustbox}
\end{table}

\section{Further theory for Algorithms 1 and 2}\label{S-sec:moved-theory}
This section collects results that support Sections~\ref{sec:method} and~\ref{sec:estimation} of the main text; their proofs are in Sections~\ref{S-sec:proofs}--\ref{S-sec:newproofs}.

\subsection{The coupling vector as deflated inverse iteration}

\begin{proposition}\label{S-prop:inviter}
$u=Bq_{m+1}/\|Bq_{m+1}\|$. If $q_{m+1}^\top v_1\ne0$ and the largest eigenvalue $\lambda_1(B)$ of $B$ on $\range\Pp$ is simple with eigenvector
$v_1$ and the second is $\lambda_2(B)$, then
\[
\tan\angle(u,v_1)\le(\lambda_2(B)/\lambda_1(B))\tan\angle(q_{m+1},v_1).
\]
\end{proposition}

Lanczos can approximate both ends of the spectrum; the starting vector and spectral gaps determine which directions are resolved. Directions of large posterior variance can remain in the complement. In hierarchical models these are typically weakly identified contrasts, such as an intercept against the
mean of a random effect. Proposition~\ref{S-prop:inviter} shows that the single extra vector $u$ captures the dominant
such direction when it is well separated and the starting vector has nonzero overlap. The inequality does not imply exact recovery after a single step.

\subsection{Error control for Algorithm 1}

\begin{lemma}[Denominator]\label{S-lem:denominator}
$\delta=a_1/s_{11}\in[\lambda_{\min}/\lambda_{\max},1]$. In exact arithmetic the Gauss estimate satisfies $\hat a_j\le a_j$ $(j=1,2)$,
hence $\hat\delta\ge\delta\ge\kappa^{-1}$ and $0\le\hat c\le c_{\mathrm{SM}}\le\|B\|$. Moreover
$|\hat c-c_{\mathrm{SM}}|\le\gamma\kappa|\hat a_2-a_2|+\gamma^2\kappa^2a_2|\hat a_1-a_1|$.
\end{lemma}

In exact arithmetic the Gauss denominator is positive. Floating-point implementations must still check positivity, orthogonality and the validity of the supplied spectral bounds. Reading $s_{11}$ and $p_j$ directly from
$\Theta_{b,\gamma}$ avoids the $\delta^{-2}$ amplification that the Sherman--Morrison route would incur.

\begin{theorem}[End-to-end error]\label{S-thm:e2e}
Let $\kappa_S=\lambda_{\max}(\Sp)/\lambda_{\min}(\Sp)$ and $\rho_S=(\kappa_S^{1/2}+1)/(\kappa_S^{1/2}-1)$, and define
$\kappa_\perp,\rho_\perp$ analogously for $\Tp$. For nondegenerate spectral intervals choose $1<\bar\rho_S<\rho_S$ and $1<\bar\rho_\perp<\rho_\perp$. Constants below may depend on these interior ellipse parameters. For Rademacher trace probes, exact arithmetic, and nonzero boundary iterates,
\begin{align}
\|\widehat\Sigma-\Sigma_m\|_2&\le2|\hat\omega-\omega_m|+\|\hat G-G\|_2+2\|G-\omega_mI\|_2\|\hat u-u\|_2,
\label{S-eq:e2e}\\
\|\hat u-u\|_2&\le4\kappa_S^{1/2}\rho_S^{-l_b},\qquad \|\hat G-G\|_2\le C_G\,\bar\rho_S^{-2l_b},\nonumber\\
|\hat\omega-\omega_m|&\le\frac{|\hat t-t_\perp|+|\hat c-c_{\mathrm{SM}}|+|\hat\sigma_u-\sigma_u|}{d-k},\nonumber\\
\{\E(\hat t-t_\perp)^2\}^{1/2}&\le\Big(\frac{2}{N}\Big)^{1/2}\|\Tp^{-1}\|_F+C_\perp\bar\rho_\perp^{-2l}\,d,\nonumber
\end{align}
where $t_\perp=\tr\Tp^{-1}$, and $C_G,C_\perp$ depend only on the spectra of $\Sp$, $\Tp$ and on $\beta_m\|t\|$.
These are fixed-operator bounds, with constants that need not be uniform in $d$. Consequently $\widehat\Sigma\to\Sigma_m$ in probability as $\min(l_b,l,N)\to\infty$, and
$\widehat\Sigma-A^{-1}=(\Sigma_m-A^{-1})+O_p(\rho_S^{-l_b}+\bar\rho_\perp^{-2l}+N^{-1/2})$.
\end{theorem}

\begin{proposition}[Certified safeguard]\label{S-prop:safeguard}
$\omega_m$ is the mean of the eigenvalues of the compression of $A^{-1}$ to $\range(V)^\perp$, so
$\omega_m\in[\lambda_{\max}^{-1},\lambda_{\min}^{-1}]$. For certified bounds, the projection
$\Pi_{[\lambda_{hi}^{-1},\lambda_{lo}^{-1}]}$ satisfies $|\Pi(\hat\omega)-\omega_m|\le|\hat\omega-\omega_m|$ and
guarantees $\hat\omega>0$. Likewise, projecting $\hat G$ onto $\{X\succeq\lambda_{hi}^{-1}I\}$ does not increase
$\|\hat G-G\|_F$. Gauss and Gauss--Radau rules with node $\lambda_{lo}$ bracket the inverse-power quadratic forms. This does not automatically bracket ratios of moments or the complete covariance error. The implementation uses spectral clipping and, at no extra cost, returns the Gauss--Radau bracket of the remainder trace (Proposition~\ref{S-prop:radau}).
\end{proposition}

Certified bounds are cheap in our applications: $\lambda_{lo}=\lambda_{\min}(Q)$ (or $1$ after prior whitening) and
$\lambda_{hi}$ by Gershgorin's theorem for explicit sparse $A$.

\subsection{Residual trace with inexact solves}
\begin{proposition}[Conditional residual trace with inexact solves]\label{S-prop:fresh}
Let $V$ be any random orthonormal basis constructed without using the $N$ independent standard Gaussian or Rademacher probes $\xi_i$, let $R=I-VV^\top$, $r=d-\dim V>0$, $D=RA^{-1}R$ and $z_i=R\xi_i$. If $A\succeq aI$ and numerical solves $\hat x_i$ have residuals $e_i=z_i-A\hat x_i$, then
\[
\left|\frac{1}{Nr}\sum_i z_i^\top\hat x_i-\frac{\tr D}{r}\right|
\le\left|\frac{1}{Nr}\sum_i\xi_i^\top D\xi_i-\frac{\tr D}{r}\right|
+\frac{1}{Nra}\sum_i\|z_i\|\|e_i\|.
\]
Conditional on $V$, the stochastic term before absolute values has mean zero and variance at most $2\tr(D^2)/(Nr^2)$. Spectral clipping to an interval containing $\tr(D)/r$ cannot increase absolute error.
\end{proposition}
This bound covers a learned subspace without requiring consistency of its directions, provided the final probes are independent. It does not remove errors in the separately computed compressed coefficient matrix. Independence between the augmenting directions and the trace probes is, however, unnecessary for the remainder of Algorithm~2.

\subsection{Nested exact compressions}
\begin{proposition}[Nested exact compressions]\label{S-prop:nested}
For a fixed $C\succ0$ and orthonormal basis $V$ of rank strictly less than $d$, the covariance $V(V^\top CV)V^\top+\omega(I-P_V)$, with $\omega=\tr\{(I-P_V)C\}/(d-\dim V)$, minimizes both Frobenius error and $\KL\{N(0,C)\|N(0,S)\}$ over $S=VHV^\top+w(I-P_V)$, $H\succ0,w>0$. Enlarging the basis cannot increase either optimum. This statement concerns exact compressions; stochastic and solve errors can reverse the empirical ordering.
\end{proposition}

\subsection{A certified diagnostic for unresolved variance}\label{S-sec:radau}
Theorem~\ref{S-thm:hd} assumes exact quadrature, and Theorem~\ref{S-thm:e2e} bounds the quadrature error by constants that are not computable. The dangerous error is one-sided: Gauss quadrature underestimates inverse moments (Lemma~\ref{S-lem:denominator}), and most strongly for unresolved small eigenvalues of the complement, which are the large-variance directions a subspace method misses. The certified floor turns this into a computable bracket.

\begin{proposition}[Gauss--Radau bracket]\label{S-prop:radau}
Condition on the basis. Let $\lambda_{lo}\le\lambda_{\min}(A)$ and, for probe $i$, let $\tau_i$ be the $l$-point Gauss and $\tau_i^R$ the $(l+1)$-point Gauss--Radau estimate with prescribed node $\lambda_{lo}$ of $z_i^\top C_qz_i$, where $C_q=\Qp\Tp^{-1}\Qp^\top$, or $C_q=B$ for Schur-complement probes. In exact arithmetic $\tau_i\le z_i^\top C_qz_i\le\tau_i^R$ for every $i$. Hence $\E\hat t\le\tr C_q\le\E\hat t_R$ for $\hat t_R=N^{-1}\sum_i\tau_i^R$. Holding boundary terms fixed, let $\omega_{\rm bd}=\{\tr C_q+\hat c-\hat\sigma_u\}/(d-k)$, with $\hat c=0$ for Schur probes. The trace-quadrature component of bias satisfies
\[
-\frac{\E(\hat t_R-\hat t)}{d-k}\le\E\hat\omega_{\rm raw}-\omega_{\rm bd}\le0.
\]
This does not bound boundary bias relative to $\omega_m$, sampling error, or the bias after clipping. The relative sampled gap $\hat g=(\hat t_R-\hat t)/\hat t$ is defined when $\hat t>0$ and requires no additional products.
\end{proposition}

For the realized probes, $\hat t_R-\hat t$ bounds the discrepancy between their Gauss average and their exact quadratic-form average. It is not a confidence interval for the population trace. A small relative gap addresses only this quadrature component. A large gap can reflect a loose spectral floor, and does not prove that the actual error is large. Neither gap size alone certifies the estimated covariance, the plug-in KL, or response-subspace recovery; the latter also depends on the scale factor in Theorem~\ref{S-thm:inexact}. A cutoff such as $0.05$ is a heuristic diagnostic, not a universal acceptance threshold or a validated geometry-selection rule.

\subsection{Probe law}
\begin{remark}[Probe law]\label{S-rem:probelaw}
Gaussianity is not intrinsic to the problem: the probes are chosen by the analyst, and Rademacher probes are the usual default for trace estimation because they have smaller variance. Theorem~\ref{thm:spikes}(a), (b) and (d) need only independent entries with bounded fourth moment, because the proofs use the probes only through the moments of $D_0\Xi$ and through $V_s^\top\Xi$ (Sections~\ref{S-sec:spikeproofs}--\ref{S-sec:newproofs}): when $N\to\infty$, $V_s^\top\Xi\Xi^\top V_s/N\to I_s$ by the law of large numbers, and for fixed $N$ part~(a) uses the delocalisation hypothesis stated there, under which Lindeberg's theorem makes $V_s^\top\Xi$ asymptotically Gaussian. The probe law does change limiting variances (Corollary~\ref{S-cor:clt}) and, for fixed $N$, limiting distributions (Theorem~\ref{thm:nr}(b)).
\end{remark}

\subsection{Asymptotic normality and rates}
\begin{corollary}[Asymptotic normality]\label{S-cor:clt}
Let $N\to\infty$ and $j\le s$, with $M_j=\Var\{(v_j^\top\xi)^2\}$ and $\liminf M_j>0$. Let Assumptions~\ref{ass:probes} and~\ref{ass:spikes} hold, and assume either (a) the probes are Gaussian and Assumption~\ref{ass:sparse}(i) holds; or (b) Assumption~\ref{ass:strength}(b) holds, $N^{1/2}\nu_4^{1/2}/\vartheta_s^2\to0$, and $\sup_d\E|v_j^\top\xi|^{4+\delta}<\infty$ for some $\delta>0$. Then
\[
\Big(\frac{N}{M_j}\Big)^{1/2}\Big(\frac{\tilde\lambda_j}{\vartheta_j^2}-1\Big)\Rightarrow N(0,1),\qquad M_j=2+(\mu_4-3)\|v_j\|_4^4,
\]
\end{corollary}

Here $\mu_4=\E\xi_{11}^4$, so $M_j=2$ for Gaussian probes and $M_j=2-2\|v_j\|_4^4$ for Rademacher probes. Case (a) follows from Proposition~1 of \citet{yata2025automatic}, through Lemma~\ref{S-lem:embed} with $n=N+1$; it needs only the strongly spiked condition for $D^2$. Case (b) is proved directly in Section~\ref{S-sec:newproofs} and covers Rademacher probes. Its moment condition holds whenever $\sup_d\E|\xi_{11}|^{4+\delta}<\infty$, by Rosenthal's inequality, and in particular for Gaussian and Rademacher probes. It ensures that $\{(v_j^\top\xi)^4\}_{d\ge1}$ is uniformly integrable, which is all that the proof uses (Lemma~\ref{S-lem:ui}). Case~(b) therefore holds under uniform integrability alone; this covers any entry law that does not depend on $d$ and has a finite fourth moment, and every probe law satisfying Assumption~\ref{ass:probes} when $\|v_j\|_\infty\to0$. A uniform bound on $M_j$ alone is not sufficient when the probe law may change with $d$ (Section~\ref{S-sec:newproofs}). Its spike condition $N^{1/2}\nu_4^{1/2}/\vartheta_s^2\to0$ is stronger than in case (a), and Theorem~4.2 and Remark~8 of \citet{yata2013pca} suggest that it can be weakened for the centred estimator. For Gaussian probes the corollary reads $\sqrt N(\tilde\lambda_j/\vartheta_j^2-1)\Rightarrow N(0,2)$. The conventional estimator has the same limit only when its bias is negligible, that is when $N\psi_j^2\to0$ \citep[Theorem~3.2]{yata2013pca}. Sparse spikes and Rademacher probes give $M_j<2$, so Gaussian-based intervals for $\vartheta_j^2$ are conservative. For Rademacher probes the plug-in $\hat M_j=2-2\|\tilde h_j^\ast/\|\tilde h_j^\ast\|\|_4^4$ uses the A-SPCA direction; it is a heuristic, because A-SPCA consistency is proved only for Gaussian probes, but it performs well in Section~\ref{sec:sim-a}.

With bulk eigenvalues bounded above and below by positive constants, $\nu_2\asymp d$ and $\nu_4\asymp d$. For $\vartheta_j\asymp d^{\alpha}$, Theorem~\ref{thm:spikes}(a) recovers
the spike subspace with fixed $N$ when $\alpha>1/2$ and with $N\gg d^{1-2\alpha}$ probes when $1/4<\alpha\le1/2$, and
for $1/4<\alpha<1/2$ part (b) gives squared cosine $1/(1+\psi_j)$ when $N\to\infty$ under its eigenvalue-ratio condition, so conventional directions are lost when $Nd^{2\alpha-1}$ stays bounded; part (c) gives the random fixed-$N$ limit for one spike and Gaussian probes; and part (d) shows that they are lost for $\alpha<1/4$ when $N=o(d^{1/2})$. Theorem~\ref{thm:nr} recovers the spike eigenvalues by
noise reduction for every $\alpha>1/4$, strictly above the threshold at which $D^2$ becomes strongly spiked, whereas the conventional
estimates need $N\gg d^{1-2\alpha}$. At the boundary $\alpha=1/4$, Proposition~\ref{prop:aspca} and Corollary~\ref{S-cor:clt}(a) still apply to sparse spikes with $\vartheta_j^2\ge c\,d^{1/2}$ when $\log d/N\to0$.

\subsection{Inexact responses}
The responses are computed by conjugate gradients, either on $A$ with right-hand side $z_i=P\xi_i$ followed by projection (the route used in our implementation), or on the Schur complement $K=(Z_\perp^\top A^{-1}Z_\perp)^{-1}$ of the basis, lifted back by $Z_\perp$, where $Z_\perp$ has orthonormal columns spanning $\range P$. For $V=Q_m$, $K=S_\perp$; for a general basis, $K$ can be applied with one product with $A$ and $O(dk)$ work using $AV$. Both routes have the same certified error.

\begin{theorem}[Inexact responses]\label{S-thm:inexact}
Let $\Xi=[\xi_1,\ldots,\xi_N]$ and $z_i=P\xi_i$. In exact arithmetic, let $\hat r_i$ be either (i) $P\hat x_i$, where $\hat x_i$ is the $l$-step CG iterate for $Ax=z_i$ from the zero start, or (ii) the lifted $l$-step CG iterate for $Ky=Z_\perp^\top z_i$. Let $\tau_i\le\tau_i^R$ be the corresponding Gauss and Gauss--Radau values of $\xi_i^\top D\xi_i$ with node $\lambda_{lo}\le\lambda_{\min}(A)$, and $e_i=\hat r_i-D\xi_i$.
Then $\|e_i\|^2\le\lambda_{lo}^{-1}(\tau_i^R-\tau_i)$, so $\sum_i\|e_i\|^2\le\lambda_{lo}^{-1}N\hat g\,\hat t$. The
conclusions of Theorem~\ref{thm:spikes}(a) hold for the computed responses if, in addition,
$\hat g\,\hat t/(\lambda_{lo}\vartheta_s^2)\to0$ in probability; more precisely, on the event $\|D_0\Xi\|_2+(\lambda_{lo}^{-1}N\hat g\hat t)^{1/2}\le\vartheta_s\sigma_s(V_s^\top\Xi)/2$,
\[
\|\sin\Theta_{\mathrm{comp}}\|_2\le\frac{2\{\|D_0\Xi\|_2+(\lambda_{lo}^{-1}N\hat g\hat t)^{1/2}\}}{\vartheta_s\,\sigma_s(V_s^\top\Xi)}.
\]
\end{theorem}

In route (i) the Gauss values $\tau_i=z_i^\top\hat x_i$ are exactly the quadratic forms used for the remainder trace, and the Gauss--Radau values follow from the CG coefficients, so the certificate costs no products. It bounds the numerical response error relative to the spike strength and the smallest singular value of the spike coordinates. The same certificate controls the computed eigenvalues. Weyl's inequality for singular values and the Davis--Kahan theorem bound the change in the eigenvalues, noise-reduced eigenvalues and dual eigenvectors by $\|\hat R-R\|_2$ and $\|\hat R-R\|_F$, where $R=D\Xi$ and $\hat R=[\hat r_1,\ldots,\hat r_N]$, with $\|\hat R-R\|_F^2\le\lambda_{lo}^{-1}N\hat g\hat t$. Hence Theorem~\ref{thm:nr}(a) holds for computed responses if $\hat g\hat t\{1+\psi_s+\vartheta_1^2/(N^2\vartheta_s^2)\}/(\lambda_{lo}\vartheta_s^2)\to0$ (Proposition~\ref{S-prop:inexact-nr} and Corollary~\ref{S-cor:inexact-nr} of the Supplement).

\subsection{Cost of Algorithm 2}
\begin{remark}[Cost]\label{S-rem:cost}
Algorithm~2 uses $m+l_b+\sum_{i\le N}c_i+(\hat s+1)\bar c$ products with $A$, where $c_i$ and $\bar c$ are conjugate gradient iteration counts. For relative residual tolerance $\epsilon$, each count is at most $\lceil\frac12\kappa^{1/2}\log(2\kappa^{1/2}/\epsilon)\rceil$ \citep{saad2003}, and in a well-chosen geometry $\kappa$ is that of the preconditioned operator. Storage is $O\{d(m+l_b+N+\hat s)\}$. For fixed iteration counts the product count has no explicit factor of $d$, whereas storage grows linearly in $d$. Each sparse product costs $O(\mathrm{nnz}(A))$; reorthogonalization, geometry application and response analysis add dimension-dependent arithmetic.
\end{remark}

\subsection{Remarks on Sections~\ref{sec:intro} and~\ref{sec:estimation}}
\paragraph{Krylov-based methods closest to this paper.}
\begin{table}[htbp]\centering\footnotesize\setlength{\tabcolsep}{3pt}
\caption{Krylov-based methods closest to this paper. ``Full rank'' means that every contrast receives a positive variance; ``probe responses'' means that the random vectors used for trace or log-determinant estimation are reused as data.}\label{S-tab:related}
\begin{adjustbox}{max width=\textwidth}
\begin{tabular}{>{\raggedright\arraybackslash}p{.17\textwidth}>{\raggedright\arraybackslash}p{.17\textwidth}>{\raggedright\arraybackslash}p{.16\textwidth}>{\raggedright\arraybackslash}p{.1\textwidth}>{\raggedright\arraybackslash}p{.22\textwidth}>{\raggedright\arraybackslash}p{.16\textwidth}}\toprule
Work & Target & Remainder outside the Krylov space & Probe responses & Theory & Largest real data\\\midrule
\citet{schneider2001krylov,schneider2003krylov} & error variances, low-rank covariance, samples & prior covariance ($\omega=1$); conservative & -- & convergence of variances under eigenvalue decay & $d=320{,}400$ (sea-surface temperature)\\
\citet{spantini2015optimal} & optimal low-rank prior update & prior ($\omega=1$) & -- & optimality over low-rank updates & --\\
\citet{liu2022large} & Gaussian log-likelihood & not applicable & trace only & MLE consistency, iterations $\asymp\log N$ & $5\times10^6$ LiDAR heights\\
\citet{lu2026optimal} & regression shrinkage filter & not applicable & -- & oracle risk, proportional asymptotics & single-cell, neural recordings\\
Randomized Nystr\"om; stochastic diagonal & low-rank $A^{-1}$; $\operatorname{diag}(A^{-1})$ & none; none & trace only & spectral-norm and variance bounds & --\\
This paper & full-rank posterior covariance & trace-matched, geometry-adapted & reused (covariance $D^2$) & sharp PCA transition, A-SPCA recovery, CLT, exact KL decomposition and bound & $d=50{,}241$ (county syphilis surveillance); networks to $10^6$\\
\bottomrule\end{tabular}\end{adjustbox}\end{table}

\paragraph{Fixed-$N$ consistency of the remainder level.}
In high dimension the random quadratic forms that drive $\hat t$ concentrate, exactly as squared norms of HDLSS
observations do \citep{hall2005geometric,yata2012effective}. Let $\eta_d=\tr(B^2)/\tr(B)^2$, and note that
$(d-m)\eta_d-1$ is the squared coefficient of variation of the eigenvalues of $B$. By Theorem~\ref{thm:compression}(d)
and Corollary~\ref{S-cor:frob} of the Supplement, this quantity is also the squared Frobenius error divided by the squared norm of the isotropic surrogate (not divided by $\|B\|_F^2$)
before the correction for $u$ and $c$.

\begin{theorem}[Fixed-$N$ consistency]\label{S-thm:hd}
Condition on a fixed or independently constructed Lanczos basis. Let $N\ge1$ be fixed, the fresh probes independent Rademacher or Gaussian, and the P-SLQ trace quadrature exact. Assume $d-m>1$ and $\eta_d<1$. Boundary moments may be finite-depth Gauss values and clipping must use certified bounds. Then for every
$\varepsilon>0$,
\[
\Pr\Big\{\Big|\frac{\hat\omega}{\omega_m}-1\Big|>\frac{\varepsilon+2\eta_d^{1/2}}{1-\eta_d^{1/2}}\Big\}\le\frac{2\eta_d}{N\varepsilon^2}.
\]
Hence, along any sequence with $d-m\to\infty$ and $\eta_d\to0$, $\hat\omega/\omega_m\to1$ in probability for fixed $N$.
\end{theorem}

The condition $\eta_d\to0$ is the price of a fixed probe count, not of the estimator. Write $\hat t_N=N^{-1}\sum_i\xi_i^\top B\xi_i$ for the stochastic term.

\begin{corollary}[Growing and fixed probe counts]\label{S-cor:hd-n}
For independent Gaussian or Rademacher probes, $\E(\hat t_N/\tr B-1)^2\le2\eta_d/N\le2/N$. Hence $\hat t_N/\tr B\to1$ in probability whenever $N\to\infty$, with no condition on $\eta_d$. Conversely, for Gaussian probes and fixed $N$, if $\limsup\eta_d>0$ then $\hat t_N/\tr B$ does not converge in probability to one. Thus, for fixed $N$ and Gaussian probes, $\eta_d\to0$ is necessary and sufficient for relative consistency of the stochastic trace term.
\end{corollary}

The necessity statement is specific to rotation-invariant probes: for a diagonal $B$, Rademacher probes have zero variance (Section~\ref{S-sec:newproofs}).

\paragraph{Remarks on Theorem~\ref{thm:spikes}.}
Part~(b) is the response analogue of the geometric representation of \citet{yata2012effective} and \citet[Section~3]{yata2013pca}: the spectral decomposition $V_s^\top D_0=0$ makes the spike and noise parts of $Y$ exactly orthogonal, $Y^\top Y=Z^\top\Lambda_s^2Z+E^\top E$ (Section~\ref{S-sec:spikeproofs}), and the proof reduces to a perturbation argument in $\R^N$. This spectral orthogonality is standard in PCA; the contribution here is its use for probe-response covariance approximation. The theorem gives a sharp transition rather than sufficient conditions only. Under the stated eigenvalue conditions, the noise-to-spike ratio $\psi_s$ alone decides whether conventional PCA directions are consistent, and the limiting squared cosine is $1/(1+\psi_j)$. The ratio $\tilde\lambda_j/\hat\lambda_j$ estimates it from the probes without additional inverse actions, so Algorithm~2 can report how far each conventional direction can be trusted. Equivalently, the noise-reduced scaled direction $\tilde h_j=Y\hat u_j/(N\tilde\lambda_j)^{1/2}$ satisfies $\|\tilde h_j\|^2/(1+\psi_j)=\hat\lambda_j/\{\tilde\lambda_j(1+\psi_j)\}\to1$ and $v_j^\top\tilde h_j\to1$ up to sign: it is $v_j$ plus a noise vector of squared norm about $\psi_j$. Thresholding removes that noise when $v_j$ is sparse, which is the mechanism of A-SPCA below. Part~(c) shows that with a fixed number of probes the limit is random unless $\psi_1\to0$ or $\psi_1\to\infty$. Part~(d) covers spikes below the scale $\nu_4^{1/2}$ that part~(b) requires.

\paragraph{Delocalisation in Theorem~\ref{thm:spikes}(a).}
In part~(a), delocalisation is a hypothesis rather than a consequence of the other assumptions, and it is needed only for fixed $N$ and non-Gaussian probes. The proof requires the $s\times N$ matrix $V_s^\top\Xi$ to have full row rank with probability tending to one, uniformly in $d$. This holds by the law of large numbers when $N\to\infty$, exactly for Gaussian probes, and under delocalisation because Lindeberg's theorem then makes $V_s^\top\Xi$ asymptotically a Gaussian matrix. Some condition of this kind is necessary. For Rademacher probes with $N=s=2$, $v_1=e_1$ and $v_2=e_2$, the matrix $V_s^\top\Xi$ consists of four independent signs and is singular with probability $1/2$ for every $d$; on that event the second estimated direction is asymptotically orthogonal to $\range V_s$, so $\|\sin\Theta\|_2\to1$ (Section~\ref{S-sec:nongauss}). Part of~(b) also follows from the results of \citet{yata2013pca} on conventional sample eigenvectors, applied to $\Sigma=D^2$. In this setting their conditions (B-i) and (C-iii) are equivalent to Assumptions~\ref{ass:strength}(a) and~(b), respectively, and by their Remark~5, (B-i) implies their condition (C-i) under Assumption~\ref{ass:probes}. Their Theorem~3.1 and Corollary~7.1 then give the first two limits in~(b). The third limit, and with it the equivalence, also requires $v_s^\top\hat h_j=o_p(1)$ for $j<s$, which is not established there. The proof in Section~\ref{S-sec:spikeproofs} covers all three limits, is self-contained, holds for every probe law that satisfies Assumption~\ref{ass:probes}, and is uniform in $\psi_j$. For part~(c), \citet[Lemma~3.1]{ishii2016asymptotic} gives a related unknown-mean result; our known-mean Gaussian-probe setting is different. For part~(d), Corollary~7.1 and Remark~12 of \citet{yata2013pca} give a related one-direction inconsistency result. We retain the self-contained proof of the full subspace assertion.

\paragraph{Eigenvalues with a fixed number of probes.}
Under (b) neither eigenvalue estimator is relatively consistent for fixed $N$, although noise reduction removes the bias $\nu_2/N$ without any condition on $\nu_2/\vartheta_1^2$. This is not an impossibility theorem for estimators using the known probe vectors: for a rank-one operator, the probe--response pairs identify its scale exactly. For other probe laws the fixed-$N$ limit is the law of $\|\Xi^\top v_1\|^2$; for Rademacher probes and $v_1=e_1$ it is degenerate at $N$, so the $\chi^2_N$ obstruction is a property of rotation-invariant probes rather than of the problem. Part~(a) is proved directly in Section~\ref{S-sec:spikeproofs} for every probe law in the theorem; for centred data it is also Corollary~3.1 and Remark~8 of \citet{yata2013pca}, applied to $\Sigma=D^2$ with $\tr(\Sigma_{(2)}^2)=\nu_4$.

\paragraph{Remarks on Theorem~\ref{thm:kl}.}
The angle term is quadratic in the sine distances without a restriction on the largest angle. The coupling penalty is exact as a determinant discrepancy, but is an upper-bound contribution rather than a necessary error at $\hat H=V_s$. Indeed the subspace excess can be negative: the leading eigenspace of $D$ need not minimize KL over all augmentation spaces. For the exact extended basis $V=[Q_m,u]$, Theorem~\ref{thm:compression}(d) gives $PCV=ce_k^\top$. Hence, with $g_u=e_k^\top G_V^{-1}e_k$,
\[
 \Gamma_V=-\log(1-g_u\|\Lambda_s^{-1/2}V_s^\top c\|^2).
\]
If $g_u\|c\|^2<\vartheta_s$, this is at most $-\log(1-g_u\|c\|^2/\vartheta_s)$. The formula uses the exact basis and exact moments through $p_4$; finite-depth quadrature and estimated spike eigenvalues give a diagnostic, not a certificate, unless rigorous error bounds are supplied. A safe, possibly loose bound uses $\Gamma_V\le s\log(\lambda_{hi}/\lambda_{lo})$, or rank one instead of $s$ for the exact extended basis. For an approximate basis the general formula remains valid, but rank one is not guaranteed.

The remainder term is $O_p[\bar\varrho^2\{1+\mathrm{CV}^2(D)\}/N]$ if $\bar\varrho$ stays bounded and $N\to\infty$. The trace condition of Theorem~\ref{thm:main} says only that the bulk keeps a nonvanishing share of the residual trace, so that $\bar\varrho=\tr D/\tr D_0$ stays bounded. It is implied by $\limsup s\vartheta_1/\tr D<1$, because $\tr D_0=\tr D-\sum_{j\le s}\vartheta_j\ge\tr D-s\vartheta_1$, but not conversely. Without it the same rate holds provided $\bar\varrho^{\,2}\eta_D/N\to0$. This has no explicit dimension factor, but the spectral coefficient of variation may grow with dimension. A-SPCA yields the squared-angle rate of Proposition~\ref{prop:aspca}; for conventional directions, under the hypotheses of Theorem~\ref{thm:spikes}(b), $\sum_i\sin^2\theta_i\ge\psi_s/(1+\psi_s)+o_p(1)$, so the angle term does not vanish unless $\psi_s\to0$. Neither a nonvanishing angle nor an upper bound implies a lower bound on the actual KL excess.

\paragraph{Remarks on Theorem~\ref{thm:main}.}
The bound separates coupling, subspace, remainder and coefficient contributions. Vanishing of the upper bound requires each displayed contribution to tend to zero; no dimension-uniform KL consistency follows from $N\to\infty$ alone. For exact supports, $\zeta_j=0$, the angle contribution is $O_p\{\vartheta_1/(N\omega_{V_\star})\}$. Theorem~\ref{thm:main} assumes exact responses and exact subtracted trace, and does not establish rank-selection consistency. For a finite-solve implementation, writing $a_N$ for the error in the mean quadratic form and $b_N$ for the error in the subtracted trace, the remainder relative error becomes $y=(\hat t_N-\tr D+a_N-b_N)/\{(d-k_+)\omega_{V_+}\}$. Theorem~\ref{thm:kl}'s scalar inequality and certified clipping still apply; rates need separate controls of both errors and of sparse thresholding. Theorem~\ref{S-thm:inexact} controls the conventional response directions, and Corollary~\ref{S-cor:inexact-nr} the noise-reduced eigenvalues and the scaled directions that A-SPCA thresholds; the stability of the thresholding step itself under inexact responses is not yet covered. The implementation of Study~B departs from the setting of Theorem~\ref{thm:main} in three ways: Rademacher probes, conjugate gradients with relative tolerance $10^{-6}$, and the heuristic rank rule. Corollaries~\ref{S-cor:rank} and~\ref{S-cor:inexact-nr} and Theorem~\ref{S-thm:inexact} cover part of this gap, but not A-SPCA with Rademacher probes or the stability of its thresholding step. The accuracy of that implementation is therefore an empirical finding, not a consequence of the theorem.

\paragraph{Spectral questions and probe responses.} The trace ratio $\eta_d$, the strongly spiked (SSE) ratio $r_B=\lambda_1(B)^2/\tr(B^2)$ of \citet{aoshima2018two} and the spikedness of the squared spectrum $B^2$ answer different questions, and Section~\ref{S-sec:spectral} of the Supplement gives counterexamples separating them. In particular, with exact solves the probe responses $r_i=B\xi_i$ have covariance $B^2$, and squaring sharpens spikes: for $\vartheta\asymp d^\alpha$ with bounded bulk, the strongly spiked transition is at $\alpha=1/2$ for $B$ and at $\alpha=1/4$ for $B^2$. Section~\ref{sec:spike-theory} turns this observation into recovery theorems.

\paragraph{Proof of Proposition~\ref{prop:reuse} and its relative error.} The proof is one line: $\hat H\perp V$ gives $\tr\{(I-P_{V_+})A^{-1}\}=\tr D-\tr(\hat H^\top A^{-1}\hat H)$, so the only random error is that of $\hat t_N$ for the fixed operator $D$. Relative to $\omega_{V_+}$, the error is $|\hat t_N/\tr D-1|\cdot\tr D/\{\tr D-\tr(\hat H^\top D\hat H)\}$, which inherits Theorem~\ref{S-thm:hd} and Corollary~\ref{S-cor:hd-n} when the captured variance is a vanishing fraction of $\tr D$.
\section{Further results for the simulations and applications}\label{S-sec:moved-apps}
\subsection{Study B: one dataset as maps}\label{S-sec:studyb-maps}
\begin{figure}[htbp]\centering\includegraphics[width=\textwidth]{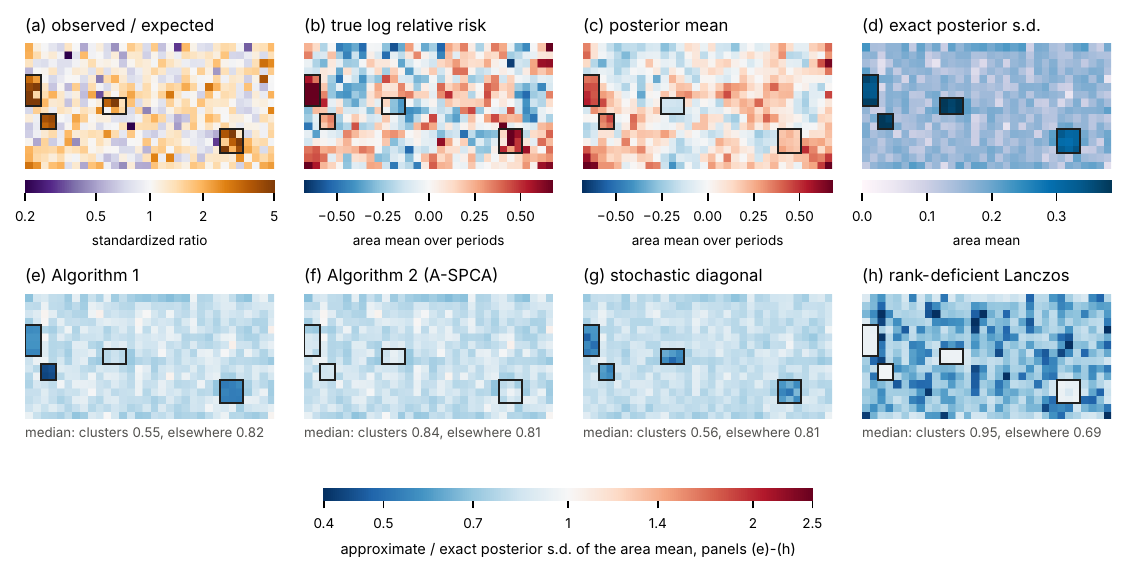}
\caption{Study B, one dataset on the $32\times16$ map ($d=4096$); black rectangles mark the four under-surveilled clusters. (a) Observed over expected counts, summed over the eight periods. (b) True and (c) posterior mean log relative risk, averaged over periods. (d) Exact posterior standard deviation of each area's mean log relative risk. (e)--(h) Approximate over exact standard deviation of the same quantity; blue is too narrow, white is exact. Algorithms~1 and~2 use the same probes; stochastic diagonal estimation and the rank-deficient Lanczos covariance receive the products of Algorithm~2. Medians are over the 27 cluster areas and the 485 other areas.}\label{S-fig:studyb-maps}\end{figure}

Figure~\ref{S-fig:studyb-maps} shows one dataset at $d=4096$ as maps. The clusters are where the posterior is least certain (panel d), and where the posterior mean has shrunk furthest from the truth (panels b and c). They are also where the base estimator fails: in panel (e) the cluster areas are dark, with a median standard-deviation ratio of 0.55 against 0.82 elsewhere, so a 95\% interval there has the width of a 72\% interval. A-SPCA augmentation, computed from the same probes, removes the contrast between the clusters and the rest of the map (0.84 against 0.81; panel f). Stochastic diagonal estimation has the same pattern as the base estimator (0.56 inside the clusters), because the variance of an area mean depends on covariances between periods that a diagonal cannot carry. The rank-deficient Lanczos covariance is accurate inside the clusters, which its Krylov space resolves, but understates variance unevenly across the rest of the map (median 0.69, panel h). The common ratio of about 0.81 outside the clusters is the within-area temporal correlation that no isotropic or diagonal remainder represents; it affects all four methods equally, and appending the contrasts of interest to the basis removes it (the fifth finding of Section~\ref{sec:sim-b}).

\subsection{Weekly US syphilis: maps of the fit and calibration}\label{S-sec:us-maps}
\begin{figure}[htbp]\centering\includegraphics[width=\textwidth]{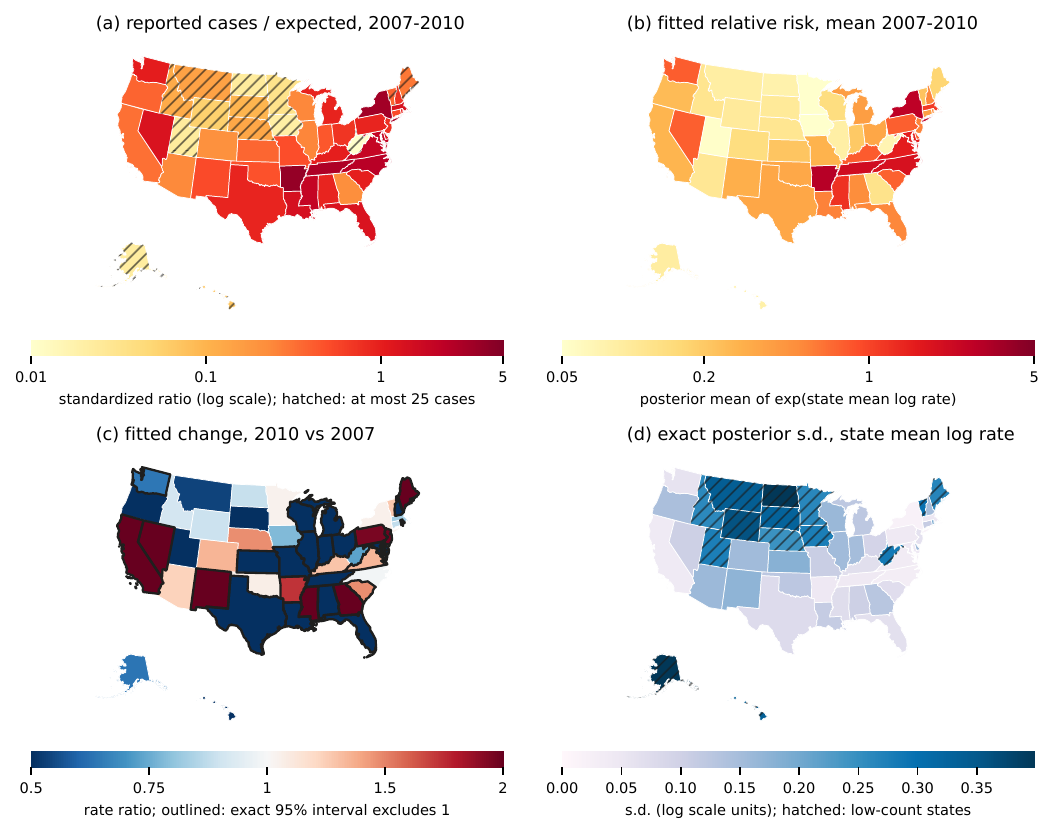}
\caption{Weekly primary and secondary syphilis, 50 states and DC, 2007--2010: data and exact Laplace fit ($d=10{,}660$). (a) Reported over expected cases; hatched states reported at most 25 cases. (b) Posterior mean relative risk, $\exp$ of the state's mean weekly log rate. (c) Posterior mean rate ratio, 2010 against 2007; outlined states have an exact 95\% interval that excludes one. (d) Exact posterior standard deviation of each state's mean log rate. Alaska and Hawaii are drawn as insets, not to scale.}\label{S-fig:us-fit}\end{figure}

\paragraph{The fitted model as maps.} Figure~\ref{S-fig:us-fit} shows the data and the exact Laplace fit that every approximation in this section targets. Fourteen states, mostly in the northern Plains and the Mountain West, reported at most 25 cases in four years (hatched). The model borrows strength across neighbours and weeks, so their fitted relative risks (panel b) are smoothed toward their neighbours, and their posterior standard deviations are about three times those of the other states (median 0.29 against 0.10 on the log scale; panel d). Twenty-eight states have a 2010-to-2007 rate ratio whose exact 95\% interval excludes one: twelve increases, including California, Georgia and Pennsylvania, and sixteen decreases, including Texas, Florida and Illinois (panel c). Provisional weekly reports are incomplete and uneven across states; in these data California reports fewer cases than New York, for example. The maps therefore describe the reported series, not incidence, and serve here as a realistic target for covariance approximation. The low-count states are where an approximation is most likely to misstate uncertainty and where the uncertainty matters most.

\begin{figure}[htbp]\centering\includegraphics[width=\textwidth]{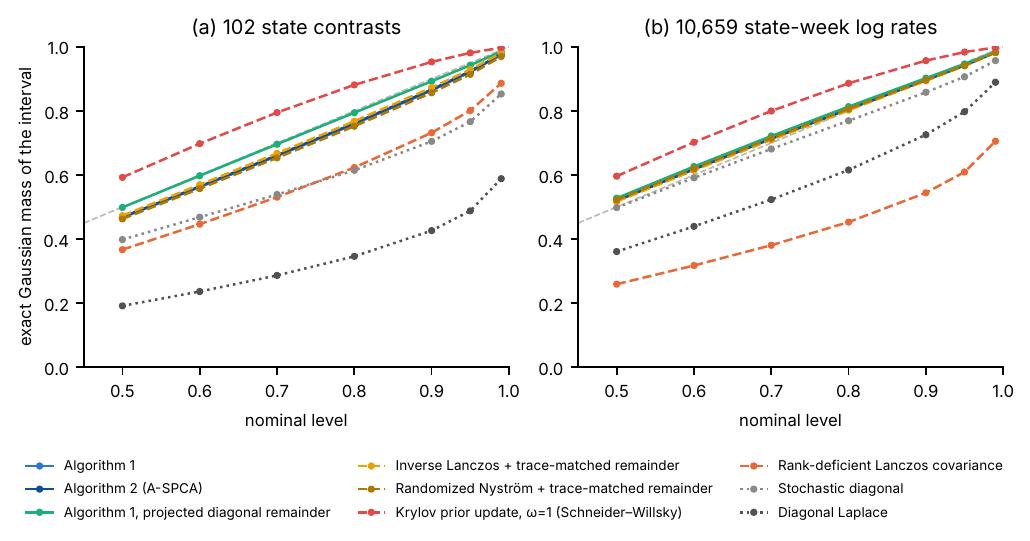}
\caption{Weekly US syphilis: exact Gaussian mass of approximate intervals against their nominal level, averaged over (a) 102 state contrasts and (b) 10{,}659 state-week log rates, means over 5 probe seeds at a common product budget. Solid: proposed estimators; dashed: other subspace methods; dotted: diagonal methods. The grey line is perfect calibration.}\label{S-fig:calibration}\end{figure}

\paragraph{Calibration across nominal levels.} Figure~\ref{S-fig:calibration} and Supplementary Table~\ref{S-tab:r5} compare interval estimates at all nominal levels with the exact Laplace covariance, for the 102 state contrasts (51 mean log rates and 51 changes from 2007 to 2010) and for all 10{,}659 state-week log rates, at a common budget of products. This is the real-data analogue of a coverage-calibration curve: a calibrated method lies on the diagonal. Three groups emerge. The rank-deficient Lanczos covariance, the stochastic diagonal estimator and the diagonal Laplace approximation are badly miscalibrated: at the nominal 95\% level their contrast intervals contain 0.801, 0.767 and 0.488 of the exact mass, because they lose variance outside the Krylov space or ignore covariances. The Krylov prior update with $\omega=1$, the construction of \citet{schneider2003krylov} and \citet{spantini2015optimal}, errs in the opposite direction (0.981 for contrasts, 0.984 for cells): it assigns prior variance to every unresolved direction and so ignores the data information that the trace captures. All subspace methods that use a trace-matched remainder are close to the diagonal, including randomized Nystr\"om and inverse Lanczos once they are given the remainder of Definition~\ref{def:sigma}; the projected diagonal remainder of Section~\ref{S-sec:diagrem} of the Supplement is the best calibrated for contrasts (0.943). The remainder, not the particular subspace, is what makes a matrix-free covariance usable for interval estimation; among subspaces, the extended Krylov basis gives the smallest divergence at matched cost (Table~\ref{S-tab:bench-us}).

\begin{figure}[htbp]\centering\includegraphics[width=\textwidth]{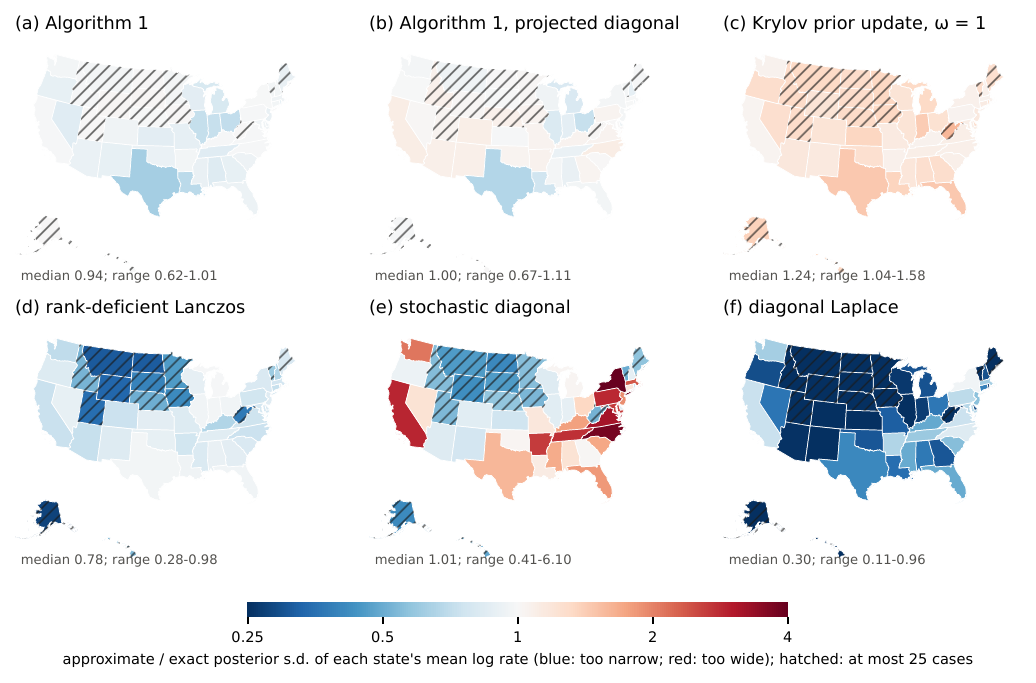}
\caption{Weekly US syphilis: approximate over exact posterior standard deviation of each state's mean log rate at a common budget of about 2{,}200 products (probe seed 0). Blue states have intervals that are too narrow, red states intervals that are too wide; hatched states reported at most 25 cases. Text: median and range over the 51 states.}\label{S-fig:us-accuracy}\end{figure}

\paragraph{Where the approximations fail.} Figure~\ref{S-fig:us-accuracy} maps, for one probe seed, the ratio of approximate to exact posterior standard deviation of each state's mean log rate, the quantity behind panel~(d) of Figure~\ref{S-fig:us-fit}. The errors are not spread evenly. The rank-deficient Lanczos covariance is accurate for the populous states that dominate its Krylov space, but in the fourteen low-count states its median ratio is 0.41, and it falls to 0.28 in Alaska. Its intervals there have less than half the correct width. Diagonal methods fail in the same states: the stochastic diagonal estimator gives a median of 0.51 in the low-count states and 1.23 elsewhere, and the diagonal Laplace approximation gives 0.15 and 0.37, because a state mean over 209 weeks depends on covariances between weeks. The Krylov prior update errs in the other direction everywhere (median 1.24, and 1.30 in the low-count states). Algorithm~1 gives a median of 1.00 in the low-count states and 0.91 elsewhere, and the projected diagonal remainder gives 1.01 and 0.99. Its largest error is in Texas (0.62 for Algorithm~1, 0.67 with the projected diagonal), a high-count state; the base estimator is not uniformly conservative. Figure~\ref{S-fig:us-series} of the Supplement shows the same pattern week by week. In California and New York all three approximations are close to the exact band. In Minnesota (11 cases) and Wyoming (2 cases) the rank-deficient band is a fraction of the exact band, the prior update is too wide, and Algorithm~1 is close to the exact band throughout.

\subsection{Probe-response diagnostics and augmentation on the weekly data}\label{S-sec:r4}
The provisional weekly tables are incomplete for several jurisdictions: 14 of them (AK, HI, IA, ID, ME, MN, MT, ND, NE, SD, UT, VT, WV, WY) report at most 25 primary and secondary syphilis cases in four years. Their mean log rates are weakly identified and are supported on 209 of the 10{,}660 coordinates, the kind of sparse residual direction that Section~\ref{sec:spike-theory} studies. We ran Algorithm~1 and its augmentations with 10 independent probe seeds in four geometries and evaluated every covariance against the exact Laplace covariance from the sparse factorisation (Table~\ref{S-tab:r4-diag} and Supplementary Table~\ref{S-tab:r4-aug}).

The choice of geometry has the largest effect. In the Kronecker geometry the divergence of Algorithm~1 is 447 nats and the low-count jurisdictions are already resolved (mass 0.948); in the Jacobi geometry it is 3{,}756 nats and their intervals contain only 0.42 of the exact mass. The probe responses estimate two features of the residual at no extra cost (Table~\ref{S-tab:r4-diag}). The relative isotropy error $\mathrm{CV}^2(D)$ is estimated accurately in every geometry (7.89 against 7.90; 5.98 against 5.37; 0.23 against 0.23; 0.36 against 0.31 for the four geometries). The noise-reduced estimate of the largest residual scale $\vartheta_1$ is accurate when the residual is strongly spiked with few spikes, as in the original geometry (98.1 against 100.0), and errs upwards when many residual directions have comparable variance, as in the Jacobi geometry (210 against 95.4), so the worst-case ratio $\hat\omega/\tilde\lambda_1^{1/2}$ is then conservative. The conventional eigenvalue overstates $\vartheta_1$ in every geometry, as Theorem~\ref{thm:nr}(a) predicts. Both diagnostics separate the two poor geometries from the two good ones: $\mathrm{CV}^2$ is 7.89 and 5.98 for the original and Jacobi geometries against 0.23 and 0.36 for the prior and Kronecker geometries, and the worst-case ratio is 0.011 and 0.017 against 0.126 and 0.047. Neither detects the failure of the prior geometry, whose remainder is too large rather than too small for many data-dominated directions: its intervals are too wide (mass 0.995) and its divergence is 1{,}532 nats, against 447 for the Kronecker geometry. The diagnostics bound under-dispersion of the remainder; over-dispersion needs the small residual eigenvalues, which the responses do not reveal.

In the Jacobi geometry the residual is not a few spikes on a flat bulk: Algorithm~2 selects 0.6 directions on average and changes the divergence by less than one per cent, so the numerical gain is small. In the Kronecker geometry Algorithm~2 selects 2.2 directions on average and lowers mean divergence across 10 seeds from 447 to 434 nats, more than conventional PCA augmentation (440) or a rank-matched basis (443). Allocating extra Lanczos steps is far more effective (277 nats), at a rank of about 433 instead of 33, the trade-off already seen in Study~B. Appending the 51 state-mean contrasts makes their variances exact (mass 0.950) at one solve each. The stochastic diagonal estimator, with the same products, gives low-count masses of 0.64 because it has no covariances, in particular none with the intercept.

This application also shows why Algorithm~2 recomputes the boundary column of $\hat G_+$. The boundary column of $\hat G$ comes from Gauss quadratures of the boundary probe, whereas the new blocks come from conjugate gradient solves. When the boundary probe has not converged, combining the two can make $\hat G_+$ inconsistent: in one seed the coefficient term of Proposition~\ref{prop:klpyth} rose from 0.3 to 602 nats after augmentation when the quadrature-based column was retained. Recomputing that column with one further solve, as in Algorithm~2, removes the inconsistency in every seed.

\begin{table}[htbp]\centering\small
\caption{Weekly US syphilis ($d=10{,}660$): probe-response diagnostics of Algorithm~1 ($m=30$, $l_b=30$, $N=20$ Rademacher probes, CG tolerance $10^{-6}$) in four geometries, means over 10 probe seeds with MCSE for the divergence. $\hat\omega$: remainder level; $\tilde\lambda_1^{1/2}$: noise-reduced estimate of the largest residual standard deviation scale $\vartheta_1=\|D\|_2$, which is computed exactly from the factorisation (three seeds); $\hat\omega/\tilde\lambda_1^{1/2}$ estimates $\omega/\vartheta_1$, the smallest ratio of approximate to exact variance over contrasts orthogonal to the basis; $\mathrm{CV}^2(D)=(d-k)\tr(D^2)/(\tr D)^2-1$ is the squared relative Frobenius error of the isotropic remainder (Corollary~\ref{S-cor:frob}), estimated by $(d-k)N^{-1}\sum_i\|r_i\|^2/\hat t_N^2-1$ from the same responses; its exact value uses the factorisation. The last two columns give the mean exact Gaussian mass of nominal 95\% intervals for the mean log rate of the 14 jurisdictions with at most 25 reported cases and of the other jurisdictions.}\label{S-tab:r4-diag}
\begin{adjustbox}{max width=\textwidth}\begin{tabular}{lrrrrrrrrrr}\toprule
 & & & \multicolumn{2}{c}{$\vartheta_1$} & \multicolumn{2}{c}{$\omega/\vartheta_1$} & \multicolumn{2}{c}{$\mathrm{CV}^2(D)$} & \multicolumn{2}{c}{state-mean mass}\\
\cmidrule(lr){4-5}\cmidrule(lr){6-7}\cmidrule(lr){8-9}\cmidrule(lr){10-11}
Geometry & KL & $\hat\omega$ & $\tilde\lambda_1^{1/2}$ & exact & estimate & exact & estimate & exact & low-count & other\\\midrule
original ($M=I$) & 5{,}212 (1.29) & 1.004 & 98.1 & 100.0 & 0.011 & 0.010 & 7.89 & 7.90 & 0.385 & 0.828\\
Jacobi ($M=\operatorname{diag}A$) & 3{,}756 (11.7) & 2.717 & 210 & 95.4 & 0.017 & 0.029 & 5.98 & 5.37 & 0.419 & 0.790\\
prior ($M=Q$) & 1{,}532 (0.02) & 0.673 & 5.33 & 1.00 & 0.126 & 0.674 & 0.23 & 0.23 & 0.995 & 1.000\\
Kronecker & 447 (4.04) & 1.027 & 27.3 & 20.6 & 0.047 & 0.050 & 0.36 & 0.31 & 0.948 & 0.910\\
\bottomrule\end{tabular}\end{adjustbox}\end{table}

\subsection{Scaling on simulated contact networks}\label{S-sec:bench-scale}
\begin{figure}[htbp]\centering\includegraphics[width=\textwidth]{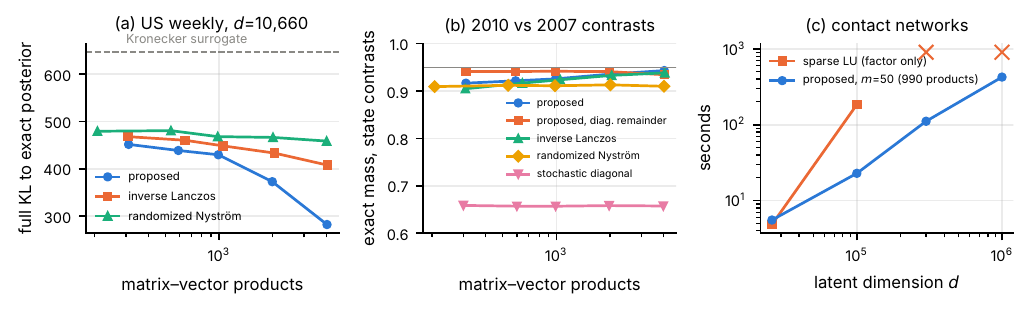}
\caption{(a) Full divergence to the exact Laplace posterior against products for three subspace choices with the same
trace-matched remainder (US weekly syphilis, Kronecker geometry). (b) Exact Gaussian mass in the approximate 95\% intervals for
the 51 state contrasts. (c) Time for a sparse LU of the posterior precision (crosses: failed under the 5 GiB cap or the
time limit) and for the proposed estimator, contact networks of increasing size.}\label{S-fig:bench}\end{figure}

We generate configuration-model networks with the fitted power-law degree distribution of the Kingston, Frontenac, Lennox and
Addington (KFL\&A) syphilis outbreak model of \citet{zhao2025} (exponent 1.738, maximum degree 200), simulate an epidemic by
bond percolation with their fitted transmissibility, and observe infection status for a random 20\% of nodes and for reported
cases (reporting probability 0.2755, their estimate). The latent log-odds are $\eta_v=\mu+z_v$ with
$z\sim N[0,\{\tau(\kappa^2I+L_{\rm graph})\}^{-1}]$, a Bernoulli-logit likelihood and strong network dependence ($\tau=1$,
$\kappa^2=0.01$). The population size of the original analysis is 26{,}000; we increase it to $10^6$. The Laplace
mode is fitted by Newton's method with conjugate gradient solves so that no step needs a factorisation (Table~\ref{S-tab:bench-scale},
Figure~\ref{S-fig:bench}c). The sparse LU took 5 s, 184 s for $d=26{,}001, 100{,}001$, and failed for $d=300{,}001, 1{,}000{,}001$ (timeout $>$ 900 s). The reported approximation times are 6, 23, 111 and 424 seconds. Storage estimates of 26, 98, 295 and 984 MB count the isotropic representation's vectors only. They exclude the diagonal extension, model, solver workspaces and other peak memory costs. The cap applies to the LU attempts.

Reference variances use CG at relative tolerance $10^{-10}$ for a random sample of 200 untested nodes at each of the first three sizes and 100 at the largest size. With nominal 95\% intervals the isotropic remainder gives average reference Gaussian mass near 0.97. The projected diagonal gives 0.947--0.949. For log-odds mean $\eta$ and variance $v$, the probability column measures the mean absolute discrepancy between $g(\eta,\hat v)$ and $g(\eta,v_{\rm ref})$, where $g(\eta,v)=\Phi\{\eta/\sqrt{8/\pi+v}\}$. This compares two evaluations of the same approximation. It does not measure prediction error against simulated infection outcomes.

\begin{table}[htbp]\centering\footnotesize\setlength{\tabcolsep}{3pt}
\caption{Contact networks calibrated to the KFL\&A outbreak model, strong network dependence ($\tau=1$, $\kappa^2=0.01$).
Sparse LU of the posterior precision under a 5 GiB memory cap and a 15-minute limit, against the proposed estimator in the
Jacobi geometry ($m=50$, 990 products; memory for the stored vectors). Accuracy at random untested nodes whose reference
variances were computed by conjugate gradients: reference Gaussian mass in the 95\% interval for the log-odds / mean absolute
difference in the probability proxy ($\times10^{-3}$). The stochastic diagonal estimator uses the same 990 products.}\label{S-tab:bench-scale}
\begin{adjustbox}{max width=\textwidth}\begin{tabular}{lllccccc}\toprule
 & \multicolumn{2}{c}{time, memory} & \multicolumn{4}{c}{95\% mass / probability error ($\times10^{-3}$)} & \\
\cmidrule(lr){2-3}\cmidrule(lr){4-7}
$d$ & sparse LU & proposed & diagonal Laplace & proposed & proposed + diag.\ remainder & stochastic diagonal & ref.\ nodes\\\midrule
26{,}001 & 5 s, 50 MB & 6 s, 26 MB & 0.901 / 12.8 & 0.975 / 41.1 & 0.947 / 1.8 & 0.959 / 3.2 & 200 \\
100{,}001 & 184 s, 698 MB & 23 s, 98 MB & 0.890 / 15.9 & 0.966 / 40.1 & 0.949 / 1.8 & 0.946 / 1.7 & 200 \\
300{,}001 & timeout $>$ 900 s & 111 s, 295 MB & 0.892 / 15.4 & 0.967 / 40.3 & 0.949 / 1.9 & 0.938 / 1.5 & 200 \\
1{,}000{,}001 & timeout $>$ 900 s & 424 s, 984 MB & 0.887 / 16.5 & 0.962 / 41.4 & 0.949 / 1.7 & 0.947 / 1.8 & 100 \\
\bottomrule\end{tabular}\end{adjustbox}\end{table}

\subsection{Study A: further summaries and checks of the theory}\label{S-sec:studya-more}
Supplementary Table~\ref{S-tab:study-a-supp} gives further summaries. The relative error of the reused trace estimate decreases with $d$ for fixed $N$ (Corollary~\ref{S-cor:hd-n}, Proposition~\ref{prop:reuse}), and Rademacher probes reduce it by a factor of two to six. The conventional eigenvalue $\hat\lambda_3$ overstates $\vartheta_3^2$ by a factor of up to 10.6. The noise-reduced $\tilde\lambda_3$ removes this bias but keeps the fixed-$N$ variability of Theorem~\ref{thm:nr}. The selection rule of Algorithm~2 returns $\hat s=3$ in 97\% of all replicates, and in at least 78\% within every cell; the misses occur at the smallest $d$ and $N$.

\paragraph{Checks of the theory.} Supplementary Table~\ref{S-tab:study-a-theory} compares the realised quantities with Theorems~\ref{thm:spikes}(b) and~\ref{thm:kl}. The free estimate $\tilde\lambda_j/\hat\lambda_j$ tracks the limit $1/(1+\psi_j)$ of the squared cosine of the conventional direction: within 0.05 throughout for the strongest spike, and within 0.02 once $d\ge2^{14}$. The realised squared cosine approaches the same limit more slowly and stays below it, by 0.03 to 0.19, because the design keeps $\nu_4^{1/2}/\vartheta_j^2$ fixed (the boundary regime of A-SPCA), so the condition of Theorem~\ref{thm:spikes}(b) holds only approximately. Here there is no initial basis, so $\Gamma_V=0$ and Theorem~\ref{thm:kl} bounds the excess by its angle term alone. This bound holds in every one of the 12{,}800 replicate--method pairs, and its mean is 1.5 to 1.9 times the mean realised excess. For A-SPCA directions it decreases with $d$ (from 6.7 to 3.6 nats with $N=\lceil d^{1/3}\rceil$), and for conventional directions it increases (from 12 to 53), as the theory predicts.

\paragraph{Asymptotic normality.} Supplementary Table~\ref{S-tab:study-a2} checks Corollary~\ref{S-cor:clt} with one spike $\vartheta^2=d^{3/4}$, $d=2^{13}$, and supports of size $k=2$, $16$ and $d$. The standardized noise-reduced eigenvalue has mean near zero and standard deviation near one for both probe laws. Across the 24 cells the mean of $z$ lies within $\pm0.06$ and its standard deviation between 0.96 and 1.07. For Rademacher probes and $k=2$, $M=1$, so intervals based on the Gaussian value $M=2$ over-cover (0.975--0.992). The A-SPCA plug-in $\hat M$ recovers $M$ to two decimals and gives coverage 0.936--0.947. The conventional eigenvalue overstates $\vartheta^2$ by 5--43\%, its bias $\nu_2/(N\vartheta^2)$.

\subsection{County-level data: the fitted model}\label{S-sec:county-fit}
\begin{figure}[htbp]\centering\includegraphics[width=\textwidth]{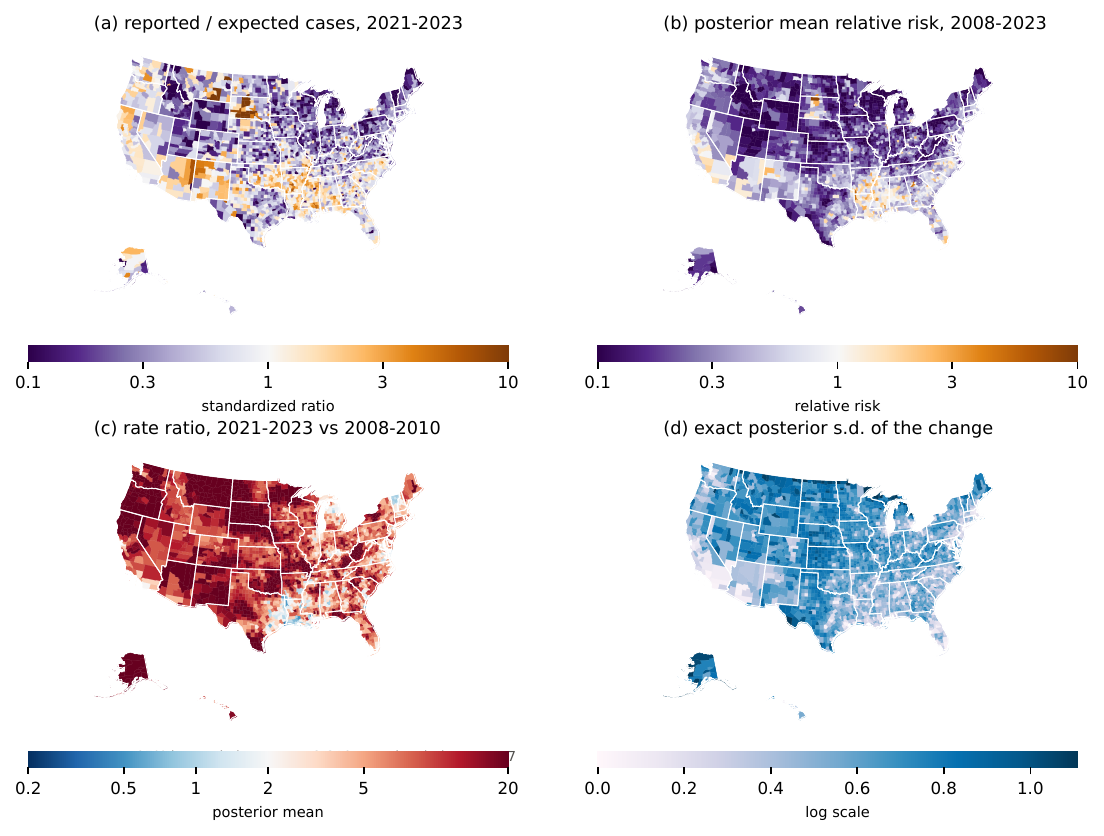}
\caption{Annual primary and secondary syphilis in 3,140 US counties, 2008--2023 ($d=50{,}241$): data and exact Laplace fit. (a) Reported over expected cases, 2021--2023. (b) Posterior mean relative risk, averaged over 2008--2023. (c) Posterior mean rate ratio, 2021--2023 against 2008--2010, including the national increase. (d) Exact posterior standard deviation of the change in log rate. White lines: state boundaries. Alaska and Hawaii are drawn as insets, not to scale.}\label{S-fig:county-fit}\end{figure}
\begin{table}[htbp]\centering\small
\caption{Separate county memory benchmark at seed zero, one process per method. Times include geometry and spectral setup where applicable. Approximate methods stop at construction. Product counts exclude spectral setup and pilot solves. Algorithms 1 and 2 used 1,646 construction products each. The prior and low-rank methods used the rounded mean budget in Table~\ref{tab:county}. Peak memory is the increase above the loaded model. Array sizes cover LU factors, basis arrays or a diagonal, excluding geometry and small coefficient matrices. $^\dagger$Includes all 6,280 contrast solves after 6.2 seconds of factorisation. $^\ddagger$Marginal variances only.}\label{S-tab:r8-cost}
\begin{tabular}{lrrrrr}\toprule
Method & Products & Rank & Seconds & Peak MB & Array MB\\\midrule
Sparse LU + exact contrast variances$^\dagger$ & -- & 50{,}241 & 131.4 & 724 & 269.2\\
Algorithm 1 & 1{,}646 & 51 & 60.4 & 309 & 19.5\\
Algorithm 2 (A-SPCA) & 1{,}646 & 51 & 62.3 & 310 & 19.5\\
Krylov prior update, $\omega=1$ & 1{,}462 & 1{,}462 & 214.1 & 791 & 560.4\\
Rank-deficient Lanczos & 1{,}462 & 1{,}462 & 214.2 & 716 & 560.4\\
Stochastic diagonal$^\ddagger$ & 1{,}389 & 0 & 2.2 & 23 & 0.4\\
\bottomrule\end{tabular}\end{table}
\section{Detailed simulation and application comparisons}\label{S-sec:submission-details}
\subsection{Study B comparisons}\label{S-sec:study-b-details}
Supplementary Table~\ref{S-tab:study-b-4096} reports $d=4096$; Figure~\ref{fig:study-b} and Supplementary Tables~\ref{S-tab:study-b-1024}--\ref{S-tab:study-b-probes} report all map sizes and probe counts. We summarise five findings.

First, the base estimator is miscalibrated exactly where Proposition~\ref{prop:miss} predicts. It reports 28\% of the true variance of the cluster contrasts, and its 95\% intervals cover the cluster truth 62\% of the time, against 95.0\% for the exact Laplace covariance. The estimated total is close to the reference (trace ratio 0.97), so this failure is invisible to trace-based diagnostics.

Second, A-SPCA augmentation nearly triples the captured cluster variance (ratio 0.80), raises cluster coverage to 0.92, and reduces KL from 227 to 202 nats. The paired mean KL reduction is 24.28 nats (Monte Carlo standard error 0.23); the paired increase in cluster coverage is 0.3025 (0.0208), using datasets as the replication unit. It costs 24\% more products: one solve for each of the $\hat s\approx3.6$ selected directions and one for the boundary column (Section~\ref{S-sec:r4}). Conventional PCA augmentation, using the same probes and selection rule at a similar product count, captures less (ratio 0.57, coverage 0.85). Its advantage over the base estimator shrinks as $d$ grows, from a ratio of 0.73 at $d=1024$ to 0.57 at $d=4096$, while A-SPCA stays between 0.79 and 0.82 (Figure~\ref{fig:study-b}a). This is qualitatively consistent with Study~A; the exact-Gaussian theory does not itself cover the Rademacher probes and finite solve tolerances used here. Spending the same rank on Lanczos steps instead (rank-matched) gives ratio 0.32. A-SPCA dominates PCA augmentation at $N=10$, 20 and 40 (Table~\ref{S-tab:study-b-probes}).

Third, a larger Krylov basis is the most accurate option when storage permits. Spending the extra products of Algorithm~2 on Lanczos steps gives $m\approx230$, KL 151 and essentially exact cluster variances, at fewer total products (625), as the projected right-hand sides change the CG iteration counts. It stores eighteen times as many basis columns. The two mechanisms are complementary: with $m=40$, A-SPCA augmentation still lowers KL from 195 to 189 and raises the cluster variance ratio from 0.82 to 0.94, at the cost of about 120 products.

Fourth, the competitors with comparable nominal product budgets that do not use a remainder of this form fail in different ways. The rank-deficient Lanczos covariance resolves the leading directions but has infinite KL, reports 39\% of the total variance, and covers the pointwise truth 72\% of the time. Its total-variance ratio deteriorates from 1.00 at $d=1024$ to 0.39 at $d=4096$, because its rank is fixed by the product budget rather than by $d$. The stochastic diagonal estimator matches the total variance (ratio 1.00), with marginal accuracy comparable to the extended-Krylov variants, but it captures 8\% of the cluster-contrast variance because it discards all covariances. The projected diagonal remainder improves the trace but not the contrasts.

Fifth, no sparse augmentation captures the map-wide trend, a dense smooth direction. The base and A-SPCA fits retain 33\% and 35\% of its variance. The large basis retains 68\%. Appending the five estimand vectors to the basis (five more solves) makes all of their variances exact (ratio 1.000) and their coverage equal to that of the exact Laplace covariance. When accurate uncertainty for a small number of pre-specified contrasts is the objective, including them in the basis is an effective option.

\subsection{Weekly syphilis surveillance at state--week resolution: matched-cost comparison}\label{S-sec:weekly-details}
The weekly comparison uses the same working geometry for all methods and counts inner conjugate gradient iterations. Section~\ref{S-sec:county-details} describes the separate county experiment and its accounting conventions.

We use the public provisional weekly counts of primary and
secondary syphilis from the Morbidity and Mortality Weekly Report for 2007--2010, as distributed with the R package
\texttt{ZIM}, for the 50 states and DC (New York City and upstate New York combined), $209$ weeks and
19{,}803 cases. We multiplied each annual state population by the pooled notification rate, computed as total notifications divided by the sum of the populations over all state-weeks. We used the 2007--2010 totals from the \href{https://github.com/jakevdp/data-USstates}{data-USstates compilation by Jake VanderPlas}, which draws on the US Census Bureau and Wikipedia. The graph aggregates county adjacencies within the contiguous states and DC, then links
Alaska with Washington and Hawaii with California. The model is $y_{it}\sim\operatorname{Poisson}\{E_{it}\exp(\mu+\delta_{it})\}$ with
$\delta\sim N[0,\{\tau R_t(\rho_t)\otimes R_s(\rho_s)\}^{-1}]$, an AR(1) precision in time and a Leroux precision in space, and $\mu\sim N(0,100)$.
It has $d=10{,}660$ latent variables; maximising the
Laplace marginal likelihood with exact log-determinants gives $\hat\tau=0.88$, $\hat\rho_t=0.891$, $\hat\rho_s=0.175$ and a log marginal likelihood of -14{,}158. The
competitors are the randomized Nystr\"om approximation of $A^{-1}$ \citep{halko2011finding} and inverse (shift-invert)
Lanczos, the simplest rational Krylov method, each completed with the same trace-matched remainder from stochastic Lanczos
quadrature; the optimal low-rank prior update of \citet{spantini2015optimal}; the stochastic diagonal estimator of
\citet{bekas2007estimator}; and exact-sample Monte Carlo, which needs the factorisation.

Table~\ref{S-tab:bench-us} and Figure~\ref{S-fig:bench}(a,b) give the results. In the Kronecker geometry the proposed covariance
has divergence 430 at 990 products, against 449 for inverse Lanczos, 468 for the randomized Nystr\"om method and 646 for the Kronecker surrogate alone; at about 4{,}000 products the
values are 283, 408 and 459. The proposed covariance has the smallest divergence at every budget considered. The plug-in estimate tracks the exact divergence closely (424 at 990 products). The stochastic diagonal
estimator gives good marginal variances for cells (mass 0.949), but because it has no covariances its
intervals for state contrasts contain only 0.66 of the exact mass, against 0.926 for the proposed covariance and 0.942 with the projected diagonal remainder of Section~\ref{S-sec:diagrem} of the Supplement.
The diagonal remainder matters most in the prior geometry, where it corrects over-wide intervals (cell mass from
0.990 to 0.947, contrast mass from 0.998 to 0.952). Noise-reduction directions change
the divergence only slightly here (424) because the Kronecker geometry leaves no strong residual spike; Section~\ref{S-sec:r4} examines the probe responses in detail. For the
log-determinant, the deflated estimator and plain stochastic Lanczos quadrature, as used for spatial likelihoods by \citet{liu2022large}, have errors of the same order at these
budgets (mean absolute errors 10.1 and 12.4 over the five budgets), so we claim no advantage for log-determinant estimation.

Direct methods remain competitive at this dimension. The sparse factorisation takes 0.16 seconds
and exact-sample Monte Carlo is the most accurate method for marginal and contrast variances (mass 0.947 and 0.950). At this size the matrix-free method is useful when a single fit must also return samples, divergences and
log-determinants without factorising, not because the factorisation is infeasible.
\begin{table}[htbp]\centering\footnotesize\setlength{\tabcolsep}{3pt}
\caption{Weekly primary and secondary syphilis, 50 states and DC, 2007--2010 (Model I, $d=10{,}660$): matrix-free methods at
about 1{,}000 products and the exact Laplace posterior. KL: full divergence of the reported covariance; plug-in: matrix-free
estimate of the divergence of the exact compression. Cells: the 10{,}659 state-week log relative risks; contrasts: the 51
changes in mean weekly log relative risk from 2007 to 2010. $^\dagger$Needs the sparse factorisation. $^\ddagger$Marginal
variances only; contrast variances from the diagonal alone.}\label{S-tab:bench-us}
\begin{adjustbox}{max width=\textwidth}\begin{tabular}{lrrrrrrrr}\toprule
 & & & \multicolumn{2}{c}{parameter space} & \multicolumn{2}{c}{cells} & \multicolumn{2}{c}{contrasts}\\
\cmidrule(lr){4-5}\cmidrule(lr){6-7}\cmidrule(lr){8-9}
Method & products & sec & KL & plug-in & s.d.\ ratio & mass & s.d.\ ratio & mass\\\midrule
Diagonal Laplace & -- & 0.0 & 7{,}915 & -- & 0.72 & 0.798 & 0.31 & 0.486 \\
Kronecker surrogate $M^{-1}$ & -- & 0.0 & 646 & -- & 1.00 & 0.938 & 0.96 & 0.906 \\
Stochastic diagonal$^\ddagger$ & 990 & 0.2 & -- & -- & 1.06 & 0.949 & 0.47 & 0.657 \\
Randomized Nystr\"om + SLQ remainder & 983 & 0.6 & 468 & -- & 1.01 & 0.942 & 0.97 & 0.911 \\
Inverse (shift-invert) Lanczos + SLQ remainder & 1{,}051 & 0.9 & 449 & -- & 1.00 & 0.940 & 0.96 & 0.924 \\
Proposed, $M=I$ & 990 & 2.5 & 5{,}146 & 4{,}964 & 1.19 & 0.933 & 0.53 & 0.683 \\
Optimal low-rank prior update ($\omega=1$, $M=Q$) & 50 & -- & 1{,}860 & -- & 2.34 & 0.997 & 3.84 & 0.999 \\
Proposed, $M=Q$ & 990 & 3.5 & 1{,}496 & 1{,}499 & 1.92 & 0.990 & 3.15 & 0.998 \\
Proposed, $M=Q$, diagonal remainder & 990 & 3.5 & -- & -- & 1.17 & 0.947 & 1.30 & 0.952 \\
Kronecker geometry, $\omega=1$ & 50 & -- & 437 & -- & 1.00 & 0.940 & 0.95 & 0.918 \\
Proposed, $M$ Kronecker & 990 & 2.9 & 430 & 424 & 1.01 & 0.942 & 0.97 & 0.926 \\
Proposed, $M$ Kronecker, diagonal remainder & 990 & 2.9 & -- & -- & 1.01 & 0.946 & 0.99 & 0.942 \\
Proposed, $M$ Kronecker, + NR directions & 1{,}470 & 5.4 & 424 & -- & 1.01 & 0.943 & 0.97 & 0.928 \\
Proposed, $M$ Kronecker, $m=400$ & 4{,}040 & 43.5 & 283 & 279 & 1.00 & 0.947 & 0.98 & 0.943 \\
Exact-sample MC, $n=100^\dagger$ & -- & 0.6 & -- & -- & 0.99 & 0.947 & 1.01 & 0.950 \\
\bottomrule\end{tabular}\end{adjustbox}\end{table}
\subsection{County-level surveillance, 2008--2023}\label{S-sec:county-details}
\paragraph{Data and model.} The CDC AtlasPlus tables \citep{cdc2026atlasplus} give annual primary and secondary syphilis cases for every US county. We use 2008--2023 for the 50 states and the District of Columbia, with county boundary changes harmonised to 3,140 units. The 470,026 cases are sparse at this resolution: 54\% of county-years have no reported case, and 1,073 counties report at most five cases in sixteen years. The 40 county-years that are suppressed or not reported (Connecticut 2022--2023, Maryland 2021) are treated as missing. Expected counts are the 2019 county population times the national rate of each year. The model of Section~\ref{sec:bench-us} is used with an AR(1) process over the 16 years and a Leroux field over the county adjacency graph, so $d=50{,}241$. The marginal-likelihood estimates are $\hat\tau=2.45$, $\hat\rho_t=0.92$ and $\hat\rho_s=0.89$. The sparse factor of $A$ has 23.5 million nonzeros; it gives the exact posterior variances of the 3,140 county mean log rates and of the 3,140 changes from 2008--2010 to 2021--2023, which serve as the reference. Figure~\ref{S-fig:county-fit} shows the data and the fit. The national rate rose 4.0-fold between the two periods. The exact 95\% interval for the change lies above zero in 2,819 counties and below zero in 7. The posterior standard deviation of the change has median 0.78 on the log scale in the counties with at most five cases and 0.51 elsewhere.

\begin{figure}[htbp]\centering\includegraphics[width=\textwidth]{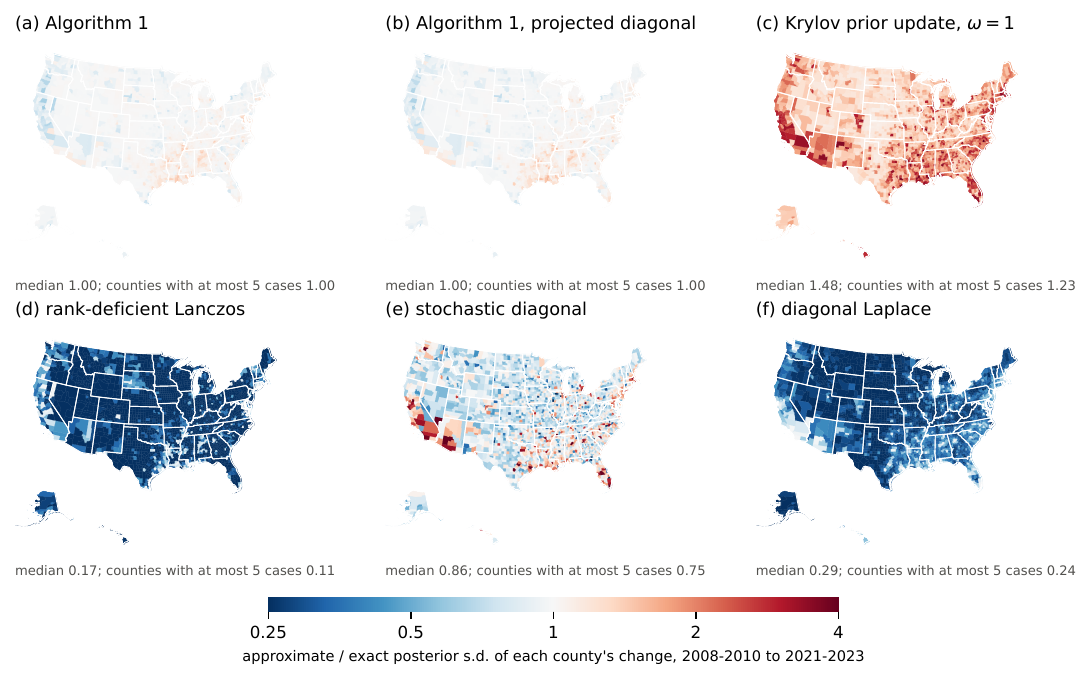}
\caption{County-level syphilis: approximate over exact posterior standard deviation of each county's change in log rate, 2008--2010 to 2021--2023, for probe seed 0. Blue counties have intervals that are too narrow, red counties intervals that are too wide; values are truncated to $[0.25,4]$. Text: median over all counties and over the 1,073 counties with at most five cases.}\label{S-fig:county-accuracy}\end{figure}

\paragraph{Accuracy of approximate covariances.} Algorithm~1 used $m=50$, boundary depth 40, 20 probes and relative CG tolerance $10^{-6}$. The starting vector and probes varied by seed, changing the number of CG iterations. At seeds 0, 1 and 2 the product counts were 1,646, 1,363 and 1,378. Their mean, $4{,}387/3$, rounds to 1,462. The prior update and rank-deficient Lanczos used the corresponding budget at each seed. Stochastic diagonal estimation used a pilot solve to choose the number of probes and averaged 1,156 products. Counts exclude pilot solves and spectral setup. Figure~\ref{S-fig:county-accuracy} maps the ratio of approximate to exact posterior standard deviation of each county's change for one probe seed, and Table~\ref{tab:county} summarises three seeds. The probe responses reveal no residual spike here, so Algorithm~2 adds no direction and coincides with Algorithm~1. Algorithm~1 is calibrated: the exact mass of nominal 95\% intervals is 0.951 for county means and 0.949 for changes. Ninety per cent of counties have a standard-deviation ratio for the change between 0.89 and 1.13, with no difference between the counties with at most five cases and the rest (medians 1.00 and 1.00 for probe seed 0). The projected diagonal remainder gives the same calibration (0.950). The competitors fail in different ways. The Krylov prior update is conservative everywhere (median ratio 1.49), most of all in the populous counties of California, Florida, the South and the Northeast, where the data are most informative and the prior variance is furthest from the posterior variance (for probe seed 0, medians 1.23 in the low-count counties and 1.71 elsewhere). The rank-deficient Lanczos covariance with the same products retains a median of 0.15 of the posterior standard deviation of the change, and 0.11 in the low-count counties for probe seed 0, so its nominal 95\% intervals for changes have exact mass 0.296. Stochastic diagonal estimation is noisy: 90\% of its ratios for the change lie between 0.47 and 2.13 (median 0.90), and it understates the variance of county means, which depends on covariances between years (mass 0.773). The diagonal Laplace approximation ignores those covariances altogether (median ratio 0.29). The timings in Section~\ref{S-sec:county-cost-details} include setup and evaluation of the contrasts.

\paragraph{A second country.} Section~\ref{S-sec:japan} of the Supplement repeats the analysis for weekly notifications in the 47 prefectures of Japan, 2012--2024 ($d=31{,}820$), during which notifications rose 17-fold. The pattern is the same: at about 255 products, Algorithms~1 and~2 are calibrated for prefecture-week rates, prefecture means, changes and the eight regional means (mass 0.949, 0.949, 0.950 and 0.949), the rank-deficient covariance is anti-conservative (0.527 for cells) and the prior update conservative (0.992). With 47 areas the maps are coarse, and the Kronecker geometry nearly whitens a posterior whose temporal process is close to a random walk, so the Japanese data add external validity rather than a new regime.
\subsection{County construction costs and augmentation}\label{S-sec:county-cost-details}
\paragraph{Matched county evaluation.}
We timed each method from the same fitted precision through all 6,280 output variances. We excluded common data loading, model fitting and reference preparation. In separate processes, each using one BLAS thread, we evaluated blocks of up to 200 counties (400 right-hand sides). Sparse LU took 6.21 seconds to factor and 130.86 seconds to evaluate. Algorithm~1 took 85.23 seconds for the Kronecker transform setup, spectral estimation and covariance construction together, and 45.68 seconds for evaluation including transformation of the contrasts. Totals computed before rounding were 137.08 and 130.91 wall seconds, respectively (136.9 and 130.8 CPU seconds). The seed-zero run used the settings of Table~\ref{tab:county}. Its 1,646 construction products and 40 Lanczos products for spectral setup give 1,686 in total. Its mean reference masses were 0.9513 and 0.9493. One shared-machine timing cannot establish a general ranking. This is the only timing comparison used in the main article.

\begin{table}[htbp]\centering\small
\caption{County standard deviation ratios at seed index zero. Percentiles and extremes are over 3,140 counties per row. The last column counts ratios outside $[0.8,1.2]$.}\label{S-tab:county12}
\begin{adjustbox}{max width=\linewidth}
\begin{tabular}{llrrrrrr}\toprule
Remainder & Contrast & Min & 1\% & Median & 99\% & Max & Outside\\\midrule
Isotropic & Mean & 0.675 & 0.860 & 1.008 & 1.148 & 1.845 & 37 \\
Isotropic & Change & 0.590 & 0.768 & 1.003 & 1.324 & 1.511 & 130 \\
Projected diagonal & Mean & 0.688 & 0.840 & 0.997 & 1.318 & 1.707 & 135 \\
Projected diagonal & Change & 0.581 & 0.802 & 1.001 & 1.374 & 1.670 & 150 \\

\bottomrule\end{tabular}\end{adjustbox}\end{table}
Averages across counties can hide local errors. For the isotropic remainder, the smallest standard deviation ratio for a change was 0.590. For consequential individual contrasts one can check $a^\top C a$ by a targeted solve or include the contrast in the retained space.
\paragraph{Separate memory benchmark.} Table~\ref{S-tab:r8-cost} records an earlier run on a two-core machine with one BLAS thread. Its timers stopped at different stages. The 60.4 seconds for Algorithm~1 include setup and construction only. The 131.4 seconds for sparse LU include factorisation and all contrast solves. We use this run to compare memory requirements. The two runs used the same seed-zero Algorithm~1 specification, but their elapsed times come from separate executions. The prior and low-rank methods in the memory benchmark used the rounded three-seed budget of 1,462 products.

\paragraph{Augmentation in a general-purpose geometry.} In the Jacobi geometry ($M=\operatorname{diag}A$), which needs no model structure, Algorithm~1 is far from calibrated on these data: nominal 95\% intervals for county means have exact mass 0.643, and 0.465 for the 1{,}447 counties with at most ten cases in 2008--2023 (three probe seeds). Algorithm~2 selects 1, 2 and 1 directions across the three seeds and changes little (mass 0.644), nor do PCA augmentation (0.643) or a rank-matched basis (0.643); spending the extra products on Lanczos steps, which gives a basis of 943 columns, helps slightly (0.680). The residual left by the Krylov basis here is not a few sparse spikes on a flat bulk, the setting of Section~\ref{sec:spike-theory}, and this three-seed experiment shows no calibration benefit from augmentation; the Kronecker geometry, not augmentation, makes the covariance calibrated. In the three real data sets studied, augmentation changed calibration little; its clear gains are those of Study~B.

\end{document}